\documentclass[11pt,a4paper]{article}
\usepackage[margin=1in,headheight=15pt,headsep=12pt,footskip=29pt]{geometry}
\usepackage{xcolor,amsmath,amssymb,iftex}
\ifPDFTeX
  \usepackage[T1]{fontenc}
  \usepackage[utf8]{inputenc}
  \usepackage{textcomp}
\else
  \usepackage{unicode-math}
  \defaultfontfeatures{Scale=MatchLowercase}
  \defaultfontfeatures[\rmfamily]{Ligatures=TeX,Scale=1}
\fi
\usepackage{lmodern}
\ifPDFTeX\else
\fi
\usepackage{microtype}
\UseMicrotypeSet[protrusion]{basicmath}
\usepackage{longtable,booktabs,array,calc,graphicx,float,caption,needspace,titlesec,fancyhdr}
\usepackage[unicode,hidelinks]{hyperref}
\usepackage{bookmark}
\IfFileExists{xurl.sty}{\usepackage{xurl}}{}
\colorlet{ink}{black}
\colorlet{sea}{black}
\colorlet{mute}{black}
\colorlet{ruleblue}{black}
\colorlet{reference}{black}
\hypersetup{pdftitle={Global Connectivity in Implicit Graphs via Independent Local Computations},pdfauthor={Nick Oak},
  pdfsubject={The Gaussian Moat Problem at Trillion-Prime Scale},
  pdfkeywords={Gaussian primes, bounded steps, tile operators, CUDA},
  hidelinks}
\providecommand{\tightlist}{\setlength{\itemsep}{0pt}\setlength{\parskip}{0pt}}
\let\footnotesize\small
\ifdefined\IfSocketPlugExistsT
  \IfSocketPlugExistsT{build/column/outputbox}{space-footnotes-floats}{%
    \AssignSocketPlug{build/column/outputbox}{space-footnotes-floats}}
\fi
\bookmarksetup{depth=5}
\titleformat{\section}{\color{ink}\Large\bfseries\raggedright}{}{0pt}{}
\titleformat{\subsection}{\color{ink}\large\bfseries\raggedright}{}{0pt}{}
\titleformat{\subsubsection}{\color{sea}\normalsize\bfseries\raggedright}{}{0pt}{}
\titlespacing*{\section}{0pt}{16pt}{10pt}
\titlespacing*{\subsection}{0pt}{14pt plus 3pt minus 2pt}{6pt}
\titlespacing*{\subsubsection}{0pt}{11pt plus 2pt minus 2pt}{5pt}
\renewcommand{\sectionmark}[1]{}
\renewcommand{\subsectionmark}[1]{}
\newcommand{\maprow}[3]{%
  \noindent\hyperref[#1]{\makebox[3.1em][l]{\textbf{#2}}\textcolor{ink}{#3}%
    \enskip\textcolor{ruleblue}{\dotfill}\enskip\pageref*{#1}}\par}

\title{Global Connectivity in Implicit Graphs via Independent Local Computations}
\author{Nick Oak}
\date{31 December 2026}
\renewcommand{\maketitle}{%
  \thispagestyle{plain}
  \vspace*{3mm}
  \begin{center}
  {\LARGE Global Connectivity in Implicit Graphs\\[.2em]via Independent Local Computations\par}
  \vspace{2.5mm}
  {\Large\itshape The Gaussian Moat Problem at Trillion-Prime Scale\par}
  \vspace{1.6mm}
  {\large Nick Oak\par}
  \vspace{-.3mm}
  {\includegraphics[width=21mm]{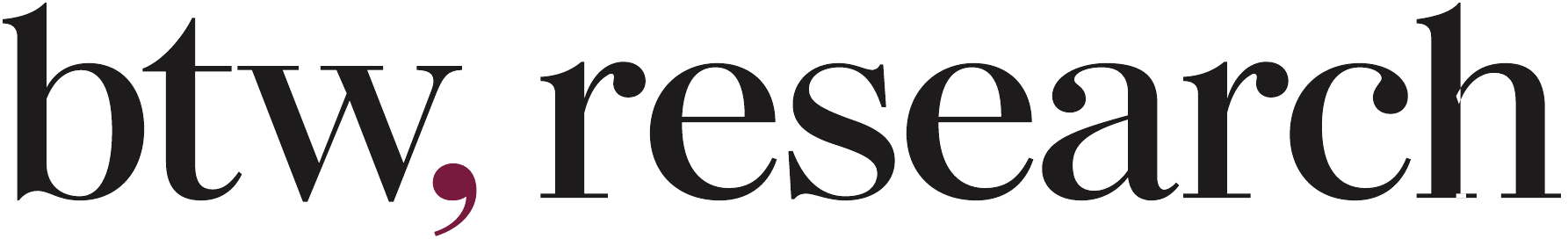}\par}
  \vspace{.1mm}
  {\small 31 December 2026\par}
  \end{center}
  \vspace{3mm}}
\begin{document}
\maketitle
\Needspace{7\baselineskip}
\phantomsection
\subsection*{\makebox[\linewidth][c]{Abstract}}\label{tilesec:intro-0}

In 2004 Tsuchimura used 38 CPUs at 1.4~GHz\begingroup\renewcommand{\thefootnote}{\fnsymbol{footnote}}\footnote[1]{Each of the 19 machines had two single-core Intel Pentium III CPUs, giving 38 cores (\hyperref[tilesec:2.4]{\S2.4}).}\endgroup{} for about 80 hours to determine how far one could travel from zero among the Gaussian primes in steps of at most \(\sqrt{32}\). On one RTX 4090 and its host CPU we recovered his farthest prime and his count of \(103\,711\,268\,594\) reachable primes in one octant. Our fixed-radius census took \textbf{9.4 minutes}, a \textbf{roughly 500-fold difference in elapsed time} between the two systems.

Tsuchimura had parallelised prime generation. Connectivity was the bottleneck.

We show how to divide the connectivity calculation itself into independent jobs. Each job can generate its part of the graph, compute local connectivity and discard the graph before any neighbour has begun. Two neighbours independently find and order the connected groups in their common strip. Our \textbf{Tile Operator} reports how these groups connect within each job. We join the reports by matching list entries, without exchanging vertex coordinates or testing any further adjacencies in the original graph.

We ask whether a walk confined to an annulus can come within one jump length of both boundary circles. \textbf{We prove that the local and subsequent streaming reductions preserve the answer exactly} and formalise the proof in Lean 4. For the crossing test alone at \(\sqrt{32}\), the GPU sent the host \(12.23\) GB of tile reports for approximately \(139\) billion distinct primes, an average of \textbf{0.704 bits per prime}.

For jumps of at most \(\sqrt{40}\) we found a separating annulus in May 2026, giving the \textbf{upper bound} \(|z|<855\,262\,145-\sqrt{40}\) for every point reachable from zero. Tinsman later found the farthest reachable prime at a distance of about \(834\,831\,720\). Repeating our scan in December, we covered an estimated 5.45 trillion primes in 8.62 hours. The host processed 688.6 GB of reports as they arrived. Its observed peak resident memory stayed below 449 MiB.

We also use the method to explore the structure of connectivity beyond the reach of zero. With jumps of at most six units we found a walk starting just beyond that limit. We traced its entire component in the plane. \textbf{None of its \(215\,967\,229\) primes is reachable from zero.} Yet the nearest lies some \(23\,615\) units inside the circle through the farthest prime we can reach.

\vspace{8mm}
{\small
\hyperref[tilecontents]{How to read this paper and contents\enskip\pageref*{tilecontents}}\qquad \hyperref[tileindex]{Figures\enskip\pageref*{tileindex}}\par}
\clearpage

\markright{Global Connectivity in Implicit Graphs}
\section{How to read this paper}\label{tilecontents}
\newcommand{\gotoSec}[1]{\hyperref[tilesec:#1]{\S#1}}
\newcommand{\stepref}[2]{\noindent\hyperref[tilesec:#1]{%
  \makebox[2.74em][l]{\textbf{#1}}#2\enspace\dotfill\enspace\pageref*{tilesec:#1}}\par}
\begingroup
\linespread{1}\fontsize{10pt}{14.2pt}\selectfont
\setlength{\parskip}{4pt}
We came to this problem through engineering and a certain fondness for difficult problems. Computational mathematics is familiar ground. In analytic number theory we are very much guests.
\par
In the best traditions of overengineering, we have tried to make one paper serve three readers. We appear to have written a monograph. All three routes begin with \gotoSec{1}. For the distinction between finding a barrier and reaching it, see \gotoSec{1.4} and \gotoSec{1.5}. For the choice of radius in the census see \gotoSec{6.2.1}.
\par
\textbf{Computational mathematics.} Compare earlier methods in \gotoSec{2}. Read \gotoSec{3.1} and the opening of \gotoSec{3.2}, then join two reports by hand in \gotoSec{3.2.5}. For the full scan continue through \gotoSec{3.4.2}. The checks and experiments are in \gotoSec{5} and \gotoSec{6}.
\par
\textbf{The mathematical argument.} Read \gotoSec{3.1}, the opening of \gotoSec{3.2} and the example in \gotoSec{3.2.5}. Follow the proof from \gotoSec{4.1} and the assumptions in \gotoSec{4.2} to \hyperref[tileres:14]{Theorem~14 on p.~\pageref*{tileres:14}}. For Lean see \gotoSec{4.9}.
\par
\textbf{Implementation.} Continue with \gotoSec{3.1}. Follow one job through \gotoSec{3.2}, lay out the grid in \gotoSec{3.3}, combine the answers in \gotoSec{3.4} and schedule the work in \gotoSec{3.5}. Appendices A and B give the details.
\par
For other graphs see \gotoSec{4.10} and \gotoSec{7.6}. The link at the \hyperref[tilecall:A.1]{end of \S3.2.1} leads to \hyperref[tilesec:A.1]{A.1} on dividing the prime search among GPU threads. Both ends of each note link back to its main discussion. From any other reference, use your reader’s \emph{Previous View} command to retrace your steps.
\par
\emph{A note on dates.} We began work on the algorithm in March 2026 and published code and results on GitHub as we went. By December the general problem had been settled and some of our code had already found a use in another researcher's work (\gotoSec{2.6}).\par
\endgroup
\subsection*{Contents}
\begingroup\linespread{1}\fontsize{10pt}{10.75pt}\selectfont
\setlength{\parskip}{0pt}
\renewcommand{\maprow}[3]{\noindent\hyperref[#1]{%
  \ifx\relax#2\relax\else\makebox[1.4em][l]{\textbf{#2}}\fi#3%
  \hspace{.28em}\dotfill\hspace{.28em}\pageref*{#1}}\par}
\noindent\begin{minipage}[t]{.56\linewidth}\setlength{\parskip}{0pt}
\maprow{tilesec:1}{1}{The Gaussian moat problem}
\maprow{tilesec:2}{2}{Previous methods and the computational challenge}
\maprow{tilesec:3}{3}{The algorithm}
\maprow{tilesec:4}{4}{Analytical correctness}
\maprow{tilesec:5}{5}{From the proof to a checked computation}
\maprow{tilesec:6}{6}{Results and performance}
\maprow{tilesec:7}{7}{Further results and open questions}
\end{minipage}\hfill%
\begin{minipage}[t]{.405\linewidth}\setlength{\parskip}{0pt}
\maprow{tilesec:intro-75}{}{Software and computational records}
\maprow{tilesec:intro-76}{}{Thanks}
\maprow{tilesec:intro-77}{}{On the use of AI}
\maprow{tilesec:intro-78}{}{References}
\maprow{tileindex}{}{Figures}
\end{minipage}\par
\endgroup
\subsection*{Technical appendices}
\begingroup\small\noindent
\begin{minipage}[t]{.492\linewidth}\setlength{\parskip}{0pt}\linespread{1.0}\fontsize{10pt}{10.9pt}\selectfont
\hyperref[tilesec:A]{\textbf{A. CUDA}}\par
\stepref{A.1}{Sieving and testing in parallel}
\stepref{A.2}{Concurrent unions in the halo}
\stepref{A.3}{Ordering ports on the GPU}
\stepref{A.4}{Collar tests and packing}
\stepref{A.5}{A full-size tile and its report}
\vspace{3pt}
\hyperref[tilesec:B]{\textbf{B. Host}}\par
\stepref{B.1}{Updating the frontier on the CPU}
\stepref{B.2}{Scheduling and tracing a walk}
\vspace{3pt}
\hyperref[tilesec:C]{\textbf{C. Verification}}\par
\stepref{C.1}{Varying the radii}
\stepref{C.2}{Arithmetic and storage checks}
\stepref{C.3}{Two complete path certificates}
\stepref{C.4}{What the independent checks cover}
\stepref{C.5}{Counts and timing intervals}
\end{minipage}\hfill%
\begin{minipage}[t]{.492\linewidth}\setlength{\parskip}{0pt}\linespread{1.0}\fontsize{10pt}{10.9pt}\selectfont
\hyperref[tilesec:D]{\textbf{D. Measurements}}\par
\stepref{D.1}{Time and memory in a full scan}
\stepref{D.2}{Early exit and complete scans}
\stepref{D.3}{The CUDA corrections}
\stepref{D.4}{Independent CPU scans}
\stepref{D.5}{The K26 and K32 censuses}
\stepref{D.6}{Pairs of timed runs}
\stepref{D.7}{The K34 join and detour}
\stepref{D.8}{Counting crossings at each width}
\stepref{D.9}{Certifying compulsory jumps}
\stepref{D.10}{Measuring the island}
\vspace{3pt}
\hyperref[tilesec:E]{\textbf{E. Proofs}}\par
\stepref{E.1}{Coverage and radial tests}
\stepref{E.2}{Collars and witnesses}
\stepref{E.3}{Attaining the height bound}
\stepref{E.4}{Counting live classes}
\stepref{E.5}{The minimum message}
\vspace{3pt}
\hyperref[tilesec:F]{\textbf{F. Lean}}\par
\stepref{F.1}{From the lattice to the frontier}
\stepref{F.2}{Two complete calculations}
\stepref{F.3}{Counting each reachable prime once}
\stepref{F.4}{A detour via a representative}
\end{minipage}\par
\endgroup

\clearpage
\markright{1. The Gaussian moat problem}
\section{1. The Gaussian moat problem}\label{tilesec:1}

What, after all, is the Gaussian moat problem?

Mark the ordinary primes on the number line. Starting at 2, we can get as far as 89 by jumping from prime to prime, at most six units at a time. The next prime is 97. There is no way round the gap.

Now mark the Gaussian primes in the plane. What would it take to stop us here? A gap in one direction leaves us free to go round it. To put an upper bound on how far we can get, we must account for every possible detour.

For any fixed jump limit the set of points we can reach is finite (\hyperref[tilesec:1.3]{§1.3}). How far does it extend? How many primes does it contain? Even a computation that gets the farthest prime exactly right can miss hundreds of millions of reachable primes (\hyperref[tilesec:6.3]{§6.3}).

\Needspace{7\baselineskip}
\subsection{1.1. Gaussian primes}\label{tilesec:1.1}

The Gaussian integers are \[
\mathbb Z[i]=\{a+bi : a,b\in\mathbb Z\},\qquad i^2=-1.
\] Writing \(\mathbb P\) for the ordinary positive primes, the Gaussian primes are exactly \[
\begin{aligned}
\mathcal P={}&\{a+bi\in\mathbb Z[i]:ab\ne0,\ a^2+b^2\in\mathbb P\}\\
&{}\cup\{\pm p,\pm ip:p\in\mathbb P,\ p\equiv3\pmod4\}.
\end{aligned}
\]

These numbers play the role of primes when both real and imaginary integer parts are allowed. Geometrically, \(a+bi\) is the lattice point \((a,b)\). The \textbf{origin} is \((0,0)\).

For \(z=a+bi\) we write \(|z|\) for its distance from the origin and \(N(z)=|z|^2=a^2+b^2\) for its Gaussian norm. Thus \(N(2+i)=5\), whereas the distance of \(2+i\) from the origin is \(\sqrt5\).

The formula gives two tests. Away from the axes, a point is prime exactly when the sum of its squared coordinates is an ordinary prime. On either axis, its distance from the origin must be an ordinary prime that leaves remainder \(3\) when divided by \(4\), such as \(3\), \(7\) or \(11\).

For example, \(2+i\) is Gaussian prime because \(2^2+1^2=5\) is an ordinary prime. The number \(5\) (that is, \(5+0i\)) is not Gaussian prime, since \[
5=(2+i)(2-i).
\] Allowing complex integer factors therefore changes which numbers are prime. \(5\) can now be factored, whereas \(3\) remains prime. See \href{https://kconrad.math.uconn.edu/blurbs/ugradnumthy/Zinotes.pdf\#page=33}{Conrad, Theorem 9.9} for this classification.

\begin{figure}
\centering
\includegraphics[width=0.7\linewidth,height=\textheight,keepaspectratio]{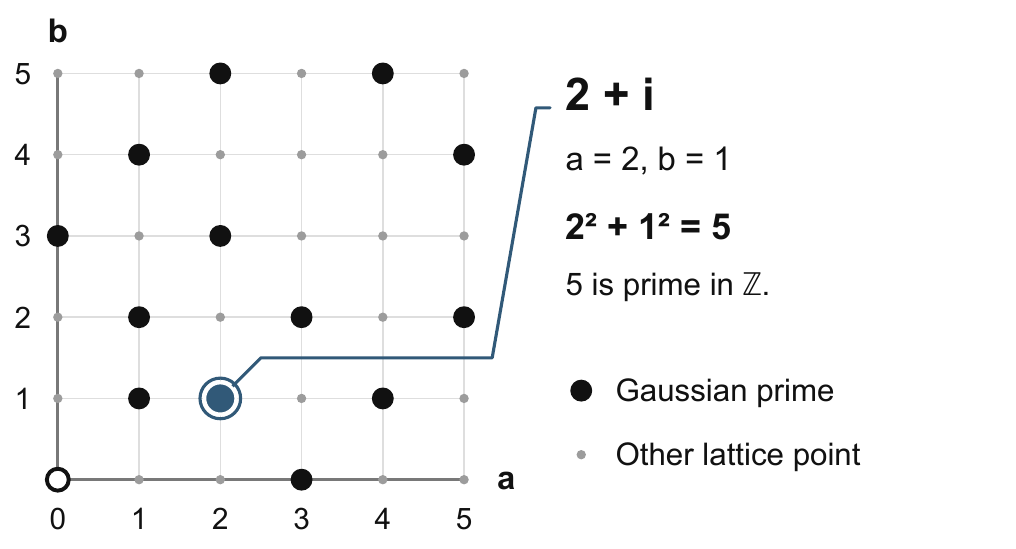}
\caption{Gaussian primes (large filled dots) among the integer lattice points. The ringed prime is \(2+i\). The origin is not prime.}
\label{tilefig:1}
\end{figure}

\Needspace{0.40\textheight}

\textbf{Symmetry.} Reflections across the axes and diagonals preserve Gaussian primality and Euclidean distances. In particular, \[
a+bi\in\mathcal P\quad\Longrightarrow\quad
\pm a\pm bi,\ \pm b\pm ai\in\mathcal P.
\] The prime pattern is therefore repeated in eight \(45^\circ\) sectors, called \emph{octants}. We use the octant \(0\le a\le b\), immediately to the right of the positive imaginary axis.

\begin{figure}
\centering
\includegraphics[width=0.7\linewidth,height=\textheight,keepaspectratio]{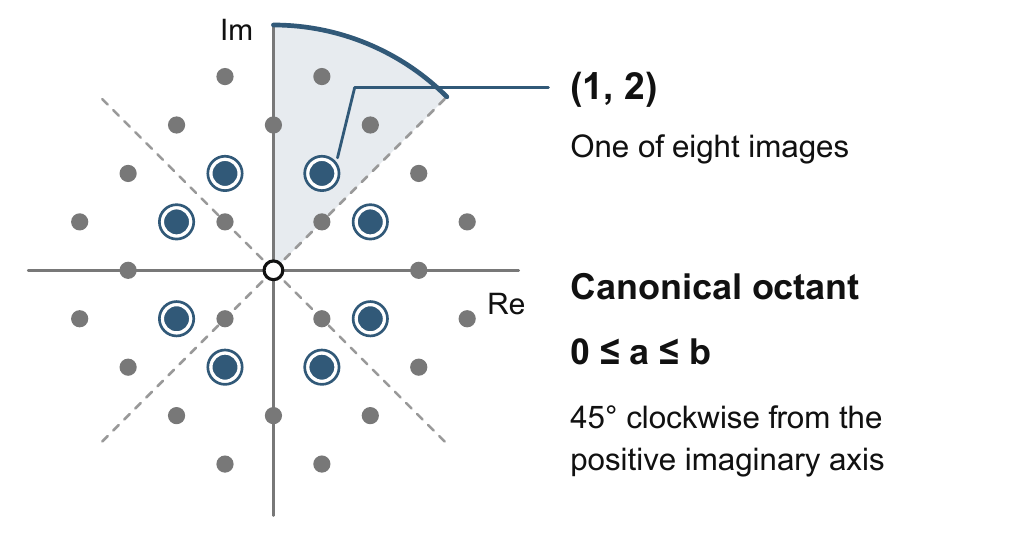}
\caption{Reflection symmetry of actual Gaussian primes. The eight ringed points are the images of \((1,2)\) under these symmetries. The shaded sector is our canonical octant, \(0\le a\le b\).}
\label{tilefig:2}
\end{figure}

\Needspace{7\baselineskip}
\subsection{1.2. Bounded jumps}\label{tilesec:1.2}

Following \href{https://www.keisu.t.u-tokyo.ac.jp/data/2004/METR04-13.pdf\#page=3}{Tsuchimura}, define a graph \(G_K\) on \(\mathcal P\cup\{0\}\) for a fixed positive integer \(K\). Distinct vertices \(p=a+bi\) and \(q=c+di\) are joined when \[
|p-q|^2=(a-c)^2+(b-d)^2\le K.
\]

\Needspace{6\baselineskip}

Imagine an impala\footnote{\label{tilefn:01-problem-impala} An impala rather than a frog: a better long jumper, with adults capable of leaps up to 10 metres (\href{https://www.zoo-palmyre.fr/en/impala}{Zoo de La Palmyre}). I have always wanted to tame an impala; teaching it to cross stepping stones seemed a good start.} that can jump no farther than \(\sqrt K\). Each edge represents one permitted jump. Only the endpoints and the distance between them matter. A jump may pass over nonprime points.

\begin{figure}
\centering
\includegraphics[width=0.9\linewidth,height=\textheight,keepaspectratio]{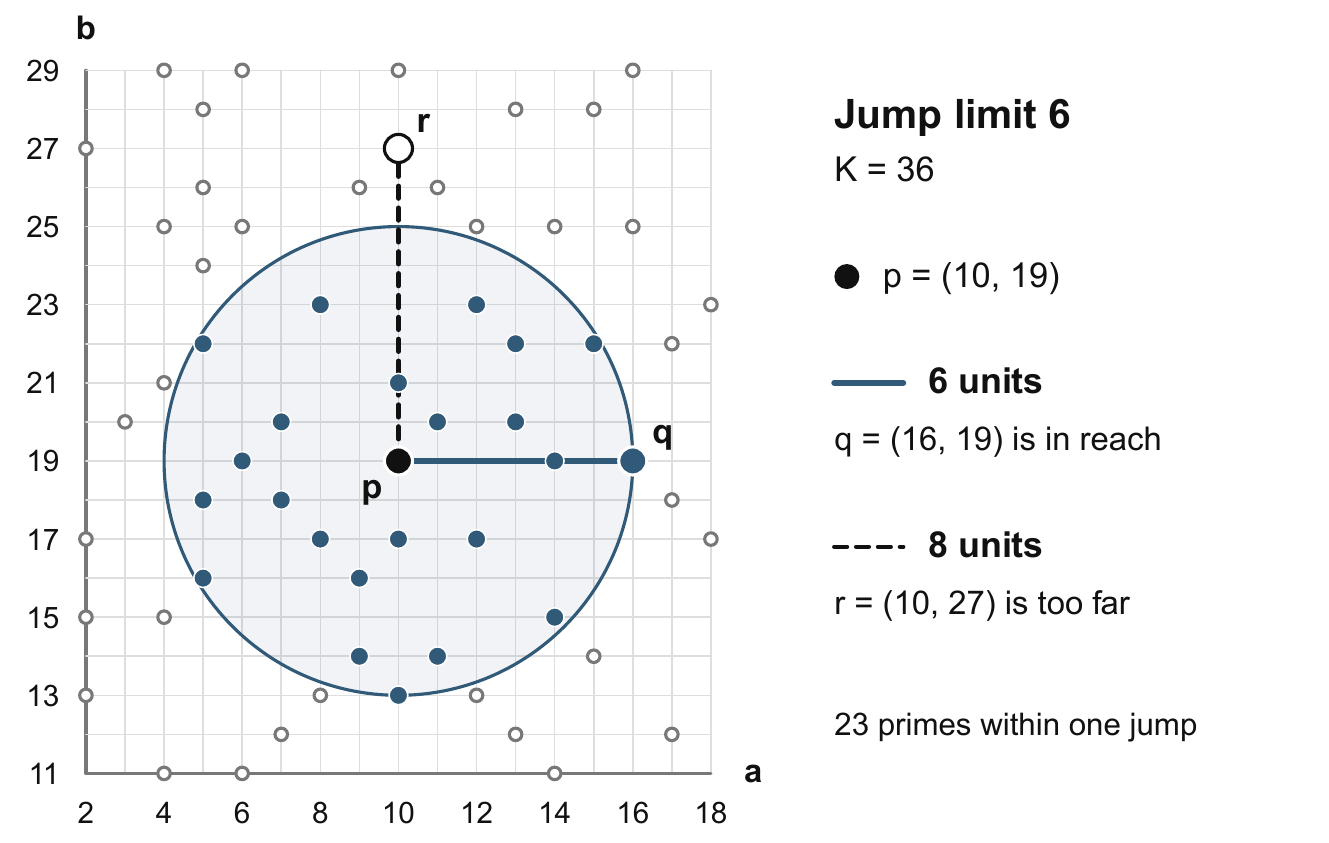}
\caption{Actual Gaussian primes near \(p=(10,19)\). A jump to \(q=(16,19)\) on the circle of radius \(6\) is allowed. The jump to \(r=(10,27)\) is too long. Hollow dots lie beyond the jump limit.}
\label{tilefig:3}
\end{figure}

Throughout the paper, \(K\) denotes the \textbf{squared} jump limit. K36 means \(K=36\). For \(K=36\), the maximum jump length is \(6\). From \((10,19)\), a jump to \((16,19)\) is exactly \(6\) units long and is allowed, whereas \((10,27)\) is \(8\) units away and cannot be reached in one jump. All three points are Gaussian primes. \hyperref[tilefig:3]{Figure~3} illustrates these two jumps.

\Needspace{7\baselineskip}
\subsection{1.3. Escape and moats}\label{tilesec:1.3}

Start the impala at the origin with jump limit \(\sqrt K\). Allow it as many jumps as it likes and consider all the places it can reach. Can it get arbitrarily far from the origin?

Let \(C_K(0)\) denote this reachable set, the \textbf{connected component of the origin}. Escape to infinity is possible for some finite jump limit exactly when \[
\exists K\in\mathbb N_{>0}\;\forall R>0\;\exists p\in C_K(0):\quad |p|>R.
\]

The order of the quantifiers matters. We choose a single jump limit before we are told how far we must go. If the reachable set is finite, no choice of route leads out of it. We call this obstruction a \textbf{moat}.

\begin{figure}
\centering
\includegraphics[width=0.95\linewidth,height=\textheight,keepaspectratio]{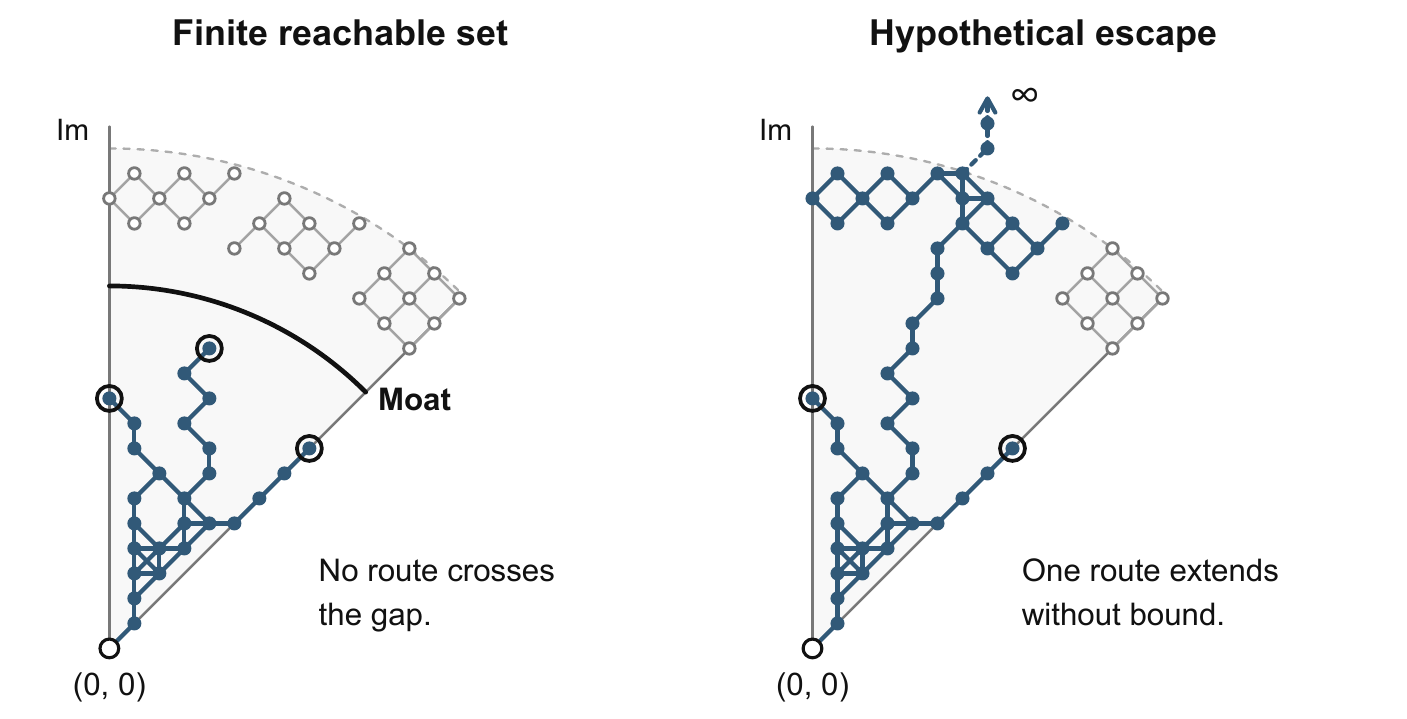}
\caption{Two schematic alternatives for a fixed jump limit, shown in the octant beside the positive imaginary axis. On the left a moat blocks all routes. On the right some routes end, but one continues without bound. Filled dots mark points reachable from the origin. Rings mark selected branch ends. Neither panel shows computed Gaussian-prime data. The theorem below rules out the right-hand case for Gaussian primes.}
\label{tilefig:4}
\end{figure}

The moat need not be circular or a prime-free strip. It means that no permitted jump leads out of the finite reachable set. The \textbf{Gaussian moat problem} asks whether such a moat exists for \textbf{every finite} \(K\).\footnote{\label{tilefn:01-problem-history} \href{https://doi.org/10.1080/00029890.1998.12004889}{Gethner, Wagon and Wick (p.~327)} trace the question to Basil Gordon in 1962. \href{https://web.archive.org/web/20241212042457id_/https://renyi.hu/~p_erdos/1977-27.pdf\#page=27}{Erdős (p.~69)} recalled hearing it from Theodore Motzkin the next year. The question is catalogued as \href{https://www.erdosproblems.com/952}{Erdős problem 952}.} Equivalently, is it true that \[
\forall K\in\mathbb N_{>0},\qquad C_K(0)\text{ is finite}\,?
\] The barrier may lie at a different distance for each \(K\). Finding a moat for one jump limit therefore does not settle the problem. The usual formulation allows the walk to start at any Gaussian prime.\footnote{\label{tilefn:01-problem-origin} The usual formulation asks for an infinite bounded-step sequence of distinct Gaussian primes, without fixing its starting point. To start such a walk at the origin, enlarge the bound if necessary to include the first jump. Conversely, an unbounded origin component contains an infinite simple path because the graph has finite degree.}

\textbf{A moat exists for every finite jump limit.} In \href{https://github.com/openai/math/blob/adc7f1241b42e322a6451854ab7e4b4c146bf78a/preprints/Bounded-Step-Walks-on-Gaussian-Primes-September-26-2026/paper.pdf}{\emph{Bounded-Step Walks on Gaussian Primes}, Theorem 1.1}, OpenAI proves a stronger statement. Fix the jump limit and consider the graph on the Gaussian primes alone. There is a common finite bound \(B\) on the number of primes in \textbf{every} connected component of this graph. The paper is accompanied by a \href{https://github.com/openai/math/blob/adc7f1241b42e322a6451854ab7e4b4c146bf78a/lean/OAI/NumberTheory/GaussianMoat/Main.lean\#L99-L103}{Lean formalisation}.

In our graph we have added the origin. Only finitely many primes are within one jump of it, so it can join only finitely many of these components. Take a shortest route from the origin to any reachable prime. After its first jump it stays in one prime component, visiting each prime at most once. Hence the route has at most \(B\) jumps and ends within \(B\sqrt K\) of the origin. The paper does not state a numerical value of \(B\) for jumps of six units.

\Needspace{7\baselineskip}
\subsection{1.4. A finite test for a moat}\label{tilesec:1.4}

Knowing that a moat exists leaves us to locate one. For six-unit jumps (\(K=36\)), \href{https://www.keisu.t.u-tokyo.ac.jp/data/2004/METR04-13.pdf\#page=11}{Tsuchimura (§4)} placed the reach from zero below \(80\,015\,782\). We may be stopped much sooner. Enumerating the enclosed octant would involve roughly \(88\) trillion primes.\footnote{\label{tilefn:01-problem-density} \href{https://www.keisu.t.u-tokyo.ac.jp/data/2004/METR04-13.pdf\#page=7}{Tsuchimura, §2, p.~5}, gives the octant count \(N(R)\sim R^2/(4\log R)\). Dividing by the sector's lattice-point estimate \(\pi R^2/8\) gives density \(2/(\pi\log R)\). At \(R=80\,000\,000\), these leading estimates are \(8.79\times10^{13}\) and \(3.50\%\). They count all primes in the sector, not only those reachable from the origin, and are not exact counts.}

\begin{figure}
\centering
\includegraphics[width=0.9\linewidth,height=\textheight,keepaspectratio]{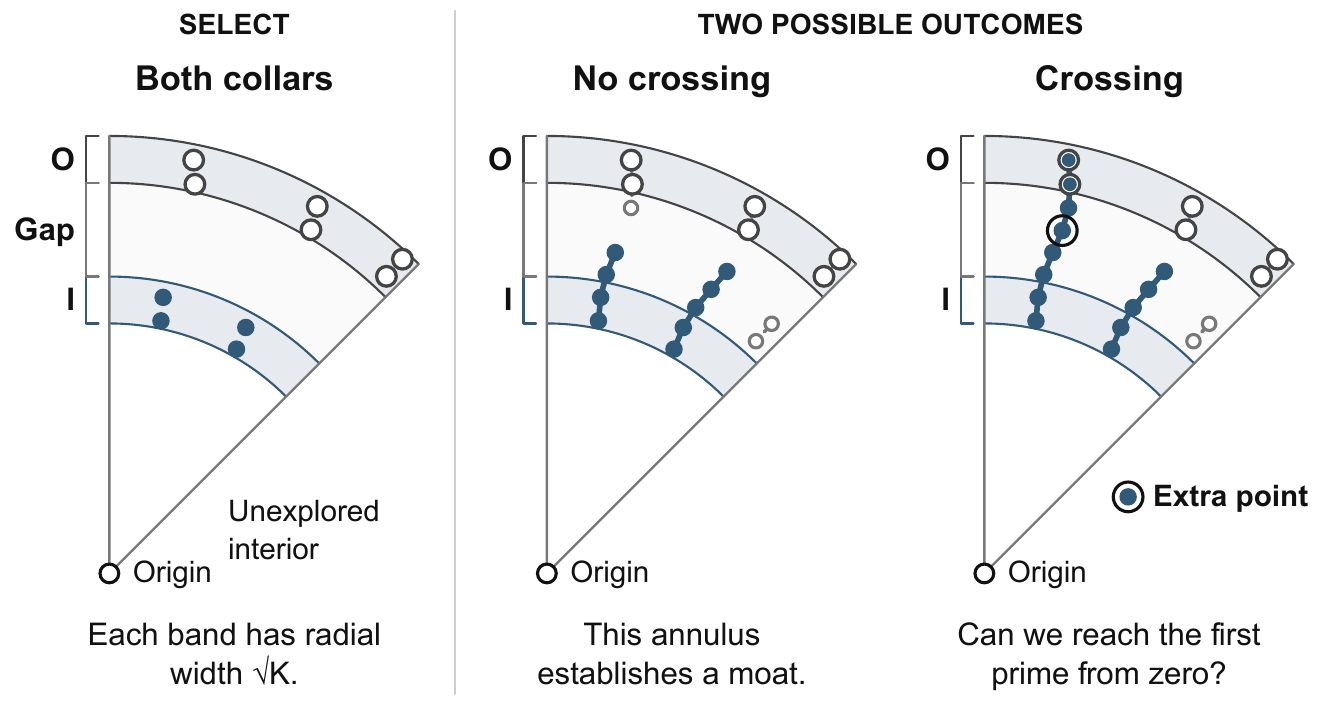}
\caption{Boundary sets and two possible outcomes. Filled dots mark points connected to \(I\). Points in the outer band belong to \(O\). In the right-hand panel a single extra point, ringed, completes a crossing. The points in this octant are schematic. The interior has not been searched.}
\label{tilefig:5}
\end{figure}

Consider just the closed \emph{annulus} between two circles about zero (\hyperref[tilefig:5]{Figure~5}). Along each circle take a \emph{collar} of radial width \(\sqrt K\), leaving a positive gap. No jump can skip a collar, since the radius changes by at most \(\sqrt K\).

Let \(I\) and \(O\) contain all primes in the inner and outer collars respectively. The collars select primes by position, not by connectivity. Two primes in the same collar need not connect. We test every prime in \(I\) as a possible starting point and every prime in \(O\) as a possible destination.

Include every prime in the annulus, gap and collars alike. A \emph{crossing} is a path within it from \(I\) to~\(O\).

\textbf{If no crossing exists, a walk from zero must stay strictly inside the near edge of the outer collar.} Indeed, stop the walk when it first reaches that far. Its last entry into the annulus must have been in \(I\), giving a crossing. We shall prove this even for walks that turn back towards the origin (\hyperref[tilesec:4.7]{§4.7}).

Ruling out all crossings gives an \textbf{upper bound}. A \textbf{lower bound} requires a route from zero. A crossing alone supplies none, since its starting prime may be unreachable.

\Needspace{7\baselineskip}
\subsection{1.5. A worked example with jumps of two units}\label{tilesec:1.5}

We shall find exactly how far a walk from the origin can go, then exhibit a crossing entirely beyond its reach.

Take \(K=4\). It suffices to work in the octant \(0\le a\le b\). To see why, fold the plane along the axes and then the diagonal, taking absolute values and putting the smaller coordinate first. Each fold preserves distance from the origin and Gaussian primality. Folding cannot increase the distance between two points. A permitted jump therefore remains permitted, unless its ends coincide, in which case we omit it. Conversely, every route in the octant is already a route in the plane. \hyperref[tilesec:4.7]{Section~4.7} gives the general argument.

\textbf{Start at the origin.} Visit every prime within one jump. From each newly reached prime visit all its neighbours, until no new prime appears. In our octant this gives 92 primes. The farthest is \((17,42)\), with \(N(17+42i)=2053<46^2\). We can check the stopping condition by trying all 12 nonzero integer steps of length at most two from each of the 92 primes and folding the destinations back into the octant.

\textbf{Start in a collar.} Draw circles of radii 46 and 58. Here is a crossing, written as pairs of integer coordinates. \[
(19,44),\ (19,46),\ (20,47),\ (20,49),\ (20,51),\ (20,53).
\] All six points are off the axes. Their squared distances from the origin are ordinary primes, so all six are Gaussian primes. Their consecutive squared distances are \(4,2,4,4,4\). The first Gaussian norm is \(2297\), between \(46^2\) and \(48^2\). The last is \(3209\), between \(56^2\) and \(58^2\). The walk connects the two collars. Even its first point is out of reach from zero.

\begin{figure}
\centering
\phantomsection\label{tileexample}
\includegraphics[width=1\linewidth,height=\textheight,keepaspectratio]{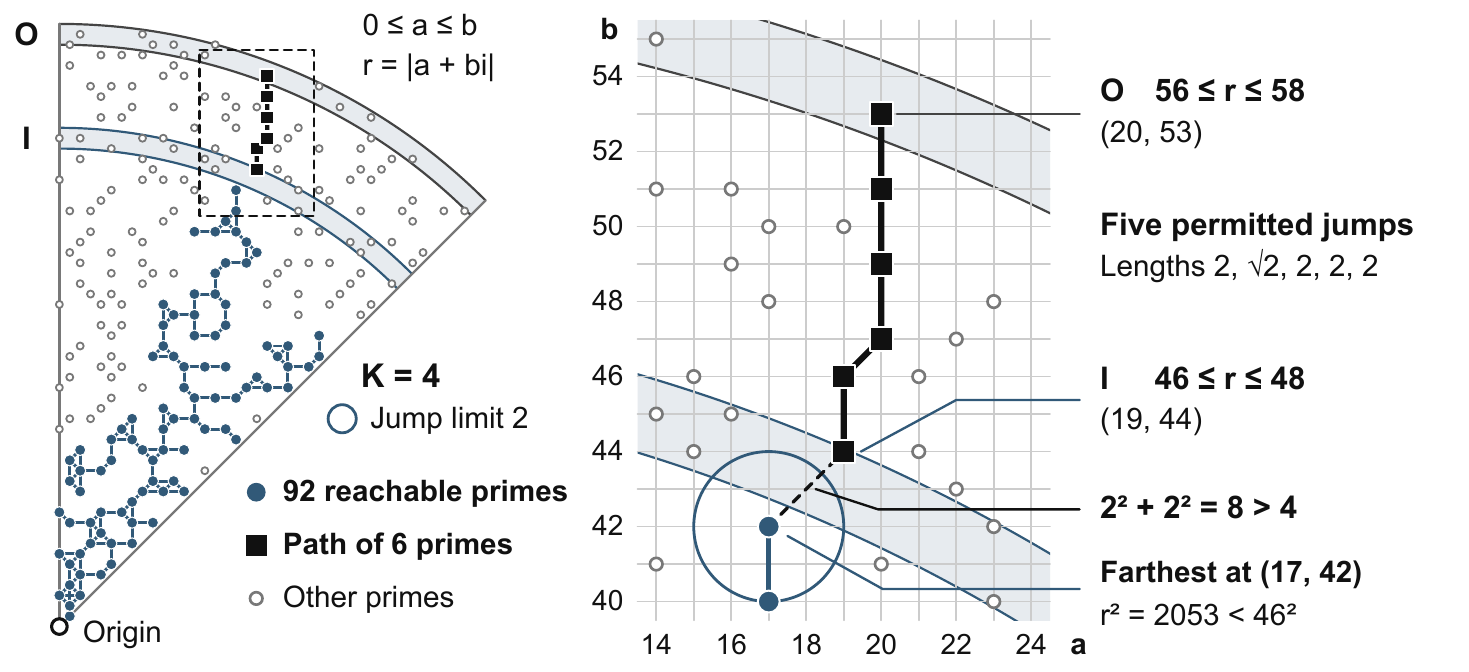}
\caption*{\textbf{\textcolor{sea}{Worked example.}} At \(K=4\) the six squares cross from \(I\) to~\(O\). The origin reaches 92 primes in this octant, all inside radius 46. The circle shows one jump from the farthest prime. The least squared distance from the reachable set to the six squares is \(8>4\). Hollow dots show other primes through radius 58.}
\end{figure}

\textbf{Move the circles.} Keep the jump length at two. Bring the two circles inwards to radii 35 and 47. The farthest reachable prime now lies in the outer collar. Move just the outer circle one unit farther out. The table compares these two tests with the one in the picture.

{\def\LTcaptype{none} 
\Needspace{10\baselineskip}
\begin{longtable}[]{@{}
  >{\raggedright\arraybackslash}p{(\linewidth - 2\tabcolsep) * \real{0.3333}}
  >{\raggedright\arraybackslash}p{(\linewidth - 2\tabcolsep) * \real{0.6667}}@{}}
\toprule\noalign{}
\begin{minipage}[b]{\linewidth}\raggedright
Radii
\end{minipage} & \begin{minipage}[b]{\linewidth}\raggedright
What happens
\end{minipage} \\
\midrule\noalign{}
\endhead
\bottomrule\noalign{}
\endlastfoot
\(35\) to \(47\) & We can get from \((15,32)\) to \((17,42)\). This time the origin can reach the path. \\
\(35\) to \(48\) & Keep the same nine possible starts. Together they reach 34 primes. None gets as far as \(48-2=46\). \\
\(46\) to \(58\) & The six points in the picture cross. We cannot get to them from the origin. \\
\end{longtable}
}

\Needspace{9\baselineskip}
In the first row we can write out the route. \[
\begin{aligned}
 &(15,32),\ (15,34),\ (16,35),\ (18,35),\\
 &(18,37),\ (17,38),\ (17,40),\ (17,42).
\end{aligned}
\] Of the nine possible starts we can reach only two from zero, \((25,26)\) and \((15,32)\). Of all nine, only \((15,32)\) gets us across within the annulus.

Which of the eight primes on our route do we lose by increasing the outer radius to \(48\)? We keep all eight. There are even eight additional primes in the annulus. From the nine possible starts we still reach precisely the same 34 primes. What we lose is the right to stop at \((17,42)\).

The last landing is at distance \(\sqrt{2053}\simeq45.31\) from the origin. It is within two units of the circle of radius 47. To reach the new outer collar we must get to radius 46. None of the 34 primes is that far out. Move \emph{both} circles beyond this barrier and we have a crossing again.

\textbf{Which errors affect a negative answer?}\footnote{\label{tilefn:01-problem-correction} This example corrects the direction of the implication in \href{https://raw.githubusercontent.com/buildoak/gaussian-moat-cuda/3a88e752dbdc9f0c3d41c06695bda35409029111/research/2026-03-23-gpcto-methods.pdf\#page=5}{Remark 3.3 of our early working draft}.}

Return to the first row of the table. In our octant the annulus contains \(63\) primes and admits \(50\) jumps, counting each pair once. Erase just the last jump of the displayed route, from \((17,40)\) to \((17,42)\). We are free to start again at any of the nine primes in \(I\) and to take as many detours as we please. We now reach \(33\) primes. None belongs to \(O\). By erasing one jump in the octant we have manufactured a false negative.

Restore the jump and take the second row. This time allow a single additional landing at \((19,42)\). From \((17,42)\) jump two units to the right. We are already in the outer collar. We can even finish on a genuine prime. Two units up we find \((19,44)\), the first prime of the six-point walk above. We have manufactured a crossing. The extra landing fails the prime test since \[
19^2+42^2=2\,125=5^3\cdot17.
\]

Omitting one jump can destroy every crossing. Adding vertices or edges preserves every path, provided we keep all original collar memberships. \textbf{If we allow more places to land and still cannot cross, we cannot cross on the primes alone.} We use this fact to check negative answers in very large annuli (\hyperref[tilesec:D.4]{§D.4}). A positive answer on the enlarged graph requires a separate check. The small examples above can be checked in Lean (\hyperref[tilesec:F.2]{§F.2}).

To find the last prime we must account for every continuation from zero. To put an upper bound on its distance we can give the walker a head start. The difference in the amount of work can be enormous.

\clearpage
\markright{2. Previous methods and the computational challenge}
\section[2. Previous methods and the computational challenge]{2. Previous methods and\\the computational challenge}\label{tilesec:2}

Give the impala jumps of at most six units. How far can it get? Can we give it a fixed jump allowance large enough to travel arbitrarily far?

\Needspace{7\baselineskip}
\subsection{2.1. Reachability, barriers and analytical arguments}\label{tilesec:2.1}

The analytical solution of the general problem tells us that every fixed jump allowance has its limit. Where is it? We can search outwards from zero, look for a barrier farther out, or do as Tinsman did and exhibit a walk and a barrier which agree on the very last prime. Each approach tells us something different about the intervening primes.

\textbf{Search from the origin.} Begin at \((0,0)\) and make a list of the primes within one jump. From each prime on the list try every permitted jump, adding each new prime once. Even a single loop admits infinitely many walks, but revisiting an already checked prime cannot reveal a new continuation. When the search terminates, no permitted jump leads out of the set we have found. Its farthest point gives the exact reach. At \(K=1\) there is no first jump and this point is the origin itself.

\textbf{Search for an outer barrier.} Start from a distant cut or band covering every possible arrival from the interior. Presume for the test that every starting prime is connected to the origin. This is a deliberate overestimate. Ask whether any can cross the region beyond. If none can cross, neither can a route from the origin. We obtain an \textbf{upper bound} without exploring the interior. A crossing alone gives no lower bound, because its presumed connection to the origin may not exist.

Both \href{https://doi.org/10.1080/00029890.1998.12004889}{Gethner, Wagon and Wick (§3)} and \href{https://www.keisu.t.u-tokyo.ac.jp/data/2004/METR04-13.pdf\#page=8}{Tsuchimura (§3.2)} use origin searches and outer-barrier searches. We shall see how the choice of order, by number of jumps (\hyperref[tilesec:2.3]{§2.3}) or by distance from the origin (\hyperref[tilesec:2.4]{§2.4}), determines which primes may safely be forgotten.

\textbf{Analytical and probabilistic approaches.} How much can we establish without enumerating the graph? For any fixed jump limit, OpenAI rules out escape by considering divisibility by finitely many primes (\hyperref[tilesec:2.2]{§2.2}).

\href{https://empslocal.ex.ac.uk/people/staff/mrwatkin/zeta/vardi2.pdf}{Vardi (1998)} replaces primes by random points of comparable density. \emph{Percolation theory} studies when local links in such a random system form an unbounded component. The model predicts where barriers should appear. Whether they occur there among the primes requires a separate argument. In the experiments of \href{https://topology.nipissingu.ca/tp/reprints/v56/tp56001.pdf\#page=13}{Hammarsten et al.~(2020)}, components merged at much the same rate in the models and among the primes as the jump limit increased. The agreement was poorer for the range of jump lengths over which loops persisted.

Another approach estimates the supply of primes in small discs. \href{https://ems.press/content/serial-article-files/46986?nt=1\#page=47}{Merikoski (2022), reporting joint work in progress with Maynard}, announced routes to infinity when the jump allowance grows with radius.

\textbf{What must a search keep?} Prasad preserves connectivity for many jump limits with a single tree. This economy would cost us information if, like Florez and Cárdenas-Avendaño, we wanted a shortest path. Engberg passes on the connections made in one block of the plane before proceeding to the next (\hyperref[tilesec:2.5]{§2.5}).

\textbf{Exact endpoints.} Tinsman exhibits a walk to a particular prime and a barrier which excludes every more distant prime (\hyperref[tilesec:2.6]{§2.6}). The walk gives a lower bound. The barrier gives a matching upper bound.

Our starting point was the search for an outer barrier. We wanted to be able to put an annulus wherever we pleased and find \emph{all} the groups of primes crossing it. How much of the work of finding these connections could we do in parallel (\hyperref[tilesec:2.7]{§2.7})?

\Needspace{7\baselineskip}
\subsection{2.2. OpenAI's solution of the Gaussian moat problem}\label{tilesec:2.2}

A graph may have arbitrarily large components, each of them finite. Consider, for instance, a graph consisting of disjoint paths, one of each finite length.

For Gaussian primes, can we make a component as large as we please simply by changing the starting prime? In \href{https://github.com/openai/math/blob/adc7f1241b42e322a6451854ab7e4b4c146bf78a/preprints/Bounded-Step-Walks-on-Gaussian-Primes-September-26-2026/paper.pdf}{Theorem 1.1 of \emph{Bounded-Step Walks on Gaussian Primes}}, OpenAI proves that a single bound on component size suffices for \textbf{every starting prime}, including those on the axes, once we fix the maximum length of a jump. The preprint is dated 26 September 2026 and was \href{https://openai.com/index/sharing-ai-progress-in-mathematics/}{released on 6 October}.\footnote{\label{tilefn:02-related-work-extensions} See also the extensions to irreducibles in \href{https://zenodo.org/records/23249743}{quadratic orders by Zhang} and in \href{https://hexagonmath.org/2612.00582v1}{rings of integers of quadratic fields by Popescu}.}

\textbf{A periodic obstruction.} \href{https://doi.org/10.1080/10586458.1997.10504616}{Gethner and Stark (1997)} used divisibility to construct repeating obstructions, ruling out escape from any starting prime for jumps of at most two units. \href{https://empslocal.ex.ac.uk/people/staff/mrwatkin/zeta/vardi2.pdf\#page=10}{Vardi (1998, §§6--7)} studied how such an obstruction gives a uniform bound. We can see the principle with a sheet of squared paper.

Recall that \(5=(2+i)(2-i)\). Cross out every multiple of \(2+i\) or \(2-i\). Move the paper five units to the right or five units up. Each mark falls exactly on another mark. We could do the same with several ordinary primes congruent to \(1\) modulo \(4\), crossing out multiples of both Gaussian factors of each. The pattern repeats in both directions with period \(Q\) equal to the product of the ordinary primes.

Imagine dividing the plane into squares of \(Q\) rows and \(Q\) columns of lattice points. Suppose we can walk on surviving points from one position in a square to the same position in another square. Translating the walk by the displacement between its ends lets us repeat it as often as we please and go arbitrarily far. Conversely, if no such walk exists, a connected group contains at most \(Q^2\) points. There are only \(Q^2\) different positions in one copy of the pattern.

\textbf{A finite sieve.} The difficult part is to show that, however large a jump we allow, \textbf{finitely many primes suffice} to prevent such a walk. This is \href{https://github.com/openai/math/blob/adc7f1241b42e322a6451854ab7e4b4c146bf78a/preprints/Bounded-Step-Walks-on-Gaussian-Primes-September-26-2026/build/main.tex\#L106-L133}{OpenAI's Theorem 1.2}.

The argument starts with a hypothetical infinite walk of distinct lattice points. Knowing its jumps can tell us something about its starting point. If the first jump is one unit to the right and we know that the walk avoids multiples of \(2+i\), we can rule out every starting point congruent to \(-1\) modulo \(2+i\). Its very next landing would be forbidden.

Each subsequent jump allows another such test. For a fixed jump limit there are only finitely many possible displacements. This bounds the information that a single jump can convey. By sampling pieces of the walk at many different scales, OpenAI shows that avoiding all the chosen multiples would reveal more information about the starting residues of the sampled pieces, per jump, than this bound allows (\href{https://github.com/openai/math/blob/adc7f1241b42e322a6451854ab7e4b4c146bf78a/preprints/Bounded-Step-Walks-on-Gaussian-Primes-September-26-2026/paper.pdf\#page=24}{Proposition 7.1 and §8}). The walk is fixed. The randomness enters in the sampling and the choice of factors used in the argument.

\textbf{The missing primes.} In crossing out the multiples of \(2+i\) we have crossed out \(2+i\) itself. The only Gaussian primes lost in the sieve are the chosen factors and their associates, obtained by multiplication by \(\pm1\) or \(\pm i\). There are finitely many to put back. Each can join only a bounded number of groups, since there are only finitely many landing places within one jump. This gives the uniform bound for the primes (\href{https://github.com/openai/math/blob/adc7f1241b42e322a6451854ab7e4b4c146bf78a/preprints/Bounded-Step-Walks-on-Gaussian-Primes-September-26-2026/paper.pdf\#page=3}{OpenAI, Proposition 2.1}).

Restoring these few primes can make an appreciable difference. At jump limit \(\sqrt2\), \href{https://empslocal.ex.ac.uk/people/staff/mrwatkin/zeta/vardi2.pdf\#page=11}{Vardi (p.~285)} reports a largest group of 71 points after sieving by the factors of 390. The largest group of actual primes has 100 members (\href{https://erdosproblemaday.com/report/952}{\emph{Erdős Problem a Day}, problem 952, §3}). All 24 primes removed by this sieve belong to that one group.\footnote{\label{tilefn:02-related-work-small-sieve} Here \(390=2\cdot3\cdot5\cdot13\). The exceptional primes are the associates of \(1+i\), \(3\), \(2\pm i\) and \(3\pm2i\). Every component avoiding them is contained in one of the sieved groups. The calculations are in \mbox{\texttt{paper/evidence/periodic/check.py}}. OpenAI's proof can use primes congruent to \(1\) modulo \(4\) alone.}

\textbf{A consequence for the annular search.} Fix the jump limit \(\sqrt K\) and let \(B\) bound the number of primes in every component. A shortest crossing visits each prime at most once, so it has at most \(B-1\) jumps. Each jump changes the radius by at most \(\sqrt K\). Each end of the path lies within \(\sqrt K\) of its respective circle. The width \(W\) of any annulus admitting a crossing must satisfy \[
W\le \sqrt K+(B-1)\sqrt K+\sqrt K=(B+1)\sqrt K.
\] A sufficiently wide annulus therefore admits no crossing, wherever we put it. For a particular pair of circles we still need a way to decide whether a crossing exists.

The theorem also guarantees that a search from zero will terminate, given enough time and memory.

\Needspace{7\baselineskip}
\subsection{2.3. The two searches of Gethner, Wagon and Wick}\label{tilesec:2.3}

Suppose we have just found all the primes which can first be reached in ten jumps. To find those which require eleven, we need keep only the primes first reached in nine or ten jumps. We may discard the earlier primes once we have recorded how far we got.

\href{https://doi.org/10.1080/00029890.1998.12004889}{Gethner, Wagon and Wick (1998, §3)} begin at \(1+i\), reachable from our origin in one jump for \(K\ge2\). At \(K=1\) the distinction matters. From \(1+i\) we can jump to \(2+i\). From zero we cannot move.

Fix the jump limit \(\sqrt K\). Put \(L_{-1}=\varnothing\). Level \(L_0\) contains the starting prime. For \(n>0\), \(L_n\) contains primes whose \textbf{shortest route takes exactly \(n\) jumps}. A level counts jumps. Its primes need not lie on a circle, and a route may turn inward.

To build \(L_{n+1}\), find all prime neighbours of \(L_n\), remove those already in \(L_{n-1}\) or \(L_n\), and keep each remaining prime once. Why are older levels unnecessary? An edge can join only the same or consecutive levels. If a level-\(n\) prime had a neighbour in \(L_{n-2}\) or earlier, that neighbour would give it a route of at most \(n-1\) jumps, contradicting its level. Thus two completed levels suffice while the next is formed (\href{https://www.keisu.t.u-tokyo.ac.jp/data/2004/METR04-13.pdf\#page=7}{Tsuchimura, §3.1}). Once the next level is complete, discard the oldest. When the next level is empty, the whole component has been exhausted and its extent is exact.

\begin{figure}
\centering
\includegraphics[width=1\linewidth,height=\textheight,keepaspectratio]{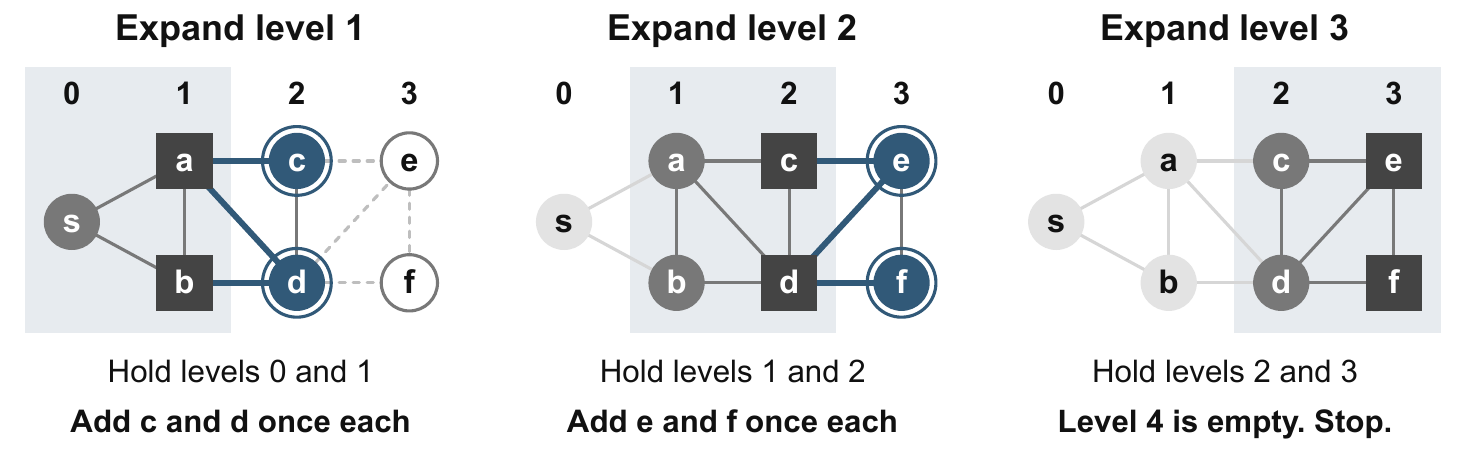}
\caption{Three consecutive expansions of one schematic graph. The vertex \(s\) represents \(1+i\). Columns give the minimum number of jumps from \(s\). Squares mark the level being expanded. Rings identify new arrivals. Earlier levels to the left of the shaded pair have been discarded. Hollow vertices have not yet been found.}
\label{tilefig:6}
\end{figure}

At \(K=4\) we counted 92 reachable primes in our octant. \href{https://ccsenet.org/journal/index.php/jmr/article/download/0/0/53805/58804\#page=6}{Bandara (2026, Table 1)} gives 720 in a disc of radius 50. Of our 92 points, \(1+i\), \(3i\), \(7i\) and \(11i\) have four images apiece under the symmetries of \hyperref[tilesec:1.1]{§1.1}. The other 88 have eight. Thus \(4\cdot4+88\cdot8=720\). In this example even the farthest reached prime is more than one jump short of the edge of the disc.

For \(K=18\), Gethner, Wagon and Wick report accounting for \(2\,386\,129\) primes in one octant while retaining only several hundred at once. The two-level argument tells us how many levels to keep. It gives no bound in advance on the size of a level.

For \(K=26\) the authors use the reflected octant \(0\le y\le x\). Put \(h=4\,000\,000\). Their cut runs up the line \(x=h\) from the real axis to the diagonal. Take any walk from the origin ending to the right of this line. Consider its last jump from \(x\le h\) to \(x>h\). Whatever the walk did before that jump, the rest of it stays on the right. We can therefore allow every such arrival and exhaust the continuations on the right. If all of them die out, we have proved finiteness without exploring the interior. Separate sections could run on different computers. Each author took at least a million values of the other coordinate. Between them they examined \(9\,631\,177\) primes in pursuing possible continuations from this cut. \href{https://doi.org/10.1080/00029890.1998.12004889}{Their account (§3, pp.~330--332)} describes the test.

It matters here that a prime reached from the cut may be out of reach from the origin. Consider the following jump across the cut. \[
 (3\,999\,999,3\,999\,964)\longrightarrow(4\,000\,001,3\,999\,964).
\] Both primes are more than \(5.65\) million units from zero. Yet the authors give \(5\,586\,757\) as their upper bound (\href{https://doi.org/10.1080/00029890.1998.12004889}{their Table 1}).

Put \(c=(4\,000\,000,3\,999\,959)\). From \(c\) we can jump to our two primes and to three others. Their displacements from \(c\) are \((-1,5)\), \((1,5)\), \((4,2)\), \((0,-2)\) and \((-1,-3)\). All \(213\) other lattice points within one jump of these six primes lie off the axes and have composite norm. These six primes form a component on their own. No walk starting at zero can use the displayed jump.\footnote{\label{tilefn:02-related-work-cut-bound} See \mbox{\texttt{paper/evidence/cut}} and the proof in \mbox{\texttt{formal/paths/Cut.lean}}.}

Thus the greatest radius seen from the cut alone cannot account for the smaller bound in the table. The authors mention refinements but give no derivation of their figure. Tsuchimura later computed the exact extent.

The savings in these two searches depend on where the primes lie. A level can contain many primes, and continuations from a cut too near the origin can be long.

\Needspace{7\baselineskip}
\subsection{2.4. Tsuchimura's moving band}\label{tilesec:2.4}

Order the primes by distance from the origin instead of the number of jumps. We can now draw the part of the plane we still need to keep.

\href{https://www.keisu.t.u-tokyo.ac.jp/data/2004/METR04-13.pdf\#page=10}{Tsuchimura (2004, §3.2, p.~8)} used both an origin search for exact reach and a distant start for upper bounds. The latter fictitiously connects \textbf{every prime in the starting band} to the origin, covering all possible arrivals from the unexplored interior without claiming that the origin actually reaches them.

We keep every group still represented in the moving band. One group decides when the search stops. Initially it contains the origin or all the primes in the starting band.

Picture a ring sweeping outward. By symmetry (\hyperref[tilesec:1.1]{§1.1}) we need scan only a \(45^\circ\) octant, but we scan it from one edge to the other. Ordinary primes are sieved in batches and used to generate Gaussian primes, which enter in order of increasing radius. Each new prime joins the groups of all earlier neighbours within one jump, \(d=\sqrt K\). Without such neighbours, it starts a one-point group that later arrivals may join. Once the scan moves more than \(d\) beyond the tracked group's farthest point, no later prime can join that group. A moat has been detected.

The groups are stored in a \textbf{union--find} structure. Each prime's record holds its coordinates and a pointer towards its group's representative, the farthest point. Following pointers identifies the group. Redirecting representatives to a new prime merges their groups. Records ending at the same representative are connected. The pointers record membership, not necessarily permitted jumps (\href{https://www.keisu.t.u-tokyo.ac.jp/data/2004/METR04-13.pdf\#page=9}{§3.2, p.~7}).

\begin{figure}
\centering
\includegraphics[width=1\linewidth,height=\textheight,keepaspectratio]{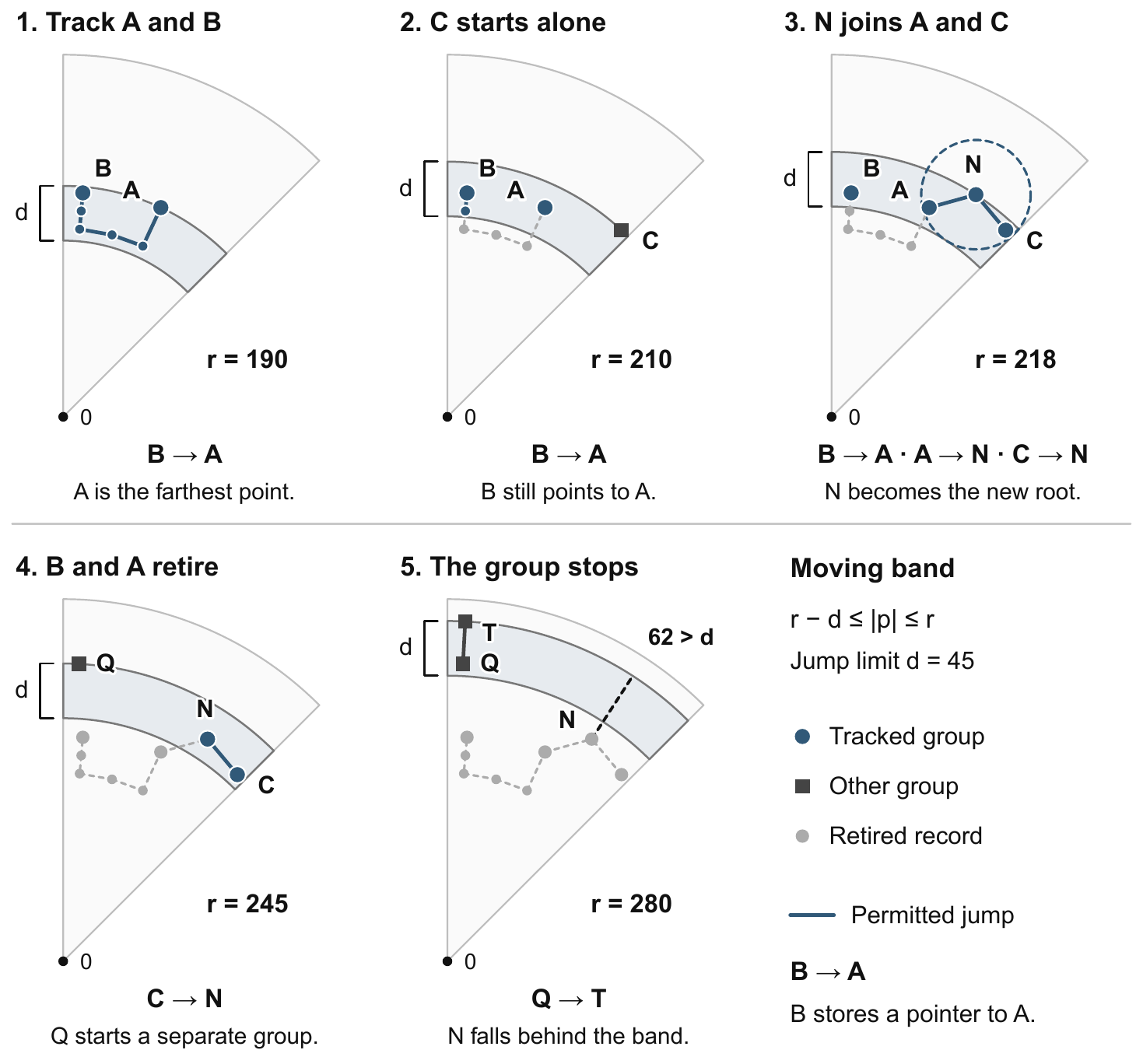}
\caption{Five stages of the scan. C starts separately. N merges groups. Old records retire. The tracked group stops while Q and T remain. Lines show selected jumps. The dashed circle shows N's jump range. Points left behind the moving band are no longer stored. The geometry is synthetic, in the canonical octant.}
\label{tilefig:7}
\end{figure}

When the scan reaches radius \(r\), only the moving band \(r-d\le |p|\le r\) needs to remain in memory. Points behind it cannot neighbour future arrivals. Their records can be deleted without losing earlier connections. Pointers lead outward, so retained records never depend on deleted ones. \hyperref[tilefig:7]{Figure~7} shows B still linked to A after the intervening path has been discarded. The band stays \(d\) units thick, but grows longer as radius \(r\) increases.

Consider the pointer \(B\to A\) at \(r=210\). The jump limit is 45. The distance from B to A is more than 65. Their route went by way of points at radius 155, already outside the band. We have discarded these points but retained the connection they established. At \(r=218\) we can jump from A to N, and from N to C. So B is now connected to C as well. At \(r=280\) even N is \(280-218=62\) units behind the scan. The tracked group can grow no farther, although Q and T are still in the band.

On termination, the origin search gives exact reach. The enlarged distant start gives only an upper bound. Its survival alone supplies no origin-connected route. The following table gives the results reported by \href{https://www.keisu.t.u-tokyo.ac.jp/data/2004/METR04-13.pdf\#page=11}{Tsuchimura (§4)}.

{\def\LTcaptype{none} 
\Needspace{14\baselineskip}
\begin{longtable}[]{@{}
  >{\raggedright\arraybackslash}p{(\linewidth - 8\tabcolsep) * \real{0.0500}}
  >{\raggedright\arraybackslash}p{(\linewidth - 8\tabcolsep) * \real{0.3500}}
  >{\raggedright\arraybackslash}p{(\linewidth - 8\tabcolsep) * \real{0.2875}}
  >{\raggedright\arraybackslash}p{(\linewidth - 8\tabcolsep) * \real{0.2125}}
  >{\raggedleft\arraybackslash}p{(\linewidth - 8\tabcolsep) * \real{0.1000}}@{}}
\toprule\noalign{}
\begin{minipage}[b]{\linewidth}\raggedright
\(K\)
\end{minipage} & \begin{minipage}[b]{\linewidth}\raggedright
Farthest prime \(a+bi\)
\end{minipage} & \begin{minipage}[b]{\linewidth}\raggedright
Distance from origin
\end{minipage} & \begin{minipage}[b]{\linewidth}\raggedright
Result
\end{minipage} & \begin{minipage}[b]{\linewidth}\raggedleft
Hours
\end{minipage} \\
\midrule\noalign{}
\endhead
\bottomrule\noalign{}
\endlastfoot
\(26\) & \(943\,460+376\,039i\) & \(\approx1\,015\,638.765\) & Exact & \(11\) \\
\(32\) & \(2\,106\,442+1\,879\,505i\) & \(\approx2\,823\,054.542\) & Exact & \(80\) \\
\(34\) & \(\text{–}\) & \(<24\,289\,452\) & Upper bound & \(130\) \\
\(36\) & \(\text{–}\) & \(<80\,015\,782\) & Upper bound & \(26\) \\
\end{longtable}
}

\emph{Elapsed hours on 19 dual-CPU machines with 38 Pentium III CPUs at 1.4 GHz, 1 GB RAM per machine, Gigabit Ethernet. Coordinates follow the source. Exact-case distances are rounded. Dashes mean no farthest prime was reported.}

At \(K=26\) we can now see how much room the earlier upper bound left. Gethner, Wagon and Wick placed the reach below \(5.6\) million. Starting at the origin, Tsuchimura found that we get only a little beyond one million. His distant starts at \(K=34\) and \(36\) left the corresponding exact distances to be found.

\Needspace{7\baselineskip}
\subsection{2.5. Tree compression and segmented search}\label{tilesec:2.5}

A calculation made for one jump limit can sometimes serve for many others. On a given finite set of primes a single tree suffices for all of them.

\href{https://arxiv.org/pdf/1412.2310v1\#page=6}{Prasad (2014, §§2.2.4--2.2.6)} replaces a finite prime graph by a \emph{minimum spanning tree}, a cycle-free graph joining every prime with the least total edge length. Construct it by considering edges from shortest to longest, retaining an edge only when it joins previously separate groups. This is Kruskal's algorithm.

Now remove tree edges longer than the jump limit \(d=\sqrt K\). The remaining groups are exactly the components of the full allowed-jump graph. Discarding edges is safe because, whenever a short edge was rejected, its endpoints were already joined by equally short or shorter edges. It therefore supplied no new connection. One tree records connectivity for every jump limit, as the example shows.

\begin{figure}
\centering
\includegraphics[width=1\linewidth,height=\textheight,keepaspectratio]{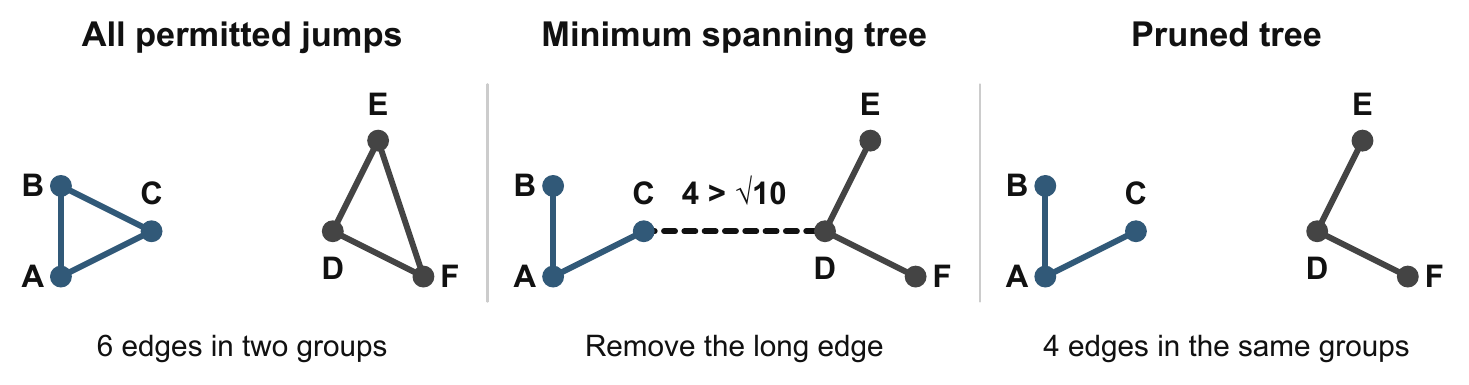}
\caption{Six prescribed points, irrespective of primality. At jump limit \(\sqrt{10}\) the edge of length \(4\) drops out. We have the same groups \(\{A,B,C\}\) and \(\{D,E,F\}\) at left and right. On the left we can jump from \(B\) to \(C\) directly. On the right we must go by way of \(A\).}
\label{tilefig:8}
\end{figure}

To avoid considering all pairs, Prasad first triangulates the points so that no triangle's circumscribed circle contains another point inside. This \emph{Delaunay triangulation} has linearly many edges and contains a minimum spanning tree. His Gaussian results extend through \(K=18\) (\href{https://arxiv.org/pdf/1412.2310v1\#page=9}{Table 1}), alongside results in other imaginary quadratic integer rings. Finite cutoffs still need checking. A component farther than \(d\) from each artificial boundary cannot jump to an omitted outside prime. Closer to a boundary, we must either rule out the possible exits explicitly or enlarge the region.

In \hyperref[tilefig:8]{Figure~8} it now takes two jumps to get from \(B\) to \(C\) instead of one. The tree preserves \emph{which} points are connected. It can change \emph{how many jumps} we need. \href{https://doi.org/10.1007/978-3-030-61702-8_33}{Florez and Cárdenas-Avendaño (2020)} studied shortest paths in a graph of Gaussian primes, using backtracking to find the primes to include.

\href{https://github.com/zebengberg/gaussian-integer-sieve/blob/7b9ddb39d7ba906789702f680571efd86b67c8f2/README.md\#the-gaussian-moat-problem}{Engberg's software} limits the region processed at once. Its segmented search sieves a block, explores the components there and passes the primes on the far boundary, together with group labels and counts, to the next block. It keeps even groups which have yet to meet the origin. A route in the next block may double back into one of them. A separate vertical-strip search uses contacts with the walls of one block to decide where to place the next in testing for a barrier. Segmentation and boundary handoffs therefore already occur in Gaussian moat software.

\Needspace{7\baselineskip}
\subsection{2.6. Tinsman's exact endpoints and certificates}\label{tilesec:2.6}

For \(K=34\) and \(36\) Tsuchimura gave upper bounds. To establish the exact reach we can approach it from both sides. A walk from the starting point to a prime \(P\) gives us a lower bound, however many jumps it takes. If we can also exclude \emph{every} walk to a more distant prime, the two bounds agree.

John Tinsman did this for both jump limits and for \(K=40\). His \href{https://doi.org/10.5281/zenodo.24600452}{certificates} appeared on 27 November 2026 and his \href{https://doi.org/10.20944/preprints202612.0779.v1}{preprint} on 8 December. He starts at \(1+i\). For these jump limits, starting at the origin gives the same reachable primes (\hyperref[tilesec:4.7]{§4.7}).

\noindent\begin{minipage}{\linewidth}
\phantomsection\label{tiletab:2.1}
\begin{center}
\small
\setlength{\tabcolsep}{6pt}
\renewcommand{\arraystretch}{1.16}
\begin{tabular}{@{}r r r r@{}}
\hline
$K$ & Farthest prime $P$ & Distance from origin & Jumps in the walk\\
\hline
34 & $24\,023\,000+3\,587\,889i$ & $24\,289\,451.959$ & $14\,286\,844$\\
36 & $58\,086\,090+33\,129\,139i$ & $66\,869\,527.457$ & $31\,193\,632$\\
40 & $825\,296\,609+125\,815\,370i$ & $834\,831\,719.663$ & $550\,562\,822$\\
\hline
\end{tabular}
\end{center}

\vspace{-5pt}{\small\textcolor{sea}{\textbf{Table 2.1.}} Tinsman's endpoints and the walks in his deposit, starting at \(1+i\). Coordinates follow his order \(0\le b\le a\). Distances are rounded. For the number of jumps we count a shared endpoint of consecutive pieces only once.\par}\vspace{5pt}
\end{minipage}\par

\textbf{Finding the walk.} Tinsman follows a connected group of primes through a narrow angular sector. If the group comes within one jump of a side, a continuation may lie just outside the sector. He widens or moves the sector to follow possible continuations. At selected radii he computes across the entire octant. At \(K=36\) he reports about 11 minutes for a radial band of width \(50\,000\) across the octant and an average of 2.6 seconds for the same width over \(0.2^\circ\) (\href{https://www.preprints.org/manuscript/202612.0779/v1}{Tinsman, §7}). The narrow calculation has much less ground to cover.

The walk found at \(K=34\) is still available at \(K=36\). Tinsman followed it outwards and extended it. Near the end he used twelve consecutive full-octant bands. Of all the groups entering from below, three were still represented in the last band. None got through. He connected the group reaching farthest back to a walk already known to come from \(1+i\) (\href{https://www.preprints.org/manuscript/202612.0779/v1}{Tinsman, §5.2}). The same idea at \(K=40\) requires particular care. Some groups extend farther than \(P\) and cannot be reached from \(1+i\).

\textbf{Checking that we cannot go farther.} The search for a walk can afford to miss a branch. To prove an upper bound we have to account for every one of them. The second certificate describes a region containing \(1+i\) and \(P\). Tinsman specifies it by tracing a curve between lattice sites. Two facts suffice. No permitted jump leads from a prime inside the region to a prime outside it. No prime inside has greater norm than \(P\). Any walk to a farther prime would therefore require a first jump out of the region. We can check these conditions without retracing the search for the curve (\href{https://www.preprints.org/manuscript/202612.0779/v1}{Tinsman, §3.9}).

\begin{figure}
\centering
\phantomsection\label{tilecertificates}
\includegraphics[width=1\linewidth,height=\textheight,keepaspectratio]{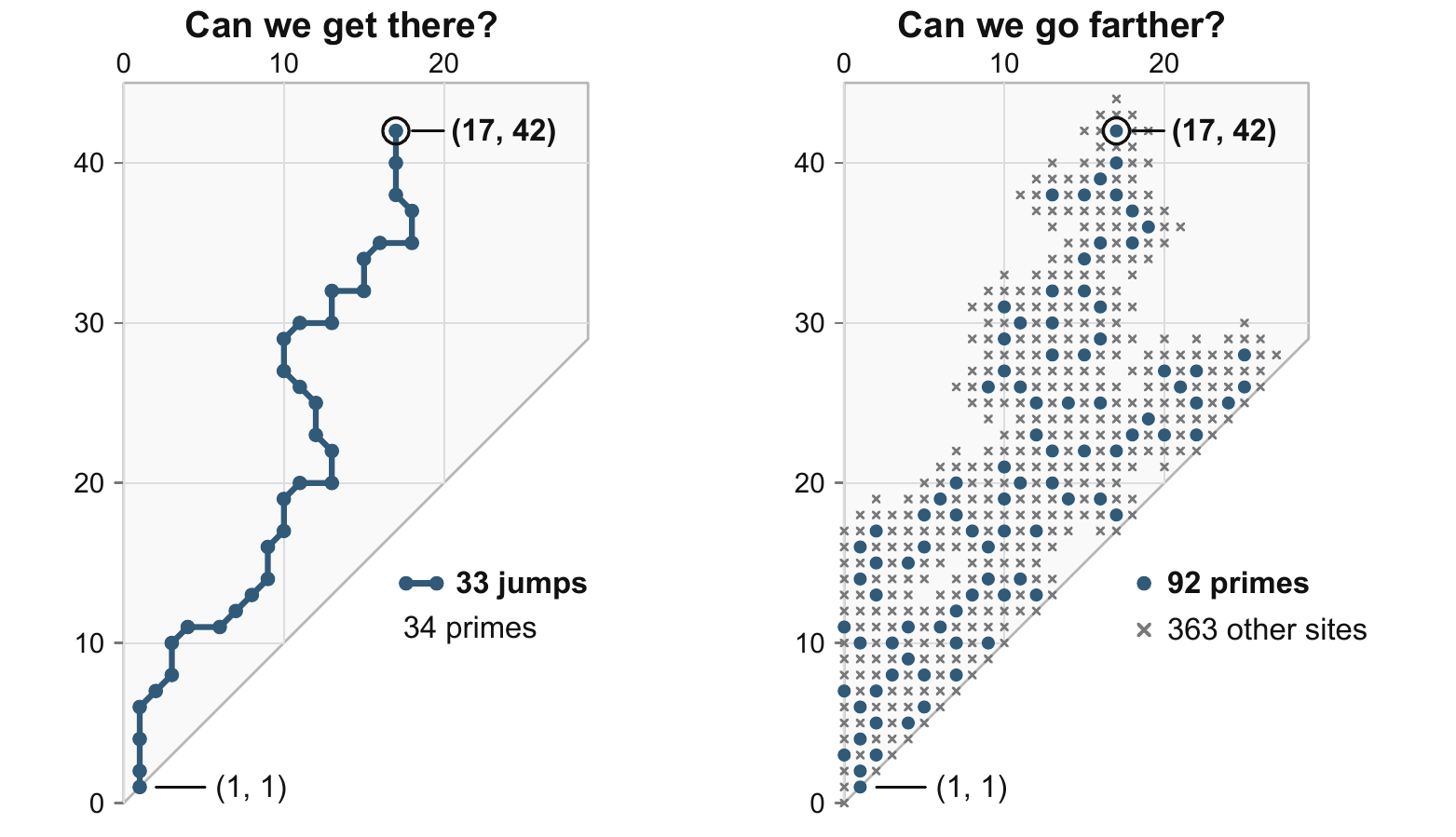}
\caption*{\textbf{\textcolor{sea}{Two certificates.}} On the left we need check only the primes on the walk and the lengths of the jumps. On the right we put a cross at every site outside our list to which a jump from the list might take us. We fold each landing into the octant and count it once.}
\end{figure}

\textbf{\hyperref[tilecertificates]{Two certificates} for the same prime.} The walk on the left takes us to \((17,42)\) in 33 jumps of at most two units each. Which jumps should we check to establish that we cannot go farther?

We could check all 33 and still have no idea whether we could go farther. Take the list on the right. It contains \((1,1)\). None of the 92 primes has norm greater than \(2053\). None of the 363 crosses is a Gaussian prime. How then can we make the first jump off the list? At this scale we can afford to give the list itself. Tinsman uses a curve to specify his region.

The two parts can be checked quite separately. In \mbox{\texttt{Certificates.lean}}, \mbox{\texttt{left\_panel}} checks the 33 jumps in order. The statements \mbox{\texttt{crosses\_iff}} and \mbox{\texttt{right\_panel}} account for all twelve possible jumps from each of the 92 dots and prove that none of the 363 crosses is prime.

\Needspace{16\baselineskip}
\textbf{Our public implementation.} Since March 2026 we had been putting our code and results on GitHub as we went along, in the hope that somebody might come across them and find a use for them. On 17 December, while rereading our results, we found Tinsman's paper. He had done precisely that.

In \href{https://doi.org/10.20944/preprints202612.0779.v1}{§3.2 of his preprint} Tinsman credits our \href{https://github.com/buildoak/gaussian-moat-cuda/blob/6c174b777d8b642745c9a7737d893031ad2b3f0c/tiles-maxxing/cuda-campaign-v2-sqrt-36/src/kernel_sieve.cu}{sieve for a graphics processing unit (GPU)}. He reports that adopting this design sped up the sieve phase of his own program by a factor of approximately \(3.5\).\footnote{\label{tilefn:02-related-work-sieve} Tinsman specifies the same two rules for sieving with small primes and the same cutoff of \(10\,000\) (\hyperref[tilesec:3.2.1]{§3.2.1}). For the remaining candidates he reports using the same hash function and a byte-for-byte identical table to select a witness for the primality test. The underlying test is due to Forišek and Jančina. The timing compares Tinsman's two sieves.} He also cites our \href{https://github.com/buildoak/gaussian-moat-cuda/blob/6c174b777d8b642745c9a7737d893031ad2b3f0c/reference/cuda-band-results-ledger.md\#L24-L58}{May results} for two annuli in which we found no crossing, at \(K=36\) and~\(40\).

Tinsman's own preliminary sieve already worked on tiles. He computes connected components independently within squares (\href{https://doi.org/10.20944/preprints202612.0779.v1}{§3.4 of his preprint}). To join two squares he tests for jumps between vertices saved at their boundaries. To join adjacent radial bands he matches the coordinates of common primes.

Our March program for joining rectangles also involved testing jumps between them.\footnote{\label{tilefn:02-related-work-development} By \href{https://github.com/buildoak/gaussian-moat-cuda/blob/547e9bfd89c700a8cb2ac0edd0ac7a66dfdf02f5/README.md\#L14-L34}{15 March} our CUDA sieve ran on the GPU. A separate program in Rust connected the primes on the CPU. On \href{https://github.com/buildoak/gaussian-moat-cuda/blob/1340eb07faf331efe1ed20656c205d880d56d973/tile-probe/src/tile.rs\#L18-L41}{20 March} we divided the region into rectangles and \href{https://github.com/buildoak/gaussian-moat-cuda/blob/1340eb07faf331efe1ed20656c205d880d56d973/tile-probe/src/compose.rs\#L59-L69}{tested jumps between them} using the coordinates of primes near their sides. A \href{https://raw.githubusercontent.com/buildoak/gaussian-moat-cuda/3a88e752dbdc9f0c3d41c06695bda35409029111/research/2026-03-23-gpcto-methods.pdf\#page=5}{working draft} followed on 25 March and \href{https://github.com/buildoak/gaussian-moat-cuda/blob/d3ee09e1c8e37869413f60914d4ec6cf506cb35d/src/gpu_uf.cu\#L104-L190}{code for local connectivity on the GPU} on 26 March.} By 2 May we were sending one \href{https://github.com/buildoak/gaussian-moat-cuda/blob/0559cfb2a45f59b902b2ef09d04315e0acb172b3/tiles-maxxing/cpp-campaign-v2/include/campaign/tileop.h\#L46-L63}{256-byte record per square}. Each record contains \href{https://github.com/buildoak/gaussian-moat-cuda/blob/0559cfb2a45f59b902b2ef09d04315e0acb172b3/methodology/tile-operator-definition-v-claude.md\#L146-L187}{four ordered lists}, one for each side. To join two neighbours we \href{https://github.com/buildoak/gaussian-moat-cuda/blob/0559cfb2a45f59b902b2ef09d04315e0acb172b3/tiles-maxxing/cpp-campaign-v2/src/compositor.cpp\#L195-L228}{match the two facing lists}. The join requires neither a prime coordinate nor a further jump test.

We had put a \href{https://github.com/buildoak/gaussian-moat-cuda/blob/6c174b777d8b642745c9a7737d893031ad2b3f0c/methodology/tile-operator-definition-v-claude.md}{mathematical description of our method} in the repository in May. By 7 October we had a complete draft which we had yet to publish. Finding that the code had already helped another researcher obtain new results gave us a particularly welcome reason to publish the mathematics behind it.

\Needspace{40\baselineskip}
\subsection{2.7. Why build another algorithm?}\label{tilesec:2.7}

When we started in March 2026 the general problem was open and we knew of no upper bound at \(K=40\). How far could we push the search by changing the way we organised the computation? Tsuchimura had put his finger on the difficulty twenty-two years earlier.

Tsuchimura had sped up prime generation approximately twentyfold.\footnote{\label{tilefn:02-related-work-parallel-jobs} Tsuchimura reports 19 dual-CPU machines (\href{https://www.keisu.t.u-tokyo.ac.jp/data/2004/METR04-13.pdf\#page=11}{§4}). Reserving the two machines assigned in his \href{https://www.keisu.t.u-tokyo.ac.jp/data/2004/METR04-13.pdf\#page=12}{Figure 6} to connectivity and scheduling leaves \(17\times2=34\) prime-generation CPU slots. Actual occupancy is unspecified. This estimates concurrent workers. The same worker could take many successive interval jobs. Gethner--Wagon--Wick report distributed sections, not a concurrent-job count, and envisage dozens or hundreds of participants (\href{https://doi.org/10.1080/00029890.1998.12004889}{§3}).} The machines could work on separate intervals quite independently. Their output had to be put back in order of increasing radius to feed \textbf{one connectivity calculation}. He wrote ``It seems difficult to parallelize the connectivity testing, which is now the bottleneck of the process'' (\href{https://www.keisu.t.u-tokyo.ac.jp/data/2004/METR04-13.pdf\#page=13}{§4, p.~11}).

\href{https://doi.org/10.1090/S0025-5718-1970-0256976-8}{Jordan and Rabung (1970, p.~223)} give an early illustration of the division of labour. An IBM 360 generated and plotted the Gaussian primes. The authors found the separating trails by inspecting the plot. They could not get the machine to do this part within their computing budget.

Gethner, Wagon and Wick had already divided a connectivity calculation among several computers. Each took a section of the cut and pursued the possible continuations as far as they went. How much work had we given each computer? We should have to wait and see.

\Needspace{19\baselineskip}
\textbf{A whole band at a time.} For a GPU we wanted tens of thousands of jobs, each with a prescribed amount of ground to cover. Give each job a square. Let it find the primes there and decide which of them are connected within the square. What must we keep when the job finishes?

There is a useful precedent in percolation. \href{https://arxiv.org/pdf/cond-mat/0211240v2\#page=2}{Moloney and Pruessner (2003, Figs. 1--2)} solved independent patches of a lattice. They went clockwise round each patch, recording at each border site which cluster, if any, occupied it. A collector could then join clusters meeting across a border. The order of the sites told the collector which ones faced one another.

The same question arises in labelling the connected components of an image. \href{https://davidbader.net/publication/1995-bj/1995-bj.pdf\#page=6}{Bader and JáJá (1995, §5)} used a border graph for labelling images. \href{https://www.cs.purdue.edu/cgvlab/www/resources/papers/Stava-2011-Chapter_35_-_Connected_Component_Labeling_in_CUDA.pdf\#page=4}{Štava and Beneš (2011, §35.3)} used CUDA to label tiles independently and to merge their components at the borders. Rectangular GPU blocks, local union--find and boundary merging also appear in the algorithm of \href{https://arxiv.org/pdf/1708.08180v2\#page=2}{Chen et al.~(§II)}. For a survey see \href{https://doi.org/10.1109/TPDS.2024.3434357}{Bolelli et al.~(2026)}.

In our graph a single jump can skip several rows of lattice sites. We could retain every prime within jumping distance of a boundary and leave it to the collector to test the possible jumps, as in \hyperref[tilesec:2.6]{§2.6}.

\textbf{Could we arrange for the GPU to do \emph{all} the jump tests? Could each job finish its work independently and leave behind a sufficiently small account of what it had found?}\footnote{\label{tilefn:02-related-work-message} How much must each job tell the host? For a fixed set of named contacts and arbitrary undirected continuations, \hyperref[tilesec:E.5]{§E.5} gives an exact answer.}

\clearpage
\markright{3. The algorithm}
\section{3. The algorithm}\label{tilesec:3}

We wish to divide an annular connectivity calculation into a large number of independent jobs. Each must fit in a limited amount of memory and leave behind enough information for us to decide whether the two collars are connected.

There is a difficulty. A path may leave a square and subsequently return to it. Two groups quite separate in our square may therefore turn out to be one. We shall ask four things of our algorithm.

\begin{enumerate}
\def\labelenumi{\arabic{enumi}.}
\tightlist
\item
  \textbf{Independent computation.} Each job must find primes and their local connections without waiting for another job's results.
\item
  \textbf{Bounded working memory.} Each job must process a limited region with a controlled amount of temporary storage. As the search radius increases we should be able to keep this bound fixed and add more jobs.
\item
  \textbf{Compact reports.} Minimise the information each job exports, retaining only what the composition stage needs to recover connectivity across regions.
\item
  \textbf{Faithful composition.} Combining those reports must preserve the connectivity needed for the annular crossing question. We must neither invent connections nor lose routes that pass through several regions.
\end{enumerate}

We could satisfy the fourth requirement by sending every prime and every permitted jump to the computer that combines the answers. How much of this can we leave out?

\Needspace{7\baselineskip}
\subsection{3.1. Algorithm overview}\label{tilesec:3.1}

\textbf{Does any prime in the inner collar connect to any prime in the outer collar?} One connected pair is enough for a positive answer. A negative answer must rule out every such pair.

Reflections across the axes and diagonals preserve Gaussian primes and distances (\hyperref[tilesec:1.1]{§1.1}). The question is defined on the full annulus. The computation uses its canonical octant, \(0\le a\le b\), retaining every prime there and every permitted jump between them. \hyperref[tilesec:4]{Section~4} justifies recovering the full-annulus crossing answer from this symmetry reduction.

\begin{figure}
\centering
\includegraphics[width=0.94\linewidth,height=\textheight,keepaspectratio]{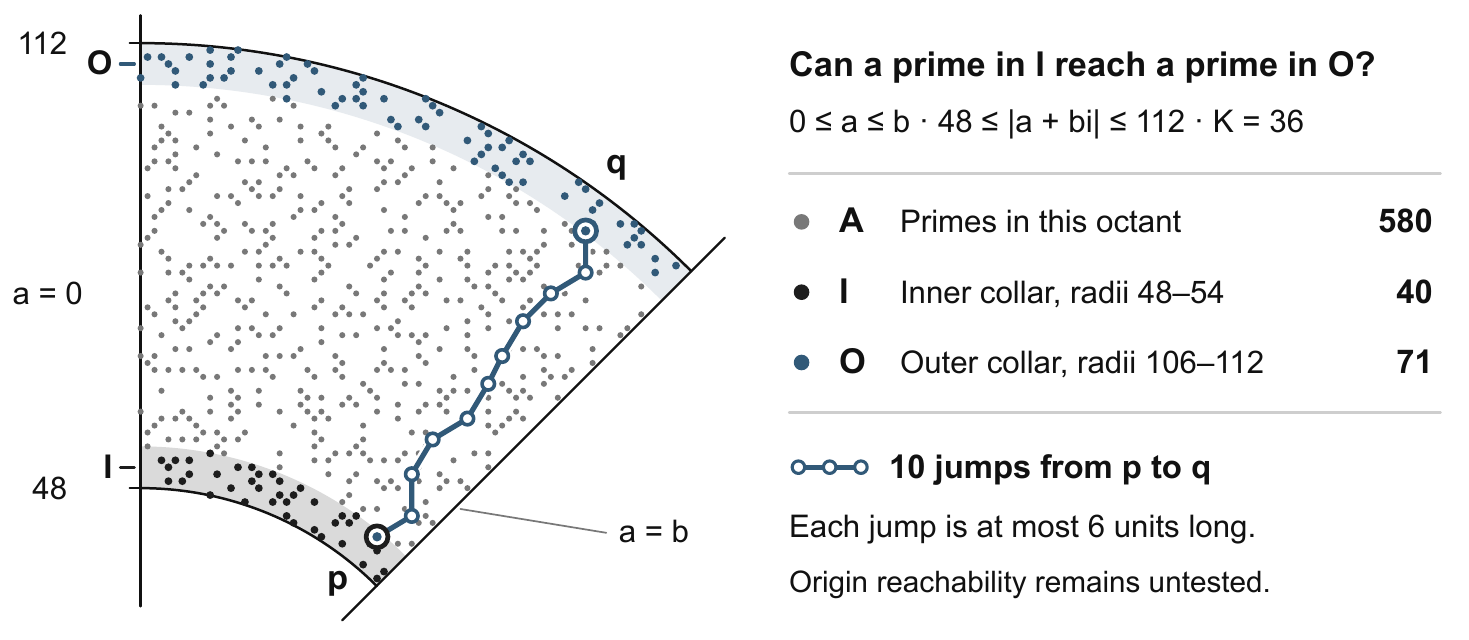}
\caption{The sets \(A\), \(I\) and \(O\) in the canonical octant of a small example. Dots are actual Gaussian primes. The shaded bands locate the collars, each of radial width \(\sqrt K\). The ten jumps from \(p\) to \(q\) give one checked positive answer for this example. We have not tested its connection to the origin.}
\label{tilefig:9}
\end{figure}

Fix the squared jump limit \(K\). Choose positive integer radii \(R_{\mathrm{in}}<R_{\mathrm{out}}\), with \(R_{\mathrm{out}}-R_{\mathrm{in}}>2\sqrt K\). Write \(A\) for the primes in the closed annulus and \(I\) and \(O\) for those within one jump length of the respective circles (\hyperref[tilefig:9]{Figure~9}). Thus

\[
\begin{aligned}
A&=\{p\in\mathcal P:R_{\mathrm{in}}\le |p|\le R_{\mathrm{out}}\},\\
I&=\{p\in A:|p|\le R_{\mathrm{in}}+\sqrt K\},\\
O&=\{p\in A:|p|\ge R_{\mathrm{out}}-\sqrt K\}.
\end{aligned}
\]

Let \(G_A\) be the finite graph with vertex set \(A\), joining distinct primes \(p,q\) whenever \(|p-q|^2\le K\). In these terms we ask whether

\[
\exists\,p\in I,\quad \exists\,q\in O:\qquad p\longleftrightarrow_{G_A}q.
\]

Here \(p\longleftrightarrow_{G_A}q\) means that there is a finite sequence \(p=p_0,p_1,\ldots,p_m=q\) of primes in \(A\), with \(0<|p_{j+1}-p_j|^2\le K\) at every step. The sequence may turn back towards the origin as often as needed.

The definitions above specify the crossing question. Our implementation imposes additional conditions on tile size, annulus width and numerical range. We introduce each where it becomes necessary and collect them in \hyperref[tilesec:B.2.1]{§B.2.1}.

Recall that our impala may jump no farther than \(\sqrt K\). We allow it to start at \textbf{any prime in the inner collar} and ask whether it can reach the outer collar. The starting prime may be unreachable from the origin. If no such crossing exists, the annulus establishes a moat. A crossing alone does not establish a route from the origin.

Let us first see how much of the computation we can do independently.

Gaussian primes give us a useful freedom. We can generate every prime in a bounded region without exploring any other region. For the fixed-\(K\) problem considered here, the jump rule is the same at every radius. Each region's local graph and connected groups can therefore also be computed independently. What remains unknown is how these local groups connect through other regions.

The annular searches of \hyperref[tilesec:2]{§2} suggest dividing the region into rings. Here, the GPU ``thinks in tiles.''\footnote{\label{tilefn:03-algorithm-tiles} Mostly a joke. GPUs do not require square geometry. Yet this change of viewpoint genuinely helped us find the construction. The annular region remains. It is the unit of local work that becomes square.} Fixed-size squares give us regular pieces of the integer lattice, each with a bounded number of positions to examine.

\begin{figure}
\centering
\includegraphics[width=1\linewidth,height=\textheight,keepaspectratio]{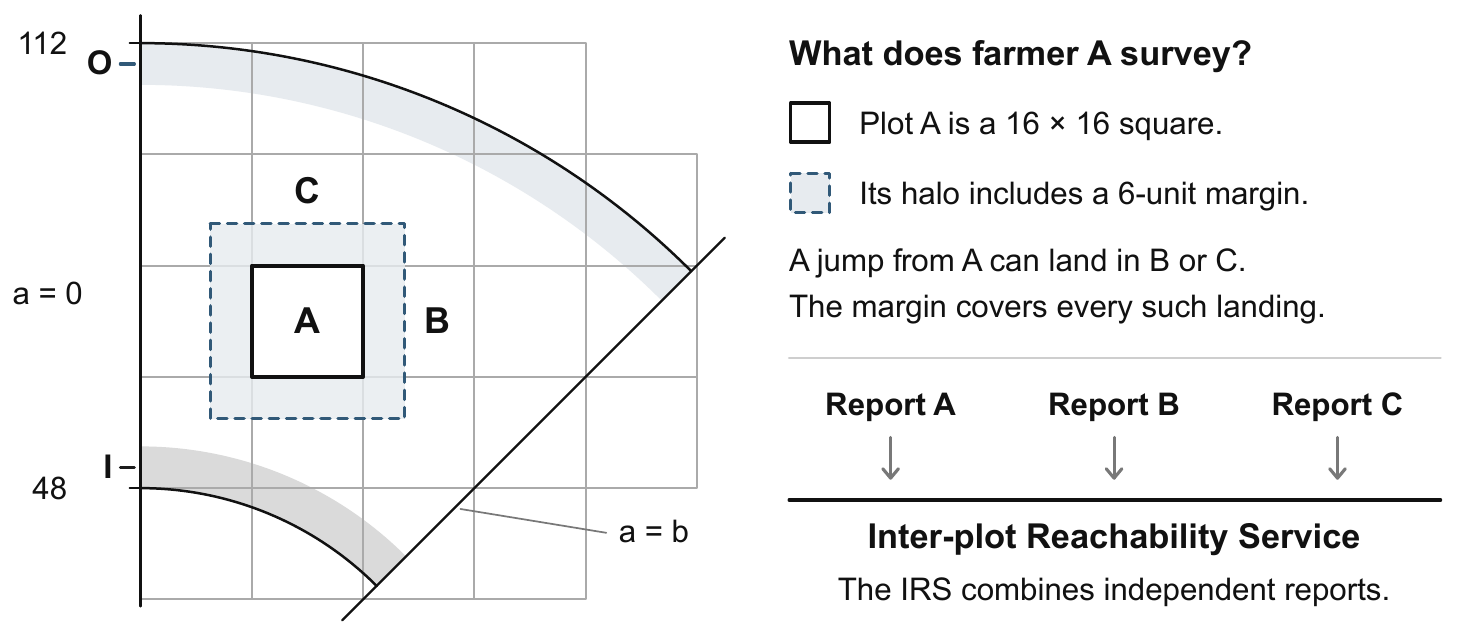}
\caption{Conceptual farmland in the canonical octant. The grid covers the tested region. The solid square bounds farmer A's plot. The dashed square encloses the plot and its tile collar. Together they form its halo. Every farmer surveys independently and reports to the IRS. The top point \((0,112)\) is already covered. A square touching it from above would also be included in the computation.}
\label{tilefig:10}
\end{figure}

The impalas now encounter an agricultural revolution. We divide their land into square plots and assign each plot to a farmer (\hyperref[tilefig:10]{Figure~10}). No land in the tested region is left unallocated. Squares along the curved boundaries extend beyond the annulus to keep the grid aligned. These extra portions do not enlarge the graph being tested.

Each farmer conducts an independent survey and sends the result in \textbf{one letter} to the Inter-plot Reachability Service (IRS).\footnote{\label{tilefn:03-algorithm-irs} Also known as Impala Reporting Service.} This letter is the tile's report. The IRS must determine whether the annulus can be crossed without repeating the surveys or asking the farmers to consult one another.

Independent surveys must account for connections across plot boundaries. A farmer looking only within its own plot could miss a jump whose landing point lies just outside. Each farmer therefore also surveys a margin of neighbouring land, wide enough to include every possible landing point in the tested region for a jump from its plot. The extension is \(\lfloor\sqrt K\rfloor\) units in each coordinate direction. Coordinate differences are integers, and neither can exceed \(\sqrt K\). This margin is the \textbf{tile collar}. The square and its margin together form the \textbf{halo}. The local graph contains the Gaussian primes that lie in both the halo and the annulus. When computing the canonical octant, it also excludes primes outside \(0\le a\le b\).

For both \(K=36\) and \(K=40\), the tile collar is six units wide. Although \(\sqrt{40}\approx6.325\), a coordinate difference of seven already gives squared distance at least \(49>40\). The annulus's radial collars are different. Their width remains \(\sqrt K\), without rounding down.

The difficult part is the \textbf{report contract}. How little information can a farmer send while preserving the connections the IRS needs?

A farmer cannot report only ``my plot can be crossed.'' One plot may contain several disconnected groups, and their identities matter. Suppose two neighbours both report a crossing from west to east. The first route may end near the top of the common side and the second begin near the bottom. There may be no way of getting from one to the other.

The converse difficulty is just as important. Two groups separate within one survey may connect through a neighbour's land. The impala can leave the region surveyed by the first farmer and return to it elsewhere.

To distinguish these cases we divide the work into four steps.

\begin{enumerate}
\def\labelenumi{\arabic{enumi}.}
\item
  \textbf{Assign the land.} Cover the tested region with aligned squares, allowing boundary plots to extend beyond the annulus. Give each farmer one square and its tile collar to survey, counting only primes in the tested region. The overlapping surveys capture jumps across plot boundaries.
\item
  \textbf{Find the local connections.} Each farmer generates the primes in the survey and groups them using permitted jumps. Two primes belong to the same local group when a sequence of jumps through the surveyed primes connects them. These are the local \textbf{connected components}. No other farmer's results are needed to compute them.
\item
  \textbf{Report to the IRS.} A farmer whose survey meets either radial collar marks each local group containing a prime of that collar. Each farmer sends a compact description of the local connections needed to combine the surveys, together with any \(I\) and \(O\) marks. We shall see how to preserve the distinctions between the groups without sending a list of primes or jumps. We call the computation that produces this report the \textbf{Tile Operator}, or TileOp.
\item
  \textbf{Recover the crossing answer.} The IRS identifies the groups which the reports connect. When groups join, the combined group retains their \(I\) and \(O\) marks. In this way an inner-collar mark can become connected to an outer-collar mark through a chain of reports. A group with both marks establishes a crossing. If all required reports have been combined and no group has acquired both marks, there is no crossing.
\end{enumerate}

We call the plots \textbf{tiles} and the letters \textbf{reports}. The GPU executes the independent tile jobs. The host, running on the CPU, composes their reports. Let us first give the GPU one square and see exactly what it has to return.

\Needspace{7\baselineskip}
\subsection{3.2. The Tile Operator (TileOp)}\label{tilesec:3.2}

Each square plot of land in \hyperref[tilesec:3.1]{§3.1} is a \textbf{tile} \(T\), a closed, axis-aligned square in the complex plane with integer-coordinate corners and fixed side length \(S\). We call the square itself, including its boundary, the \textbf{tile proper}. Given its position and size, \(K\) and the two radii, the job must produce the report \(\operatorname{TileOp}(T)\).

Write \(H_T\) for the \textbf{halo}, obtained by extending the tile by \(C=\lfloor\sqrt K\rfloor\) units on all four sides. Using the annular prime set \(A\) and graph \(G_A\) from \hyperref[tilesec:3.1]{§3.1}, the job's local graph is

\[
V_T=\{p=a+bi\in A\cap H_T:0\le a\le b\},
\qquad G_T=G_A[V_T].
\]

Here \(G_A[V_T]\) retains precisely these primes and every permitted edge between them. The job generates \(V_T\) and uses union--find to compute the connected components of \(G_T\). Give each component a number, its \textbf{halo-group label}. The jobs share read-only arithmetic tables. No job needs another's primes or connectivity results.

What can two jobs agree on before either has seen the other's report?

Each of the four boundary line segments of a tile is a \textbf{face}. Place two tiles full face to full face. Their halos overlap in a \textbf{strip} extending \(C\) units to either side of the line of the face and along the full halo, including its corners. Clipping both halos to the tested annular octant leaves exactly the same primes in this strip (\hyperref[tilefig:12]{Figure~12}). Here is our first reason for insisting on a common grid (\hyperref[tilesec:3.3]{§3.3}).

We could agree to list the strip primes in a fixed order. Each job would then report the halo-group label of every prime in the list. But if two of these primes are connected by a path entirely within the strip, the second entry tells us nothing new. In \emph{either} halo the two labels must agree.

Each job therefore performs a separate union--find calculation confined to the strip. Each connected component of this smaller graph is a \textbf{port}. Read the agreed list of primes and write down each port the first time we encounter it. The two jobs must obtain the same list of ports without exchanging any data.

\begin{figure}
\centering
\includegraphics[width=1\linewidth,height=\textheight,keepaspectratio]{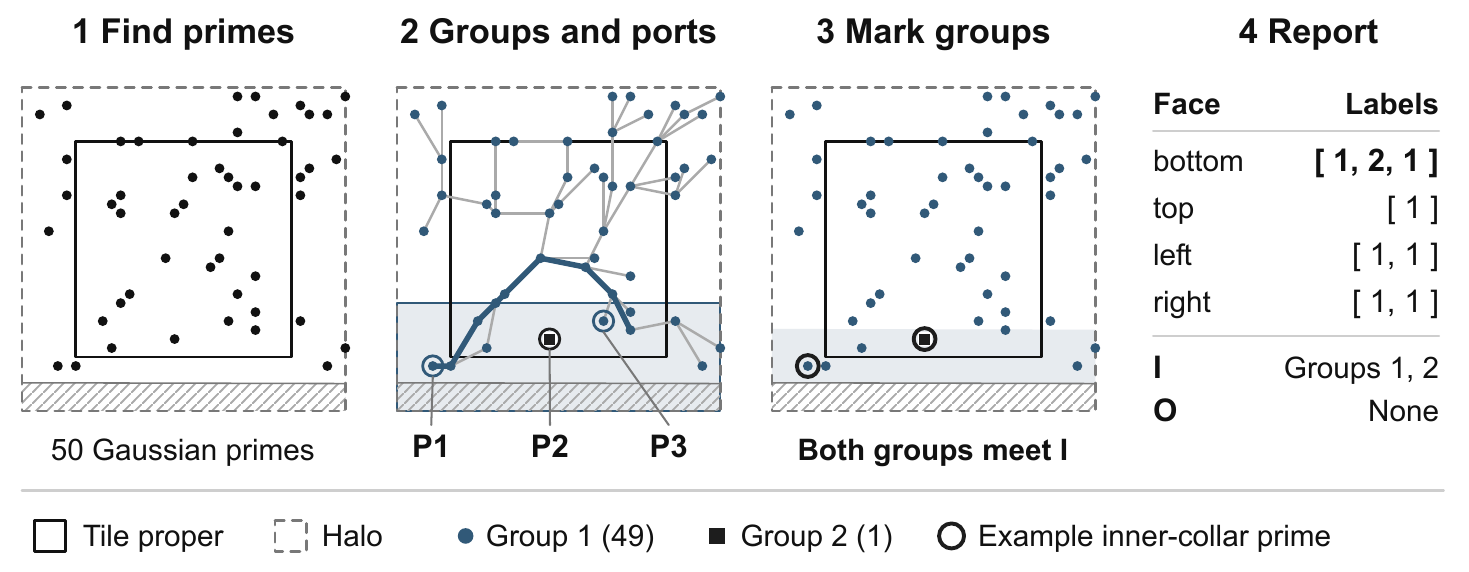}
\caption{One independent TileOp computation. The first three panels show the same square and halo, with 50 actual Gaussian primes forming groups of 49 and 1. Panel 2 distinguishes bottom-strip ports \(P_1\) and \(P_3\) but joins them through the halo, giving \([1,2,1]\). The edges drawn in panel 2 form a spanning forest. Step 3 marks every group containing a prime in \(I\) or \(O\). Groups without collar primes remain unmarked. Both groups meet \(I\) and neither meets \(O\). Here \(K=36\) and \(S=24\). Production uses \(S=256\).}
\label{tilefig:11}
\end{figure}

\begin{figure}
\centering
\includegraphics[width=1\linewidth,height=\textheight,keepaspectratio]{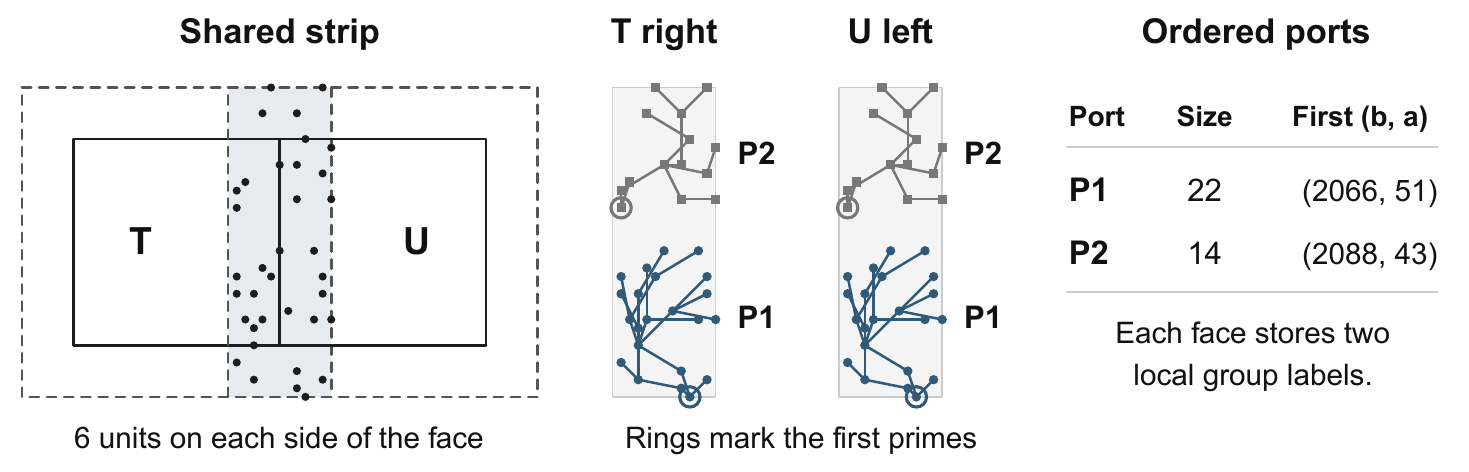}
\caption{Two independent jobs construct the same interface. Their halos overlap in the shared face strip. Each job computes connectivity using only this strip's primes, then orders the groups by their first prime in a common coordinate order. The 36 actual Gaussian primes give the same two ports, of 22 and 14 primes. Each face report needs two group-label entries, one for each port among the 36 primes. Circles mark \(P_1\) and squares mark \(P_2\). The edges show spanning forests. Here \(K=36\), \(S=24\). The two squares start at \((24,2072)\) and \((48,2072)\) on a common grid translated up by 8. The production grid in \hyperref[tilesec:3.3]{§3.3} has zero offset.}
\label{tilefig:12}
\end{figure}

\Needspace{21\baselineskip}
For each port write down the label of the halo group containing it. Two distinct ports receive the same label precisely when a route in \(G_T\) connects them (\hyperref[tilefig:11]{Figure~11}). Such a route may leave the strip. In that case the other job may quite correctly give the ports different labels.

This gives us one entry per port and dispenses with coordinates altogether. The position in the list identifies the shared port. The label tells us what connects to it within one halo. To join the reports the host need only join the two groups named at each position.

\Needspace{6\baselineskip}
Tiles near either annular boundary have an additional task. Recall that

\[
I=\{p\in A:|p|\le R_{\mathrm{in}}+\sqrt K\},
\qquad O=\{p\in A:|p|\ge R_{\mathrm{out}}-\sqrt K\}.
\]

The halo may meet a collar even if the tile proper misses it. It may also meet the collar without containing a single prime of it. We give a local group an \(I\) mark if any of its primes belongs to \(I\), and similarly for \(O\). A port can thus lead to the inner collar without containing an inner-collar prime.

We retain every group with a port or a collar mark. The implementation packs the four ordered lists of labels and the retained groups' \(I/O\) marks into a fixed \textbf{256-byte record}. A group without a port can still leave a collar mark in the record. Only groups named in the four lists take part in the joins (\hyperref[tilesec:3.2.4]{§3.2.4}). We can now discard every prime coordinate and every individual jump.

The fixed area of the survey bounds the number of sites to be examined. Do all the answers fit into 256 bytes? That depends on how the primes in a halo are connected. We know of no radius above which a fit is guaranteed. We test each report and reject the run on overflow.

To follow one tile from its primes to its report, take \(K=36\), \(S=24\) and the square with lower-left corner \((2\,400,1\,000\,008)\). The radii are \(1\,000\,008\) and \(1\,000\,200\). There are \(50\) primes in the clipped halo.

Look at the bottom face of this tile in \hyperref[tilefig:11]{Figure~11}. Its list reads \([1,2,1]\). The tile immediately below it reports \([1,3,2]\) on its top face.

Can we get from group 1 to group 2 in the lower tile? We can. Enter the upper tile through the first port and return through the third. Both belong to group 1 in the upper tile.

And the two groups numbered 2? This join leaves them separate. The 2 in the upper list faces the 3 in the lower one.

\Needspace{.76\textheight}

\Needspace{7\baselineskip}
\subsubsection{3.2.1. Generating the primes in a tile}\label{tilesec:3.2.1}

The square and its margin in \hyperref[tilefig:11]{Figure~11} contain \(37^2=1\,369\) lattice sites. Our first task is to find the 50 Gaussian primes among them.

\begin{figure}
\centering
\includegraphics[width=1\linewidth,height=\textheight,keepaspectratio]{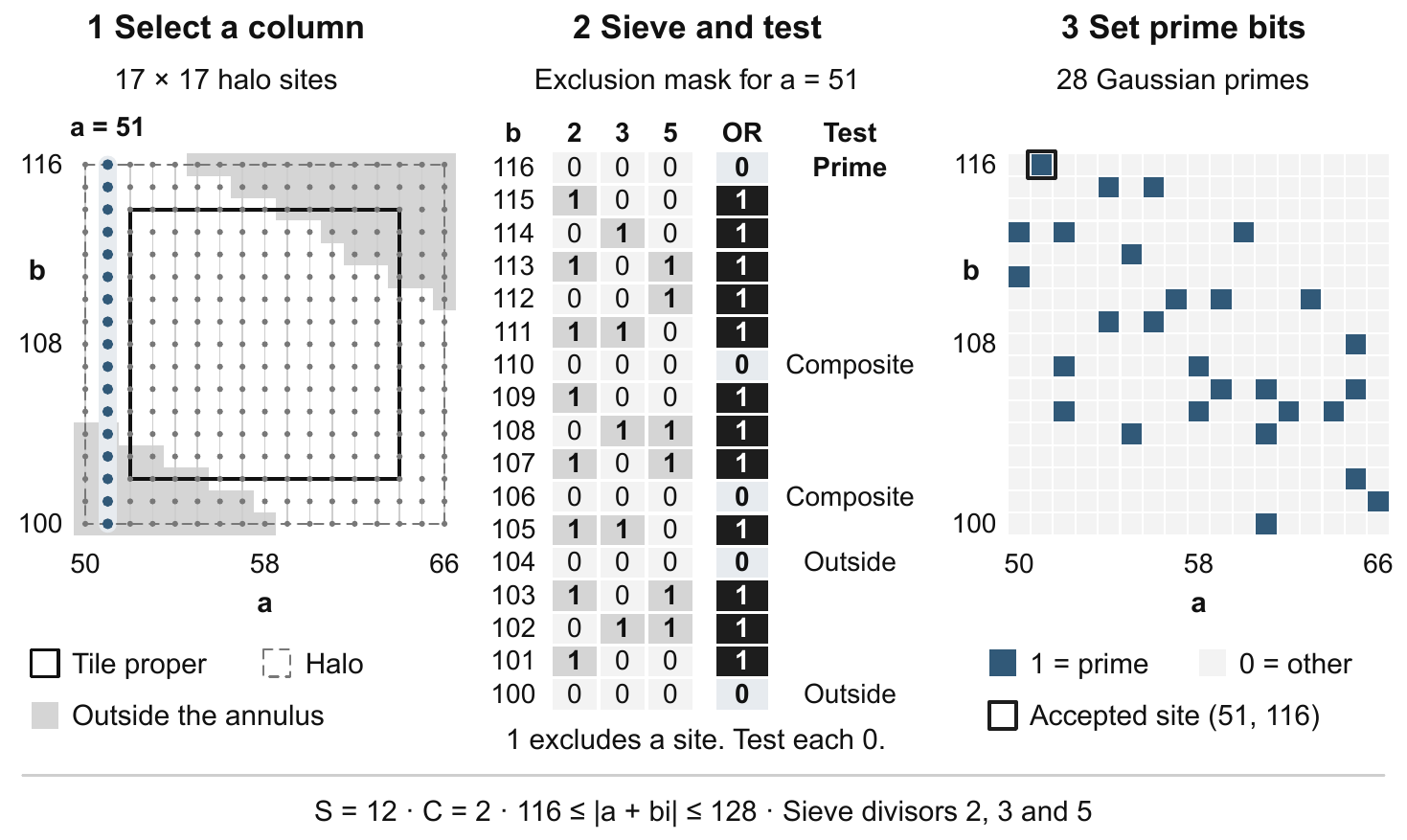}
\caption{Prime generation in an illustrative halo. Each active thread sieves one fixed-\(a\) column using a private exclusion mask. Unmarked positions become candidates. Clipping and primality tests determine the final bitmap, whose rows follow \(b\) and columns follow \(a\). The column at \(a=51\) leaves five candidates. Two lie outside the annulus, two are composite and one is accepted. Only divisors 2, 3 and 5 are illustrated. The production sieve uses every ordinary prime through 10,000. Trial division and an independent Eratosthenes sieve agree on all 289 sites and the 28 retained Gaussian primes. The calculation illustrates the method independently of CUDA.}
\label{tilefig:13}
\end{figure}

These are the vertices \(V_T\) of the local graph. \hyperref[tilefig:13]{Figure~13} follows the geometry, sieve and resulting bitmap. For a tile whose lower-left corner is \((t_a,t_b)\), the closed halo is

\[
H_T=[t_a-C,t_a+S+C]\times[t_b-C,t_b+S+C].
\]

We seek every Gaussian prime in this rectangle that also belongs to the tested annular octant.

Because both endpoints are included, the halo contains \((S+2C+1)^2\) lattice sites (points \(a+bi\) with \(a,b\in\mathbb Z\)) before clipping. With \(S=256\) and \(K=36\) or \(40\), this is \(269^2=72\,361\) sites. The bound depends on tile size and jump limit, not on distance from the origin. We can therefore allocate the same working layout to every tile.

Testing primality separately at every site would repeat much arithmetic. We first use a sieve to remove candidates with small divisors, then test the survivors. Before processing tiles, the host enumerates the ordinary primes through \(10\,000\). For each prime \(p\equiv1\pmod4\), it also finds a root \(r_p\) satisfying \(r_p^2\equiv-1\pmod p\). These tables of odd primes and roots, together with reciprocal constants for fast remainder calculations, are uploaded to GPU constant memory and shared by every job.

In each vertical column of the halo we fix \(a\) and mark exclusions among the integer values of \(b\). Each column can be processed independently.

Off the axes the prime test is a test of the ordinary integer \(n=a^2+b^2\). A small divisor of \(n\) saves us a primality test provided \(n\) exceeds the divisor. We shall deal with the axis separately. Equal-parity coordinates give an even norm, so an alternating mask removes them. For odd primes there are two cases.

\[
\begin{aligned}
p\equiv1\pmod4:\quad&
p\mid a^2+b^2
\iff b\equiv \pm r_pa\pmod p,\\
p\equiv3\pmod4:\quad&
p\mid a^2+b^2
\iff p\mid a\ \text{and}\ p\mid b.
\end{aligned}
\]

If \(p\) does not divide \(a\), divide the congruence by \(a^2\). We are asking whether \((b/a)^2\equiv-1\pmod p\). For an odd prime, \(-1\) has a square root precisely when \(p\equiv1\pmod4\). If \(p\) divides \(a\), we simply need \(p\) to divide \(b\) as well.

The first case marks two regularly spaced sequences of positions along the line. Coincident sequences are marked once. The second marks multiples of \(p\) only when \(a\) is itself a multiple of \(p\). A small table entry therefore identifies many exclusions without dividing every candidate norm separately.

For example, take \(p=5\) and fix \(a=42\). One square root of \(-1\) modulo 5 is 2. Start at \(b=84\) and step up and down by five. Do the same from \(-84\). We have marked all positions in the column whose heights leave remainder 4 or 1 on division by five. In column 45 both sequences mark exactly the same positions. For \(p=3\) we mark every third position in these two columns, and none at all in the two columns between them.

\Needspace{21\baselineskip}
There is one danger in crossing out multiples of a prime. We may have found the prime itself. The optimised sieve does not restore small prime norms removed by these rules. The large experiments take \(R_{\mathrm{in}}>100\), so every retained norm exceeds the sieve limit \(10\,000\).\footnote{\label{tilefn:03-algorithm-generation-domain} The sieve omits norm \(2\) and off-axis prime norms equal to a sieving prime. The arithmetic permits \(R_{\mathrm{in}}=100\) since \(100^2\) is composite. All halo coordinates must fit the sieve's signed 32-bit arithmetic, excluding the signed minimum. Retained nonnegative coordinates then give norms below \(2^{63}\), stored in 64-bit integers. The squared annulus bounds and collar arithmetic must also be representable (\hyperref[tilesec:B.2.1]{§B.2.1}). Applying the cited primality construction to a run requires checking the implementation and its table (\hyperref[tilesec:C.2]{§C.2}).} The small examples near the origin use the exact prime sets of \hyperref[tilesec:1.1]{§1.1}.

We can allow \(R_{\mathrm{in}}=100\) since \(100^2\) is composite. We cannot in general go down even one more unit. At inner radius 99 we may admit \((57,82)\), of norm \(9\,973\), the last prime in our sieve table. The sieve would cross it out. The large-run sieve therefore requires \(R_{\mathrm{in}}\ge100\). This restriction concerns arithmetic. The number of primes that fit in the allocated storage is a separate matter.

The axis requires separate treatment. In the canonical octant it is \(a=0\), where \(bi\) is Gaussian prime precisely when \(b\) is an ordinary prime congruent to \(3\pmod4\). Its norm \(b^2\) is composite. The sieve therefore skips the \(p\equiv3\pmod4\) exclusion rule on this axis, preserving possible axis primes for a separate test.

All arithmetic-sieve survivors are collected into a bounded candidate list, before geometric clipping. A second GPU stage rejects positions outside the octant or the closed annulus, using

\[
0\le a\le b,
\qquad
R_{\mathrm{in}}^2\le a^2+b^2\le R_{\mathrm{out}}^2.
\]

After clipping, an off-axis survivor is accepted when its norm \(a^2+b^2\) is an ordinary prime. On the axis, where \(a=0\), the job instead tests \(b\) for ordinary primality and requires \(b\equiv3\pmod4\). Testing \(b^2\) would reject valid axis primes. Both branches use the primality construction described next. The off-axis branch relies on the preceding sieve for small-factor screening. The axis branch additionally trial-divides \(b\) by the twelve odd primes through 41.

The primality routine follows Forišek and Jančina's \textbf{FJ64\_262k} construction. After small-factor screening, it applies a base-2 strong probable-prime test. A fixed hash of the surviving integer then selects the base for a second test. The table is designed to reject the remaining composites in the prescribed range. Our implementation stores its \(262\,144\) 16-bit bases in a read-only 512 KiB device table shared by all jobs. This exchanges a reusable lookup table for at most two modular-exponentiation tests per survivor.\footnote{\label{tilefn:03-algorithm-fj64} Michal Forišek and Jakub Jančina, \href{https://ceur-ws.org/Vol-1326/020-Forisek.pdf\#page=6}{\emph{Fast Primality Testing for Integers That Fit into a Machine Word}}, 2015, sections 2.2--3. For the table see \href{https://github.com/Eppie/euler/blob/d45112ecb86e4cca7946d3062c4d30a129947168/bench/FJ64_262K.cc}{A. Epstein's implementation} and \hyperref[tilesec:C.2]{§C.2}.}

Each accepted point sets its corresponding bit in the tile's \textbf{prime bitmap}. We need no coordinate pair for an unoccupied lattice site.

Notice two changes. A set bit in the sieve excludes a site. A set bit in the prime bitmap identifies a prime. We also transpose the data. We sieved up a column of fixed \(a\). We shall count primes along a row of fixed \(b\).

The candidate buffer must hold the survivors \emph{before} clipping. Candidate overflow invalidates the tile, even when many of those candidates would subsequently have been discarded. \hyperref[tilesec:A.1]{Section~A.1} gives the division of this work among the GPU threads.

\par\nobreak{\footnotesize\itshape\noindent\phantomsection\label{tilecall:A.1}\hyperref[tilesec:A.1]{A.1\enspace Sieving and testing in parallel, p.~\pageref*{tilesec:A.1}}\par}

\Needspace{7\baselineskip}
\subsubsection{3.2.2. Computing local connectivity}\label{tilesec:3.2.2}

The set bits in the prime bitmap give us the vertices of the local graph (\hyperref[tilesec:3.2.1]{§3.2.1}). These are the primes in the part of the halo inside the tested annular octant. We now wish to find the connected components of this graph. Starting with one group per prime, we inspect nearby bitmap positions for permitted jumps and merge the groups whenever a jump connects them. This is the local union--find calculation.

Two GPU routines, or \emph{kernels}, perform the work. The first gives each prime a compact record. The second performs the unions. Each kernel assigns one cooperating thread block to each tile.

We could reserve a record at every lattice site. Adding a jump offset to the starting coordinates would then take us straight to a neighbour's record. In one full-size tile near radius 73 million we would set aside \(72\,361\) records and use \(2\,506\) of them. We should like to keep just the \(2\,506\) without losing this convenience.

\begin{figure}
\centering
\includegraphics[width=1\linewidth,height=\textheight,keepaspectratio]{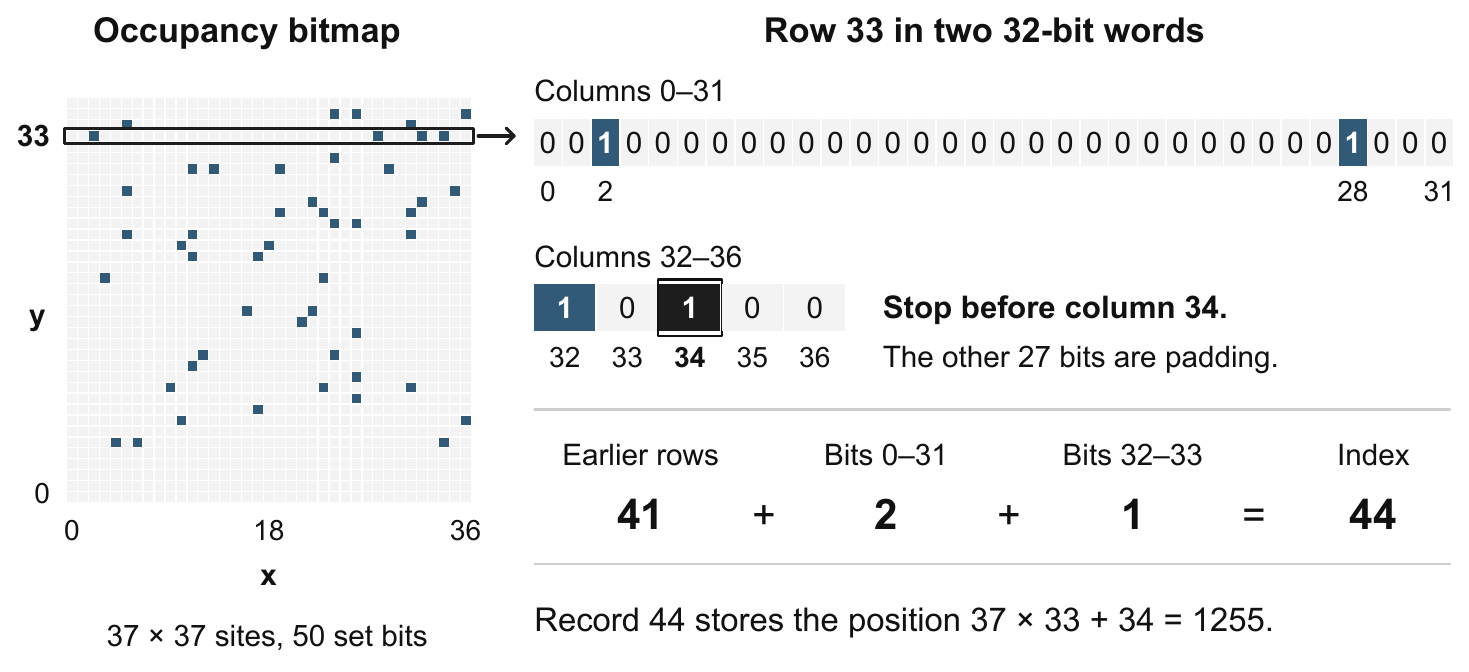}
\caption{From an occupied lattice site to its compact prime record. The bitmap is the actual 50-prime halo of \hyperref[tilefig:11]{Figure~11}. Row 33 starts after 41 primes. Its occupied columns are 2, 28, 32 and 34. Looking up column 34 gives index \(41+2+1=44\). We count two set bits in the preceding word and one earlier bit in the current word. The target bit itself is not counted. Bits are drawn in increasing coordinate order, with the least significant bit on the left.}
\label{tilefig:14}
\end{figure}

\textbf{From bits to prime indices.} Number the primes in the order in which we read the bitmap (\hyperref[tilefig:14]{Figure~14}). Write \(h=S+2C+1\), and let \(B[y,x]\) be the bit at row \(y\) and column \(x\), counting from the lower-left corner of the halo. Count the set bits in each row, then form their exclusive prefix sums.

\[
q_y=\sum_{x=0}^{h-1}B[y,x],\qquad
P_y=\sum_{v=0}^{y-1}q_v,\qquad n=P_h.
\]

Thus \(P_y\) is the number of primes in earlier rows, and \(n\) is the number in the halo. For an occupied site, its zero-based compact index is

\[
\operatorname{index}(y,x)
=P_y+\sum_{u=0}^{x-1}B[y,u].
\]

This numbers primes by increasing \(b\), then increasing \(a\). First count the primes below the point, then those to its left on the same row. Each occupied point writes its packed position \(hy+x\) into the resulting list. The index counts preceding \emph{primes}. The packed position counts preceding \emph{lattice sites}. Dividing the latter by \(h\) recovers the row, and its remainder recovers the column.

The implementation obtains these counts with \emph{population count}, the number of set bits in a machine word. For a neighbour lookup, it first tests the requested bit. If the bit is set, it adds \(P_y\), the population counts of preceding words on that row, and the count of bits preceding \(x\) in its own word. With \(S=256\) and \(C=6\), the \(269\)-column layout needs at most nine word counts. There is no search through a coordinate list and no separate integer-to-record table covering every lattice site.

In data-structure terms we have a bitset and a dense array of prime positions. The number of set bits before a position is its \emph{rank}. It gives the array index directly. The array converts that index back into coordinates. The same indices address the union--find parent array. We use one occupancy bit per grid point and one connectivity entry per prime.

For instance, record 44 in \hyperref[tilefig:14]{Figure~14} contains \(33\cdot37+34=1\,255\). Divide by \(h=37\) to recover row 33 and column 34. Counting earlier set bits takes us from those coordinates to 44 again.

\textbf{Finding every permitted jump.} The last prime in our full-size tile has \(2\,505\) earlier primes. With \(K=36\) there are at most 56 earlier \emph{lattice sites} within reach. Moreover, the list of possible displacements is the same for every prime in every tile.

\begin{figure}
\centering
\includegraphics[width=1\linewidth,height=\textheight,keepaspectratio]{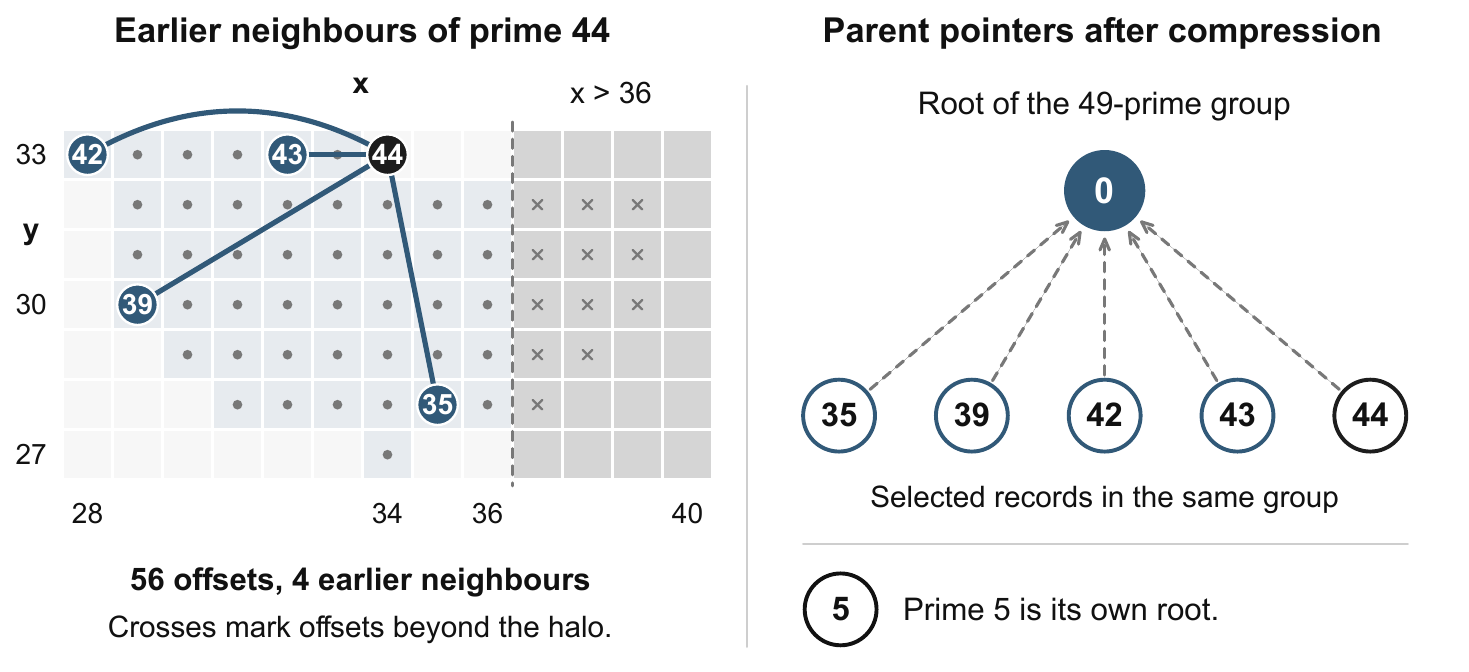}
\caption{Permitted jumps and component records are different objects. At left, the jump-offset table applied at prime 44 in the \hyperref[tilefig:11]{Figure~11} tile. Four occupied offsets give earlier neighbours 35, 39, 42 and 43. The arc joins 44 directly to 42. Positions beyond the halo are rejected. At right, after all halo edges have been processed, the compressed records point to root 0 for the 49-prime group and root 5 for the isolated prime. Only selected records are drawn, in schematic positions. The dashed pointer \(44\to0\) would require a jump of squared length 1684, exceeding \(K=36\).}
\label{tilefig:15}
\end{figure}

We keep this list in a \textbf{precomputed jump-offset table}, denoted by \(\mathcal J_K\). Each entry specifies a horizontal and a vertical displacement. \hyperref[tilefig:15]{Figure~15} (left) shows the resulting checks around one prime.

Each thread loops over the primes assigned to it and, for each prime, over this short table. We can thus find the neighbours by direct lookup in the bitmap without comparing a prime with every other prime in the halo.

We retain only offsets to earlier grid positions, either below the current point or to its left on the same row. Each pair of neighbouring primes is then checked once. This does not restrict the direction of travel. Formally, the table contains the offsets

\[
\mathcal J_K=
\left\{(\delta_x,\delta_y)\in\mathbb Z^2:
\begin{array}{l}
0<\delta_x^2+\delta_y^2\le K,\\
\delta_y<0\ \text{or}\ (\delta_y=0\ \text{and}\ \delta_x<0)
\end{array}\right\}.
\]

The table depends on \(K\), not on the tile's position or prime density, and is shared in GPU constant memory.

For each offset, the job first checks that the destination is in the halo. It then tests the bitmap bit and obtains the compact index if the site is occupied. Points outside the annulus or the canonical octant already have zero bits, even when they are Gaussian primes. Each successful lookup supplies one edge to union--find. The number of candidate neighbour positions checked is bounded by

\[
\text{neighbour checks}\;\le\;n\,\cdot\,\bigl|\mathcal J_K\bigr|.
\]

The bars denote the number of offsets. For \(K=36\), the table contains 56 offsets, giving at most 56 checks per prime. For \(K=40\), it contains 64. Following parent chains and retrying concurrent updates require additional work.

\textbf{Joining the local groups.} \hyperref[tilefig:15]{Figure~15} (right) shows how parent records represent the resulting groups. Initially, every prime is its own group, with \(\mathrm{parent}[i]=i\). Following parent pointers reaches a root, whose index identifies the group. For each discovered edge \(\{i,j\}\), the job finds both roots. If they differ, it links the larger root index to the smaller one. The CUDA implementation uses atomic compare-and-swap. The link succeeds only if that record is still a root. If another thread has changed it, the union retries with newly found roots. Threads can therefore process different primes concurrently, including edges that meet the same growing component. The reads during these operations must also be atomic (\hyperref[tilesec:A.2]{§A.2}).

Before extracting the final group identifiers, every thread in the tile's block waits at a barrier until all threads have finished their assigned neighbour checks and unions. The threads then divide a second pass over the primes. Each follows a parent chain to its root and replaces the prime's parent with that root. A second barrier ensures that all these writes are complete before later work reads the compressed array. These barriers coordinate one tile's threads. Different tile jobs remain independent. Each component then has the smallest compact index among its primes as its root. Equal final roots mean equal halo groups, regardless of the order in which threads found their edges.

A parent pointer records membership in a group. It can point well beyond jumping distance. In \hyperref[tilefig:15]{Figure~15}, for example, prime 44 points to prime 0 after compression. A jump between the two would require \(K\ge1\,684\). It was a succession of permitted jumps at \(K=36\) that put them in the same group.

In graph-algorithm terms, we compute connected components of an \textbf{implicit graph}. The prime array stores its vertices, while the bitmap and offset table generate edges on demand. Each discovered edge is immediately consumed by union--find. We store no adjacency list. After compression, the parent array identifies each prime's component in one lookup.

The root numbers identify groups within this halo. We shall give the groups we retain consecutive labels for use in the report (\hyperref[tilesec:3.2.4]{§3.2.4}). Recovering an actual path requires a separate search through the permitted jumps.

An empty bitmap gives an empty partition. Exceeding the prime-record capacity, or any earlier candidate overflow, invalidates the TileOp. We cannot use a truncated partition.

\par\nobreak{\footnotesize\itshape\noindent\phantomsection\label{tilecall:A.2}\hyperref[tilesec:A.2]{A.2\enspace Concurrent unions in the halo, p.~\pageref*{tilesec:A.2}}\par}

\Needspace{7\baselineskip}
\subsubsection{3.2.3. Constructing shared ports}\label{tilesec:3.2.3}

Two farmers find the same twelve primes in the strip they share. Using the whole of the first farm's survey we can connect eleven of them. Using the whole of the second we cannot. How many entries should each farmer put in the letter?

\hyperref[tilesec:3.2.1]{Sections~3.2.1}--\hyperref[tilesec:3.2.2]{3.2.2} have produced three pieces of working data for each tile.

\begin{enumerate}
\def\labelenumi{\arabic{enumi}.}
\tightlist
\item
  A \textbf{prime bitmap}, identifying the Gaussian primes in the halo within the tested annular octant.
\item
  A \textbf{compact prime list}, storing those primes' positions under consecutive indices.
\item
  A \textbf{compressed parent array}, assigning each prime the root of its halo connectivity group.
\end{enumerate}

The jobs agree on every connection available \emph{within the strip}. Once we allow a path to leave the strip and return, their answers may differ. We need to retain both answers and a way of matching the groups to which they refer.

\begin{figure}
\centering
\includegraphics[width=1\linewidth,height=\textheight,keepaspectratio]{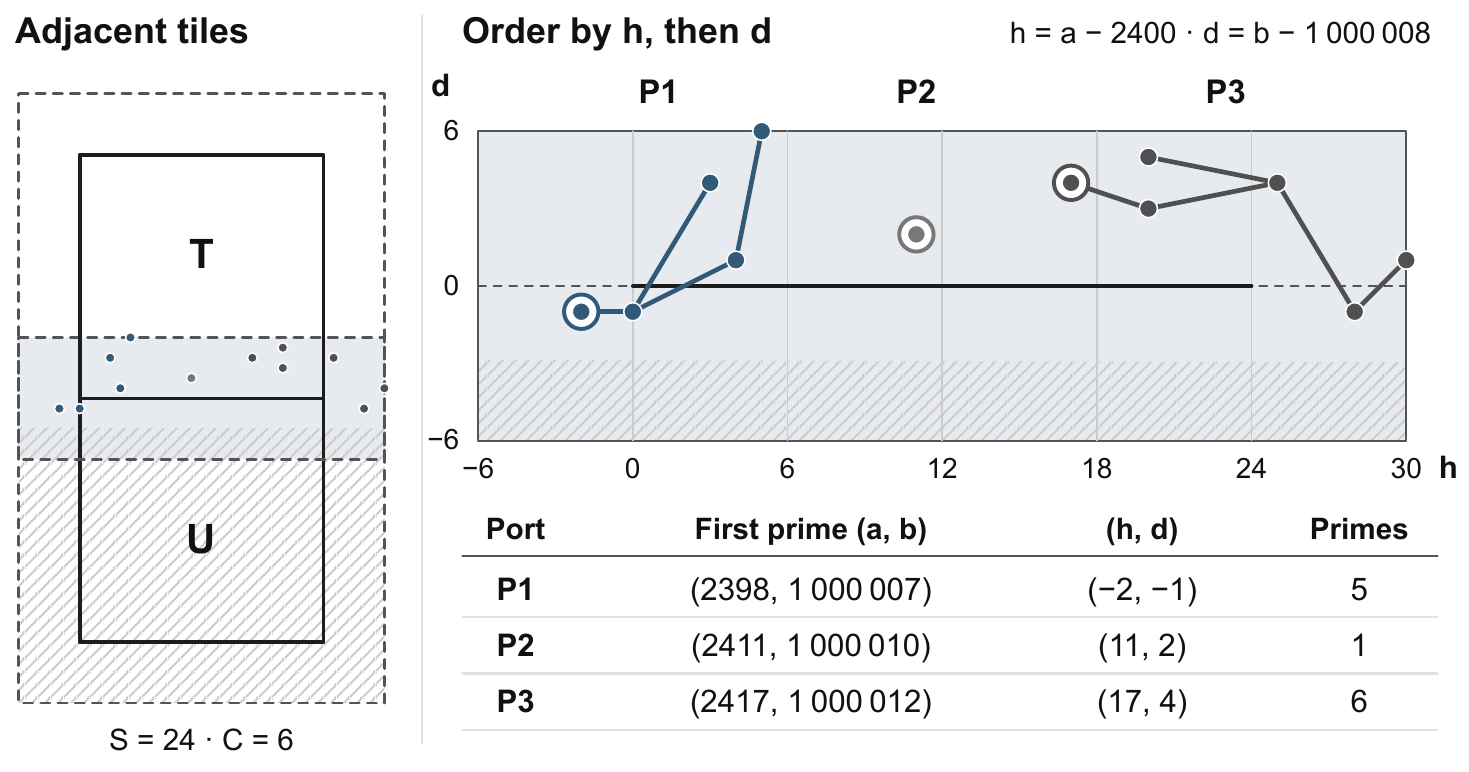}
\caption{Exact strip selection and canonical representatives for the \hyperref[tilefig:11]{Figure~11} tile and its neighbour below. The common face is at \(b=1\,000\,008\), with \(-6\le d\le6\) and \(-6\le h\le30\) in the strip. Hatching excludes points below the inner circle. The remaining 12 Gaussian primes form three ports of sizes 5, 1 and 6. Rings mark their lexicographically first primes. The drawn edges form a spanning forest. Coordinates \((a,b)\) are absolute and \((h,d)\) are relative to the common face. Here \(S=24\), \(K=36\) and \(C=6\).}
\label{tilefig:16}
\end{figure}

We can construct the ordered port lists from the compact prime list and the halo roots. No primes are generated again, and the bitmap need not be rescanned. \hyperref[tilefig:16]{Figure~16} takes us back to the 50-prime tile \(T\) of \hyperref[tilefig:11]{Figure~11} and adds its neighbour \(U\) immediately below.

Two kernels carry out the work on the four faces, one for face encoding and one for sorting and packing. \hyperref[tilesec:A.3]{Section~A.3} describes how they divide the work and store the results. We shall mark the groups that reach either collar in \hyperref[tilesec:3.2.4]{§3.2.4}.

\textbf{1. Select the strip primes.} For a prime \(p=a+bi\in V_T\), write

\[
u=a-t_a,\qquad v=b-t_b.
\]

These coordinates are relative to the lower-left corner of the tile proper.

The halo-relative column and row used in \hyperref[tilesec:3.2.2]{§3.2.2} are \(x=u+C\) and \(y=v+C\). Thus a prime in the first column of the halo has \(u=-C\).

For each face \(f\), define an along-face coordinate \(h_f\) and a signed perpendicular displacement \(d_f\).

{\def\LTcaptype{none} 
\Needspace{7\baselineskip}
\begin{longtable}[]{@{}lccc@{}}
\toprule\noalign{}
Face \(f\) & \(h_f(p)\) & \(d_f(p)\) & Strip condition \\
\midrule\noalign{}
\endhead
\bottomrule\noalign{}
\endlastfoot
Bottom & \(u\) & \(v\) & \(-C\le v\le C\) \\
Top & \(u\) & \(v-S\) & \(S-C\le v\le S+C\) \\
Left & \(v\) & \(u\) & \(-C\le u\le C\) \\
Right & \(v\) & \(u-S\) & \(S-C\le u\le S+C\) \\
\end{longtable}
}

\Needspace{6\baselineskip}
In every case the strip-prime set is

\[
F_{T,f}=\{p\in V_T: -C\le d_f(p)\le C\}.
\]

The signed displacement increases upwards on \emph{both} horizontal faces and rightwards on \emph{both} vertical faces. If we measured outwards from each square, the two jobs would use opposite signs. With the convention above they assign the same \((h_f,d_f)\) coordinates to every point of their shared strip, even though one calls the face top and the other bottom, or one right and the other left.

Along the face we keep the full halo range \(-C\le h_f\le S+C\). The strip therefore includes the halo corners, where a prime may occur on two faces. Clipping to the tested annulus and canonical octant has already been done in forming \(V_T\). No new primality test is needed.

\hyperref[tilefig:16]{Figure~16} shows the bottom strip of \(T\) and the top strip of \(U\). Both jobs select the same twelve primes.

The proper face extends from \(a=2400\) to \(a=2424\). The first prime of \(P_1\) is at \(a=2398\) and the rightmost prime of \(P_3\) at \(a=2430\). Restricting the search to the length of the proper face would omit both.

The rectangular strip contains \((2C+1)(S+2C+1)\) integer lattice points, counting both endpoints in each direction. Here we have thirteen rows and thirty-seven columns, or 481 sites. Only the twelve entries selected from the compact prime list enter the next calculation.

\textbf{2. Build the ports.} We can now see why the parent array by itself will not do.

Consider the five primes in \(P_1\) and the six in \(P_3\) in \hyperref[tilefig:16]{Figure~16}. The parent array of \(T\) assigns root 0 to all eleven. The remaining prime, the sole member of \(P_2\), has root 5. Using these roots to group the twelve primes would give us two entries on the bottom face of \(T\).

After clipping, these same twelve primes make up the entire prime set \(V_U\) of the lower halo. Grouping them by their halo roots gives \emph{three} entries on the top face of \(U\).

A path from \(P_1\) to \(P_3\) in the halo of \(T\) leaves the strip and returns to it (\hyperref[tilefig:11]{Figure~11}). No such route exists in the halo of \(U\). Using whole-halo connectivity to define the ports would therefore give the two jobs different partitions of the same twelve primes.

For each face we therefore initialise a fresh union--find structure on \(F_{T,f}\) and join two records exactly when their distinct primes satisfy \(|p-q|^2\le K\). Its components are the ports. In \hyperref[tilefig:16]{Figure~16} both jobs obtain three ports of sizes 5, 1 and 6. \textbf{Both reports need three entries on this face.}

For the whole halo we used the offset table \(\mathcal J_K\). In the narrow strip the implementation checks every unordered pair of primes. For \(m_f\) strip primes this gives \(m_f(m_f-1)/2\) distance tests. In this example each job makes \(12\cdot11/2=66\) tests.

The whole-halo parent array from \hyperref[tilesec:3.2.2]{§3.2.2} is kept separately. In step 4 it will allow us to report the connection between \(P_1\) and \(P_3\) in \(T\).

\textbf{3. Order the ports.} It remains to put the same port in the same position in both lists. Union--find roots identify the strip components internally, but their numerical values are not port identities. For every strip component \(P\) choose the representative

\[
\rho_f(P)=\underset{p\in P}{\operatorname{arg\,min}}\;
                  (h_f(p),d_f(p)),
\]

where the minimum is lexicographic. Compare \(h_f\) first, then \(d_f\) if the first coordinates tie. Sort the components by these representative pairs and number them \(P_{f,1},\ldots,P_{f,N_f}\).

A vertical face is ordered bottom to top, breaking ties left to right. A horizontal face is ordered left to right, breaking ties bottom to top. This rule may select a different representative from the prime with the smallest row-major index. \hyperref[tilefig:16]{Figure~16}'s third port, for example, is represented by \((2417,1\,000\,012)\) even though it also contains the lower prime \((2428,1\,000\,007)\).

For full-face neighbours, the shared strip, its clipped primes and its permitted edges are identical. The keys above also agree exactly. If \(U\) is immediately below \(T\), then \(t_b^U=t_b^T-S\), so its top-face displacement is

\[
d_{U,\mathrm{top}}(p)=b-t_b^U-S=b-t_b^T
                    =d_{T,\mathrm{bottom}}(p),
\]

and both jobs have \(h(p)=a-t_a\). The same calculation applies to a right/left join. Using absolute along-face coordinates would add a constant to every key and leave the ordering unchanged.

For example, the first prime of \(P_1\) is one unit below the bottom face of \(T\) and 23 units above the bottom face of \(U\). On its top face \(U\) uses \(d=23-24=-1\). Both jobs therefore assign this prime the pair \((-2,-1)\).

Consequently, both jobs identify the same first port, second port, and so on, even though their compact prime indices and whole-halo roots may differ. \hyperref[tilesec:3.3]{Section~3.3} specifies the grid alignment.

\textbf{4. Associate each port with its halo group.} Let \(g_T(p)\) be the final halo root of prime \(p\). Every path used to construct a port is also a path in \(G_T\), so all members of a port have the same \(g_T\) value. One lookup per port therefore supplies the ordered list

\[
R_{T,f}[k]=g_T\bigl(\rho_f(P_{f,k})\bigr),\qquad 1\le k\le N_f.
\]

The position identifies a shared port. The value identifies its group within this halo. Several positions may carry the same value.

In our twelve-prime example the bottom face of \(T\) gives \([0,5,0]\) and the top face of \(U\) gives \([0,5,2]\). The first and third positions remain distinct in both lists. The repeated zero records the connection through \(T\) without requiring \(U\) to find the route. These are still roots in the working arrays. Renumbering the groups for the reports gives \([1,2,1]\) and \([1,3,2]\) respectively.

\begin{figure}
\centering
\includegraphics[width=1\linewidth,height=\textheight,keepaspectratio]{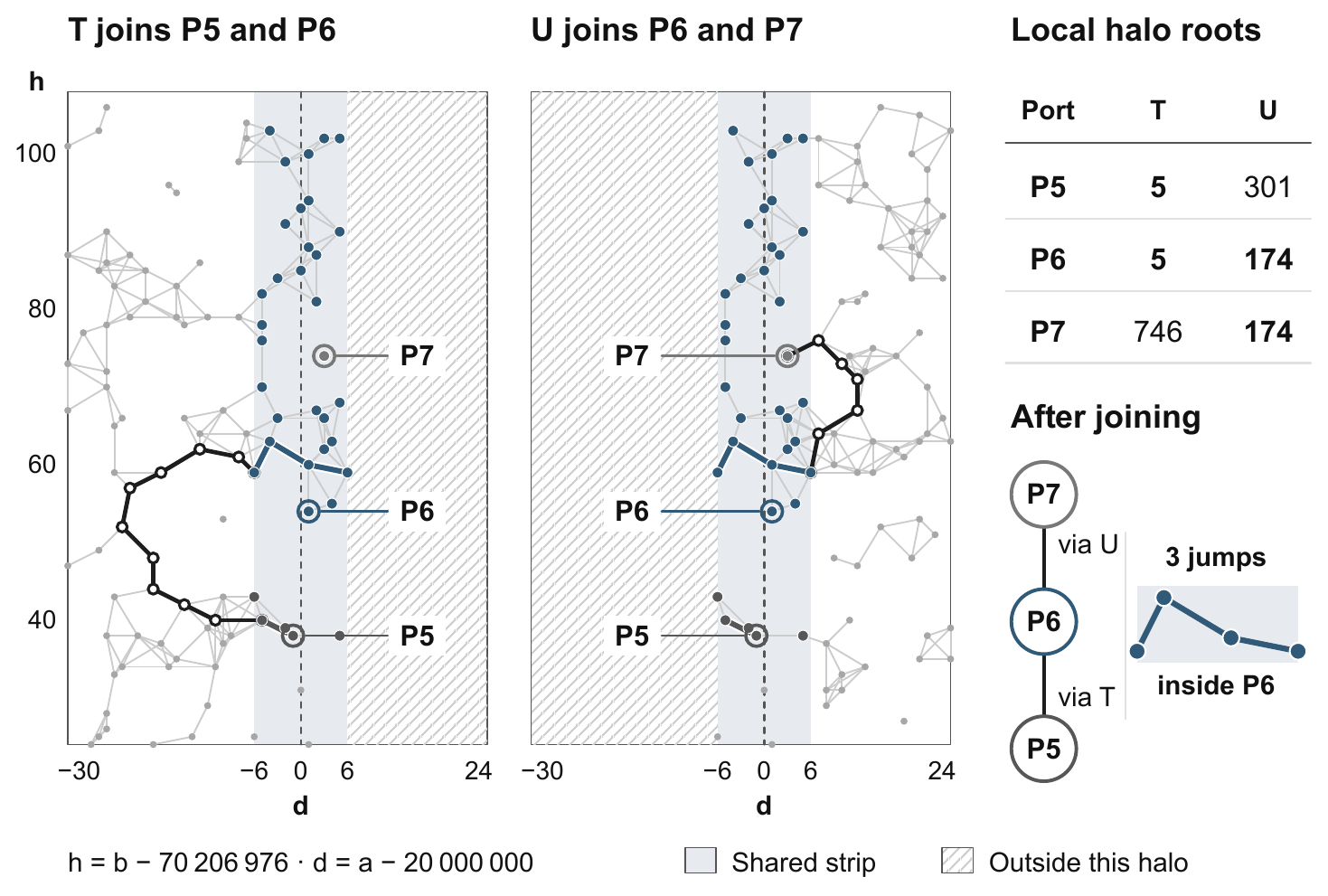}
\caption{Shared ports, different halo connections. \(P_5,P_6,P_7\) are three of the sixteen ports on the common right/left face of two \(S=256\) tiles at \(K=36\). Their sizes are 5, 30 and 1 primes. Rings mark the representatives. The path through \(T\) leaves the strip on the left and the path through \(U\) leaves it on the right. Both panels show the same three jumps within \(P_6\). For \(P_7\) the two roots 746 and 174 in the table give labels 23 and 19 in the reports. The drawing was reconstructed on the CPU. \hyperref[tilesec:A.5]{Section~A.5} compares the reports with the bytes returned by two GPUs.}
\label{tilefig:17}
\end{figure}

\hyperref[tilefig:17]{Figure~17} shows a full-size tile \(T\) near radius 73 million and its right neighbour \(U\). Three consecutive shared ports, \(P_5,P_6,P_7\), have roots \([5,5,746]\) in \(T\) and \([301,174,174]\) in \(U\). Replacing roots by consecutive labels for the groups we keep gives the following entries.

{\def\LTcaptype{none} 
\Needspace{7\baselineskip}
\begin{longtable}[]{@{}lccc@{}}
\toprule\noalign{}
Shared port & \(P_5\) & \(P_6\) & \(P_7\) \\
\midrule\noalign{}
\endhead
\bottomrule\noalign{}
\endlastfoot
\(T\), right face & \(5\) & \(5\) & \(23\) \\
\(U\), left face & \(22\) & \(19\) & \(19\) \\
\end{longtable}
}

Here we can see the danger of matching equal labels across two reports. Extend the table one position to the left. For \(P_4\) we find 21 in \(T\) and 23 in \(U\). Matching the two occurrences of 23 would connect \(P_4\) to \(P_7\).

Among the sixteen entries on this face, 21 occurs only once in \(T\) and 23 only once in \(U\). Neither halo connects \(P_4\) to any other port on the shared face. Nor can a jump go directly from the part belonging to \(T\) alone to the part belonging to \(U\) alone. It would have to clear the entire strip. The proposed match would introduce a connection that does not exist even in the union of the two halos.

We compare labels \textbf{within} each report and match positions \textbf{across} the reports. The repeated 5 connects \(P_5\) to \(P_6\) through \(T\). The repeated 19 connects \(P_6\) to \(P_7\) through \(U\). Taken together they connect \(P_5\) to \(P_7\), although neither halo alone does so.

The path through the first halo reaches one prime of \(P_6\). The path through the second starts at a different prime of \(P_6\). By construction these two primes are connected within the shared strip. The inset in \hyperref[tilefig:17]{Figure~17} shows the three jumps which supply this part of the route.

In the \((d,h)\) coordinates of the drawing, the path through \(T\) ends at \((-6,59)\) and the path through \(U\) begins at \((6,59)\). The distance between them is twice the permitted jump length. Within \(P_6\) we can take the following route.

\[
(-6,59)\to(-4,63)\to(1,60)\to(6,59).
\]

The squared jump lengths are \(20\), \(34\) and \(26\), all at most \(36\). Start at the representative of \(P_5\), at \((-1,38)\). One jump takes us to \((-5,40)\) and ten more take us through \(T\) to \((-6,59)\). Count the three jumps inside \(P_6\) just once. Six more in \(U\) bring us to the sole prime of \(P_7\), at \((3,74)\). The walk shown uses \(1+10+3+6=20\) jumps. It never visits the representative of \(P_6\) at \((1,54)\).

The representative determines the position of a port in the list. To join the two walks it suffices that the last prime of one and the first prime of the other belong to the same port.

For example, \(P_6\) contains thirty primes. Both jobs select \((20\,000\,001,70\,207\,030)\) as its representative. The same prime has compact index 542 in \(T\) and 540 in \(U\). Its port occupies the sixth position in both facing lists.

An empty strip gives an empty list. A prime near a halo corner can contribute to lists on two faces, with both entries referring to the same halo group.

Once the lists are in order we can discard the sort keys. We still need the positions of the primes to determine which groups reach the two collars.

\par\nobreak{\footnotesize\itshape\noindent\phantomsection\label{tilecall:A.3}\hyperref[tilesec:A.3]{A.3\enspace Ordering ports on the GPU, p.~\pageref*{tilesec:A.3}}\par}

\Needspace{7\baselineskip}
\subsubsection{3.2.4. Packing the TileOp report}\label{tilesec:3.2.4}

The bottom list \([0,5,0]\) of our 50-prime tile tells us that the first and third ports connect. To tell whether either port can reach the inner collar we have to look at the primes once more.

We shall give the groups that we retain consecutive labels in place of their halo roots. Which groups do we keep? That depends in part on the collar marks.

\begin{figure}
\centering
\includegraphics[width=1\linewidth,height=\textheight,keepaspectratio]{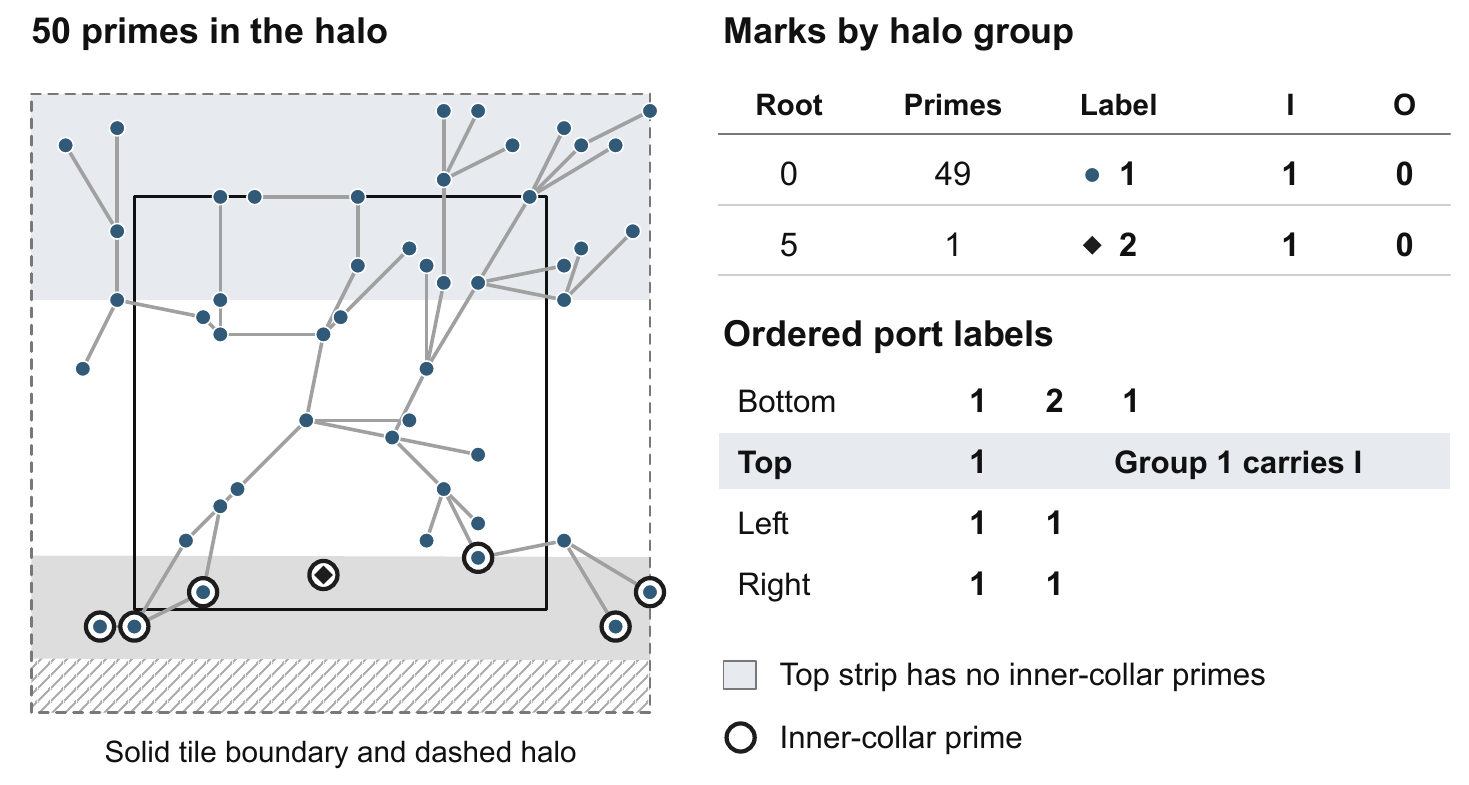}
\caption{Component-wide marking in the actual 50-prime tile of \hyperref[tilefig:11]{Figure~11}. Rings identify inner-collar primes. Solid circles and a diamond distinguish the two halo groups. The top strip contains no such witness, but its port inherits the mark of the 49-prime group. The component table renumbers raw roots 0 and 5 as report labels 1 and 2. All four ordered lists use these labels. The forest edges are permitted jumps, not parent pointers. Here \(S=24\) and \(K=36\).}
\label{tilefig:18}
\end{figure}

\textbf{Collar-marking procedure.} The top strip of the tile in \hyperref[tilefig:18]{Figure~18} contains no inner-collar prime. Yet from its only port we can reach the inner collar. The reason is that the same group contains primes elsewhere in the halo which belong to \(I\). We therefore give the marks to the whole group. For a connected component \(Q\) of \(G_T\), define

\[
m_I(Q)=\mathbf 1\{Q\cap I\ne\varnothing\},\qquad
m_O(Q)=\mathbf 1\{Q\cap O\ne\varnothing\}.
\]

Each mark is one bit. Every prime in \(V_T\) participates, including primes outside all four strips. The halo may overlap a collar yet contain no prime of that collar. In that case none of its groups receives the corresponding mark.

In the implementation both radii are integers. We can test membership of either collar without rounding \(\sqrt K\). For a surveyed prime with squared radius \(n=a^2+b^2\), the two integer comparisons are

\[
\begin{aligned}
p\in I&\iff (n-R_{\mathrm{in}}^2-K)^2\le4R_{\mathrm{in}}^2K,\\
p\in O&\iff (n-R_{\mathrm{out}}^2-K)^2\le4R_{\mathrm{out}}^2K.
\end{aligned}
\]

For a boundary radius \(R\ge\sqrt K\), the comparison is equivalent to \((R-\sqrt K)^2\le n\le(R+\sqrt K)^2\). We already know that the prime lies in the annulus. At the inner circle only the upper bound remains to be checked, and at the outer circle only the lower one. The squared test allows both comparisons to be made in integer arithmetic. We assume \(R_{\mathrm{in}}\ge\sqrt K\) and that the intermediate values are representable (\hyperref[tilesec:A.4]{§A.4}).

\textbf{Connectivity-encoding procedure.} We retain a halo group if it contains at least one port or has either collar mark. Equivalently, we retain it if any of its primes lies in a face strip, in \(I\) or in \(O\). This last test can be made before the strip connectivity calculation has finished. A group meeting none of these sets can be omitted. An unmarked group that joins two ports can be indispensable.

We first identify every retained root. We then scan \emph{all} prime records in increasing compact-index order, assigning the next label \(1,2,\ldots,g\) when a retained root first appears. We must include primes away from every strip and collar in this second scan. One of them may be the first member of a retained group. Zero is reserved for omitted groups and unused report entries. These \textbf{report labels} are consecutive, one-based names for retained halo groups. They are distinct from raw union--find roots and from a port's position in a face list.

For example, record 877 in the full-size tile \(T\) of \hyperref[tilefig:17]{Figure~17} is the first member of its group. We have to read as far as record \(1\,550\) to find a member in any strip. Five more groups have appeared in the meantime. Numbering this group at its first strip prime would give it label 30. Scanning all primes after identifying retained roots gives label 25, the one in the actual report. Either numbering would do for connectivity. To reproduce the bytes we need to know which rule was used.

Replace each port's raw root with its report label, leaving the port order unchanged. In the 50-prime tile, roots \(0\) and \(5\) become labels \(1\) and \(2\). The bottom list becomes \([1,2,1]\). Its first and third ports belong to the 49-prime group and the middle port to the isolated prime. Both groups meet \(I\) and neither meets \(O\). The top list is \([1]\). Its sole entry gives us the \(I\) mark of the 49-prime group even though the top strip itself contains no prime of \(I\) (\hyperref[tilefig:18]{Figure~18}).

The report retains groups containing ports or collar primes. A collar-marked group may therefore appear in the report without appearing in any port list. The host program which combines the reports is the \textbf{compositor}. The current compositor creates nodes only for groups referenced by ports. It ignores the stored marks of groups without ports.

We must therefore rule out a crossing confined to a group with no port. For a tile of side \(S\) we impose the stronger width condition

\[R_{\mathrm{out}}-R_{\mathrm{in}}>S\sqrt2+2\sqrt K.\]

Recall that the margin of the tile is \(C=\lfloor\sqrt K\rfloor\) units wide. Every prime of a group without a port lies inside the tile proper, more than \(C\) coordinate units from each face. A jump changes either coordinate by at most \(C\), so the group cannot gain a connection outside its halo. Its members are at most \(S\sqrt2\) apart. Under the width condition any prime in \(I\) is farther than this from every prime in \(O\). Thus the group cannot contain a crossing. The whole halo may still meet both collars.

\textbf{The report contract.} Each valid 256-byte report gives four ordered port-label lists, the retained groups' two collar marks, and a status byte. The limits are 192 ports across the four faces together and 128 retained groups. Repeating a label uses another port entry. It costs no additional group. Conversely, a marked group with no port uses a group label and no port entry.

A halo containing no primes and one whose groups are all omitted both give valid reports. Neither contributes any host nodes. Neither answers the crossing question on its own. Exceeding any checked capacity invalidates the TileOp. In fact, an overflow can force the internal crossing flag on as a precaution against returning a false negative. We reject the run whichever answer it prints.

With these rules we can take the \(2\,506\) primes in a full-size halo and reproduce every byte of its report. For our first attempt at \emph{using} a report we can manage with a much smaller example.

\par\nobreak{\footnotesize\itshape\noindent\phantomsection\label{tilecall:A.4}\hyperref[tilesec:A.4]{A.4\enspace Collar tests and packing, p.~\pageref*{tilesec:A.4}}\par}

\par\nobreak{\footnotesize\itshape\noindent\phantomsection\label{tilecall:A.5}\hyperref[tilesec:A.5]{A.5\enspace A full-size tile and its report, p.~\pageref*{tilesec:A.5}}\par}

\Needspace{7\baselineskip}
\subsubsection{3.2.5. Joining two tile reports}\label{tilesec:3.2.5}

Let us read two reports before reading several billion of them. Can we use the second to connect two groups in the first?

Take the annulus of radii 35 and 47 and allow jumps of at most two units. The collars leave a gap of eight. We require a tile diagonal shorter than eight to exclude a crossing in a group without a port. Six is already too large a side. We also want the halos of tiles separated by a whole tile to miss one another. Each halo extends two units beyond its tile, so a side of four would let them touch.

\begin{figure}
\centering
\includegraphics[width=1\linewidth,height=\textheight,keepaspectratio]{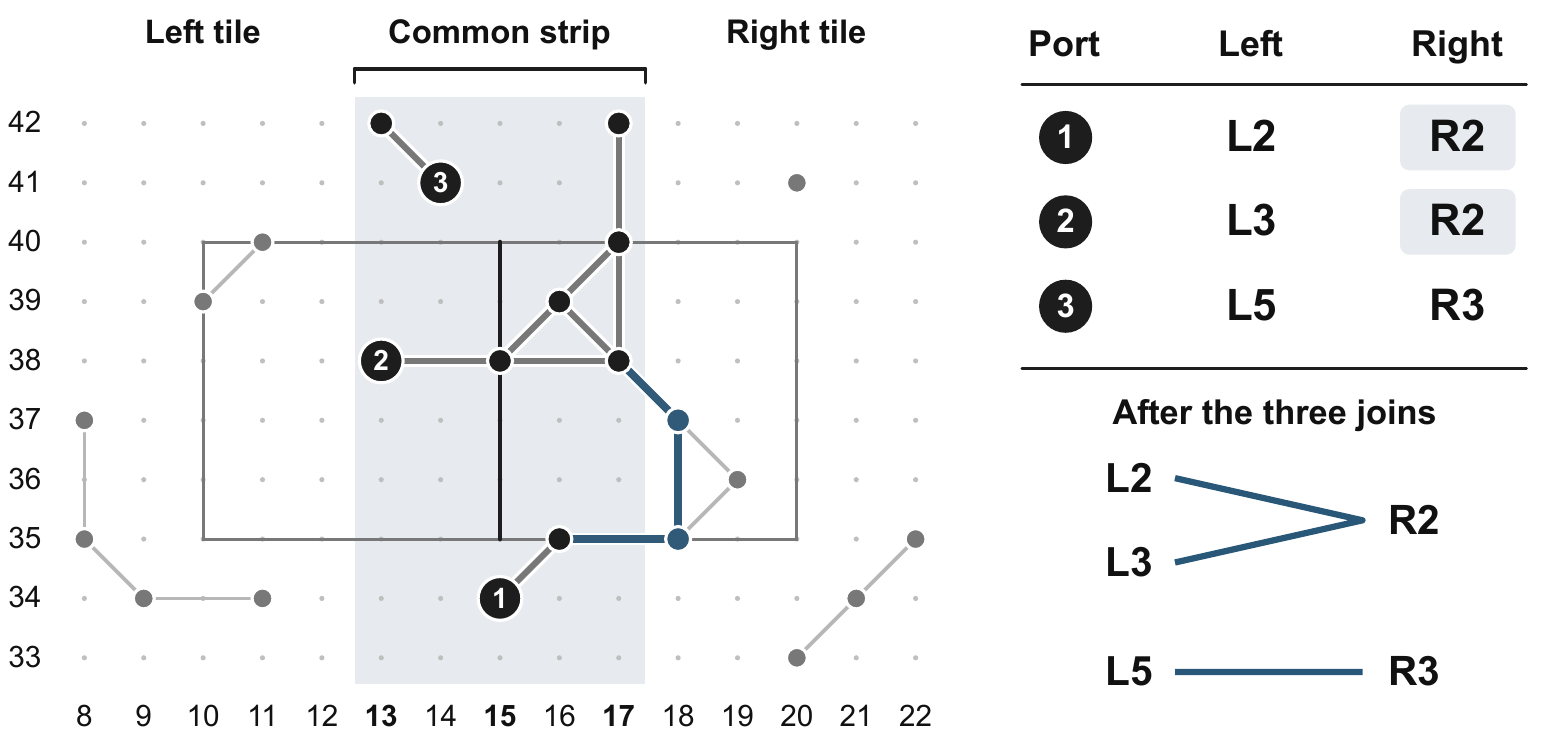}
\caption{The common face lies at \(a=15\). Read the table from the top down. Each row names a group in the left report (L) and one in the right (R). The three ports have 2, 6 and 2 primes. The numbered dots are their first primes in the common order. The two primes at \(a=18\) lie one unit beyond the left halo. Below the table we have drawn the connections made at this face.}
\label{tilefig:19}
\end{figure}

That leaves five. The tiles in \hyperref[tilefig:19]{Figure~19} have lower-left corners at \((10,35)\) and \((15,35)\). Their halos contain 23 distinct primes between them, ten in the common strip. These ten form three ports. Read the two facing lists \([2,3,5]\) and \([2,2,3]\) side by side. Can we get from the first port to the second?

Put a finger on L3. Read across to R2. We can now go up a row, since both entries say R2. Read back across and we arrive at L2. We have joined two groups in the left tile without even knowing that \((18,35)\) is prime.

What about L3 and R3? Each tile numbers its own groups. R3 is in the third row and joins L5. We have finished with this face. Its three ports have given us two connected groups, \[
\{\mathrm{L2},\mathrm{L3},\mathrm{R2}\}
\qquad\text{and}\qquad
\{\mathrm{L5},\mathrm{R3}\}.
\]

\textbf{Within a report we follow equal labels. Between facing lists we follow equal positions.}

On paper, give R2 the name A and R3 the name B throughout the right report, taking their marks with them. Try the calculation again.

Back in \hyperref[tilefig:19]{Figure~19} we can check how the first two ports came to be connected. From \((16,35)\) we jump two units right, two up, then diagonally back to \((17,38)\). Squared lengths \(4,4,2\) suffice. The two middle primes lie beyond the left survey. The repeated R2 told us of the connection without telling us any of that.

Can we also reach the outer collar from the first port? Move the outer circle out by one unit. Of the 256 bytes in each report, just one changes. It is the same byte in both.

Byte 212 holds the first eight outer marks.\footnote{\label{tilefn:03-algorithm-bits} Count from zero. Four counts, 192 label positions and 16 bytes of inner marks take us to byte \(4+192+16=212\). The bit for group \(\ell\) has value \(2^{\ell-1}\) (\hyperref[tilesec:A.4]{§A.4}).} At radius 47 the prime \((17,42)\) gives group 3 on the left its outer mark and group 2 on the right its own. On the right, \((20,41)\) also marks group 4. The two bytes read \(4\) and \(2+8=10\).

The norms of these primes are \(2\,053\) and \(2\,081\). Both lie between \(45^2\) and \(46^2\). The outer collar used to begin at 45. It now begins~at~46. Both bytes read zero. We can still get from the first port to the second. At 47 we could also reach the outer collar. At 48 the very same primes fall short of it. The left report has an inner mark on group 1. Neither report connects that group to the two ports we have just joined. We shall need other tiles to decide whether the annulus can be crossed.

\Needspace{14\baselineskip}
\subsection{3.3. The snapped grid}\label{tilesec:3.3}

What entitled us to pass from L3 to R2 in \hyperref[tilefig:19]{Figure~19} simply by staying in the same row? We had placed the squares full face to full face. Both jobs found the same strip of primes and put its ports in the same order.

Let us now place \emph{all} the squares needed to cover the annulus in our octant. We should like to choose the jobs before we find a single prime.

\textbf{Choosing the jobs.} Lay down one grid of equal squares. Retain a square if the square itself, including its boundary, contains at least one lattice point in the tested region. We call such a tile \textbf{active}. A point on a common side counts for both tiles.

Why is this sufficient? Take any permitted jump \(p\to q\) in the region. Every square containing \(p\) is active, and its halo contains \(q\). Thus some job sees the jump. Merely seeing every prime in one survey or another would give us no such assurance. In \hyperref[tilesec:E.1]{§E.1} we can omit one unmarked job, retain all 46 primes and lose a jump every crossing needs.

Consider the right-hand tile \(T\) of \hyperref[tilefig:19]{Figure~19}. Its lower-left corner \((15,35)\) lies in both annuli. When we move the outer circle it loses its two outer marks and keeps its place on the list. It still connects the first two ports.

\begin{figure}
\centering
\includegraphics[width=1\linewidth,height=\textheight,keepaspectratio]{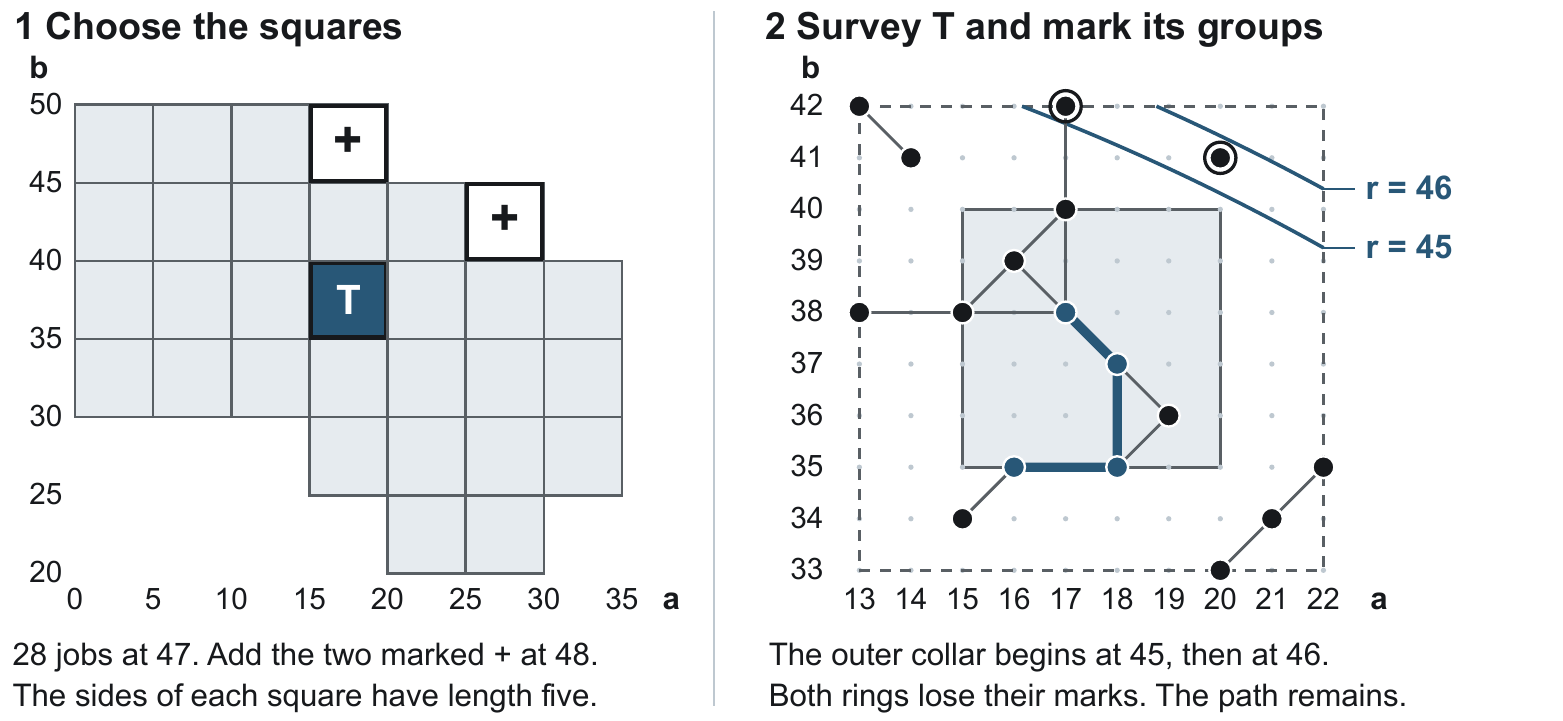}
\caption{Moving the outer circle one unit. On the left each square stands for one job. At right, the dashed outline encloses the halo of \(T\). Its 17 primes stay put. The two ringed primes lie between the arcs of radii 45 and 46. Both lose their outer marks. The heavy path still connects two ports.}
\label{tilefig:75}
\end{figure}

Moving the outer circle from 47 to 48 increases the number of jobs from \textbf{28 to 30} (\hyperref[tilefig:75]{Figure~20}). One new square has lower-left corner \((15,45)\) and the other \((25,40)\). The latter contains just two lattice points of the enlarged region, \((25,40)\) and \((26,40)\). Their norms are \(2225\) and \(2276\). Neither is prime. We send the job all the same.

It is a lattice point in the \emph{tile proper} that earns a job a place on the list. It takes a prime in the \emph{halo} and in a radial collar to give a group a mark.

\textbf{Numbering the grid.}

Formally, fix an integer side length \(S\) and one integer offset \((o_a,o_b)\) for the whole grid, with \(0\le o_a,o_b<S\). The tile at index \((i,j)\in\mathbb Z^2\) is

\[
T_{i,j}=[o_a+iS,o_a+(i+1)S]\times[o_b+jS,o_b+(j+1)S].
\]

Thus every tile begins at a common grid intersection. Its four faces line up with those of its neighbours. This is what we mean by a \textbf{snapped grid}. In the implementation \(S=256\) and the offset is \((0,0)\). With this zero offset, indices \(i,j\ge0\) suffice to cover the octant, including its axis. We use this convention below.

The survey still extends \(C=\lfloor\sqrt K\rfloor\) units beyond each side. As in our example, we require \[
2C<S,\qquad R_{\mathrm{out}}-R_{\mathrm{in}}>S\sqrt2+2\sqrt K.
\] The first condition keeps apart halos separated by a whole tile. The second excludes a crossing inside a group without a port. The selection rule itself needs neither inequality.

\begin{figure}
\centering
\includegraphics[width=1\linewidth,height=\textheight,keepaspectratio]{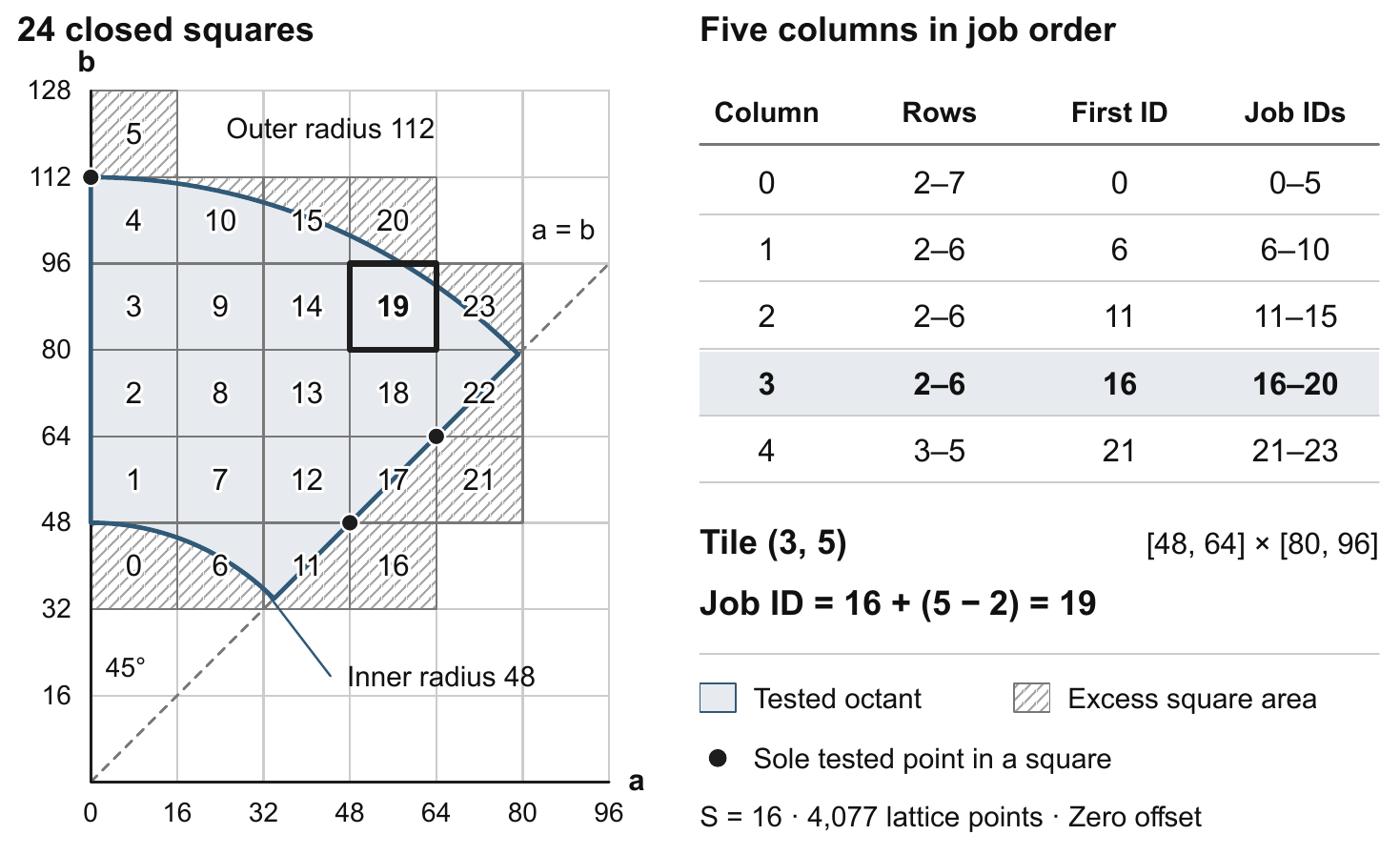}
\caption{From geometry to a finite job list. At left, the 24 active closed squares over the tested annular octant, with zero-based job numbers. The shaded sector is the tested region. Hatching marks excess square area. Each large dot is the only tested lattice point of one square (jobs 5, 16 and 21). At right, the same selection as five tower intervals, enumerated column first and then bottom to top. Tile \((3,5)\) is job 19. The diagram shows job selection with \(S=16\) and radii 48 and 112. It omits halos and primes.}
\label{tilefig:20}
\end{figure}

For a larger example take \(S=16\) with radii 48 and 112 (\hyperref[tilefig:20]{Figure~21}). The topmost square has only the single point \((0,112)\) in the tested region. Count this square as well. How many numbers do we need to specify all the jobs in a column?

Two suffice. The selected rows in each column form a vertical stack, or \textbf{tower}. Following the annulus from left to right changes the row range, producing a staircase along the arcs and the diagonal. Neighbouring columns still use the same row boundaries. We need only the first and last row of each tower. We can find them without testing every square in an enclosing box.

\Needspace{16\baselineskip}
\textbf{From circles to row intervals.} For the zero-offset grid, every active column lies in the finite range \(0\le i\le\lfloor R_{\mathrm{out}}/S\rfloor\). The implementation searches inward from the ends of this range for the first and last columns with an active tile, denoted \(i_{\min}\) and \(i_{\max}\). In particular \(i_{\min}=0\) because the integer point \((0,R_{\mathrm{in}})\) lies in the tested region.

\Needspace{6\baselineskip}
For a column \(i\), write \(x_i=iS\). The inner and outer circles give the necessary bounds

\[
\begin{aligned}
L_i&=\left\lceil\sqrt{\max\{0,R_{\mathrm{in}}^2-(x_i+S)^2\}}\right\rceil,
&U_i&=\left\lfloor\sqrt{R_{\mathrm{out}}^2-x_i^2}\right\rfloor,\\
j^-_i&=\max\left\{0,\ i-1,\ \left\lceil\frac{L_i-S}{S}\right\rceil\right\},
&j^+_i&=\left\lfloor\frac{U_i}{S}\right\rfloor.
\end{aligned}
\]

The upper-right corner must reach the inner radius, the lower-left corner must not exceed the outer radius, and the square's top must reach \(b\ge a\). These conditions give the candidate rows \(j^-_i,\ldots,j^+_i\). The term \(i-1\) is intentional. Row \(i-1\) can touch the octant at the single corner \((iS,iS)\). Requiring \(j\ge i\) would discard it. If \(j^-_i>j^+_i\), the candidate interval is empty.

These bounds only screen possible jobs. To confirm a candidate \(T_{i,j}\) exactly, scan its integer columns \(a=iS,\ldots,(i+1)S\). Skip \(a\) if \(a^2>R_{\mathrm{out}}^2\). Otherwise its admissible integer rows are bounded by

\[
\begin{aligned}
b_{\min}(a)&=\max\left\{jS,\ a,\ \left\lceil\sqrt{\max\{0,R_{\mathrm{in}}^2-a^2\}}\right\rceil\right\},\\
b_{\max}(a)&=\min\left\{(j+1)S,\ \left\lfloor\sqrt{R_{\mathrm{out}}^2-a^2}\right\rfloor\right\}.
\end{aligned}
\]

The tile is active exactly when some scanned column has \(b_{\min}(a)\le b_{\max}(a)\), in which case \((a,b_{\min}(a))\) is a witness. Floor and ceiling square roots are evaluated by integer comparisons, using wide products. No floating-point tolerance or positive-area assumption enters this test.

Starting at \(j^+_i\), the builder removes inactive rows from the top. Starting at \(j^-_i\), it removes them from the bottom. It stores the surviving endpoints as \(j_{\mathrm{low}}(i)\) and \(j_{\mathrm{high}}(i)\) and includes every row between them.

This saves testing the interior rows. It also leaves us something to prove. We selected squares by the presence of an \emph{integer point}. Even if the arc passes through a square, what guarantees such a point in every intermediate row? \hyperref[tilesec:4]{Section~4} proves that there are no gaps in a tower under our assumptions, including at the boundaries. The program also checks tower shape, endpoint shifts and diagonal neighbours.

\textbf{Tile identities and order.} Enumerate columns by increasing \(i\), and rows within each tower by increasing \(j\). If \(h_i=\max\{0,j_{\mathrm{high}}(i)-j_{\mathrm{low}}(i)+1\}\) and \(q_i=\sum_{k=i_{\min}}^{i-1}h_k\), the zero-based job number is

\[
\operatorname{id}(i,j)=q_i+j-j_{\mathrm{low}}(i).
\]

The pair \((i,j)\) identifies the square. Its job number gives the position of the corresponding report in the ordered list. The host keeps that position and passes the lower-left corner \((iS,jS)\) to TileOp. No coordinate field is needed in the report (\hyperref[tilesec:A.4]{§A.4}). This ordering places no restriction on the direction of a walk. In \hyperref[tilefig:20]{Figure~21}, column 3 starts at row 2 and job 16, so tile \((3,5)\) is job \(16+(5-2)=19\).

\textbf{Clipping at the boundaries.} A square may protrude beyond either circle or the bisector \(a=b\). The first column touches the imaginary axis \(a=0\), and its halos extend across it. Every halo remains the full rectangle specified in \hyperref[tilesec:3.2]{§3.2}, while its graph retains only primes satisfying the closed annulus and octant inequalities. Near the imaginary axis, negative-\(a\) halo positions are discarded and valid axis primes remain. Along the entire bisector, positions with \(b<a\) are discarded, including portions of squares in many columns. A protruding square is an ordinary clipped job. A capacity overflow is a separate failure that invalidates its report (\hyperref[tilesec:3.2.4]{§3.2.4}).

\textbf{Why alignment matters.} Two active tiles adjacent in the same row share a complete left/right face. Tiles adjacent in the same column share a complete top/bottom face. Their halos contain the same strip around that face, clipped to the same tested region. Both jobs therefore find the same ordered ports independently (\hyperref[tilefig:12]{Figure~12}). The composition stage can match the first port with the first, the second with the second, and so on. It needs neither the ports' prime coordinates nor communication between the jobs.

In indices, right/left matching joins \((i,j)\) to \((i+1,j)\), and top/bottom matching joins \((i,j)\) to \((i,j+1)\), whenever both jobs exist. A face whose neighbour is absent is \textbf{exposed}. It supplies no cross-tile match. Exposure does not set an \(I\) or \(O\) mark. Only collar-prime membership does. The computation adds no reflected jobs or artificial links across \(a=0\) or \(a=b\). The symmetry argument relating this clipped-octant computation to the full-annulus question is a separate obligation in \hyperref[tilesec:4]{Section~4}.

\textbf{A misaligned pair.} It is tempting to fit the grid a little closer to the arc by shifting individual columns. A displacement of one unit can already give a false crossing. Take the annulus of radii 35 and 48 with \(K=4\), \(S=5\) and \(C=2\). A direct search finds no crossing. Put the lower-left corners of two neighbouring tiles at \((20,30)\) and \((25,30)\).

The common face lies at \(a=25\). In columns 23 to 27 inclusive, from row 28 to row 37, the seven strip primes form four ports. Call them \(A,B,C,D\) from the bottom up. In the left halo we can reach \(D\) from \((20,31)\) in \(I\). In the right halo we can reach \((29,36)\) in \(O\) from \(C\). These are different ports in both lists.

\begin{figure}
\centering
\includegraphics[width=1\linewidth,height=\textheight,keepaspectratio]{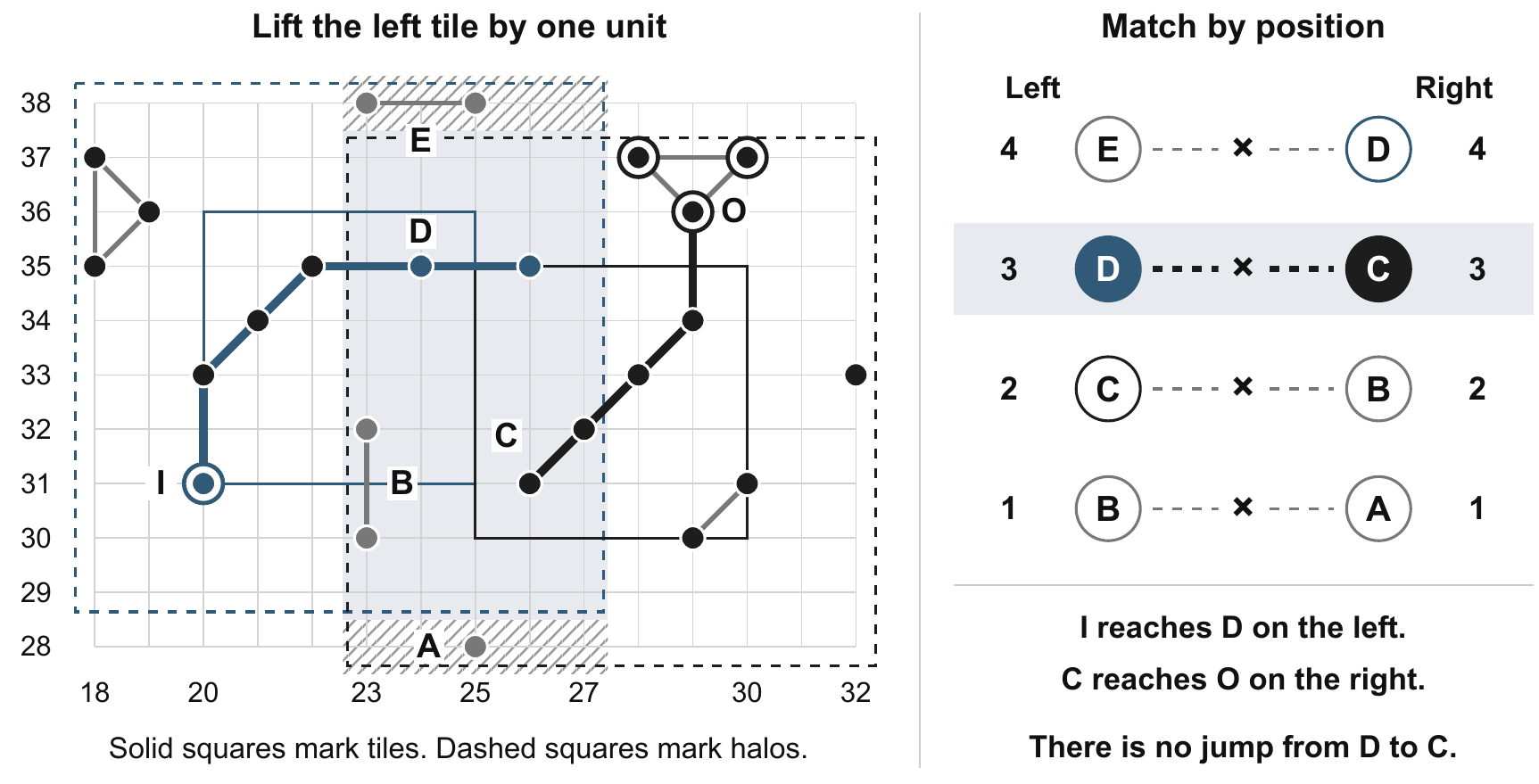}
\caption{Columns 23 to 27 after the move. The shaded rows 29 to 37 belong to both strips. The hatched rows 28 and 38 belong to just one strip each. Read the two lists upwards. A filled entry has a route to a collar. Each cross joins two different ports. The heavy lines on the map are the two walks.}
\label{tilefig:21}
\end{figure}

Now move just the left tile up one unit (\hyperref[tilefig:21]{Figure~22}). Its strip loses \(A\), the single prime \((25,28)\), and acquires \(E\), the pair \((23,38),(25,38)\). Both paths to the collars survive. The two lists now refer to \(B,C,D,E\) on the left and \(A,B,C,D\) on the right.

The reported labels are \([1,3,2,5]\) and \([1,2,4,6]\). In the first list group 2 carries the inner mark. In the second, group 4 carries the outer mark. Both occur in position three. Matching those entries would give us a crossing.

The third port on the left is \(D\), and the third on the right is \(C\). Even the closest pair of primes, \((26,35)\) in \(D\) and \((27,32)\) in \(C\), have squared distance ten. We allow four. Both jobs see all four primes in \(C\) and \(D\) and agree on every jump among them. Each list has four entries and each third port contains two primes. Even checking both counts would miss the error.

Lift the other square one unit as well. The two third ports are now both \(D\). The spurious crossing disappears. Translating the grid as a whole preserves the correspondence. An earlier prototype allowed individual columns to move. It had to store coordinates along the face and translate them when matching overlapping faces. The snapped grid lets us dispense with those coordinates.

\textbf{Corner connections.} Diagonally adjacent tiles meet only at a corner. Their halos overlap in a square around that corner. We have included this square in the face strips by extending each strip through the halo corners.

Suppose an active tile shares a face with each diagonal tile. Its halo contains the same square. A prime in that square belongs to a port on each of the two relevant faces of the intermediate tile. Both ports carry the same halo-group label. Two ordinary face matches therefore carry the connection between the diagonal tiles. \hyperref[tilesec:4]{Section~4} establishes the existence of an active intermediate tile under our geometric assumptions.

\Needspace{7\baselineskip}
\subsection{3.4. Composing the tile reports}\label{tilesec:3.4}

A tile report gives us the connections between its ports even after we have discarded the primes which provided them. We can make much the same saving a second time.

Suppose we have combined the reports up to and including one complete column. Any later column can attach to the region already processed only through the ports on the right of this column. Two of these ports may be connected by a route which goes back several columns. We should like to discard the earlier reports and keep the connection.

We therefore retain the right-hand ports, the connections between them through \textbf{all the columns processed so far}, and the collar marks acquired along the way. We call this the \textbf{live frontier}.

Given valid reports on the aligned grid, the host can do both calculations by union--find. We first describe the graph whose components we want.

\Needspace{7\baselineskip}
\subsubsection{3.4.1. Joining reports and detecting a crossing}\label{tilesec:3.4.1}

A report label names a group only within its own tile. The host identifies a group by the pair \((T,\ell)\), its tile and local label. Repeated occurrences of \(\ell\) on any of that tile's faces refer to the same node. Write \(L_{T,f}[k]\) for the label at port position \(k\) on face \(f\), whose list has length \(N_{T,f}\). The labels that create nodes are precisely

\[
\Lambda_T=\{L_{T,f}[k]:f\text{ is a face},\ 1\le k\le N_{T,f}\}.
\]

Thus a group with several ports creates one node. This includes a group whose only ports are on faces without neighbours. Its collar marks still belong to the group. A stored collar-marked group with no port creates no node. As we saw in \hyperref[tilesec:3.2.4]{§3.2.4}, such a group cannot leave its tile and the gap between the collars exceeds the tile diagonal.

\Needspace{6\baselineskip}
For active neighbours \(T,U\) sharing faces \(f,\bar f\), the host requires equal list lengths and joins

\[
(T,L_{T,f}[k])\ \sim\ (U,L_{U,\bar f}[k]),
\qquad 1\le k\le N_{T,f}=N_{U,\bar f}.
\]

These matches define the \textbf{report graph}. Its vertices are the pairs \((T,\ell)\) and each match joins two such vertices. The host checks that the counts agree. The common strip and the order of its ports justify matching the entries. A missing neighbour supplies no edge. At a corner the two ordinary face matches through the intermediate tile suffice.

As the host makes these matches it uses union--find to compute the connected components of the report graph. We need neither an edge list nor any change to the reports.

\textbf{Why keep repeated entries?} Take the full-size tile \(T\) in \hyperref[tilefig:17]{Figure~17}, this time with the neighbour below it. There are 118 primes in their common strip, forming 22 ports. Each tile uses just 16 different labels on this face. Here are the first six entries of the two reports.

{\def\LTcaptype{none} 
\Needspace{7\baselineskip}
\begin{longtable}[]{@{}lcccccc@{}}
\toprule\noalign{}
Port & 1 & 2 & 3 & 4 & 5 & 6 \\
\midrule\noalign{}
\endhead
\bottomrule\noalign{}
\endlastfoot
Upper tile & 12 & 1 & 13 & 14 & 14 & 2 \\
Lower tile & 20 & 17 & 9 & 21 & 22 & 9 \\
\end{longtable}
}

Strike out every occurrence of a label after its first appearance in each list. Both lists now have 16 entries. The fifth entries have become 2 on the upper tile and 22 on the lower tile. A direct search of all \(3\,440\) primes in the union of the two halos puts these groups in different components, of 63 and 21 primes. We have invented a connection.

We have also lost one. The second 9 told us that ports 3 and 6 connect through the lower halo. Indeed, we can go from one representative to the other in eight jumps. This connects groups 13 and 2 of the upper tile. It was the \emph{repetition} we needed. Keeping all 22 positions recovers the direct answer for every one of the \(118\times118\) pairs of shared primes.

\textbf{How often can a path change tiles?} To go from a prime \(u\) in the left halo to a prime \(w\) in the right we might try each shared prime \(v\) in turn, looking for a path from \(u\) to \(v\) in the first halo and from \(v\) to \(w\) in the second. This would allow us to change tiles only once.

Take \(u=(8599,8656)\) and \(w=(8608,8667)\) in the example below. At \(K=10\) the ten primes in the overlap form three ports of sizes 3, 3 and 4. From \(u\) we can reach only port 1 within the left halo. Working backwards from \(w\) within the right halo we can reach only port 3. There is no common prime at which to make the change.

\begin{figure}
\centering
\phantomsection\label{tilepass}
\includegraphics[width=1\linewidth,height=\textheight,keepaspectratio]{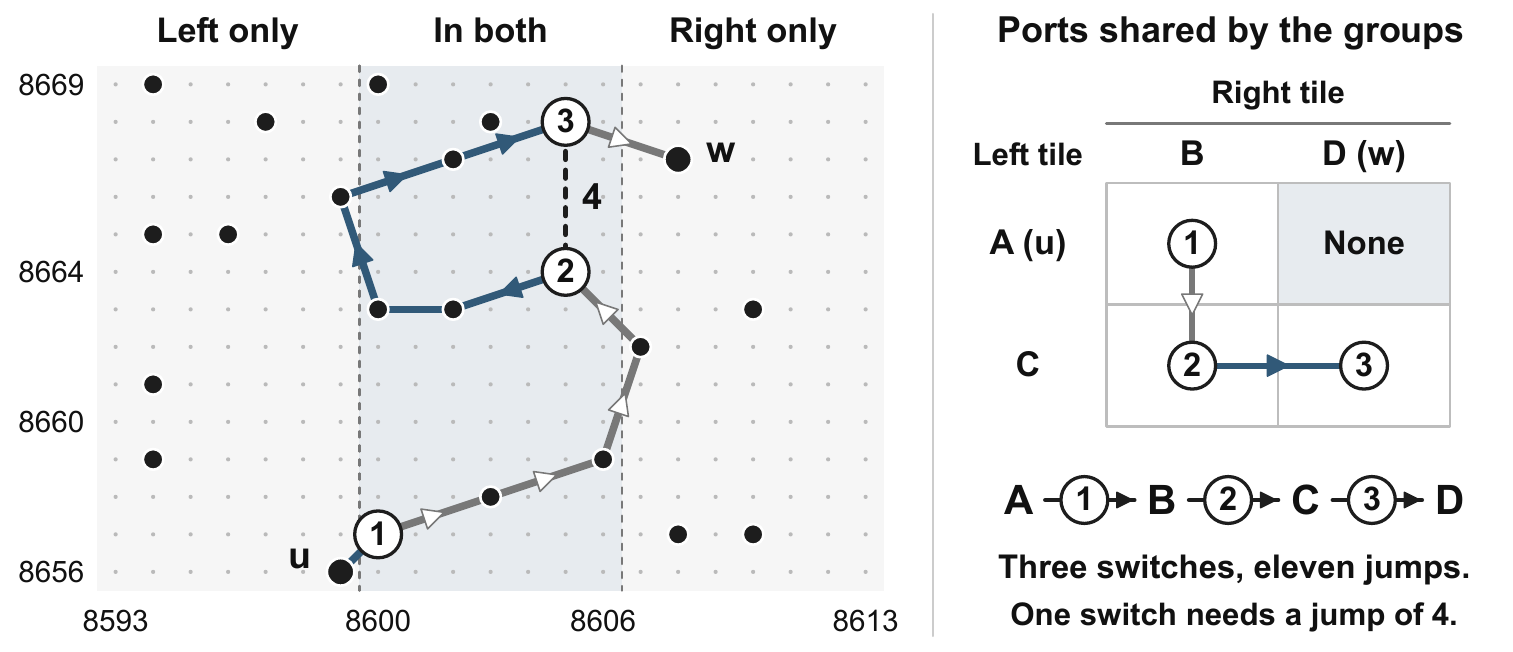}
\caption*{\textbf{\textcolor{sea}{Two neighbouring tiles.}} All 23 primes in two unclipped halos. The tiles have \(S=7\), \(C=3\) and lower-left corners \((8596,8659)\) and \((8603,8659)\). The path from \(u\) to \(w\) takes eleven jumps. Solid arrowheads mark the portion of the path in the left halo. Open arrowheads mark the portion in the right halo. At each numbered prime the path switches tiles through the indicated port. The broken line would require a jump of length four.}
\end{figure}

Yet we can go from port 1 to port 2 in the right halo. Return to the left halo at port 2 and we can reach port 3. There we change to the right halo once more and finish the walk. Taking connected components of the report graph allows all three changes. Each change uses a shared prime and costs no jump.

How much further would we have to jump if we insisted on changing tiles only once? In this example we should have to allow jumps of four units. There is even a test on the two lists alone for deciding whether a single change always suffices (\hyperref[tilesec:B.1.3]{§B.1.3}).

\textbf{Combining the marks.} We can now follow connections through as many tiles as necessary, revisiting earlier tiles along the way. To decide whether any such route joins the collars, each node starts with its group's reported collar bits. A merge combines the bits by logical OR. Thus for each component \(D\) of the report graph we have

\[
m(D)=\bigvee_{(T,\ell)\in D}\bigl(m_I(T,\ell),m_O(T,\ell)\bigr),
\qquad
\mathit{span}\iff\exists D:\ m(D)=(1,1).
\]

A component can acquire \(I\) from one tile and \(O\) from another. To combine the marks the host need never see the primes from which we computed them.

\begin{figure}
\centering
\includegraphics[width=1\linewidth,height=\textheight,keepaspectratio]{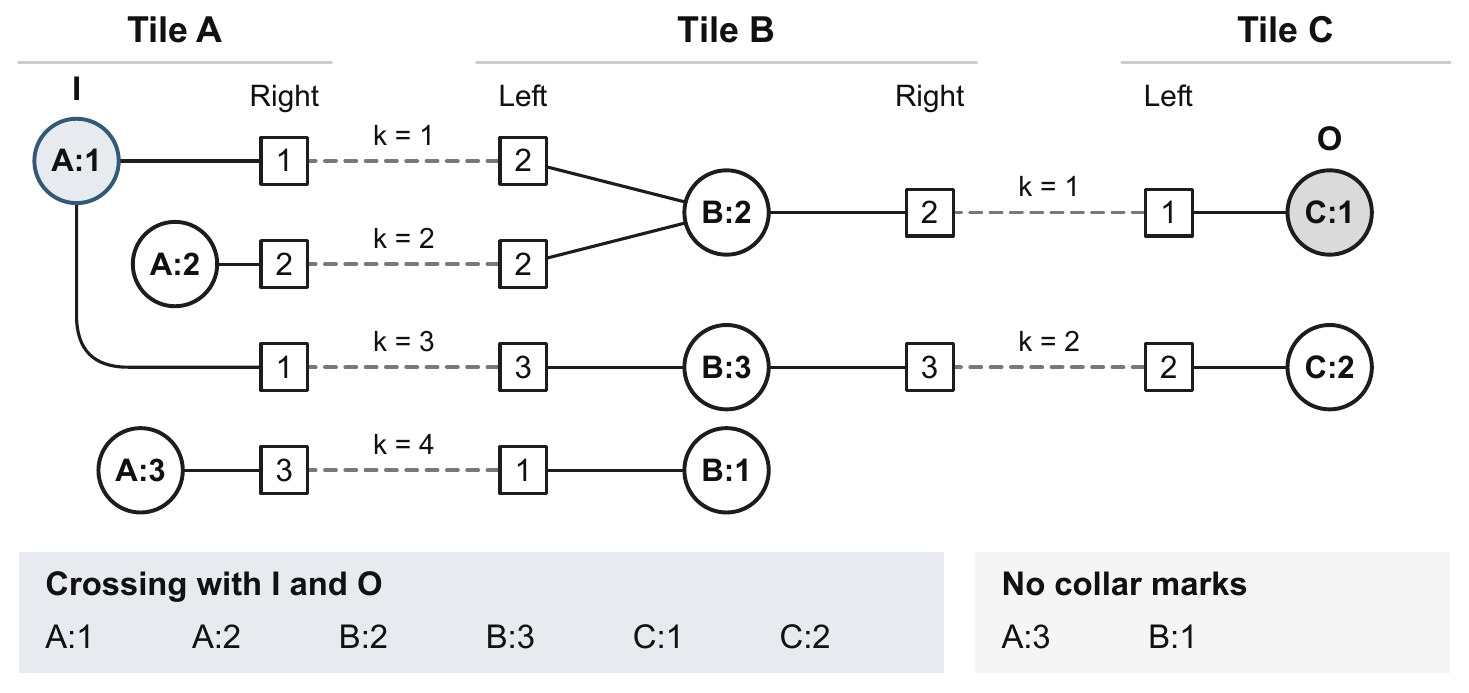}
\caption{Composing three schematic reports. Large nodes are tile-local groups, small squares are port-list entries, and dashed links match equal port positions across a shared face. Solid lines associate entries with their local groups. Neither kind of line depicts a geometric jump. The original marks are \(I\) on A:1 and \(O\) on C:1. The lower boxes give the two components after all six shared-port matches.}
\label{tilefig:51}
\end{figure}

Let us follow all six matches in a row of three tiles, \(A,B,C\) (\hyperref[tilefig:51]{Figure~23}). Before reading the last report, try to say which of the two ports on the right of \(B\) can already reach \(I\).

{\def\LTcaptype{none} 
\Needspace{7\baselineskip}
\begin{longtable}[]{@{}llll@{}}
\toprule\noalign{}
Tile & Left-face labels & Right-face labels & Collar marks \\
\midrule\noalign{}
\endhead
\bottomrule\noalign{}
\endlastfoot
\(A\) & \([\,]\) & \([1,2,1,3]\) & Group 1 meets \(I\). \\
\(B\) & \([2,2,3,1]\) & \([2,3]\) & None. \\
\(C\) & \([1,2]\) & \([\,]\) & Group 1 meets \(O\). \\
\end{longtable}
}

All top and bottom lists are empty. Here we specify the reports directly to illustrate composition independently of prime generation.

\Needspace{6\baselineskip}
At the \(A\)--\(B\) interface, port 1 joins \((A,1)\) to \((B,2)\) and port 2 joins \((A,2)\) to that same node \((B,2)\). Consequently, groups 1 and 2 of \(A\) become connected through \(B\), although \(A\)'s own survey did not connect them. Port 3 joins \((A,1)\) to \((B,3)\), so groups 2 and 3 of \(B\) also become connected, this time through \(A\). Port 4 joins \((A,3)\) to \((B,1)\) in a separate component. In particular, \((A,1)\) and \((B,1)\) remain separate despite their equal numbers.

Tile \(B\) has no collar marks, yet it supplies an essential connection. After joining \(A\) and \(B\), the component containing \((A,1)\) carries the \(I\) mark to both \((B,2)\) and \((B,3)\). The next two matches join these groups to \((C,1)\) and \((C,2)\). Since \((C,1)\) carries \(O\), the resulting six-node component has both marks. The component containing \((A,3)\) and \((B,1)\) remains unmarked and separate. An unmarked group can be just as necessary to the crossing as the two groups supplying the marks.

Notice that \(B\)'s report still puts groups 2 and 3 in different components. This is correct within its halo. The connection between them belongs to the host's calculation. It goes through \(A\), the very tile we should like to discard.

\Needspace{7\baselineskip}
\subsubsection{3.4.2. Keeping the live frontier}\label{tilesec:3.4.2}

Stop just before adding \(C\). The two ports on the right of \(B\) have local labels \([2,3]\). If we kept only this list we would lose both the connection through \(A\) and the inner mark.

Give this combined component the number 1. In place of \([2,3]\) the next column will see \textbf{\([1,1]\)}, with a single inner mark on component 1. We retain both positions because the next tile may offer a different connection at each. The number 1 belongs to the frontier and can be chosen afresh at each column. We can now discard \(A\).

The same rule works for a column of any height. Give each port on its right a pair \((j,k)\), where \(j\) is the tile row and \(k\) the position in that tile's right-face list. After column \(i\) the set of these entries is

\[
F_i=\{(j,k):T_{i,j}\text{ is active},\ 1\le k\le N_{T_{i,j},\mathrm{right}}\}.
\]

Two entries of \(F_i\) belong to the same class exactly when the reports processed so far connect them, possibly through earlier columns. This partitions \(F_i\) into classes. Each class carries the two collar marks of its entire component. We keep even a class with neither mark. A later tile may bring the inner mark to one of its ports and another tile the outer mark to a second port.

\begin{figure}
\centering
\includegraphics[width=1\linewidth,height=\textheight,keepaspectratio]{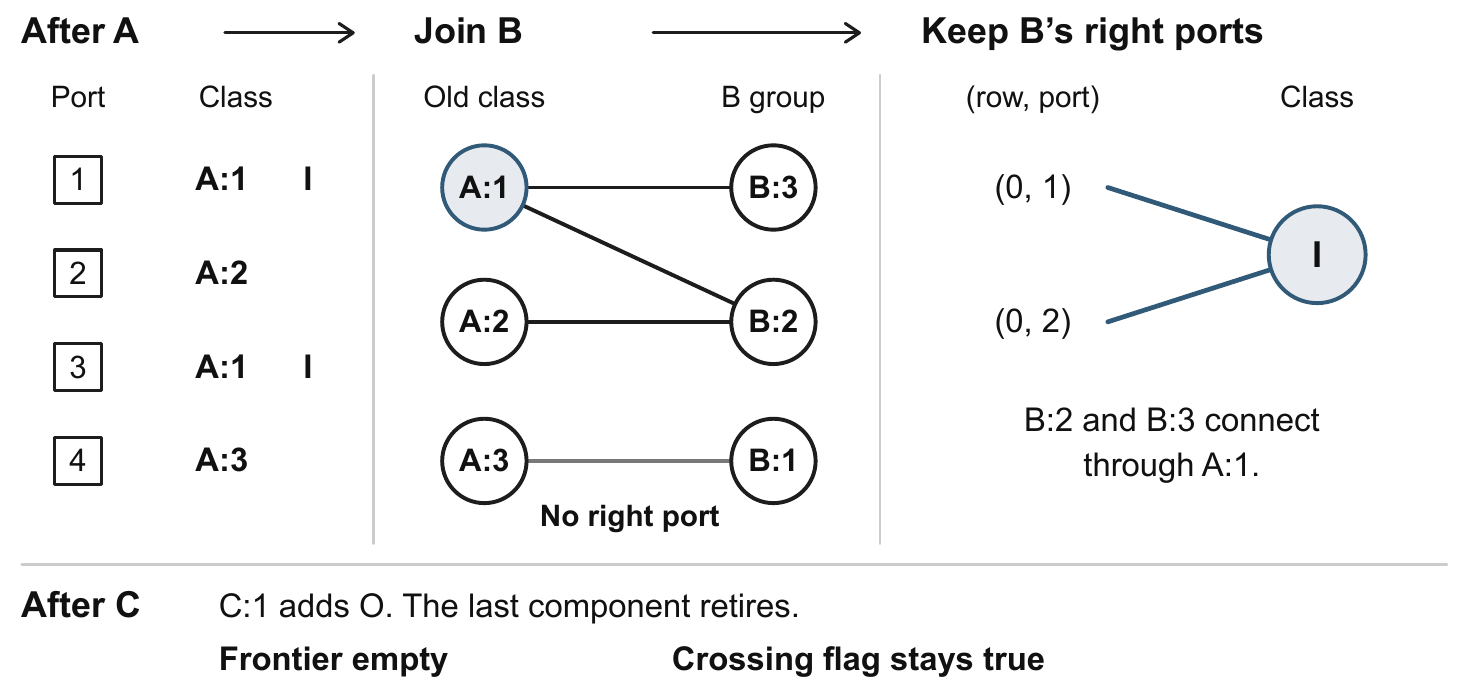}
\caption{One frontier transition in the three-tile example. After \(A\), four right ports refer to three components. Joining \(B\) merges the first two components and connects groups 2 and 3 of \(B\) through group 1 of \(A\). The third component retires. Both right ports of \(B\) now lead to one component marked \(I\). Tile \(C\) adds \(O\) and the last component retires. We have to remember the crossing even though the frontier is empty. The arrows indicate processing order. The paths are undirected.}
\label{tilefig:22}
\end{figure}

In \hyperref[tilefig:22]{Figure~24} the component containing group 3 of \(A\) and group 1 of \(B\) has no port on the right of \(B\). No later report can join it. We say that this component \textbf{retires}.

Now add \(C\). Its first port supplies the outer mark. The component already carried the inner mark, so we have a crossing. Yet \(C\) has no port on its right. This component retires too, leaving the frontier empty.

\textbf{Remembering a crossing.} Suppose that in this schematic example \(C\) had supplied the very same lists with no outer mark. We should have finished with exactly the same empty frontier. This time there would have been no crossing.

We therefore record a crossing before letting a component retire. We keep a Boolean variable \(\mathit{span}\), initially false. As soon as a component acquires both marks we set \(\mathit{span}\) to true. It remains true for the rest of the scan.

The frontier says how a future route can use the past. The bit says whether we have already succeeded. To advance one column we proceed as follows.

\begin{enumerate}
\def\labelenumi{\arabic{enumi}.}
\tightlist
\item
  Read its tile reports in increasing row order. Create a node for each group named by a port, load its marks and join vertical neighbours.
\item
  Match the new left ports to the old frontier at the same rows and port positions wherever both tiles are present. In both steps, combine marks on every join and record any crossing before retiring components.
\item
  Keep one entry for every new right port, including those on exposed faces. Give entries in the same component a common number and retain that component's marks. All other components retire. Discard their marks along with them, even if they were the ones that set \(\mathit{span}\).
\end{enumerate}

A complete empty column clears the frontier. No match skips across the gap. An empty frontier with \(\mathit{span}\) false tells us nothing about a crossing wholly in later columns. Our protocol requires every scheduled column for a negative answer.

With valid inputs we may stop at the end of the first column in which we find a crossing. If we stop, the positive answer itself records the fact. If we continue, one bit suffices to remember it irrespective of how many components retire. In addition to this mathematical state the host keeps the latest column of reports for the next matches.

\textbf{The same frontier with and without a crossing.} The distinction arises even with a nonempty frontier and actual Gaussian primes. Take \(K=4\), tiles of side five and the same two annuli as before. Fix the inner radius at 35 and put the outer circle first at 47 and then at 48. Both grids have seven columns numbered 0 to 6. We continue both computations to the end.

At outer radius 47, two of the 28 reports suffice to establish a crossing. Keep the right-hand tile of \hyperref[tilefig:19]{Figure~19}, but this time pair it with the one below it. Let \(A\) be tile \((3,7)\) and \(B\) the tile \((3,6)\) immediately below it. Their facing lists both read \([2,1]\). Matching the first entries joins group 2 of \(B\), marked \(I\), to group 2 of \(A\), marked \(O\).

The shared port contains \((15,34)\). In \(B\) we can reach it in one jump from \((15,32)\) in the inner collar. In \(A\) we can continue to \((17,42)\) in the outer collar. This is the seven-jump path of \hyperref[tilesec:1.5]{§1.5}. Its last prime is at distance \(\sqrt{2053}\simeq45.31\), just inside the outer collar, which starts at 45. The host first finds a crossing in column 3. At outer radius 48 the same path falls short, since the outer collar now starts at 46.

After column 4, number the frontier classes from one in order of first appearance, reading upwards. Here are the right-face lists in rows 4 to 8, \textbf{in both computations}.

\[
[1]\quad[1,2,3]\quad[1,2,3,4]\quad[4,5]\quad[5].
\]

Classes 1 and 4 carry the inner mark. Class 5 carries the outer mark. Classes 2 and 3 have neither. By now the component which joined the collars at radius 47 has retired. At radius 48 no crossing has been found. Thus the lists, their partition and every one of their marks agree, but the values of \(\mathit{span}\) differ. After column 6 both frontiers are empty and the answers are still different.

The two annuli are different. Even the primes in corresponding ports may differ. In row 8, for instance, \((23,42)\) joins three other primes in the last port when the radius increases to 48. What agrees is precisely what we retained about the live connections. From that information alone we cannot tell whether an earlier component joined the collars.

\textbf{The role of the corner tile.} There is another way to follow the crossing at 47. Let \(C=(2,7)\) and \(D=(2,6)\) be the tiles immediately to the left of \(A\) and \(B\). All four halos contain \((15,34)\). We could make the first jump in \(D\) and continue in \(A\). The reports of \(D\) and \(A\) alone cannot tell us this.

The tiles meet only at a corner. With no coordinates in the reports and no common face, the host cannot identify the shared prime. Adding \(C\) lets us match \(D\) to \(C\) and \(C\) to \(A\). Both matches use ports containing \((15,34)\). The connection costs two matches and no extra jump. \hyperref[tilesec:F.2]{Section~F.2} checks exactly which subsets of the 28 reports suffice.

\Needspace{10\baselineskip}
\textbf{Size of the frontier.} In a full-size example at \(K=36\), take inner radius \(80\,000\,000\) and width \(15\,782\). All 63 reports of the first column are in the saved verification sample. A separate enumeration finds \(144\,964\) distinct primes in the union of these halos, including \(7\,333\) in the strip on the right.\footnote{\label{tilefn:03-algorithm-frontier-check} The direct enumeration and a separate reading of the saved reports in \mbox{\texttt{paper/evidence/frontier}} compare all \(1\,175\) entries and their marks. The direct enumeration tests off-axis norms with the first twelve prime bases (\href{https://arxiv.org/pdf/1509.00864\#page=2}{Sorenson and Webster, Theorem 1.1}).}

The 63 reports give \(1\,175\) right-face entries referring to 847 local groups. Joining vertical neighbours leaves 714 classes. Two carry the inner mark and two others the outer mark. The remaining 710 are unmarked. We keep all 714 for the next column.

At fixed tile size and annulus width, the number of tiles in a column has a bound independent of radius (\hyperref[tileres:15]{Theorem~15}). With fixed report capacities this bounds the connectivity state that must pass from one column to the next. The grid table, working storage, reports waiting to be read and any information retained to reconstruct a path have their own costs.

\par\nobreak{\footnotesize\itshape\noindent\phantomsection\label{tilecall:B.1}\hyperref[tilesec:B.1]{B.1\enspace Updating the frontier on the CPU, p.~\pageref*{tilesec:B.1}}\par}

\Needspace{7\baselineskip}
\subsection{3.5. Executing the complete computation}\label{tilesec:3.5}

We can produce the reports in any order. To use the frontier we must read them a complete column at a time, from left to right.

Before constructing the grid, the CPU checks the input ranges. Our standard runs can also reject a choice of radii on account of a prime near the edge of a collar (\hyperref[tilesec:5.2]{§5.2}). This is an extra precaution in selecting the radii. The algorithm itself uses the full radial collars.

The CPU constructs the grid and prepares the shared arithmetic tables. To keep many GPU threads busy, we send the device a set of tile jobs at a time. We call this set a \textbf{batch}. A column is a unit of the grid. A batch is a unit of work. Even when the host requests several whole columns, the GPU may process only part of one at a time. The host puts each report in its prescribed position and gives the compositor complete columns in order, including any empty scheduled columns (\hyperref[tilesec:B.2]{§B.2}).

With several devices a column may arrive out of order. We read consecutive complete columns up to the first missing index and set the rest aside. This gives us exactly the frontier we should have had if the reports had arrived in order. The cost is space for the waiting reports (\hyperref[tilesec:7.2]{§7.2}).

On finding a crossing (\mbox{\texttt{SPANNING}}), we can stop at the end of the column and check a path of prime coordinates. In the runs reported here we require every scheduled tile and column before accepting a negative answer (\mbox{\texttt{MOAT}}, \hyperref[tilesec:4.6]{§4.6}). An interruption before either conclusion leaves the question open.

Overflow invalidates the run even when the program reports \mbox{\texttt{SPANNING}}. A sample of local reports cannot certify a negative.

We have now explained how to carry out the calculation. It remains to prove that we may discard the primes, and then the earlier reports, without changing the answer (\hyperref[tilesec:4]{§4}). Whether a particular run performed this calculation correctly is a separate question (\hyperref[tilesec:5]{§5}).

\par\nobreak{\footnotesize\itshape\noindent\phantomsection\label{tilecall:B.2}\hyperref[tilesec:B.2]{B.2\enspace Scheduling and tracing a walk, p.~\pageref*{tilesec:B.2}}\par}

\clearpage
\markright{4. Analytical correctness}
\section{4. Analytical correctness}\label{tilesec:4}

We can afford to do this calculation because we throw away almost everything we calculate. Each job discards its primes as soon as it has made its report. The host in turn discards whole columns of reports. \textbf{We shall prove analytically that both reductions preserve the answer to the crossing question.}

Give us a walk across the octant. We must be able to follow it through the reports, however often it leaves a tile and comes back. Now give us a connection made by the host. We must be able to go the other way and exhibit a walk on primes for every part of that connection.

There is a further difficulty in discarding a column. A crossing may pass through it even though we have yet to see \emph{either end} of the crossing.

We first worked out the argument on paper.\footnote{\label{tilefn:04-correctness-fountain} Yes, real paper and a fountain pen. For ten consecutive days, some time around April, I worked out the argument by hand before typing it up in Markdown. I very nearly wrote a blog post on analytical mathematics being the most mind-bending occupation on Earth.} The analytical proof below follows that construction. In December we formalised it in Lean 4 and strengthened the result for a partial scan. \hyperref[tilesec:4.10]{Section~4.10} isolates the hypotheses needed to join independent pieces of an arbitrary finite undirected graph.

\Needspace{7\baselineskip}
\subsection{4.1. Overview of the analytical proof}\label{tilesec:4.1}

Suppose we had room for a single union--find over all the primes in our octant of the annulus. Give every prime the number of its connected component. Write down the numbers we see in the inner collar, then those we see in the outer collar. \textbf{Does any number occur on both lists?} This is the calculation with which we shall compare TileOp.

\begin{figure}
\centering
\includegraphics[width=1\linewidth,height=\textheight,keepaspectratio]{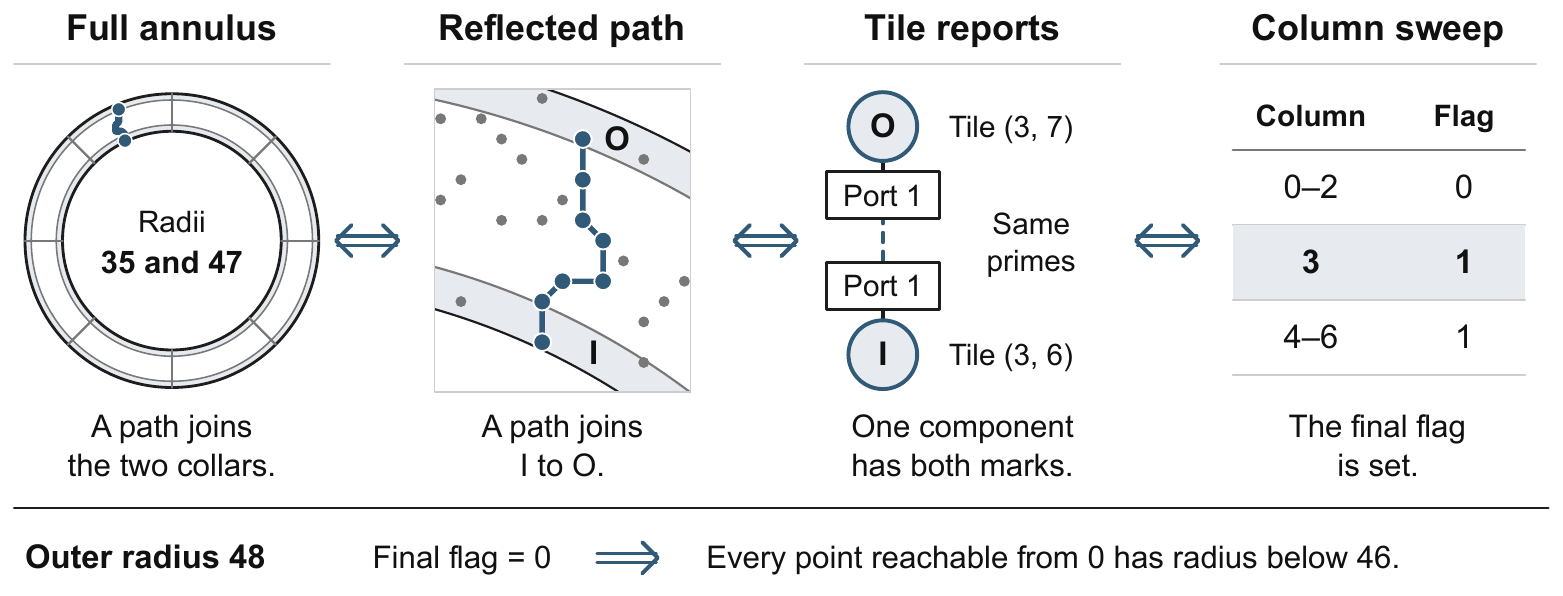}
\caption{The four tests for a crossing. At \(K=4\), \(S=5\) and radii 35 and 47 we can follow the same seven jumps through the calculation. The second panel enlarges the path after reflection in the imaginary axis. The first prime moves from \((-15,32)\) to \((15,32)\) in the octant \(0\le x\le y\). The two groups in tiles \((3,6)\) and \((3,7)\) meet at the first port of their shared face. The flag remains set after column 3. The last line gives the one-way implication for the annulus with outer radius 48.}
\label{tilefig:72}
\end{figure}

\hyperref[tilefig:72]{Figure~25} follows one crossing through four equivalent tests. The two reductions take place in the octant.

\begin{enumerate}
\def\labelenumi{\arabic{enumi}.}
\tightlist
\item
  \textbf{From primes to reports.} On the grid of \hyperref[tilesec:4.2]{§4.2}, neighbours list the same ports in the same order (\hyperref[tilesec:4.3]{§4.3}). Every jump belongs to some halo. Where two successive jumps are seen by different jobs, we can transfer the intervening prime from one to the other, even across a corner (\hyperref[tilesec:4.4]{§4.4}). Marking whole halo groups then gives the same crossing test as the single union--find (\hyperref[tilesec:4.5]{§4.5}).
\item
  \textbf{From reports to the frontier.} Every connection from a processed column to a later, unprocessed one must pass through a right-face port of the last column read. It suffices to know how these ports are connected through the columns already read, which collars their components meet and whether we have already found a crossing (\hyperref[tilesec:4.6]{§4.6}).
\end{enumerate}

Folding a path into the octant completes the equivalence. The argument which gives us the upper bound goes one way only. Any walk from zero reaching the outer collar would contain a crossing (\hyperref[tilesec:4.7]{§4.7}, \hyperref[tileres:14]{Theorem~14}).

The original argument tells us what the frontier and the crossing flag preserve about the reports read so far (\hyperref[tileres:10]{Lemma~10}). The stronger result identifies exactly which part of the prime graph we have tested (\hyperref[tileres:11]{Corollary~11}).

We bound the size of a column and of the frontier in \hyperref[tilesec:4.8]{§4.8} and compare the two proofs in \hyperref[tilesec:4.9]{§4.9}.

\Needspace{7\baselineskip}
\subsection{4.2. The graph, the grid and the local computations}\label{tilesec:4.2}

\textbf{Graph and boundary sets.} Fix positive integers \(K,S,R_{\mathrm{in}},R_{\mathrm{out}}\), with \(R_{\mathrm{in}}<R_{\mathrm{out}}\), and put \[
C=\lfloor\sqrt K\rfloor,\qquad W=R_{\mathrm{out}}-R_{\mathrm{in}}.
\] The lattice annulus \(\mathcal A\) and its canonical octant \(R\) are \[
\begin{aligned}
\mathcal A&=\{(x,y)\in\mathbb Z^2:R_{\mathrm{in}}^2\le x^2+y^2\le R_{\mathrm{out}}^2\},\\
R&=\{(x,y)\in\mathcal A:0\le x\le y\}.
\end{aligned}
\] Let \(\mathcal P\) consist of the lattice points of ordinary prime norm off the axes, together with the points on the axes whose absolute nonzero coordinate is a prime congruent to \(3\) modulo \(4\) (\hyperref[tilesec:1.1]{§1.1}). Thus \(A=\mathcal P\cap\mathcal A\) is the set of Gaussian primes in the annulus. Its graph \(G_A\) joins distinct primes at squared distance at most \(K\). We shall decompose the graph of all the octant primes, \[
G_R=G_A[A\cap R].
\] The brackets denote an induced subgraph. In particular we keep every edge of \(G_A\) with both endpoints in \(R\). Writing \(\|p\|=|p|\) for distance from the origin, define the full-annulus collars \(I,O\) and their restrictions \(I_R,O_R\) by \[
\begin{aligned}
I&=\{p\in A:\|p\|\le R_{\mathrm{in}}+\sqrt K\},\\
O&=\{p\in A:\|p\|\ge R_{\mathrm{out}}-\sqrt K\},\\
I_R&=I\cap R,\qquad O_R=O\cap R.
\end{aligned}
\]

\textbf{Connectivity and labels.} Write \(u\sim v\) for connectivity by a finite path, specifying the graph when it differs from \(G_R\). A path of length zero is allowed. For sets, \(I_R\sim O_R\) means that some \(u\in I_R\) connects to some \(v\in O_R\). Write \(I_R\not\sim O_R\) when none does.

Let \(g(u)\) label the component of \(u\) in the single union--find of \hyperref[tilesec:4.1]{§4.1}, and \(g(D)\) the set of labels appearing on a set \(D\). Thus \[
u\sim v\iff g(u)=g(v),\qquad
I_R\sim O_R\iff g(I_R)\cap g(O_R)\ne\varnothing.
\] These labels specify the reference answer. Our algorithm never has to compute them.

\begin{figure}
\centering
\includegraphics[width=1\linewidth,height=\textheight,keepaspectratio]{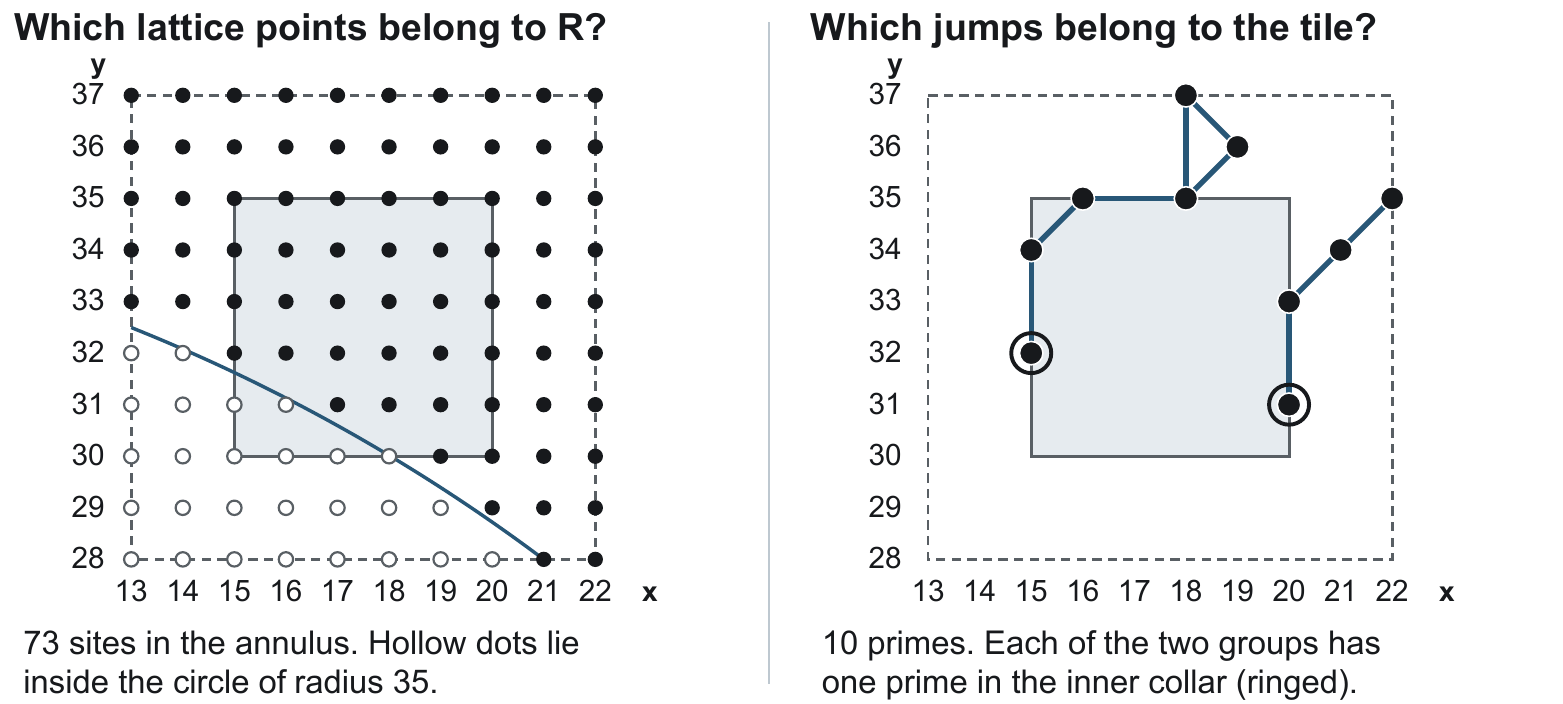}
\caption{The lower tile of a crossing at \(K=4\), \(S=5\) and radii 35 and 47. The proper square has lower-left corner \((15,30)\). The dashed boundary encloses its halo \(H_T\). Of the hundred lattice sites in the halo, 73 lie in \(R\). The ten primes among them form the vertex set \(V_T\). The nine edges give components of six and four primes.}
\label{tilefig:76}
\end{figure}

\textbf{Tiles and geometry.} Use the zero-offset closed squares \[
T_{i,j}=[iS,(i+1)S]\times[jS,(j+1)S],\qquad i,j\ge0,
\] selecting a tile exactly when its proper square contains a lattice point of \(R\). Thus a tile may be active even if it contains no prime. For a tile whose lower-left corner is \((t_x,t_y)\), set \[
\begin{aligned}
H_T&=[t_x-C,t_x+S+C]\times[t_y-C,t_y+S+C],\\
V_T&= A\cap R\cap H_T,\qquad G_T=G_R[V_T].
\end{aligned}
\] Take \(T=T_{3,6}\), the lower tile in the crossing in \hyperref[tilefig:72]{Figure~25}. The shaded square in \hyperref[tilefig:76]{Figure~26} selects the job. Its margin determines the vertices we must examine. For instance, \((18,35)\) belongs to the square. The permitted jump to \((18,37)\) takes us outside it. Both primes and the jump between them belong to \(G_T\).

We use two geometric conditions. \[
2C<S,\qquad W>S\sqrt2+2\sqrt K. \tag{4.1}\label{tileeq:4.1}
\] The first condition limits halo overlap to neighbouring tiles, including diagonal neighbours. To separate the radial collars it suffices to have \(W>2\sqrt K\). The stronger inequality in \hyperref[tileeq:4.1]{(4.1)} puts any two primes in opposite collars farther apart than the diagonal of a tile. We shall need precisely this fact when omitting groups with no ports.

\textbf{Valid reports.} A report is valid \emph{for a particular tile}. The job uses all and only the primes and permitted jumps of its clipped halo. It completes the local operations and encodes the resulting ordered lists and marks without loss. The marks here have their radial definitions. The integer tests in \hyperref[tileeq:4.6]{(4.6)} require \(K\le R_{\mathrm{in}}^2\). A valid column contains exactly one such report for each active tile, at that tile's address, and no others.

The jobs may finish in any order. The host reads complete columns in order of increasing column index, and their reports in order of increasing row index.

A mathematical report can have as many entries as its local graph requires. To realise one on the GPU we also need arithmetic and primality tests correct on the domain of the calculation and sufficient capacity in the working arrays and report. We separate these requirements from the geometric argument.

\Needspace{7\baselineskip}
\subsection{4.3. Local groups and shared ports}\label{tilesec:4.3}

On a common face the host joins group 5 in one tile to group 19 in its neighbour because both labels occur in sixth position. We must prove that the two entries refer to the same primes.

\begin{figure}
\centering
\includegraphics[width=1\linewidth,height=\textheight,keepaspectratio]{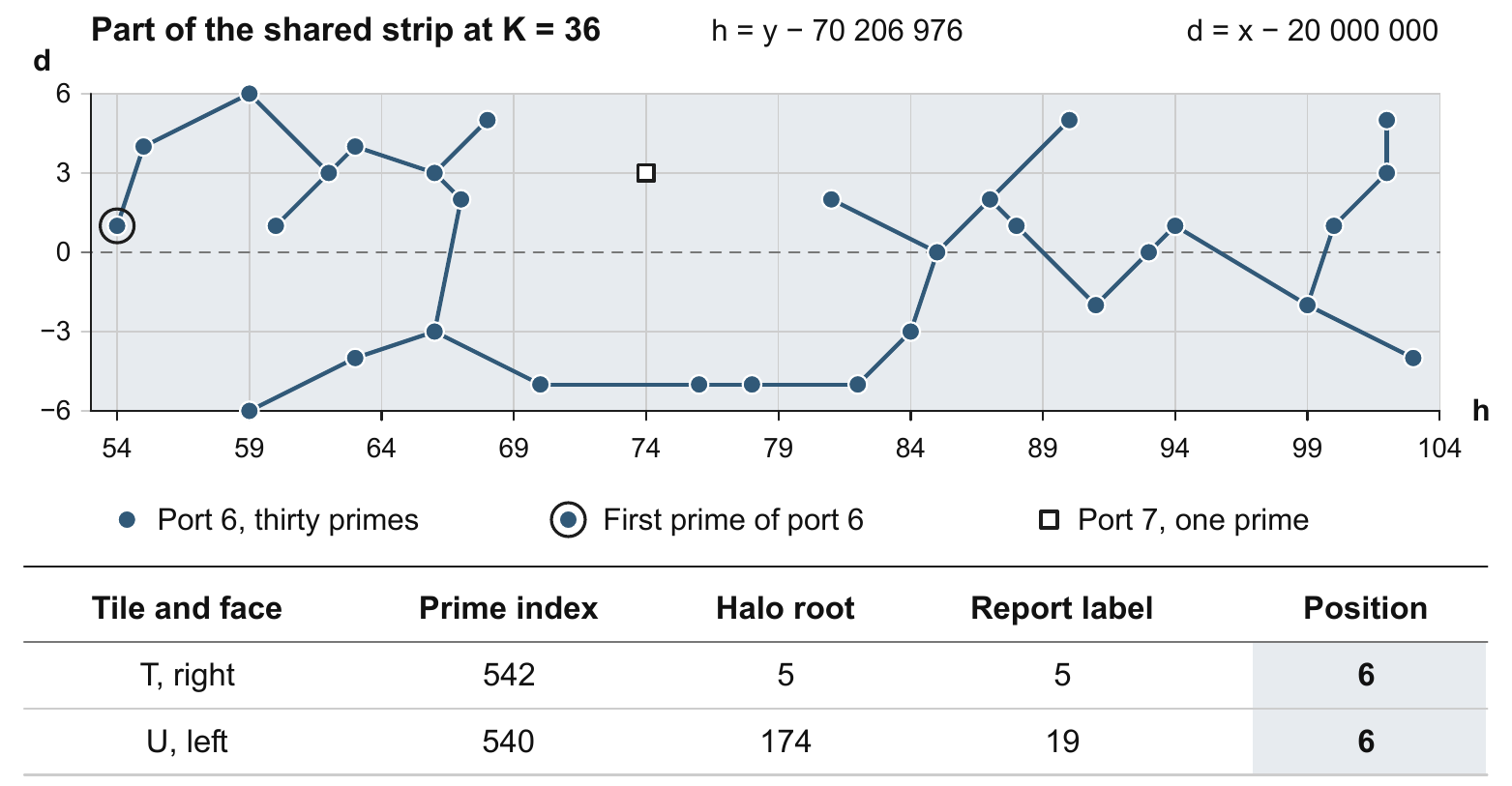}
\caption{The sixth port on the right of \(T\) and the left of \(U\). We plot the strip with \(h\) increasing to the right. The ring marks the first of the thirty primes of \(P_6\) in \((h,d)\) order. The lines give enough jumps to connect all thirty. The square is a prime of another port. The two jobs agree on the position of \(P_6\) even though they assign different indices to its first prime and different labels to its halo group.}
\label{tilefig:73}
\end{figure}

In \hyperref[tilefig:73]{Figure~27} there are thirty such primes. The first, \((20\,000\,001,70\,207\,030)\), has indices 542 and 540 in the two tiles. Its halo roots are 5 and 174, renumbered 5 and 19 in the reports (\hyperref[tilesec:3.2.3]{§3.2.3}).

Write \(f\) for a face, named bottom, top, left or right. The set \(F_{T,f}\) consists of the primes of \(V_T\) within perpendicular distance \(C\) of the line containing \(f\). It includes the extensions at the corners. The ports \(P_{T,f,k}\) are the nonempty components of \(G_T[F_{T,f}]\), ordered by the least pair \((h_f,d_f)\) in each component. The first coordinate runs along the face, the second is the signed displacement from its line (\hyperref[tilesec:3.2.3]{§3.2.3}).

Let \(g_T(w)\) label the component of \(w\) in the halo graph \(G_T\). Every path in the halo is a path in the octant. Hence for \(u,v\in V_T\), \[
g_T(u)=g_T(v)\quad\Longrightarrow\quad g(u)=g(v).
\] The converse can fail. A path may leave the halo and come back to a different local group.

Before the final renumbering the entry at position \(k\) is \[
R_{T,f}[k]=g_T(w)\qquad(w\in P_{T,f,k}).
\] Renaming the retained groups injectively gives the packed list \(L_{T,f}\).

\Needspace{5\baselineskip}
\phantomsection\label{tileres:1}
\textbf{Lemma 1 (local partitions and matching ports).} The local procedures compute the component partitions of \(G_T\) and \(G_T[F_{T,f}]\). Every port lies in one halo component, so the choice of \(w\) in its recorded label is immaterial. If face \(f\) of \(T\) coincides with face \(f'\) of its neighbour \(U\), the two ordered lists of prime sets agree, \[
N_{T,f}=N_{U,f'},\qquad
P_{T,f,k}=P_{U,f',k}\quad(1\le k\le N_{T,f}).
\]

\emph{Proof.} Exact prime generation gives the vertices. Bitmap rank numbers them bijectively. The table \(\mathcal J_K\) consists of the nonzero integer offsets of squared length at most \(K\) leading to a lower row or to the left on the same row. Exactly one orientation of each edge satisfies this rule. The halo loop therefore visits every edge once. Union--find starts with singletons and joins the sets containing the two endpoints of each edge. Each merge preserves true connectivity and every edge is eventually joined. The same argument applies to the strip, where we test all pairs. \hyperref[tilesec:E.1]{Section~E.1} gives the arithmetic details.

Since \(G_T[F_{T,f}]\subseteq G_T\), a strip component is contained in one halo component. It need not exhaust that component.

The rectangular halos of two tiles sharing a complete face intersect in exactly the strip around that face. Both jobs restrict the primes to the same \(R\). They therefore obtain identical strip graphs. On a horizontal face both measure \(h_f\) to the right from the same abscissa and \(d_f\) upwards from the same line. On a vertical face both measure \(h_f\) upwards from the same ordinate and \(d_f\) to the right from the same line. Every pair used in the ordering agrees.

Distinct ports have distinct representatives. Neither prime indices nor halo labels enter the ordering. Finally, injective relabelling preserves equality of groups, and a report within capacity loses no entries.~\(\square\)

For example, positions 5, 6 and 7 read \([5,5,23]\) in \(T\) and \([22,19,19]\) in \(U\). Tile \(T\) joins port 5 to port 6 and tile \(U\) joins port 6 to port 7. The two paths may use \emph{different} primes in port 6. By \hyperref[tileres:1]{Lemma~1} a path in the strip joins these primes. Neither job need send their coordinates.

For the proof, first keep one vertex per port. In a tile \(T\), the graph \(\Gamma_T\) has a vertex \((f,k)\) for each port. Join two distinct vertices if their labels \(L_{T,f}[k]\) agree. Each connected component of \(\Gamma_T\) represents one halo group containing ports. To form the port graph \(\Gamma\) take the disjoint union of these graphs, tagging each vertex with its tile. Add a bridge for every match \[
(T,f,k)\;-\;(U,\bar f,k)
\] between active neighbours with shared faces \(f,\bar f\). A within-tile edge represents a halo path. A bridge identifies two copies of the same set of primes (\hyperref[tileres:1]{Lemma~1}). No jump is required.

\Needspace{7\baselineskip}
\subsection{4.4. From the grid to global connectivity}\label{tilesec:4.4}

Consider two consecutive jumps of a path. One tile may have supplied the first jump and a diagonally adjacent tile the second. The intervening prime belongs to both halos, but the host makes no direct comparison between the two reports.

A third active tile sharing a face with each of the other two would suffice. We have to prove that the grid includes such a tile. Even a square cut by a circle need not contain a lattice point of our region. We first determine which rows of each column contain such points.

\Needspace{5\baselineskip}
\phantomsection\label{tileres:2}
\textbf{Lemma 2 (integer sections and towers).} Here it suffices to have integer radii \(0\le R_{\mathrm{in}}<R_{\mathrm{out}}\) and an integer \(S\ge1\). Let \(\mathrm{Tower}_i=\{j\ge0:T_{i,j}\text{ is active}\}\). The active tiles of a column have no gaps between them. More precisely, the active columns are exactly \(0\le i\le\lfloor X/S\rfloor\), where \(X=\lfloor R_{\mathrm{out}}/\sqrt2\rfloor\). Each active tower is an integer interval. Adjacent active towers share a row and their respective endpoints differ by at most one.

\emph{Proof.} At integer \(0\le a\le X\), the available heights are exactly \[
\begin{aligned}
J(a)&=[L(a),U(a)]\cap\mathbb Z,\\
L(a)&=\max\{a,\lceil\sqrt{\max(0,R_{\mathrm{in}}^2-a^2)}\rceil\},\\
U(a)&=\lfloor\sqrt{R_{\mathrm{out}}^2-a^2}\rfloor.
\end{aligned} \tag{4.2}\label{tileeq:4.2}
\] For \(a>X\), any point with \(y\ge a\) would have \(a^2+y^2\ge 2a^2>R_{\mathrm{out}}^2\). Every displayed section is nonempty. For \(a\le R_{\mathrm{in}}/\sqrt2\), the unrounded separation is \[
\frac{R_{\mathrm{out}}^2-R_{\mathrm{in}}^2}
{\sqrt{R_{\mathrm{out}}^2-a^2}+\sqrt{R_{\mathrm{in}}^2-a^2}}
\ge W\ge1.
\] A closed interval of length at least one contains an integer. For \(a\ge R_{\mathrm{in}}/\sqrt2\), the integer point \((a,a)\) meets both radial bounds.

The real functions \[
y_{\mathrm{lower}}(x)=\max\{x,\sqrt{\max(0,R_{\mathrm{in}}^2-x^2)}\},
\qquad y_{\mathrm{upper}}(x)=\sqrt{R_{\mathrm{out}}^2-x^2}
\] are 1-Lipschitz on the relevant octant interval. The lower function follows the inner arc up to its diagonal intersection and then follows \(y=x\). On either circular arc up to the diagonal the absolute value of the slope is \(x/y\le1\). Translating a real number by one translates its floor and its ceiling by one. Hence at consecutive integer arguments \[
|L(a+1)-L(a)|\le1,\qquad |U(a+1)-U(a)|\le1. \tag{4.3}\label{tileeq:4.3}
\] The union of two consecutive sections therefore contains every integer height between their extremes. The sections need not intersect. At width one, with radii 6 and 7, for instance, \(J(3)=\{6\}\) and \(J(4)=\{5\}\).

\Needspace{7\baselineskip}
The union of the sections over \[
D_i=[iS,\min\{(i+1)S,X\}]\cap\mathbb Z
\] is \([m_i,M_i]\cap\mathbb Z\) for every nonempty \(D_i\), where \(m_i=\min_{a\in D_i}L(a)\) and \(M_i=\max_{a\in D_i}U(a)\). Closed row bands meet it exactly for \[
j_{\mathrm{low}}(i)=\max\{0,\lceil m_i/S\rceil-1\},
\qquad j_{\mathrm{high}}(i)=\lfloor M_i/S\rfloor. \tag{4.4}\label{tileeq:4.4}
\] The minus one retains boundary-only intersections. Nonempty \(D_i\) give the stated column range.

Adjacent domains share the integer seam \(a=(i+1)S\). A point of its nonempty section supplies a common active row. Every integer of either domain lies within \(S\) of an integer of the other. Equation \hyperref[tileeq:4.3]{(4.3)} therefore gives \(|m_{i+1}-m_i|\le S\) and \(|M_{i+1}-M_i|\le S\). The floors and ceilings in \hyperref[tileeq:4.4]{(4.4)} change by at most one. This includes a shortened last column, even one consisting only of its left boundary.~\(\square\)

\begin{figure}
\centering
\includegraphics[width=1\linewidth,height=\textheight,keepaspectratio]{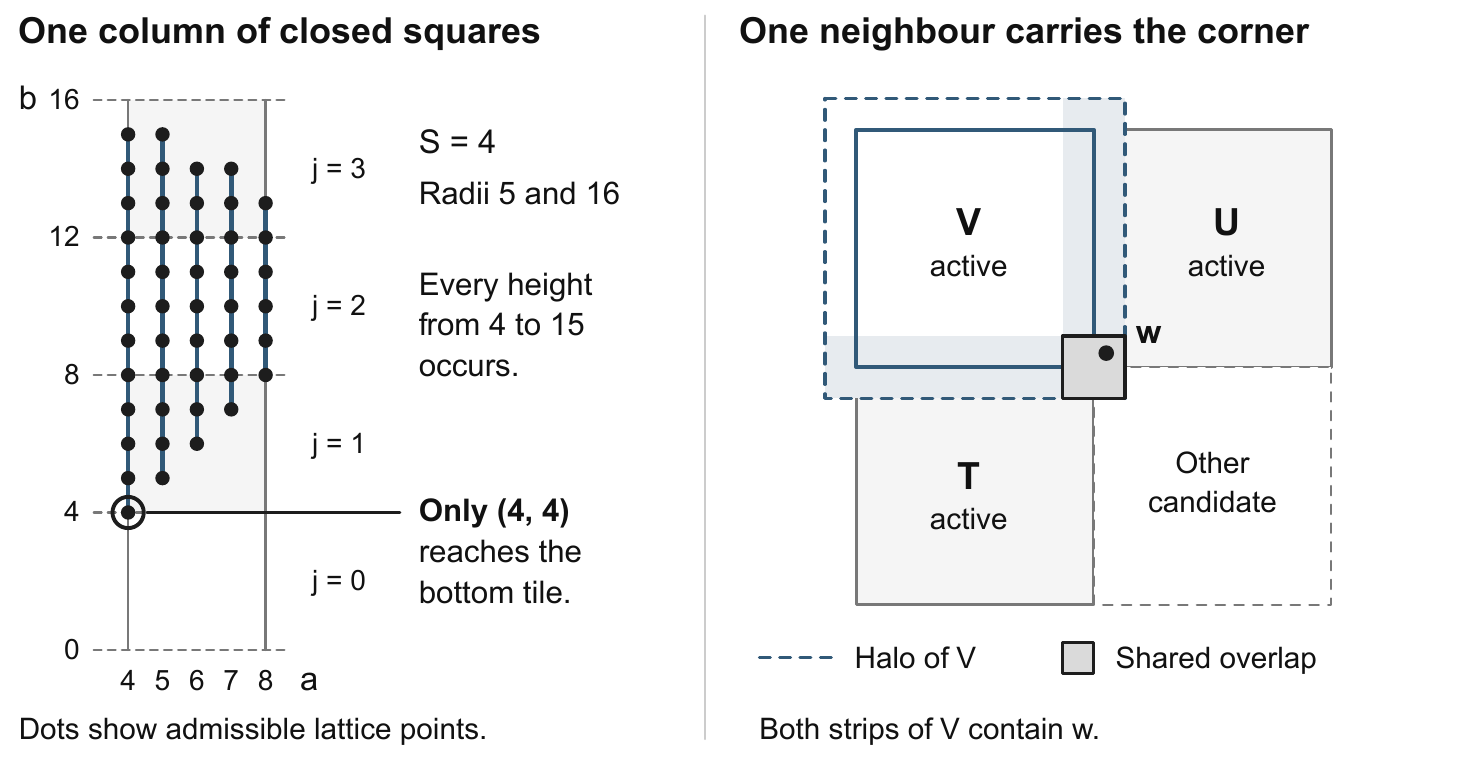}
\caption{Integer occupancy and corner transfer. At left, closed row bands include boundary-only intersections. The dots show lattice points for \(S=4\) and radii 5 and 16, irrespective of primality. At right, the strips along the bottom and right sides of \(V\) both contain the dark square where the halos of \(T\) and \(U\) overlap. The schematic shared prime \(w\) need not be the lattice point that witnesses tile activity.}
\label{tilefig:23}
\end{figure}

For instance, in column 1 of \hyperref[tilefig:23]{Figure~28}, with \(S=4\), the left edge is at \(x=4\) and the lowest point is \((4,4)\). That point alone activates row 0. Starting at \(\lfloor m_i/S\rfloor=1\) would lose it. At the opposite end of column 0, only \((0,16)\) activates row 4. Neither point is prime. The host can decide whether to include these rows before the first sieve starts.

\Needspace{5\baselineskip}
\phantomsection\label{tileres:3}
\textbf{Corollary 3 (exact enumeration).} It suffices to test candidates from either end of a column until the first active tile is found at each end. The bracket and trimming procedure of \hyperref[tilesec:3.3]{§3.3} returns precisely the rows \(j_{\mathrm{low}}(i)\le j\le j_{\mathrm{high}}(i)\) of \hyperref[tileeq:4.4]{(4.4)} in each active column, and none in any other column.

\emph{Proof.} A witnessing point in \(T_{i,j}\cap R\) satisfies \[
((i+1)S)^2+((j+1)S)^2\ge R_{\mathrm{in}}^2,\qquad
(iS)^2+(jS)^2\le R_{\mathrm{out}}^2,\qquad j\ge i-1.
\] These are the necessary corner and octant bounds defining the candidate row bracket. None excludes an active tile. Testing whether \(J(a)\) meets \([jS,(j+1)S]\) for some integer \(a\) in the tile is exact. Trimming inactive endpoints therefore finds the true first and last active rows or exhausts the bracket. \hyperref[tileres:2]{Lemma~2} supplies every row between two surviving endpoints. The enclosing column range \(0\le i\le\lfloor R_{\mathrm{out}}/S\rfloor\) contains all active columns.~\(\square\)

For the diagonal pair we need just two conclusions of \hyperref[tileres:2]{Lemma~2}. Each tower is an interval, and adjacent towers have a row in common.

\Needspace{5\baselineskip}
\phantomsection\label{tileres:4}
\textbf{Lemma 4 (corner transfer).} A prime common to two diagonal halos can always be transferred across two shared faces. If \(T,U\) are active diagonal neighbours, there is an active tile \(V\) sharing a face with each, with \[
H_T\cap H_U\subseteq H_V.
\] Every prime of the intersection lies in both of the corresponding strips of \(V\).

\emph{Proof.} Suppose \(T_{i,j}\) and \(T_{i+1,j+1}\) are active but both common face neighbours are inactive. Tower contiguity then puts every row in column \(i\) at or below \(j\), and every row in column \(i+1\) at or above \(j+1\), contradicting their common row. For a downward diagonal the inequalities reverse.

The halo overlap is the square extending \(C\) units in each coordinate direction from the shared corner. Either common face neighbour's halo contains it, and its two relevant strips contain every point of that overlap. Common clipping to \(R\) preserves these facts.~\(\square\)

\Needspace{5\baselineskip}
\phantomsection\label{tileres:5}
\textbf{Lemma 5 (prime and edge coverage).} Each permitted jump in the octant is examined by at least one job. More precisely, every prime of \(R\) belongs to an active proper square. For every active tile \(T\) and every edge \(\{p,q\}\) of \(G_R\), \[
p\in T\quad\Longrightarrow\quad \{p,q\}\in E(G_T).
\] Distinct overlapping halos belong only to face or diagonal neighbours.

\emph{Proof.} A prime \((a,b)\) belongs to \(T_{\lfloor a/S\rfloor,\lfloor b/S\rfloor}\) and witnesses its activity. Each integer coordinate difference of an allowed jump is at most \(C\), since \((C+1)^2>K\). A neighbour of a prime in the proper square therefore lies in its halo. Both endpoints are in \(R\), so clipping retains the edge. If indices differ by at least two in either coordinate, the halo intervals have a gap of at least \(S-2C>0\).~\(\square\)

Why include the edges in \hyperref[tileres:5]{Lemma~5}? At radii 35 and 48 remove the unmarked job with lower-left corner \((15,35)\) from \hyperref[tilefig:75]{Figure~20}. We still see every one of the 71 primes. Yet no remaining survey sees \emph{both} \((18,37)\) and \((17,38)\), so we lose a permitted jump. Even perfect identification of equal primes cannot restore that edge. In \hyperref[tilesec:E.1]{§E.1} we give a case in which such an omission reverses the verdict.

Now that we have a tile for each jump, we must show that a walk can change tiles at the intervening prime.

\Needspace{5\baselineskip}
\phantomsection\label{tileres:6}
\textbf{Lemma 6 (equivalence of port and prime connectivity).} Two represented primes are connected exactly when their ports are connected. For primes \(u,v\) and any tile-tagged ports \(\mathrm{port}_u,\mathrm{port}_v\) containing them, \[
u\sim v\text{ in }G_R
\iff
\mathrm{port}_u\sim\mathrm{port}_v
\text{ in }\Gamma. \tag{4.5}\label{tileeq:4.5}
\] More generally, each endpoint may be any prime of the halo component containing its chosen port.

\emph{Proof.} Start with a walk in the port graph. A within-tile edge supplies a halo path between any primes in its two ports. At each bridge choose the same prime in both copies of the shared port. Joining the local paths and attaching \(u,v\) inside their respective ports gives a prime walk.

Conversely, first consider two active halos containing the same prime \(w\). By \hyperref[tileres:5]{Lemma~5} the tiles are equal, face neighbours or diagonal neighbours. In one tile, ports containing \(w\) share its halo label. Face neighbours transfer \(w\) through matching shared-strip ports. For diagonal neighbours, \hyperref[tileres:4]{Lemma~4} supplies an active intermediate tile whose two relevant ports contain \(w\) and hence have the same halo label. Two bridges and a within-tile connection transfer \(w\). In either transfer, any specified port of the component containing \(w\) connects to the required shared-face port inside \(\Gamma_T\).

Now assign each edge of a prime path \(u=p_0,\ldots,p_n=v\) to an active covering halo. Group consecutive edges assigned to the same tile into a single subpath. Its entry and exit primes have the same halo label. At a change of tile, the shared path vertex transfers by the preceding argument. Apply the same argument between the specified endpoint tiles and the first and last edge tiles. This attaches the requested ports even when they lie on different faces from the transfer ports. If \(n=0\), the same-prime argument alone applies. Concatenation gives the port walk, without restricting path direction or repeated visits to tiles.

Finally, any prime in a port-bearing halo component connects locally to a prime of one of its ports. Attaching those local paths at both ends proves the extension.~\(\square\)

The tile assigned to an edge need not contain either endpoint in its proper square. It is enough to have seen both in the halo. We shall use this freedom to determine how far the calculation extends beyond the last processed square.

\textbf{Host contraction.} The host uses one node for all the ports of a given group in a tile. Contract each component of each \(\Gamma_T\) to \((T,\ell)\), where \(\ell\) is its report label. The bridges become exactly the host's joins. A port walk projects to a host walk after consecutive repetitions are deleted. A host walk lifts by connecting entry and exit ports inside each contracted component. Thus contraction preserves connectivity. A group without ports creates no node, even if its marks are stored. An exposed-face port still refers to a node. Only its bridge to an absent neighbour is missing.

\Needspace{7\baselineskip}
\subsection{4.5. Collar marks and the crossing test}\label{tilesec:4.5}

We can now follow a path between any two represented groups. A crossing may start or finish at a prime outside every face strip of its tile. We must still recognise its group as meeting a collar.

The top strip of our 50-prime tile contains no prime of the inner collar. Yet its only port belongs to a group of 49 primes, some of which lie in that collar. The mark records precisely this fact (\hyperref[tilefig:18]{Figure~18}).

Write \(Q_{T,f,k}\) for the component of \(G_T\) containing \(P_{T,f,k}\). A port inherits both marks from this \emph{whole component}. In symbols the sets of marked ports are \[
\begin{aligned}
I_{\mathrm{ports}}&=\{(T,f,k): Q_{T,f,k}\cap I_R\ne\varnothing\},\\
O_{\mathrm{ports}}&=\{(T,f,k): Q_{T,f,k}\cap O_R\ne\varnothing\}.
\end{aligned}
\] Testing every prime in \(V_T\) and taking the logical OR of the two bits separately within each group computes the required marks. The witnessing prime need not belong to the port. Face exposure and face names do not determine membership. All ports contracted into one host node have the same marks. Taking their OR on joining nodes preserves the two existence conditions.

\Needspace{5\baselineskip}
\phantomsection\label{tileres:7}
\textbf{Lemma 7 (integer radial tests).} Membership of either collar can be decided exactly by an integer comparison, even when the jump length is irrational. If \(p\in V(G_R)\), \(n=\|p\|^2\) and \(R_{\mathrm{in}}\ge\sqrt K\), then \[
\begin{aligned}
p\in I_R
&\iff(n-R_{\mathrm{in}}^2-K)^2\le4R_{\mathrm{in}}^2K,\\
p\in O_R
&\iff(R_{\mathrm{out}}^2-n+K)^2\le4R_{\mathrm{out}}^2K.
\end{aligned} \tag{4.6}\label{tileeq:4.6}
\] The same tests characterise \(I,O\) in the full annulus.

\emph{Proof.} For either radius \(r\ge\sqrt K\), taking square roots on both sides of \((n-r^2-K)^2\le4r^2K\) gives \(|n-r^2-K|\le 2r\sqrt K\). This puts \(n\) between \((r-\sqrt K)^2\) and \((r+\sqrt K)^2\), exactly the condition \(r-\sqrt K\le\|p\|\le r+\sqrt K\). Annulus membership supplies one inequality at each boundary. All steps are reversible.~\(\square\)

\par\nobreak{\footnotesize\itshape\noindent\phantomsection\label{tilecall:E.1}\hyperref[tilesec:E.1]{E.1\enspace Coverage and radial tests, p.~\pageref*{tilesec:E.1}}\par}

The host never reads the marks of a group without ports. We must show that such a group can neither extend through another tile nor contain a crossing of its own. Recall the reason for requiring \(W>S\sqrt2+2\sqrt K\) in \hyperref[tileeq:4.1]{(4.1)}. The two collars must be farther apart than the diagonal of a tile.

\Needspace{5\baselineskip}
\phantomsection\label{tileres:8}
\textbf{Lemma 8 (first exit and portless components).} A path leaving a halo must meet a port before it leaves. Consequently a component \(Q\) of \(G_T\) with no port is a whole component of \(G_R\), lies in \(T\) and, under \hyperref[tileeq:4.1]{(4.1)}, satisfies \[
Q\cap I_R=\varnothing\quad\text{or}\quad Q\cap O_R=\varnothing.
\]

\emph{Proof.} If a path from a halo component \(Q\) leaves \(G_T\), take its first exiting edge \(p\to q\). Its preceding subpath stays in \(Q\). Both vertices belong to \(G_R\), so the only way to leave the tile graph is to leave the halo. For example, \(q_x>t_x+S+C\) implies \[
t_x+S<q_x-C\le p_x\le t_x+S+C,
\] making \(p\) a right-face prime in \(Q\). The other exits give the other faces. Thus a portless \(Q\) cannot reach a vertex outside the halo or in a different local component. It is a whole component of \(G_R\).

Every halo point outside the proper square belongs to a face strip. A portless \(Q\) therefore has diameter at most \(S\sqrt2\). But for \(u\in I_R\), \(v\in O_R\), \[
\|v-u\|\ge\|v\|-\|u\|\ge W-2\sqrt K>S\sqrt2. \tag{4.7}\label{tileeq:4.7}
\] Such endpoints cannot both lie in \(Q\). The diameter estimate applies to the tile proper. The entire halo can meet both collars.~\(\square\)

\Needspace{12\baselineskip}

\textbf{What if we drop the width condition?} Take \(K=4\), \(S=16\) and radii 131 and 140. Direct enumeration gives 129 primes in our octant, in 46 components. Only one crosses. Here it is in full. \[
\underbrace{(5,132)}_{\text{inner collar}}
\; \longleftrightarrow \; (5,134)
\; \longleftrightarrow \; (5,136)
\; \longleftrightarrow \; \underbrace{(5,138)}_{\text{outer collar}}
\] Each jump has length two. All four primes lie in the tile with lower-left corner \((0,128)\). The nearest face is four units away. With strips extending only two units into the tile, the group has no port. The report would carry both marks, yet the compositor would miss the only crossing component.

Move the outer circle to 160. Now \(29>16\sqrt2+4\), and the same four primes still form a whole component. It meets only the inner collar. We can safely ignore it in the crossing test. How many primes can we reach from the inner collar? Leaving out these four would give us 45. The answer is 49.

\Needspace{5\baselineskip}
\phantomsection\label{tileres:9}
\textbf{Proposition 9 (exact octant verdict).} A crossing in the octant exists exactly when an inner-marked port connects to an outer-marked port. This is equivalent to having a host component with both marks after all reports have been joined. Under \hyperref[tileeq:4.1]{(4.1)}, \[
\begin{aligned}
I_R\sim O_R\text{ in }G_R
&\iff I_{\mathrm{ports}}\sim O_{\mathrm{ports}}
       \text{ in }\Gamma\\
&\iff \text{a host component has both marks}.
\end{aligned} \tag{4.8}\label{tileeq:4.8}
\]

\emph{Proof.} Suppose two ports are connected, the first marked for the inner collar and the second for the outer. Choose a prime in each port. The connection between the ports supplies a path between the chosen primes (\hyperref[tileres:6]{Lemma~6}).

The primes which supplied the marks need not belong to the ports. Each lies in the same halo component as the corresponding port. Extend the path at either end, within that halo, to the prime which supplied the mark. We have a crossing. Its endpoints give a common \(g\) label in the two collar lists.

Conversely, let \(u\in I_R\) and \(v\in O_R\) have a common global label. Each lies in the proper square of some active tile (\hyperref[tileres:5]{Lemma~5}). Each of the two halo components containing these endpoints must have a port. Otherwise it would be the entire global component and could not meet both collars (\hyperref[tileres:8]{Lemma~8}). Choose one port in each. They bear the required marks. From the first port we can reach \(u\) inside its halo, follow the crossing to \(v\) and proceed to the second port within its halo. \hyperref[tileres:6]{Lemma~6} now connects the ports.

Contracting the local port components preserves both connectivity and marks, which gives the equivalence with the host test.~\(\square\)

This covers both an empty clipped halo and a nonempty clipped halo with no ports. Neither contributes a host vertex.

\Needspace{7\baselineskip}
\subsection{4.6. The frontier and the region covered by a partial scan}\label{tilesec:4.6}

We may discard the primes and keep the reports (\hyperref[tileres:9]{Proposition~9}). We must now justify discarding earlier columns of reports as well.

Two ports on the right of the current column may be connected only by a path through several earlier columns. We must retain this connection for later joins. A component with no remaining right port can take part in no further join, but may already have supplied a crossing. We must retain that answer too.

To see why we need both kinds of information, take the two annuli with inner radius 35, outer radii 47 and 48 and jump limit two. At 47 a crossing has been found in column 3. By the time column 4 is complete its component has disappeared from the frontier. At 48 there is no crossing. With \(S=5\) we retain the same five lists at the right of column 4 in either case, \[
[1]\quad[1,2,3]\quad[1,2,3,4]\quad[4,5]\quad[5].
\] In both, 1 and 4 carry the inner mark and 5 the outer. Even retaining all these connections and marks would have lost the one bit on which the answers differ.

After processing column \(i\), let \(\Gamma^{\le i}\) be the subgraph induced by the ports in columns \(0,\ldots,i\), including the bridges between those columns. Let \(F_i\) consist of the last column's right-face ports \((T_{i,j},\mathrm{right},k)\), identified by row and position. The retained connectivity information is their partition into classes, two marks per class and a persistent Boolean \(\mathit{span}\). The implementation also keeps the latest column of reports for matching (\hyperref[tilesec:B.1.2]{§B.1.2}).

\Needspace{5\baselineskip}
\phantomsection\label{tileres:10}
\textbf{Lemma 10 (frontier invariant).} After each complete valid column the retained data give the same connections at the frontier, the same marks and the same crossing answer as the entire graph processed so far.

\begin{enumerate}
\def\labelenumi{\arabic{enumi}.}
\tightlist
\item
  Two entries of \(F_i\) have the same representative exactly when they connect in \(\Gamma^{\le i}\).
\item
  Each retained class carries the OR of all marks in its entire processed component, including retired ports.
\item
  \(\mathit{span}\) is true exactly when some processed component has both marks, including components no longer meeting \(F_i\).
\end{enumerate}

\emph{Proof.} Initially the graph and frontier are empty and \(\mathit{span}\) is false. Suppose the invariant holds for the prefix preceding column \(i\). If \(i>0\), every edge from that prefix to a future column passes through a right-face port of column \(i-1\). Face bridges cannot skip columns. Replacing each prefix component meeting the previous frontier by its retained class therefore preserves all possible attachments and their marks.

Add the nodes for groups named by ports in the new column. Join vertical neighbours and match the left ports to the old right frontier. Union--find takes exactly the resulting transitive closure, with OR of the component marks. Set \(\mathit{span}\) if any resulting component has both marks, before retiring any component. An earlier crossing persists since adding edges cannot disconnect its endpoints.

Finally, restrict to the current right-face entries, retaining one node per distinct root with its marks. A component absent from this frontier can acquire no future edge. These operations establish all three clauses for \(i\).~\(\square\)

We must retain unmarked classes too. Two later groups carrying opposite marks may connect through such a class. Processing columns from left to right does not require the paths to move in that direction.

\begin{figure}
\centering
\includegraphics[width=1\linewidth,height=\textheight,keepaspectratio]{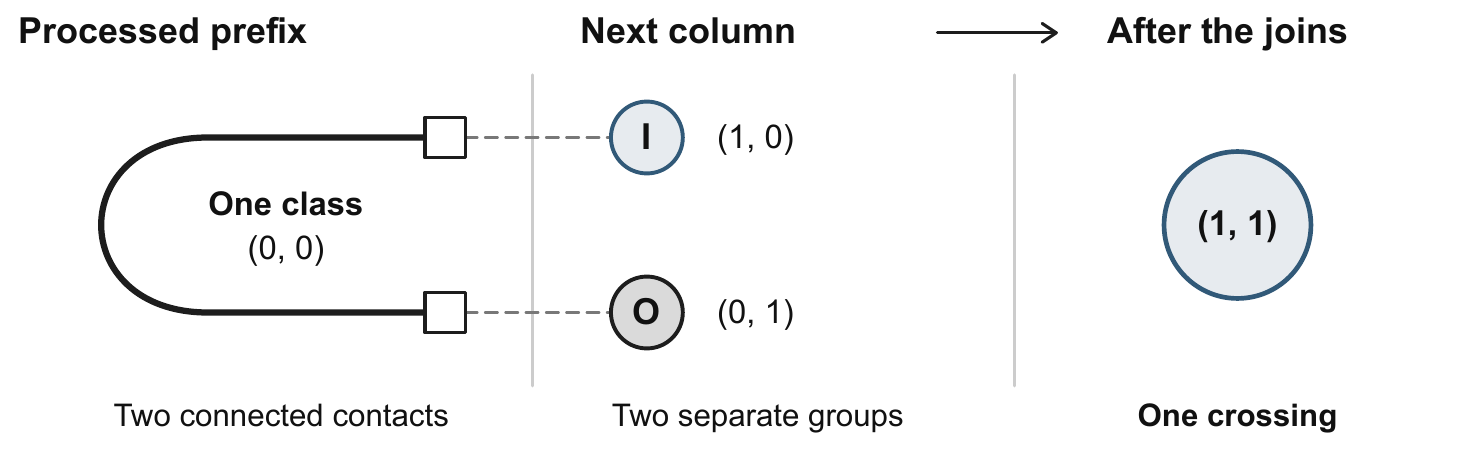}
\caption{Why an unmarked frontier class must survive. Two later groups carrying opposite collar marks attach to contacts already connected through the processed prefix. Preserving that old connection produces the crossing. The nodes represent contracted port components in a schematic graph.}
\label{tilefig:24}
\end{figure}

After the last column the processed graph is \(\Gamma\) itself. Clause 3 and \hyperref[tileres:9]{Proposition~9} give the complete octant answer. A positive answer at any earlier stage is final since the remaining columns can only add connections. An empty frontier by itself says nothing about possible crossings in later columns.

\textbf{How far have we actually searched?} The preceding argument suffices for the complete calculation. It concerns the graph of \emph{reports}. The following strengthening, obtained in December, identifies the exact region of the \emph{prime graph} decided by a prefix of the scan.

For example, with \(S=256\) and \(K=40\), the first column of proper squares ends at \(x=256\). Its halos extend to \(x=262\). A jump could have \emph{both} ends in those last six units. The coverage argument which starts with an endpoint in a proper square no longer suffices.

\Needspace{5\baselineskip}
\phantomsection\label{tileres:11}
\textbf{Corollary 11 (exact region of a partial scan).} The scan accounts for every jump up to the right-hand edge of the processed halos. After the first \(n>0\) complete valid columns, \(\mathit{span}\) is true if and only if there is a path from \(I_R\) to \(O_R\) in \(G_R\) using only primes with \[
x\le nS+C.
\] Both collars are those of the original annulus. Either answer settles the octant crossing question as soon as \(nS+C\ge X\), where \(X=\lfloor R_{\mathrm{out}}/\sqrt 2\rfloor\).

\emph{Proof.} Every processed halo ends at or before this cut. By \hyperref[tileres:10]{Lemma~10} a positive supplies a connection through processed groups. Following the local paths and matching ports as in \hyperref[tileres:6]{Lemma~6} gives a walk on the required side of the cut.

Conversely, take a crossing on that side and consider any jump along it. If either endpoint is strictly to the left of \(x=nS\), a processed proper square contains it. Its halo sees both endpoints.

Suppose instead that both abscissae lie in \([nS,nS+C]\). We need an active square in the last processed column. Recall that the admissible heights at \(x\) are the integers of \(J(x)=[L(x),U(x)]\cap\mathbb Z\). Write \((a,y)\) for the lower endpoint, choosing either in a tie. Then \(nS\le a\le X\). Since \(U\) is nonincreasing and \(L\) satisfies \hyperref[tileeq:4.3]{(4.3)}, \[
U(nS)\ge U(a)\ge y,\qquad L(nS)\le L(a)+C\le y+C.
\] Put \(h=\max\{y,L(nS)\}\). Since \(J(nS)\) is nonempty and \(y\le U(nS)\), we have \(L(nS)\le h\le U(nS)\). Thus \((nS,h)\) belongs to \(R\) and witnesses an active square in column \(n-1\). Its primality is immaterial. Both ordinates and \(h\) lie in \([y,y+C]\), so both endpoints lie in this square's halo.

We can therefore make every change of tile in the proof of \hyperref[tileres:6]{Lemma~6} within the prefix. At a diagonal change both possible intermediate tiles are in the same two columns as the original tiles. The separated collars ensure there is at least one jump. In the halos assigned to the first and last jumps, the endpoint groups must have ports by \hyperref[tileres:8]{Lemma~8}, since each belongs to a global component meeting both collars. The two marks reach a common processed component. Apply \hyperref[tileres:10]{Lemma~10}.

At \(nS+C\ge X\) we have included every prime in \(R\). Independent production in any batches gives the same transitions provided the reports are consumed in the prescribed order.~\(\square\)

Write \(X=qS+t\) with \(0\le t<S\). There are \(q+1\) columns. The test \(n>0\), \(nS+C\ge X\) succeeds with the last column omitted exactly when \(q>0\) and \(t\le C\). For example, with radii 41 and 53, \(S=5\) and \(K=4\), there are eight columns. After seven we have reached \(7\cdot5+2=37=X\). No crossing has been found. The eighth column is active, yet the seven already determine the negative answer. The companion proof \mbox{\texttt{seven\_of\_eight}} checks this example.

For the runs reported here we require \textbf{every} column for a negative. For a positive the host may stop at the end of any complete column, even in the middle of a batch.

In one timing run the GPU returned a batch of \(1\,550\) complete columns and the host stopped after reading the first two. The timing includes the cost of producing the other \(1\,548\) columns (\hyperref[tilesec:C.5]{§C.5}).

\Needspace{15\baselineskip}
\subsection{4.7. From the octant to a Gaussian moat}\label{tilesec:4.7}

A walk from zero may leave the octant, and it may enter and leave the annulus several times. We deal with these two freedoms separately. We can reflect successive vertices independently, and we can select a part of the walk lying entirely in the annulus.

\Needspace{5\baselineskip}
\phantomsection\label{tileres:12}
\textbf{Lemma 12 (octant folding).} A crossing of the full annulus exists exactly when there is a crossing in the canonical octant. The map \[
F(a,b)=\bigl(\min\{|a|,|b|\},\max\{|a|,|b|\}\bigr)
\] preserves Gaussian primality and radius and satisfies \(\|F(p)-F(q)\|\le\|p-q\|\). Hence \[
I\sim O\text{ in }G_A
\iff
I_R\sim O_R\text{ in }G_R. \tag{4.9}\label{tileeq:4.9}
\]

\emph{Proof.} Absolute values and coordinate exchange preserve primality and norm. Absolute values contract coordinate differences. Sorting nonnegative pairs in the same order cannot increase squared distance. For \(x_1\le x_2\), \(y_1\le y_2\), \[
[(x_1-y_2)^2+(x_2-y_1)^2]
-[(x_1-y_1)^2+(x_2-y_2)^2]
=2(x_2-x_1)(y_2-y_1)\ge0.
\] Fold every vertex of a full-annulus path. Successive distances remain at most \(\sqrt K\) and collar membership is unchanged. Consecutive vertices with the same image give a step of length zero. Delete such repetitions. The remaining octant walk connects the same collars. The gap \(W-2\sqrt K>0\) prevents collapse to one vertex. Conversely, an octant path is already a full-annulus path.~\(\square\)

\textbf{Radial collars and lattice witnesses.} A jump into the annulus from inside the smaller circle must land in the inner collar. The converse can fail even if we allow the jump to start at any lattice point inside that circle.

Among primes \(p\in V(G_R)\), define \(I_{\mathrm w}\) by the existence of a lattice point \(q\) with \(\|q\|<R_{\mathrm{in}}\) and \(\|p-q\|\le\sqrt K\), and define \(O_{\mathrm w}\) using \(\|q\|>R_{\mathrm{out}}\). The witness need not be prime. The triangle inequality gives \[
I_{\mathrm w}\subseteq I_R,\qquad
O_{\mathrm w}\subseteq O_R. \tag{4.10}\label{tileeq:4.10}
\] The full-annulus witness sets use the same conditions with \(p\in V(G_A)\) and are contained in \(I,O\).

The reverse inclusions can fail even after a check on the nearest integer squared radii. The program checks two short intervals of squared radii, the \emph{bad zones} (BZ), for Gaussian-prime norms. At \(K=36\) and radii \(1\,000\) and \(2\,000\) neither interval contains such a norm. Yet \((322,953)\) belongs to the inner collar and every one of its 112 possible nonzero lattice steps leaves it outside the smaller circle (\hyperref[tilesec:E.2]{§E.2}).

For the barrier argument the inclusions in \hyperref[tileeq:4.10]{(4.10)} suffice. An extra starting point can make it harder to prove a negative, but it cannot invalidate one.

\par\nobreak{\footnotesize\itshape\noindent\phantomsection\label{tilecall:E.2}\hyperref[tilesec:E.2]{E.2\enspace Collars and witnesses, p.~\pageref*{tilesec:E.2}}\par}

Suppose a walk from zero reaches the outer collar. Look back from its first visit to that collar to its last entry into the annulus. The step by which it entered supplies its own witness.

\Needspace{5\baselineskip}
\phantomsection\label{tileres:13}
\textbf{Lemma 13 (strict barrier bound).} In the absence of a crossing, no walk from zero can even reach the beginning of the outer collar. If \(R_{\mathrm{in}}>0\), \(W>2\sqrt K\) and \(I\not\sim O\) in \(G_A\), then \[
p\in C_K(0)\quad\Longrightarrow\quad |p|<R_{\mathrm{out}}-\sqrt K.
\]

\emph{Proof.} Suppose an origin route \(p_0=0,p_1,\ldots\) reaches radius at least \(B=R_{\mathrm{out}}-\sqrt K\). Stop at its first such vertex \(p_t\). We have \(B>R_{\mathrm{in}}+\sqrt K>0\), so \(t>0\). Since its predecessor has radius~below~\(B\), \[
B\le\|p_t\|\le\|p_{t-1}\|+\sqrt K<R_{\mathrm{out}},
\] so \(p_t\in O\). Take the last preceding index \(s\) with \(\|p_s\|<R_{\mathrm{in}}\), which exists since \(p_0=0\). Then \[
R_{\mathrm{in}}\le\|p_{s+1}\|
\le\|p_s\|+\sqrt K<R_{\mathrm{in}}+\sqrt K.
\] Thus \(p_{s+1}\in I\) and \(s+1<t\), because \(B>R_{\mathrm{in}}+\sqrt K\). Between these endpoints all vertices are prime and have radius at least \(R_{\mathrm{in}}\) by the last-exit choice, and below \(R_{\mathrm{out}}\) by the first-hit choice. This is an annular crossing, a contradiction. The argument excludes reaching \(B\) itself, so the bound is strict.~\(\square\)

The only property of the starting vertex used here was that it lay strictly inside the inner circle. The same bound therefore holds for a walk starting at \emph{any vertex of \(G_K\)} strictly inside that circle.

\begin{figure}
\centering
\includegraphics[width=1\linewidth,height=\textheight,keepaspectratio]{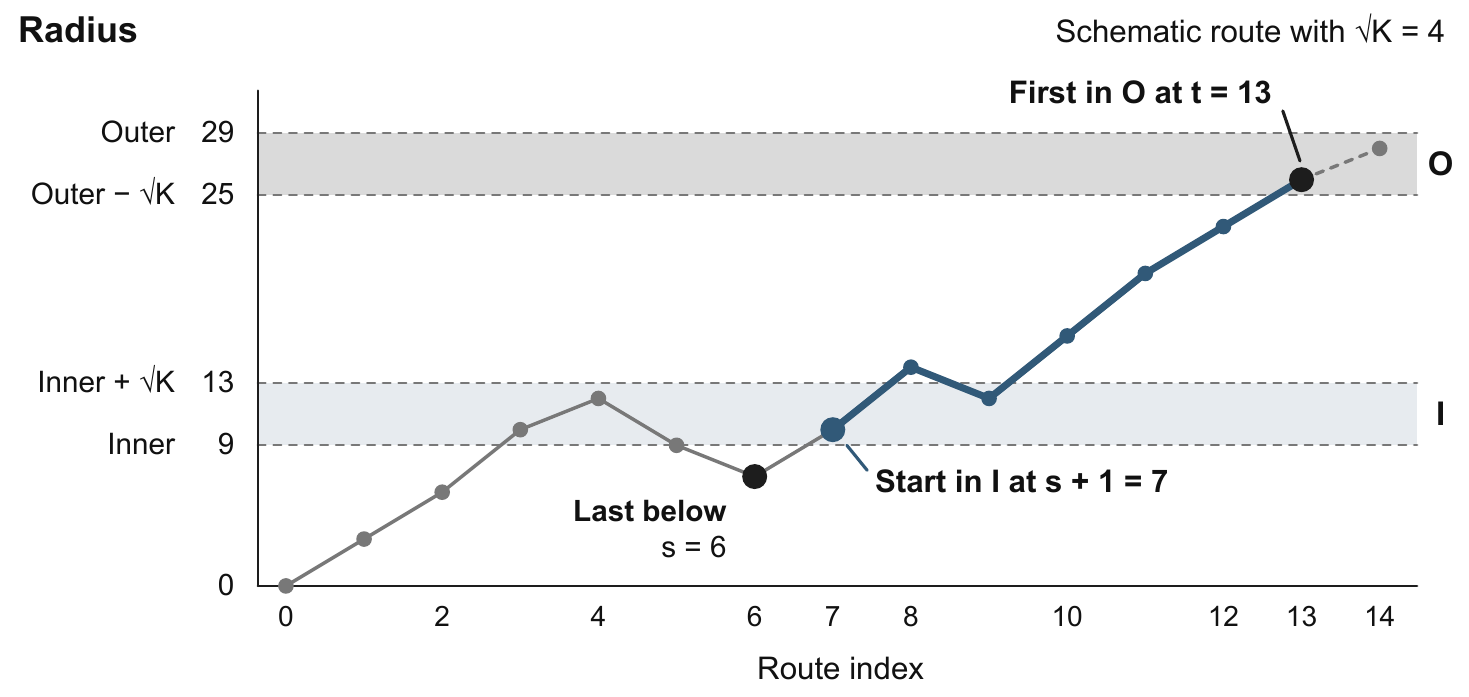}
\caption{Extracting a crossing from a route that may move inward. Stop at the first visit to the outer collar. Look backwards for the last point strictly inside the inner circle. The intervening prime path would lie in the annulus and connect its collars. The schematic plots radius against the index of a vertex along the route.}
\label{tilefig:25}
\end{figure}

\Needspace{5\baselineskip}
\phantomsection\label{tileres:14}
\textbf{Theorem 14 (correctness of the finite TileOp computation).} The complete scan decides exactly whether a prime path crosses the full annulus. Under the geometric conditions \hyperref[tileeq:4.1]{(4.1)}, with valid reports in their proper places and all columns composed in the order of \hyperref[tilesec:4.2]{§4.2}, \[
\mathit{span}=\mathrm{true}
\quad\Longleftrightarrow\quad I\sim O\text{ in }G_A.
\] A positive answer after any valid prefix of complete columns suffices to establish a crossing. A valid complete negative implies \[
\boxed{C_K(0)\subset\{z\in\mathbb Z[i]:|z|<R_{\mathrm{out}}-\sqrt K\}.} \tag{4.11}\label{tileeq:4.11}
\] The origin component is then finite and a Gaussian moat exists for this jump limit.

\emph{Proof.} \hyperref[tileres:1]{Lemma~1} gives the common ports. \hyperref[tileres:2]{Lemma~2} and \hyperref[tileres:3]{Corollary~3} give the exact grid. \hyperref[tileres:4]{Lemmas~4}--\hyperref[tileres:6]{6} and the host contraction preserve connectivity between represented groups. \hyperref[tileres:7]{Lemma~7} justifies the integer tests in their stated domain. Whole-component marks, \hyperref[tileres:8]{Lemma~8} and \hyperref[tileres:9]{Proposition~9} give the octant crossing equivalence.

By \hyperref[tileres:10]{Lemma~10} the final answer agrees with that of the entire host graph. Any earlier positive persists. We need no estimate of the region covered by a partial scan for either conclusion. \hyperref[tileres:12]{Lemma~12} identifies the octant and full-annulus answers, and \hyperref[tileres:13]{Lemma~13} gives the strict bound. A bounded lattice region contains finitely many vertices.~\(\square\)

The equivalence concerns the existence of a crossing. It gives no assurance that we can reach the start of a crossing from zero. The radius in \hyperref[tileeq:4.11]{(4.11)} is an upper bound. To locate the farthest reachable prime we also need evidence that it can be reached.

\textbf{Starting at zero or at \(1+i\).} For \(K\ge2\) the four primes \((\pm1,\pm1)\) belong to one component. Even at \(K=2\) we can get from \((1,1)\) to \((-1,1)\) via \((1,2),(0,3),(-1,2)\) and rotate this walk. For any nonzero lattice point \((x,y)\) the squared distance to the nearest of the four differs from its squared distance to zero by \[
2-2(|x|+|y|)\le0.
\] Every prime adjacent to zero therefore either is one of the four or lies within one jump of one of them. Conversely, we can jump from zero to \(1+i\). Adjoining zero therefore adds precisely one vertex to the component of \(1+i\). This explains the two starting conventions used in \hyperref[tilesec:6.2]{§6.2}.

\Needspace{7\baselineskip}
\subsection{4.8. Bounds on the size of a column and its frontier}\label{tilesec:4.8}

Discarding earlier columns would be of limited use if a single column could grow indefinitely with the radius. We first bound its height, then count the connections that must survive it.

\Needspace{5\baselineskip}
\phantomsection\label{tileres:15}
\textbf{Theorem 15 (height of a tower).} For fixed tile side \(S\) and annulus width \(W\), every column contains at most \[
                         H=3+\left\lfloor\frac{\sqrt2\,W}{S}\right\rfloor
\] active tiles, independently of the radius. For every pair of positive integers \(S,W\), the closed octant grid attains this bound at arbitrarily large integer inner radii.

\emph{Proof.} Take two lattice points \((x,m),(z,M)\) of the octant annulus with \(m\le M\) and \(|x-z|\le D\). Call their distances from zero \(u,v\), in that order. We do not know which is greater. We do know that \(v-u\le W\) and, since \(0\le x\le m\) and \(0\le z\le M\), that \(u+v\le\sqrt2(m+M)\). Consequently \[
\begin{aligned}
(M-m)(M+m)&=(v-u)(v+u)+(x-z)(x+z)\\
           &\le(\sqrt2\,W+D)(M+m).
\end{aligned}
\] Cancel \(M+m\) when it is positive. If both heights vanish the inequality \(M-m\le\sqrt2\,W+D\) holds directly. For the lowest and highest points of our column, take \(D=S\). The first active row has index \(\max\{0,\lceil m/S\rceil-1\}\) and the last has index \(\lfloor M/S\rfloor\), since a point on a grid line belongs to both closed rows \hyperref[tileeq:4.4]{(4.4)}. Thus the number of rows is at most \[
2+\lfloor(M-m)/S\rfloor\le 3+\lfloor\sqrt2\,W/S\rfloor.
\] This argument needs only positive integer \(S,W\).

To attain the bound we shall place two lattice points near the diagonal, one on each vertical side of a column. Put \(q=\lfloor\sqrt2\,W/S\rfloor\). Starting from \((m,n)=(1,1)\), iterate \((m,n)\mapsto(3m+4n,2m+3n)\). Then \(2n^2-m^2=1\), \(n\) grows without bound and \(m/n\to\sqrt2\). Choose inner radius \(r=mS\). In column \(n-1\) consider \[
P=(nS,nS),\qquad Q=((n-1)S,(n+q+1)S).
\] Both lie in the octant and \(r^2<|P|^2=r^2+S^2\le |Q|^2\). Moreover, \[
(r+W)^2-|Q|^2=2S(mW-nqS)+W^2-S^2(q^2+2q+3).
\] Since \(\sqrt2\,W\) is irrational and \(qS\) is an integer, \(qS<\sqrt2\,W\). Thus the right side is positive for all sufficiently large pairs. The two corners activate rows \(n-1\) and \(n+q+1\). \hyperref[tileres:2]{Lemma~2} supplies every intervening row, giving \(q+3\) active tiles.~\(\square\)

\par\nobreak{\footnotesize\itshape\noindent\phantomsection\label{tilecall:E.3}\hyperref[tilesec:E.3]{E.3\enspace Attaining the height bound, p.~\pageref*{tilesec:E.3}}\par}

\hyperref[tilesec:E.3]{Section~E.3} illustrates the two boundary contacts in this construction. We can also compare the bound with the actual grids of our computations.

At \(S=256\) and width \(15\,782\), no tower can have more than 90 tiles. At inner radius \(80\,000\,000\), three of the \(221\,015\) towers attain 90. Column \(220\,563\) runs from row \(221\,376\) to row \(221\,465\), inclusive. For the annulus of inner radius \(72\,739\,560\) and width \(32\,768\) the bound gives 184, and the tallest tower has 183 tiles. At inner radius \(855\,000\,001\) and width \(262\,144\) the corresponding numbers are \(1\,451\) and \(1\,450\).

With our report format and no overflow, there are at most \(192H\) right-face entries. Even if every report uses all 128 labels, there are at most \(128H\) live classes. A different bound follows from the observation that two distinct live classes cannot have primes within jumping distance of one another on the right of the current column.

\Needspace{5\baselineskip}
\phantomsection\label{tileres:16}
\textbf{Proposition 16 (size of the frontier).} The number of live classes and the number of right-face entries are each bounded in terms of the annulus width and the jump limit alone. Under \hyperref[tileeq:4.1]{(4.1)}, put \(C=\lfloor\sqrt K\rfloor\), \(d=\lfloor\sqrt{K/2}\rfloor\), \(L=\lfloor\sqrt2\,W\rfloor\) and \[
B=\left\lceil\frac{2C+1}{d+1}\right\rceil
  \left(1+\left\lfloor\frac{L+d}{d+1}\right\rfloor\right).
\] At any cut there are at most \(B\) live classes and \(3B\) right-face entries, counting repeated labels. If \(S>2C+d\) there are at most \(2B\) entries. Both counts are \(O(1+W/\sqrt K)\).

\emph{Proof.} Choose one prime of a right port for each live class. The chosen primes of two different classes must be farther apart than \(\sqrt K\). To see why, consider two right-port primes at distance at most \(\sqrt K\), possibly two copies of the same prime. All right strips in this column use the same interval of abscissae before clipping to \(R\). If the first ordinate lies in an active row's proper vertical interval, expanding the interval by \(C\) includes the second ordinate as well.

Otherwise, by \hyperref[tileres:2]{Lemma~2} the first ordinate lies strictly below or above the proper tower. Suppose it is below. Both ordinates are at least the bottom of the tower minus \(C\), since both primes were listed. Their difference is at most \(C\), so both lie at most \(C\) above the bottom. The lowest active row therefore sees both. The case above the tower is symmetric.

In this common row the two primes belong to the same right port. Any other row listing either prime is adjacent to the common row because \(2C<S\). A top/bottom match transfers that prime to the common row. Thus the two primes are already joined \emph{within this column}.

It is essential here that the connection lies in the part of the graph already processed. \hyperref[tileres:6]{Lemma~6} alone provides a connection somewhere in the grid. Such a connection might use a column we have yet to read.

Divide the \(2C+1\) possible abscissae in the strip into blocks of \(d+1\) consecutive integers, allowing a short last block. In each block take \(D=d\) in the proof of \hyperref[tileres:15]{Theorem~15}. The ordinates span at most \(L+d\). Divide these into blocks of \(d+1\) as well. We obtain at most \(B\) boxes. Each has squared diameter at most \(2d^2\le K\), so it accommodates at most one chosen prime.

Now choose one prime from \emph{each} right port. All representatives in one box from a single row must belong to the same port. The expanded intervals of rows three apart have a gap of \(2S-2C>d\). At most three rows contribute to one box. If \(S>2C+d\), even rows two apart have a gap greater than \(d\), leaving at most two.

Finally \(2C<3(d+1)\) bounds the first factor in \(B\) by three. The second is \(1+\lceil L/(d+1)\rceil\le1+\lceil2W/\sqrt K\rceil\), since \(d+1>\sqrt{K/2}\).~\(\square\)

\par\nobreak{\footnotesize\itshape\noindent\phantomsection\label{tilecall:E.4}\hyperref[tilesec:E.4]{E.4\enspace Counting live classes, p.~\pageref*{tilesec:E.4}}\par}

\hyperref[tilesec:E.4]{Section~E.4} sharpens the count of classes at the jump limits used in the large scans. At fixed width, tile side and jump limit, increasing the radius gives us more columns without increasing the bound on the connectivity information passed from one column to the next. The grid table grows, coordinates need more bits and reconstructing a path has its own cost.

There remains a separate question. How much of the partition itself must we transmit if we want only the crossing answer? \hyperref[tilesec:E.5]{Section~E.5} gives the minimum for a prescribed set of contacts when any further undirected connections are allowed. The geometry of a particular annulus may admit far fewer possibilities.

\par\nobreak{\footnotesize\itshape\noindent\phantomsection\label{tilecall:E.5}\hyperref[tilesec:E.5]{E.5\enspace The minimum message, p.~\pageref*{tilesec:E.5}}\par}

\Needspace{30\baselineskip}
\subsection{4.9. The analytical proof and its formalisation in Lean}\label{tilesec:4.9}

\hyperref[tileres:14]{Theorem~14} identifies the final bit of the scan with the existence of a crossing in the full annulus. The corresponding statement in Lean is \mbox{\texttt{Annulus.exact\_verdict}} in \mbox{\texttt{formal/TileOp/Theorem.lean}} (\hyperref[tilesec:F.1]{§F.1}). The guide \mbox{\texttt{formal/Read.lean}} groups the statements by question. It begins with the annulus, the crossing predicate and the data required of a family of reports. The construction \mbox{\texttt{ideal}} supplies such a family directly from the prime sets. The equivalence holds for \emph{any} valid family. The theorem \mbox{\texttt{barrier}} gives the strict bound \hyperref[tileeq:4.11]{(4.11)} from a complete negative.

In \hyperref[tileres:13]{Lemma~13} we stopped a walk at its first visit to the outer collar and looked backwards. In \mbox{\texttt{Barrier.lean}} we assume there is no crossing and proceed forwards by induction. After each jump the endpoint stays strictly below the outer collar. Either it lies inside the smaller circle or we have an annular path to it from the inner collar. Each fresh entry starts such a path again.

When applying the result to a particular calculation, we distinguish three kinds of evidence.

{\def\LTcaptype{none} 
\Needspace{14\baselineskip}
\begin{longtable}[]{@{}
  >{\raggedright\arraybackslash}p{(\linewidth - 2\tabcolsep) * \real{0.5758}}
  >{\raggedright\arraybackslash}p{(\linewidth - 2\tabcolsep) * \real{0.4242}}@{}}
\toprule\noalign{}
\begin{minipage}[b]{\linewidth}\raggedright
Evidence supplied
\end{minipage} & \begin{minipage}[b]{\linewidth}\raggedright
What follows
\end{minipage} \\
\midrule\noalign{}
\endhead
\bottomrule\noalign{}
\endlastfoot
Valid reports for a prefix of whole columns. Scanning them in order gives a positive verdict. & A crossing already exists on the processed side of the cut in \hyperref[tileres:11]{Corollary~11}. \\\addlinespace[4pt]
Valid reports for every column. The complete ordered scan gives a negative verdict. & Every point reachable from zero has radius strictly less than \(R_{\mathrm{out}}-\sqrt K\). \\\addlinespace[4pt]
A path of primes in the annulus between the two collars, with all jumps checked. & A crossing exists, even if every report has been discarded. \\
\end{longtable}
}

The first two lines use the hypotheses of \hyperref[tilesec:4.2]{§4.2}. A mathematical report specifies the local partitions and their ordering. For the 256-byte representation, \mbox{\texttt{word\_complete}} proves the crossing equivalence for the decoded packets constructed in the model, with the machine-word collar tests. It requires supported coordinates, \(K\le40\), \(K\le R_{\mathrm{in}}^2\), success of the preceding tile operations and room in every report for all retained groups and ports. The limits are 128 groups and 192 port positions in total across the four faces.

For a recorded answer, \mbox{\texttt{reported\_of\_packets}} gives one way to establish that the bit agrees with the mathematical scan. Besides \(K\le R_{\mathrm{in}}^2\) it requires three facts about the execution. At \emph{each tile address} in the processed columns the received packet must equal the packet constructed for that tile in the model. Its status must indicate success. The recorded bit must agree with the ordered scan of the decoded packets.

For the path certificate in the third row, the coordinates suffice. For the large negative results the distinction is particularly important. Lean proves what follows from a negative scan. Establishing that a particular GPU run performed that scan is a separate problem (\hyperref[tilesec:5]{§5}).

For the two small annuli of \hyperref[tilefig:72]{Figure~25} we can check both verdicts in Lean (\hyperref[tilesec:F.2]{§F.2}).

\par\nobreak{\footnotesize\itshape\noindent\phantomsection\label{tilecall:F.1}\hyperref[tilesec:F.1]{F.1\enspace From the lattice to the frontier, p.~\pageref*{tilesec:F.1}}\par}

\par\nobreak{\footnotesize\itshape\noindent\phantomsection\label{tilecall:F.2}\hyperref[tilesec:F.2]{F.2\enspace Two complete calculations, p.~\pageref*{tilesec:F.2}}\par}

\Needspace{31\baselineskip}
\subsection{4.10. Connectivity in general implicit graphs}\label{tilesec:4.10}

How much of the argument can we use if we take away the Gaussian primes? In \hyperref[tileres:6]{Lemma~6} we had to follow a path from one halo to the next. Each time we changed jobs we had to recognise the same vertex in two different calculations.

Suppose one job sees the edge \(av\) and another sees \(vb\). We want to get from \(a\) to \(b\). If the two jobs have no way of telling us that they share \(v\), we can see both edges and still lose the path. At a corner of our grid a third job can supply the missing connection (\hyperref[tileres:4]{Lemma~4}).

Must we give every shared vertex a name known to all the jobs which see it? It suffices for \emph{neighbours} to agree, and they can agree on whole sets of vertices at once.

\Needspace{5\baselineskip}
\phantomsection\label{tileres:17}
\textbf{Lemma 17 (joining independent pieces).} Let \(G\) be a finite undirected graph and \(A,B\) two sets of its vertices. Cover \(G\) by finitely many subgraphs \(G_i\), covering every vertex and every edge. For each pair of pieces choose a common subgraph \(F_{ij}=F_{ji}\) of their intersection, possibly empty. Call it their interface. We require the following of each vertex \(v\).

Among the pieces containing \(v\), join \(i\) to \(j\) when \(v\) belongs to \(F_{ij}\). \emph{The resulting graph must be connected.}

The components of \(F_{ij}\) are its ports. Both jobs list them in the same order. Each job groups all its ports by connectivity in its own piece and marks each group according as its component meets \(A\), \(B\), both or neither. It reports success separately if a component with no port meets both sets.

Take the reports at their proper addresses. Unite the groups at matching positions on each interface, keeping all marks. \textbf{There is a path from \(A\) to \(B\) in \(G\) if and only if some job reports success or a resulting group carries both marks.}

\emph{Proof.} Assign each edge of a path to a piece containing it. At a change of piece at \(v\), the condition gives a chain of interfaces all carrying \(v\). In each intervening piece the incoming and outgoing ports belong to the same group, since both contain \(v\). The portions of the path within pieces connect successive transfers and supply the two marks at the ends. A path lying in one piece, even one of length zero, gives either both marks on a group or a separate success.

Conversely, matching ports have a vertex in common. Choose one at each transfer. Within each group we can walk between the chosen vertices and, at either end, to a vertex supplying the mark. A separate success already gives the required path.~\(\square\)

For our annulus the pieces are the halo graphs. We use their common strips on shared faces and leave the other interfaces empty. \hyperref[tileres:5]{Lemma~5} gives coverage and \hyperref[tileres:4]{Lemma~4} supplies the chain at a corner. Ports on exposed faces may be left unmatched. Under \hyperref[tileeq:4.1]{(4.1)}, \hyperref[tileres:8]{Lemma~8} excludes a crossing in a component touching no strip.

For any such cover we could use all the common vertices and no edges in each interface. Each port would then be a single vertex. If we give each shared vertex the same name wherever it occurs, we recover the version proved by \mbox{\texttt{Cover.correct}} in \mbox{\texttt{formal/contacts/Contacts.lean}}. The proof above for ordered groups of vertices is on paper.

\hyperref[tileres:17]{Lemma~17} tells us when we can join the reports. How small we can make them and how few we need to keep at once depend on the choice of pieces, their interfaces and the order in which we process them (\hyperref[tilesec:7.6]{§7.6}).

\clearpage
\markright{5. From the proof to a checked computation}
\section{5. From the proof to a checked computation}\label{tilesec:5}

In \hyperref[tilesec:3]{§3} we described the algorithm. In \hyperref[tilesec:4]{§4} we proved it correct. To claim an upper bound from a particular run of the program we must now show that the run satisfied the hypotheses of the proof.

Take just one of these requirements. Each report must reach the host at the address of the tile that produced it. How much can go wrong if we get two addresses mixed up?

At \(K=4\), \(S=5\) and radii 55 and 70 there is a crossing. Interchange the reports of tiles \((5,10)\) and \((5,11)\). \textbf{Every report is genuine. Every face count agrees. The program now tells us that no crossing exists.} \hyperref[tilesec:B.1.2]{Section~B.1.2} gives the calculation and a second pair of tiles for which the mistake creates a crossing.

We shall examine what a run must establish and how much of it we can check independently. One walk can settle a positive answer. A negative answer has to account for every possible start and every route from it.

\Needspace{7\baselineskip}
\subsection{5.1. The choice of annulus}\label{tilesec:5.1}

Hold the inner circle fixed and suppose the width \(W\) exceeds \(2\sqrt K\). A crossing of a wider annulus starts below \(R_{\mathrm{out}}-\sqrt K\), where \(R_{\mathrm{out}}\) is the old outer radius. Stop at the first landing at or beyond this threshold. The jump began below it, so it ends inside the old circle. Thus once a width fails, all greater widths fail too. Move both circles and a crossing may reappear. We may now start at any prime in the new inner collar, even one we cannot reach from zero.

\par\nobreak{\footnotesize\itshape\noindent\phantomsection\label{tilecall:C.1}\hyperref[tilesec:C.1]{C.1\enspace Varying the radii, p.~\pageref*{tilesec:C.1}}\par}

\Needspace{7\baselineskip}
\subsection{5.2. Conditions for a valid scan}\label{tilesec:5.2}

In the large GPU scans we use squares of side \(S=256\) and zero grid offset. To separate opposite face strips and to allow us to omit groups without ports we require, respectively, \[
2\lfloor\sqrt K\rfloor<S,\qquad
W=R_{\mathrm{out}}-R_{\mathrm{in}}>S\sqrt2+2\sqrt K.
\] We check arithmetic ranges and reject a run if any tile exceeds its allowance for candidates, primes, groups or ports. An overflow can set the program's crossing bit even in the absence of a crossing.

In December we corrected two concurrent operations in the CUDA code. One thread could read an entry in the union--find array while another was changing it. The same conflict could occur when updating the marks of two different groups stored in one word. We now use atomic operations for the concurrent parent accesses and for combining the marks (\hyperref[tilesec:A.2]{§§A.2} and \hyperref[tilesec:A.4]{A.4}). We repeated the comparison on the same machine with the same sample selection (\hyperref[tilesec:D.3]{§D.3}).

Our standard runs check for starts and finishes which fail a simple test on the lattice (\hyperref[tilesec:E.2]{§E.2}). For instance a jump from strictly inside a circle of integer radius \(r\) can land no farther out than \(\sqrt{r^2-1}+\sqrt K\). If we find an inner-collar prime beyond this distance we reject the choice of radii. This precaution in choosing the annulus is separate from the proof, which allows every prime in the collars (\hyperref[tilesec:4.7]{§4.7}).

\par\nobreak{\footnotesize\itshape\noindent\phantomsection\label{tilecall:C.2}\hyperref[tilesec:C.2]{C.2\enspace Arithmetic and storage checks, p.~\pageref*{tilesec:C.2}}\par}

\Needspace{7\baselineskip}
\subsection{5.3. Checking a walk or a count}\label{tilesec:5.3}

To verify a reported crossing (\mbox{\texttt{SPANNING}}) we ask for a path. From a record of the joins we can identify the tiles concerned and regenerate their primes on the CPU (\hyperref[tilesec:B.2.4]{§B.2.4}). An independent checker verifies that every point is a Gaussian prime in the annular octant, that the path starts in \(I_R\) and ends in \(O_R\), and that every jump has squared length in \((0,K]\). The first prime need not be reachable from zero. For some early searches we have only the detector's report.

\par\nobreak{\footnotesize\itshape\noindent\phantomsection\label{tilecall:C.3}\hyperref[tilesec:C.3]{C.3\enspace Two complete path certificates, p.~\pageref*{tilesec:C.3}}\par}

\textbf{Checking a count.} A walk to the farthest prime leaves open how many others we can reach. Each prime must be counted by exactly one tile. We account also for groups retired from the frontier and check the final count and maximum against a separate search (\hyperref[tilesec:6.2]{§6.2}).

\Needspace{7\baselineskip}
\subsection{5.4. Evidence for a negative answer}\label{tilesec:5.4}

One lost connection could change the answer (\hyperref[tilesec:1.5]{§1.5}). Suppose the geometry and capacity checks pass, each active tile's report is valid and in its proper place, and the host correctly combines all the columns in order. If this scan finds no crossing (\mbox{\texttt{MOAT}}), \hyperref[tileres:14]{Theorem~14} puts every point reachable from zero strictly inside the circle of radius \(R_{\mathrm{out}}-\sqrt K\).

For each run in \hyperref[tiletab:6.2]{Table~6.2} we independently reconstructed 512 selected reports on the CPU. For each report we compared the four face counts, which ordered ports share a group, the corresponding collar marks and the status. For the upper bound at \(K=40\) the complete scan used \(2\,689\,814\,835\) reports. Agreement on 512 tiles leaves open the possibility of a missing jump on the next one.

For the two principal upper bounds and the wider calibration band we made a second calculation over the \emph{whole annular octant} on the CPU. This time we even let the walker land on some composites. We kept every prime, every permitted jump and every start in the inner collar. In the enlarged graph we may have created a crossing. We cannot have destroyed one.

\hyperref[tilesec:D.4]{Section~D.4} compares the greatest squared radius reached in each enlarged graph with the threshold for the outer collar. Each calculation, correctly executed, suffices for the bound.

\par\nobreak{\footnotesize\itshape\noindent\phantomsection\label{tilecall:C.4}\hyperref[tilesec:C.4]{C.4\enspace What the independent checks cover, p.~\pageref*{tilesec:C.4}}\par}

\Needspace{7\baselineskip}
\subsection{5.5. Measuring the work}\label{tilesec:5.5}

We could start the clock when we chose the first pair of circles or when we chose the last. The difference can be several days of unsuccessful attempts. We time the scan at the stated radii.

\textbf{Engine time} includes prime generation, computation and transfer of the reports, the host joins and any requested samples and paths. It excludes compilation and independent checks.

\textbf{Stopping at a crossing.} If the host stops at the second column of a batch, the GPU may already have computed the entire batch. The numbers of jobs scheduled, executed and used can all differ. We quote rates for complete scans, with early exit disabled.

\textbf{Counting primes.} Generating the same prime twice costs us time. It still counts once in the annular octant, both for primes per second and for bits per prime.

\par\nobreak{\footnotesize\itshape\noindent\phantomsection\label{tilecall:C.5}\hyperref[tilesec:C.5]{C.5\enspace Counts and timing intervals, p.~\pageref*{tilesec:C.5}}\par}

\clearpage
\markright{6. Results and performance}
\section{6. Results and performance}\label{tilesec:6}

Where should we look for a moat? If we can cross an annulus, the natural thing to do is to try another farther out. But suppose we have already gone past the moat?

In our search of May 2026 we tried, among others, four annuli of width \(262\,144\) with jumps of at most \(\sqrt{40}\). Here are the detector readings in order of increasing radius.

\[
\begin{array}{lrrrr}
\text{Inner radius}&850\,000\,000&855\,000\,001&860\,000\,000&870\,000\,000\\
\text{Crossing reported}&\text{Yes}&\text{No}&\text{Yes}&\text{No}
\end{array}
\]

We have no checked walk for either positive. The May code predates the December repairs to concurrent updates of parent pointers and collar marks (\hyperref[tilesec:5.2]{§5.2}). But suppose the detector was right.

\textbf{How could we cross the third annulus if we could not even get to it?}

We let the impala start at any prime in the inner collar of the third annulus. To get to any of them from zero it would first have to cross the second.

\begin{center}
\small
\setlength{\tabcolsep}{4pt}
\renewcommand{\arraystretch}{1.03}
\begin{tabular}{@{}>{\raggedright\arraybackslash}p{.207\linewidth}r>{\raggedright\arraybackslash}p{.55\linewidth}l@{}}
\toprule
\textbf{Calculation} & $K$ & \textbf{Results} & \textbf{Details}\\
\midrule
Original annular bounds & $36$ & $|z|<72\,772\,322$ for $z\in C_{36}(0)$. & \hyperref[tilesec:6.1.1]{§6.1.1}\\
& $40$ & $|z|<855\,262\,145-\sqrt{40}$ for $z\in C_{40}(0)$. The December scan took 8.62 hours on an RTX 4090 and its host. & \hyperref[tilesec:6.1.3]{§6.1.3}\\
\addlinespace
Inner radius $855\,000\,001$ & $40$ & Last crossing at width $208\,012$. None at $208\,013$. & \hyperref[tilesec:6.1.3]{§6.1.3}\\
\addlinespace
\midrule
Tsuchimura’s censuses & $26,32$ & Both farthest primes and both octant counts recovered. At $K=32$ the scan took 9.4 minutes on an RTX 4090 and its host. The endpoint was known. & \hyperref[tilesec:6.2.1]{§6.2.1}\\
\addlinespace
Tinsman’s certificates & & All six enclosing curves and $597\,684\,165$ jumps checked at $K=20,26,32,34,36,40$. & \hyperref[tilesec:6.2.2]{§6.2.2}\\
\addlinespace
Our own walks & $26,32$ & Walks to both census endpoints. & \hyperref[tilesec:6.2.2]{§6.2.2}\\
& $34,36$ & Our own walks and matching CPU upper bounds give both exact endpoints. & \hyperref[tilesec:6.2.2]{§6.2.2}\\
\midrule
A disk in two pieces & $34$ & A one-way join finds the farthest prime but misses $667\,933\,670$ of $6\,712\,781\,530\,440$ primes. Two sweeps of about $5\frac14$ hours each. Local join after decompression in 6.47 seconds. & \hyperref[tilesec:6.3]{§6.3}\\
\addlinespace
Report size & $32$ & $0.704$ bits per distinct prime for a crossing, $4.971$ for a census. & \hyperref[tilesec:6.4.1]{§6.4.1}\\
& $40$ & At least $1.0108$ bits per prime. $688.6$ GB of reports. Host memory below $449$ MiB at every sample. & \hyperref[tilesec:6.4.1]{§6.4.1}\\
\addlinespace
RTX 4090 and host & $32$ & Median engine time rose $10.3\%$ with the census. & \hyperref[tilesec:6.4.2]{§6.4.2}\\
& $36$ & With a walk, a median increase of $27.1\%$ within pairs. & \hyperref[tilesec:6.4.2]{§6.4.2}\\
\midrule
Inner radius $80\,000\,000$ & $36$ & Starts and components in one octant at $15\,778$ widths. One new prime joins two components at $6\,163$. & \hyperref[tilesec:6.5]{§6.5}\\
& & At $15\,637$ we lose 152 starts. Compulsory jumps rise from zero to 792, reaching 811 at the last crossing. & \hyperref[tilesec:6.5]{§6.5}\\
\addlinespace
An island & $36$ & $215\,967\,229$ primes in the full component, including its reflection. None reachable from zero. & \hyperref[tilesec:6.6]{§6.6}\\
\bottomrule
\end{tabular}
\end{center}

\Needspace{7\baselineskip}
\subsection{6.1. Hunting for a moat}\label{tilesec:6.1}

As the primes thinned out, would long walks become scarce everywhere at about the same radius? Or had we simply come to the first bad stretch for the component of zero? On the other side we might still walk a very long way, provided we could get to the first prime.

And what did we imagine a large component looked like? A tree? A tangle of paths branching off and joining up again? One long snake?

We had some reason to suspect our program. At \(K=34\) Tsuchimura had put every prime reachable from zero strictly inside the circle of radius \(24\,289\,452\). We took that very circle as our inner boundary. The detector reported a crossing. We doubled the width and got the same answer. We went on doubling, from 512 all the way to \(131\,072\). \href{https://github.com/buildoak/gaussian-moat-cuda/blob/6c174b777d8b642745c9a7737d893031ad2b3f0c/reference/archive/campaign-ledgers/k34-deeper-static-annulus-2026-05-04.md\#L29-L46}{All nine answers} were positive.

At \(K=36\), on the other hand, the answer changed as we moved the outer circle just eight units beyond Tsuchimura's bound. It took us rather longer to appreciate how little this apparent agreement told us about the component of zero (\hyperref[tilesec:6.5.1]{§6.5.1}).

A crossing may turn up in the first few seconds. To exclude one we have to read to the end. The longer a scan has run without finding a crossing, the more tempting it becomes to let it finish.

Finding where to put the circles took many trials. On 7 and 8 May 2026 alone we made 139 complete scans at \(K=36\). The program reported a crossing 123 times. We published the results of our \href{https://github.com/buildoak/gaussian-moat-cuda/blob/6c174b777d8b642745c9a7737d893031ad2b3f0c/reference/archive/campaign-ledgers/k36-lowest-moat-refinement-20260508.md\#L67-L95}{six-unit search} and the \href{https://github.com/buildoak/gaussian-moat-cuda/blob/6c174b777d8b642745c9a7737d893031ad2b3f0c/reference/archive/campaign-ledgers/k40-w524288-fine-and-855000001-audit-20260516.md\#L228-L250}{search at \(\sqrt{40}\)} on GitHub that month.

\Needspace{7\baselineskip}
\subsubsection{6.1.1. The search at K = 36}\label{tilesec:6.1.1}

If we start as far out as eighty million, we can hardly improve on Tsuchimura's bound. We therefore fixed the width at \(32\,768\) and moved both circles.

We have lost a useful property. With the inner circle fixed we can always shorten a crossing of a wider annulus. We simply stop on first reaching the nearer outer collar. Move both circles and we may lose the very prime at which the walk began. We may cross two annuli and fail to cross one between them (\hyperref[tilesec:C.1]{§C.1}).

\noindent\begin{minipage}{\linewidth}
\phantomsection\label{tiletab:6.1}
\begin{center}
\small
\setlength{\tabcolsep}{6pt}
\renewcommand{\arraystretch}{1.16}
\begin{tabular}{@{}l r r c r@{}}
\hline
Date & Scan & Inner radius & Crossing reported & Engine seconds\\
\hline
7 May & 47 & $73\,000\,000$ & Yes & $318.858$\\
 & 48 & $72\,875\,000$ & No & $318.559$\\
 & 49 & $72\,625\,000$ & Yes & $317.065$\\
\hline
8 May & 30 & $72\,739\,432$ & Yes & $318.364$\\
 & 31 & $72\,739\,560$ & No & $318.397$\\
 & 32 & $72\,739\,496$ & Yes & $318.455$\\
\hline
\end{tabular}
\end{center}

\vspace{-5pt}{\small\textcolor{sea}{\textbf{Table 6.1.}} Two sequences of three consecutive scans in the May search, in order of execution. Each used \(K=36\), \(W=32\,768\) and an RTX 4090. A positive entry here records the detector's answer. The search log supplies no coordinate path for these entries.\par}\vspace{5pt}
\end{minipage}\par

This is the pattern the detector reported in the first three rows of \hyperref[tiletab:6.1]{Table~6.1}. On 8 May we repeated these tests in reverse order. Approaching from below, we reduced the step from \(8\,192\) to \(1\,024\), then to \(128\) and finally to \(64\).

\begin{figure}
\centering
\includegraphics[width=1\linewidth,height=\textheight,keepaspectratio]{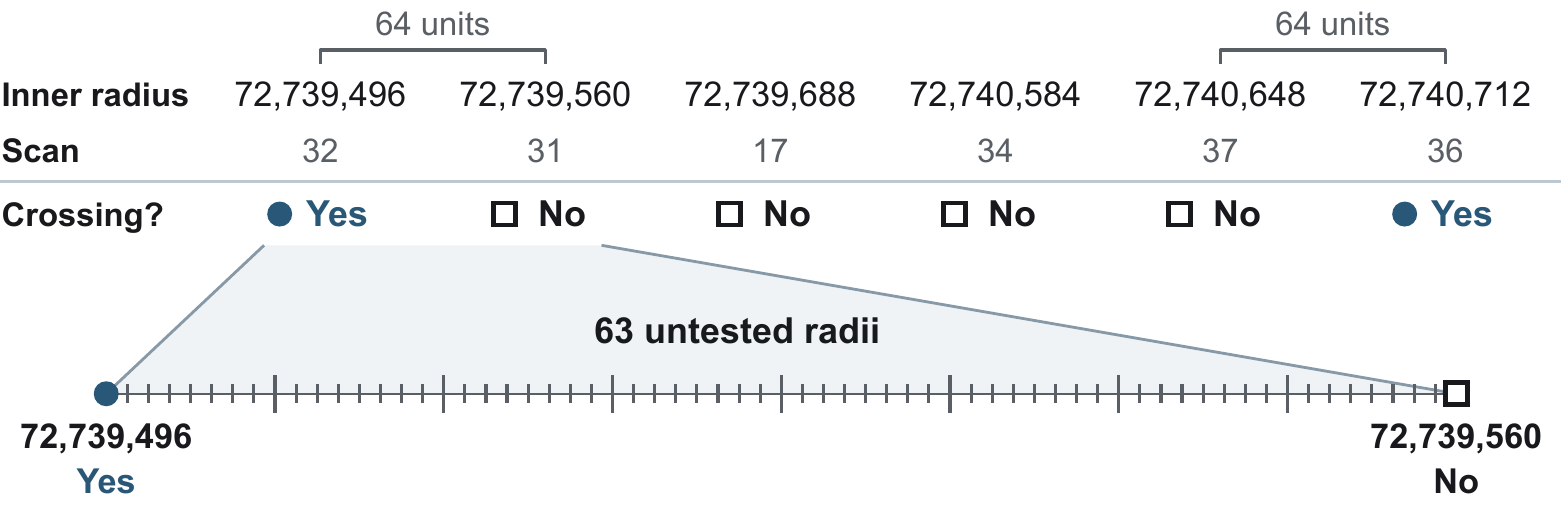}
\caption{Six scans on 8 May 2026 in order of increasing inner radius. Both circles move together, keeping the width at \(32\,768\). The first two answers differ. Below, each small tick marks one of the 63 intervening radii we did not test.}
\label{tilefig:26}
\end{figure}

Scan 31 gave the smallest inner radius with a negative in the two logs. Moving back \(64\) units in scan 32 gave a positive, leaving 63 integer positions untested (\hyperref[tilefig:26]{Figure~31}).

\textbf{The upper bound.} In the December repetition of scan 31 on the RTX 4090 we combined all \(28\,855\,587\) reports in \(201\,008\) columns. No component met both collars. Here \(C=6\), \(2C<256\) and \(32\,768>256\sqrt2+12\). Consider the first time a walk from zero reaches the outer collar. From its last entry into the annulus up to that point we should have a crossing. Subject to the conditions of \hyperref[tilesec:5.4]{§5.4}, our negative answer rules this out (\hyperref[tileres:14]{Theorem~14}). For the component of zero we obtain \[
\boxed{\quad C_{36}(0)\subset
\{z\in\mathbb Z[i]:|z|<72\,772\,322\}.\quad}
\] The inequality is strict. We subtract six from \(72\,772\,328\) because reaching the \emph{beginning} of the outer collar would already contradict the negative. This brings the upper bound \(7\,243\,460\) units inside Tsuchimura's.

\textbf{The cost of the search.} The 60 scans on 7 May and 79 on 8 May covered 134 distinct annuli. Apart from the first two calibration scans, all used width \(32\,768\). We processed \(3\,857\,673\,176\) reports in \(42\,482.809\) engine seconds. Including the intervals between scans, the searches took 12 hours 51 minutes 8 seconds. The log records scan 31 after 2 hours 51 minutes 7 seconds on the second day. We made 48 more scans that day.

\textbf{Between scans 32 and 31.} We can fill the gap without 63 further scans. One walk of \(36\,954\) jumps, shortened at either end as required, gives crossings at 48 of the missing positions. Each of the remaining 15 annuli contains the same narrower band. The independent CPU calculation of \hyperref[tilesec:D.4]{§D.4} excludes a crossing of that band. Thus, subject to this calculation, the answer changes as the inner radius goes from \(72\,739\,544\) to \(72\,739\,545\) (\hyperref[tilesec:D.4]{§D.4}). At the first position we have a walk of \(36\,912\) jumps. At the second there is no crossing. Farther out, at \(73\,339\,843\), a checked walk of \(30\,339\) jumps crosses at the very same width (\hyperref[tilesec:C.3]{§C.3}).

This settles our first question. We may cross an annulus, fail to cross the next and cross another farther out. No walk from zero can reach that last annulus. We have found a barrier without having to find the first one.

\Needspace{7\baselineskip}
\subsubsection{6.1.2. The search at K = 40}\label{tilesec:6.1.2}

From six to \(\sqrt{40}\) is an increase of rather less than a third of a unit. On 4 May we tried the same width of \(32\,768\), this time at an inner radius of \textbf{eight hundred million}. The detector reported a crossing in 4.27 seconds. At \(860\) million it took 4.42 seconds.

At \href{https://github.com/buildoak/gaussian-moat-cuda/blob/50792fc3b787fbccdb4620ac77d7bad83f8a3432/reference/k38-k40-campaign-status-2026-05-04.md\#L167-L181}{a thousand million} we waited. An hour and seventeen minutes later the host had read all \(396\,611\,825\) reports. The detector gave a negative.

We had a place to start. At width \(32\,768\) the detector still gave a negative at \(979\,500\,000\). At width \(49\,152\) we got one at \(940\,625\,000\). A wider annulus costs more to search. It pays if we can bring the inner circle in by more than the width we add.

On 11 May we tried \(262\,144\). At \(850\) million the \href{https://github.com/buildoak/gaussian-moat-cuda/blob/6c174b777d8b642745c9a7737d893031ad2b3f0c/reference/archive/campaign-ledgers/k40-current-gate-campaign-20260509.md\#L232-L264}{detector reported a crossing}. At \(860\) million we stopped after 45 minutes without an answer. On the next attempt the detector reported a crossing after seven hours and sixteen minutes, with over \(89\%\) of the reports already read. At \(870\) million it read the entire grid without reporting one.

At \(855\,000\,000\) the \href{https://github.com/buildoak/gaussian-moat-cuda/blob/6c174b777d8b642745c9a7737d893031ad2b3f0c/reference/archive/campaign-ledgers/k40-wide-probes-20260515.md\#L240-L265}{15 May scan} timed out after eight hours. A prime in the narrow interval of \hyperref[tilesec:5.2]{§5.2} would have disqualified even a completed run. Moving both circles out by one unit left no prime in either boundary interval. On 16 May we \href{https://github.com/buildoak/gaussian-moat-cuda/blob/55a100be507a7c77b6ee119bfd12404c6d43f31e/reference/k40-w524288-fine-and-855000001-audit-20260516.md\#L228-L250}{completed the scan} in 9.15 hours. The detector gave a negative. Since the application required square \(K\) for its boundary check, we overrode this check and made it separately. In December the application itself checked both intervals by integer arithmetic (\hyperref[tilesec:C.4]{§C.4}).

We now had the four answers at the beginning of this section. A search by bisection in the \emph{position} of the annulus could have missed the negative at \(855\,000\,001\) altogether. On 18 May we were still trying to do better. Even at width \(720\,896\) the detector reported a crossing at \(840\) million after nearly twenty hours (\hyperref[tilesec:D.2]{§D.2}).

\Needspace{7\baselineskip}
\subsubsection{6.1.3. Repeating the scans and checking the bounds}\label{tilesec:6.1.3}

Here are four of the scans we repeated in December after the CUDA repairs. Only the second of the four annuli at the beginning of \hyperref[tilesec:6]{§6} occurs in \hyperref[tiletab:6.2]{Table~6.2}.\footnote{\label{tilefn:06-results-performance-results-data} The archive in \mbox{\texttt{paper/evidence/tested-source}} reconstructs the exact program sources for \hyperref[tiletab:6.2]{Table~6.2} and the earlier RTX 4090 measurements in \hyperref[tilesec:6.4.2]{§6.4.2}. Under \mbox{\texttt{paper/evidence}}, \mbox{\texttt{search-cost}} contains the May search records and \mbox{\texttt{release/measurements}} these December scans, with executable and file digests. The October selection of 38 legacy profiles is in \mbox{\texttt{runs.csv}}. See \mbox{\texttt{reports}} for the port counts, \mbox{\texttt{k32-coverage}} and \mbox{\texttt{source32}} for the census, and \mbox{\texttt{verification/direct-annulus}} and \mbox{\texttt{verification/whole32}} for the separate CPU calculations.}

\noindent\begin{minipage}{\linewidth}
\phantomsection\label{tiletab:6.2}
\begin{center}
\small
\setlength{\tabcolsep}{4pt}
\renewcommand{\arraystretch}{1.2}
\begin{tabular}{@{}r r r r l r r@{}}
\hline
$K$ & $R_{\mathrm{in}}$ & $R_{\mathrm{out}}$ & $W$ & Crossing & Tiles & Seconds\\
\hline
36 & $80\,000\,000$ & $80\,015\,782$ & $15\,782$ & Yes [P] & $15\,444\,897$ & $205.276$\\
36 & $80\,000\,000$ & $80\,015\,790$ & $15\,790$ & No [S] & $15\,452\,696$ & $172.093$\\
36 & $72\,739\,560$ & $72\,772\,328$ & $32\,768$ & No [S] & $28\,855\,587$ & $319.006$\\
40 & $855\,000\,001$ & $855\,262\,145$ & $262\,144$ & No [S] & $2\,689\,814\,835$ & $31\,018.998$\\
\hline
\end{tabular}
\end{center}

\vspace{-5pt}{\small\textcolor{sea}{\textbf{Table 6.2.}} December scans on an RTX 4090, revision \mbox{\texttt{9380e08b}}. Each covered the full octant with early exit disabled. The width is \(W=R_{\mathrm{out}}-R_{\mathrm{in}}\). {[}S{]} indicates a complete negative with 512 independently checked tile reports. {[}P{]} has the same sample audit and a checked path. Engine times include producing the samples and the path where requested. They exclude the search for the radii and the independent checks.\par}\vspace{5pt}
\end{minipage}\par

All four answers agreed with those of May. The host used every scheduled report, no overflow was recorded and the integer boundary check passed without an override.

\textbf{The upper bound.} In December the host consumed all \(2\,689\,814\,835\) reports in \(2\,362\,351\) columns, again without finding a crossing. The width \(262\,144\) exceeds the diagonal of a tile by more than two jumps. Any walk from zero reaching the inner edge of the outer collar would supply a crossing. Under the conditions of \hyperref[tilesec:5.4]{§5.4}, \hyperref[tileres:14]{Theorem~14} therefore allows us to subtract one jump length from the outer radius. Thus \[
\boxed{\quad |z|<855\,262\,145-\sqrt{40}\qquad (z\in C_{40}(0)).\quad}
\] Tinsman's search from \(1+i\) places the farthest reachable prime at approximately \(834\,831\,720\) (\hyperref[tilesec:2.6]{§2.6}).

\Needspace{10\baselineskip}
\textbf{The size of the calculation.} The grid had about 93 times as many tiles as in the six-unit bound. Multiplying the area of the annular octant by the estimated density \(2/(\pi\log R)\) at the mean radius \(R=855\,131\,073\) (\hyperref[tilesec:1.4]{§1.4}) gives \[
 \frac{R_{\mathrm{out}}^2-R_{\mathrm{in}}^2}{4\log R}
 \simeq 5.45\times10^{12}
\] distinct Gaussian primes. The scan in \hyperref[tiletab:6.2]{Table~6.2} took \textbf{8.62 hours} on one RTX 4090 and its host CPU. Compared with May, the engine time fell by \(1\,913\) seconds and the time spent joining reports by \(1\,689\) seconds, to the nearest second. Both the program and the host had changed (\hyperref[tilesec:D.1]{§D.1}). In the comparison on one machine all three \(K=36\) scans took longer after the CUDA corrections (\hyperref[tilesec:D.3]{§D.3}).

Repeating all three \(K=36\) scans of \hyperref[tiletab:6.2]{Table~6.2} on an A100 gave the same answers as on the RTX 4090. Even the three sample files and the path agreed byte for byte. Both machines, however, used the same algorithm.

For an independent check we gave a CPU program just the two radii and jump limit for each negative in \hyperref[tiletab:6.2]{Table~6.2}. It joins individual sites across the whole octant. Here \textbf{we can let some composites through}. Every crossing on primes would still be a crossing in the larger graph.

On the axis we take ordinary primes congruent to 3 modulo 4. Off the axis we discard even norms and multiples of primes up to \(4\,096\). All prime norms here are larger. We keep the survivors \(n\) satisfying \(2^{n-1}\equiv1\pmod n\). By Fermat's little theorem every prime survives.

The CPU found no crossing in any of the three annuli. At \(K=40\) it retained \(5\,449\,751\,079\,571\) sites, an upper bound on the number of primes in the annular octant. These independent checks still depend on correct execution.

At \(K=40\) the greatest radius reached in this enlarged graph lets us bring the outer circle in from \(855\,262\,145\) to \(855\,208\,014\) and still exclude a crossing. This sharpens the upper bound to \(|z|<855\,208\,014-\sqrt{40}\). Move the outer circle in by one more unit and a walk of \(307\,611\) jumps gets across. \hyperref[tilesec:D.4]{Appendix~D.4} gives the walks, their Lean checks and the deductions from the recorded maxima.

At this inner radius we can therefore cross at width \(208\,012\), and cannot at \(208\,013\), subject to the computed maximum. Locating this change of answer is a different experiment from timing the scan at width \(262\,144\).

\Needspace{7\baselineskip}
\subsection{6.2. Recovering known endpoints and component sizes}\label{tilesec:6.2}

Once we have ruled out escape from a disk, a search inside it tells us how far we can get from zero and how many primes we can reach. At \(K=26\) and \(32\) we can compare both answers with those of \href{https://www.keisu.t.u-tokyo.ac.jp/data/2004/METR04-13.pdf\#page=10}{Tsuchimura (§4)} and \href{https://doi.org/10.20944/preprints202612.0779.v1}{Tinsman (§4)}.

\Needspace{7\baselineskip}
\subsubsection{6.2.1. Counting from zero}\label{tilesec:6.2.1}

Take \(K=32\). We used Tsuchimura's endpoint to choose \(2\,823\,061\), the first integer radius more than one jump beyond it. With the inner circle at 101 the complete scan found no crossing. A walk escaping from the disk would have to supply one.

Can we reach every prime we allowed ourselves to start from? In our octant \(0\le a\le b\) a direct search from zero reaches all 634 primes strictly inside the inner circle and all 59 in the inner collar (\hyperref[tilesec:D.5]{§D.5}). For this particular collar we have earned the right to start at any of its primes.

Fold a walk from zero into the octant. If it ends in the annulus its \emph{last} entry lands on one of the 59 primes. Thus we need only count the primes in the annular components meeting the inner collar, add 634 and find the largest norm in these components. Throughout we exclude zero from the count.

\textbf{Counting a prime once.} Several tiles may use the same prime to find their connections. Only one may count it. Assign each prime \((a,b)\) to the tile \[
 \left(\left\lfloor a/256\right\rfloor,\left\lfloor b/256\right\rfloor\right).
\]

\begin{figure}
\centering
\includegraphics[width=1\linewidth,height=\textheight,keepaspectratio]{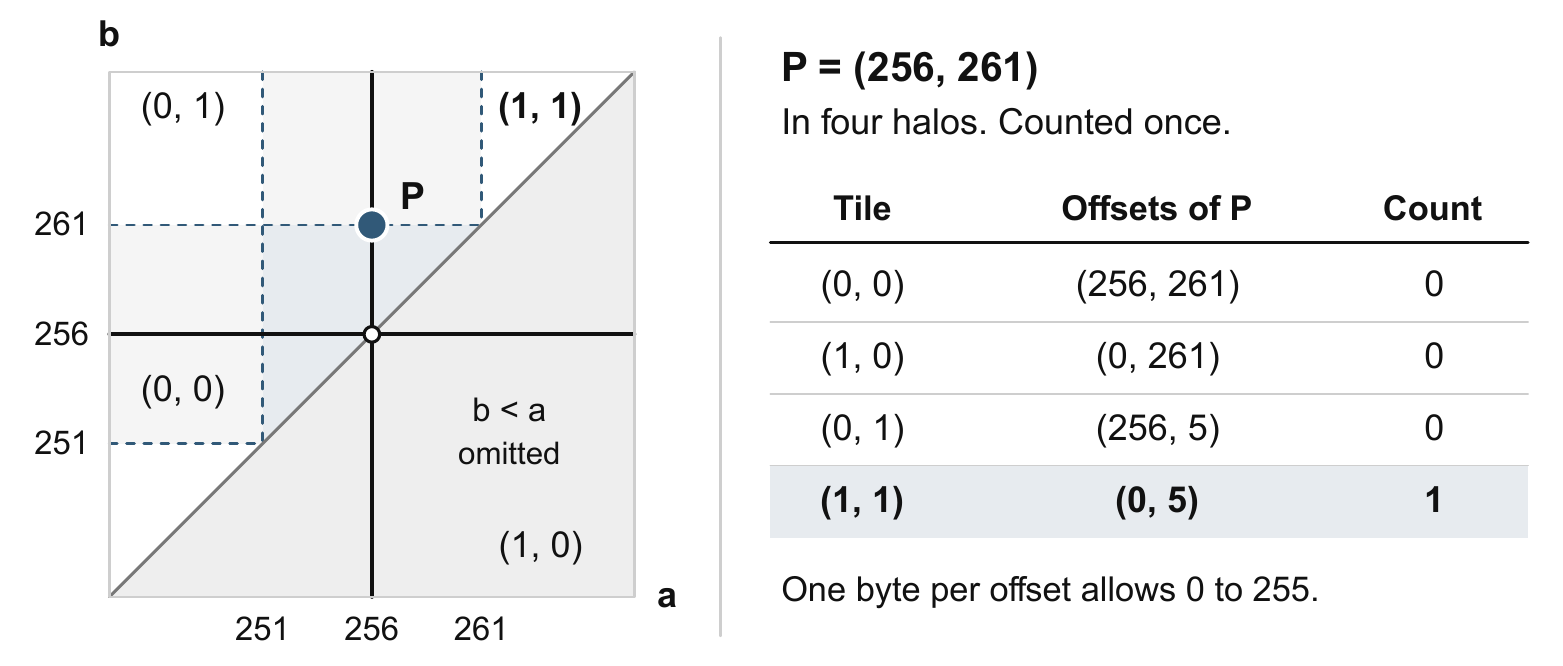}
\caption{The four halos containing \(P\). The dashed lines mark the margins. Tile \((0,1)\) misses ownership by one unit in the first coordinate. The owner can encode both offsets in the range 0 to 255.}
\label{tilefig:63}
\end{figure}

Take \(P=(256,261)\), of prime norm \(133\,657\). It lies on a grid line, five units above \((256,256)\). At \(K=32\) the halo margin is five. All four tiles in \hyperref[tilefig:63]{Figure~32} see \(P\). Only tile \((1,1)\) can express its position relative to the lower left corner in two unsigned bytes, as \((0,5)\).

Tile \((1,0)\) meets the octant only at the composite corner \((256,256)\) and owns no primes. Yet \(P\) lies in its top and left strips. The two ports containing it must bear the same group label.

We record how many primes the tile owns, including those in groups without a label. For each retained group we give the number of these primes in the group and the farthest of them, if any. Joining distinct groups adds the counts and keeps the larger maximum. A second connection changes neither. We keep this information with the frontier, since an unmarked group may become reachable later. A group with an inner mark contributes even if it has no port.

All 59 starting primes belonged to one group after the joins. We counted \(103\,711\,267\,960\) primes in it. Adding the 634 gives \(103\,711\,268\,594\). At \(K=26\) the same argument works with a slightly larger inner circle, 52 starts and 644 primes to add (\hyperref[tilesec:D.5]{§D.5}).

\noindent\begin{minipage}{\linewidth}
\phantomsection\label{tiletab:6.3}
\begin{center}
\small
\setlength{\tabcolsep}{6pt}
\renewcommand{\arraystretch}{1.16}
\begin{tabular}{@{}rrrrr@{}}
\hline
$K$ & Inner radius & Outer radius & Farthest prime & Reachable primes\\
\hline
$26$ & $102$ & $1\,015\,645$ & $(376\,039,943\,460)$ & $14\,542\,615\,005$\\
$32$ & $101$ & $2\,823\,061$ & $(1\,879\,505,2\,106\,442)$ & $103\,711\,268\,594$\\
\hline
\end{tabular}
\end{center}

\vspace{-5pt}{\small\textcolor{sea}{\textbf{Table 6.3.}} The two censuses on a Tesla T4. The counts agree with both earlier calculations. To compare the farthest primes, interchange the two coordinates in \hyperref[tilesec:2]{§2}.\par}\vspace{5pt}
\end{minipage}\par

For a separate check we followed the connections from \(1+i\) on the CPU in the whole disk, without using the GPU reports. We divided the disk into eight vertical strips at \(K=26\) and 64 at \(K=32\). Both searches recovered the count and the farthest prime.

\textbf{A difference of \(76\,390\) primes.} The counts of reachable primes agree exactly. At \(K=32\) Tsuchimura reports generating \(138\,994\,584\,350\) primes. Counting to the edge of our disk gives \(138\,994\,660\,740\). Where did we find the extra ones?

Imagine that we generate the primes in order of increasing distance. At the first prime more than one jump beyond the farthest reachable prime we can stop. Its norm is 24 above the last integer norm within jumping distance. If we include that first prime, we get Tsuchimura's number exactly. Our grid, on the other hand, runs to an integer radius fixed in advance. The remaining fraction of a unit accounts for all \(76\,390\). This reconstructs a possible stopping rule from the counts. We have no record of his last iteration.

\textbf{Three calculations of the same count.} Tsuchimura's parallel calculation at \(K=32\) took about 80 hours on 38 Pentium III processors (\hyperref[tilesec:2.4]{§2.4}). \href{https://doi.org/10.20944/preprints202612.0779.v1}{Tinsman (§4)} reports 22.7 minutes for his sweep of 149 slabs on an RTX 5070 Ti and a Ryzen 7 9800X3D.

We repeated the census of \hyperref[tiletab:6.3]{Table~6.3} at \(K=32\) on an RTX 4090 and an Intel Core i9-13900KF. Timed from outside the program, the scan took \(563.186\) seconds, or 9.4 minutes, the median of three runs after a warm-up. The ratio of Tsuchimura's elapsed time to ours is \textbf{about 500 to one}.

We knew where to stop. The time quoted excludes compilation, the separate search from zero to the inner collar and independent verification. The machines, programs and stopping rules differ. To measure the effect of changing the join alone we would have to keep the rest of the calculation and the hardware fixed.

For comparisons on the same machine we use the engine clock (\hyperref[tilesec:6.4.2]{§6.4.2}, \hyperref[tiletab:D.6]{Table~D.6}). Its median was \(563.102\) seconds. The GPU worked on \(138\,994\,660\,106\) distinct primes in the annulus, excluding the 634 strictly inside radius 101.

\par\nobreak{\footnotesize\itshape\noindent\phantomsection\label{tilecall:D.5}\hyperref[tilesec:D.5]{D.5\enspace The K26 and K32 censuses, p.~\pageref*{tilesec:D.5}}\par}

\par\nobreak{\footnotesize\itshape\noindent\phantomsection\label{tilecall:F.3}\hyperref[tilesec:F.3]{F.3\enspace Counting each reachable prime once, p.~\pageref*{tilesec:F.3}}\par}

\Needspace{7\baselineskip}
\subsubsection{6.2.2. Tinsman's certificates and our independent searches}\label{tilesec:6.2.2}

\textbf{Checking Tinsman's certificates.} We wrote separate programs to check the walks and the enclosing curves in \href{https://doi.org/10.5281/zenodo.24600452}{Tinsman's original deposit} at \(K=20,26,32,34,36,40\) (\hyperref[tilesec:2.6]{§2.6}). The walks took us through \(597\,684\,165\) jumps. Of all the possible jumps out of his regions, just eight pairs of sites survived our preliminary tests. By factoring the norms of just four sites we could exclude all eight jumps.\footnote{\label{tilefn:06-results-performance-escape} At \(K=26\), in Tinsman's order of coordinates, try \((968433,270458)\) to \((968430,270461)\). The jump has squared length 18. The landing is prime. The difficulty is with the take-off. Its norm is \(1\,011\,010\,005\,253=710\,989\cdot1\,421\,977\). See the independent programs in \mbox{\texttt{verification/compare-paths}} and \mbox{\texttt{verification/compare-curves}}.} All six walks and all six curves passed.

\textbf{Our own walks to four endpoints.} We took four published destinations and searched for routes to them on the CPU. We used no part of the published walks. As a check we read the displacements back in order, tested the primes independently and required the walk to finish at the stated point.

\noindent\begin{minipage}{\linewidth}
\phantomsection\label{tiletab:6.4}
\begin{center}
\small
\setlength{\tabcolsep}{9pt}
\renewcommand{\arraystretch}{1.16}
\begin{tabular}{@{}rlr@{}}
\hline
$K$ & Destination & Jumps from $1+i$\\
\hline
$26$ & $(376\,039,943\,460)$ & $667\,792$\\
$32$ & $(1\,879\,505,2\,106\,442)$ & $1\,745\,300$\\
$34$ & $(3\,587\,889,24\,023\,000)$ & $10\,489\,765$\\
$36$ & $(33\,129\,139,58\,086\,090)$ & $29\,341\,098$\\
\hline
\end{tabular}
\end{center}

\vspace{-5pt}{\small\textcolor{sea}{\textbf{Table 6.4.}} Four walks of ours. The files at \(K=26\) and \(32\) begin at zero. We have omitted the first jump to \(1+i\) in each. None of the lengths is claimed to be minimal.\par}\vspace{5pt}
\end{minipage}\par

\textbf{Matching upper bounds without tile reports.} At \(K=34\) and \(36\) we can prove that the walks go as far as possible by searching just a narrow band near the destination.

Draw an annulus with its outer collar just beyond the proposed destination. The separate CPU calculation of \hyperref[tilesec:5.4]{§5.4} gives every site of the enlarged inner collar a free start. If it cannot reach the outer collar, a walk from zero cannot escape from the disk. For any point in the annulus reached from zero, look back to the last entry. We allowed that entry as a start. Consequently the largest norm we find from \emph{any} free start bounds the norm of every point reachable from zero, provided the maximum is at least the squared inner radius.

At \(K=34\) we used a width of \(262\,144\). The largest norm was \(589\,977\,476\,476\,321\). This is the norm of the prime in \hyperref[tiletab:6.4]{Table~6.4}. We had given ourselves a head start of over 24 million units and got no farther.

At \(K=36\) we tried the same width. \textbf{We got across.} One might suspect a composite amongst the extra landings. We found a walk of \(280\,809\) jumps entirely on primes. It begins near radius \(66\,607\,390\). Who said we could reach its first prime from zero?

Keep the outer radius at \(66\,869\,534\). Move the inner circle \emph{inwards}, to \(66\,269\,534\). Now we have to earn the right to start on the old circle. With this width of \(600\,000\) even the enlarged graph gave no crossing. Its largest norm from the inner collar was \(4\,471\,533\,702\,369\,421\), exactly that of the last prime in \hyperref[tiletab:6.4]{Table~6.4}.

At \(K=34\) and \(36\) our own walks and the CPU bounds agree exactly. Tinsman told us where to look. At \(K=34\) the Tile Operator census also recovers the endpoint (\hyperref[tilesec:6.3]{§6.3}). At \(K=40\) we checked both of Tinsman's certificates. Our own annular search (\hyperref[tilesec:6.1]{§6.1}) gave a looser upper bound.

\par\nobreak{\footnotesize\itshape\noindent\phantomsection\label{tilecall:D.4}\hyperref[tilesec:D.4]{D.4\enspace Independent CPU scans, p.~\pageref*{tilesec:D.4}}\par}

\Needspace{7\baselineskip}
\subsection{6.3. The K = 34 census on two GPUs}\label{tilesec:6.3}

Knowing how far we can get tells us surprisingly little about the shape of the component. At \(K=34\) we got the farthest prime right before the second machine had told us anything at all. To find the last seven primes in the count we had to follow fourteen edges in the graph formed by joining the two summaries at the cut.

\Needspace{7\baselineskip}
\subsubsection{6.3.1. Joining the two frontiers}\label{tilesec:6.3.1}

At \(K=34\) we have a walk and an upper bound. This time we should like to know how many Gaussian primes we can reach. Put the outer circle at \(24\,289\,458\), as in the calculation of the bound. Start at radius 101 as in the second census.

Does the argument for starting there still work? We can still reach all 59 starting primes of the previous calculation. With the slightly longer jump the inner collar contains one more, \((28,103)\). From \((27,100)\) on the old list it takes one jump of squared length \(1^2+3^2=10\) to reach it. We can therefore start from all 60.

Cut the grid along the vertical line \[
a=21\,169\times256=5\,419\,264.
\] One machine now works from the axis to the cut. A second works from the far end of the grid back to the cut. We give each a GeForce RTX 4090. The jobs on either side can be completed without waiting for a single result from the other.

When the two machines finish we have two frontiers. Each tells us which ports at the cut are already connected on its side, how many primes the group owns, the farthest of those primes, and which collars it meets. We match the \(1\,329\,392\) ports by position.

Only one group on the left at the cut has an inner mark. Without even looking at the right side we find that this group already contains \((3\,587\,889,24\,023\,000)\). We have the correct farthest prime.

Take all the groups on the right joined directly to this one group on the left. Add their counts to its own and include the 634 primes strictly inside the inner circle.

\[
\begin{array}{lr}
\text{One passage from left to right} &6\,712\,113\,596\,770\\
\text{All connections at the cut} &6\,712\,781\,530\,440\\
\hline
\text{Primes missed} &667\,933\,670
\end{array}
\]

Of the missing primes \(632\,553\,411\) are on the \emph{left}. We have to come back for them.

Make a graph with one vertex for each group at the cut and an edge for each matched port. Measure distance in this graph from the one group with the inner mark. At distance 13 we still have seven primes to account for. We find them all in one group on the left at distance 14. The two machines sent their results once each. All fourteen changes of side took place in the calculation on these two lists.

\Needspace{7\baselineskip}
\subsubsection{6.3.2. A compulsory detour across the cut}\label{tilesec:6.3.2}

Take one of the last seven, \(A=(5\,419\,252,23\,373\,703)\), and a prime \(B=(5\,419\,257,23\,373\,682)\) in a group at distance 12. Both are on the left. How far to the right of the cut need we go to get from one to the other?

\begin{figure}
\centering
\includegraphics[width=1\linewidth,height=\textheight,keepaspectratio]{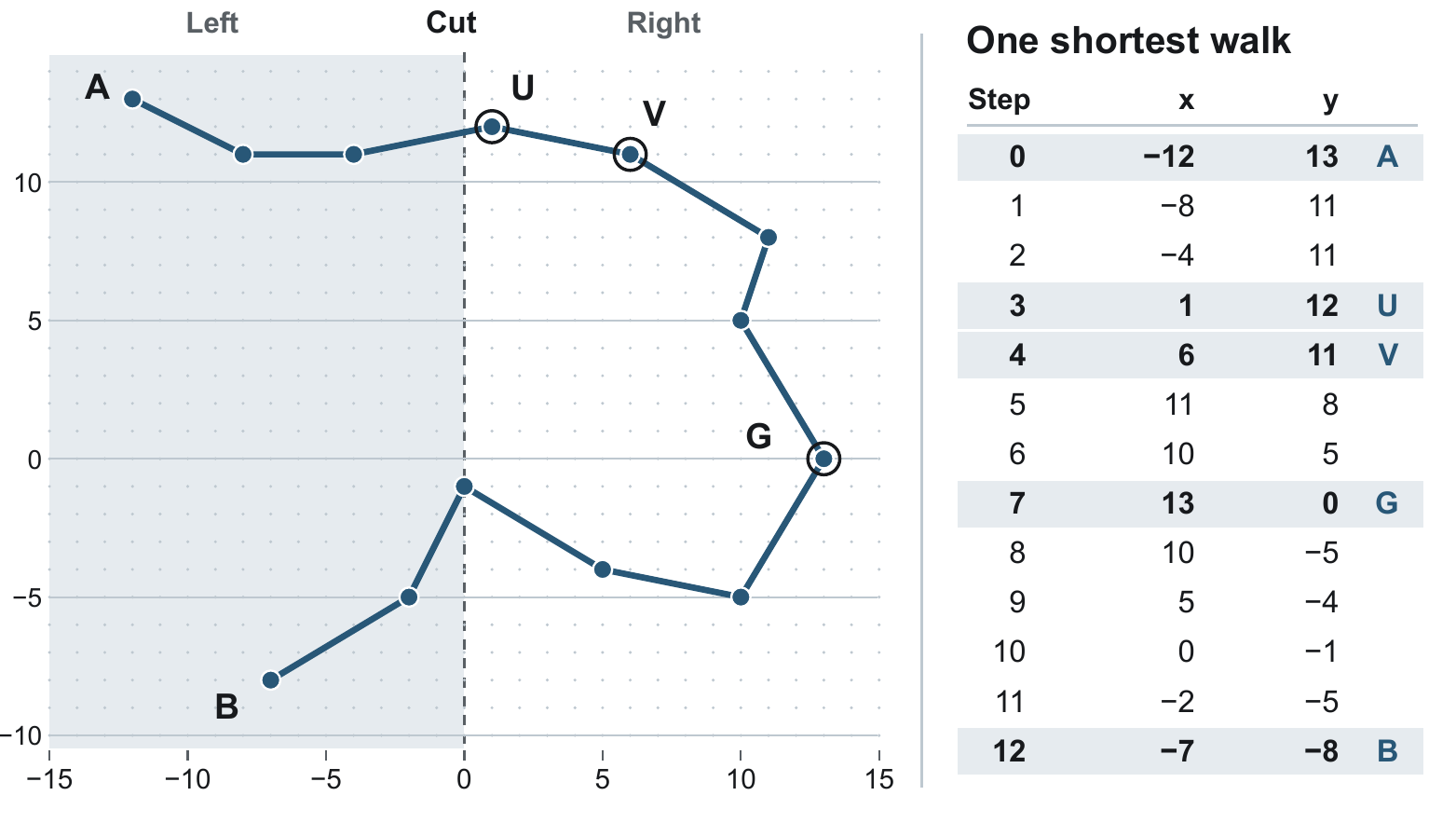}
\caption{A walk at \(K=34\). Subtract \((5\,419\,264,23\,373\,690)\) to obtain the coordinates shown. The cut is \(x=0\). Only the primes on the walk are plotted. The three rings mark primes which every walk from \(A\) to \(B\) must visit.}
\label{tilefig:78}
\end{figure}

\hyperref[tilefig:78]{Figure~33} takes us 13 units beyond the cut, to \(G\). Let us try to do without \(G\). We can now reach just 57 primes from \(A\). The check is small. From each of the 57 try all 108 nonzero displacements of squared length at most 34. Among the \(1\,899\) distinct landing sites, \(1\,841\) have composite norm. Every site is off the axes. The remaining 58 sites are the 57 we started with and \(G\) itself. No boundary was imposed on this search.

Since \(B\) is outside this set, even with the entire Gaussian plane at our disposal we have to go at least 13 units to the right of the cut. The same test with \(U\) removed confines us to precisely the seven primes we came here to find. With \(V\) removed we can reach those seven and \(U\). These checks also let us prove that the twelve jumps in \hyperref[tilefig:78]{Figure~33} are as few as possible (\hyperref[tilesec:D.7]{§D.7}).

\Needspace{7\baselineskip}
\subsubsection{6.3.3. Time spent joining the two halves}\label{tilesec:6.3.3}

It took each machine about five hours and fourteen minutes to finish its part of the census. Of this, \(3\,666\) and \(4\,500\) seconds respectively went on combining counts and connections locally, in part while the GPUs were still at work. The two binary summaries occupied \(48.25\) MB between them. With both files decompressed on one machine the \textbf{final join took 6.47 seconds}, the median of five trials. It includes reading the two summaries and checking their headers. It excludes transfer and verification.

The two sweeps covered \(3\,535\,361\,206\) tiles. The total count, the reachable count, the farthest prime and the absence of a crossing all agree with an earlier census on one GPU. We had to restart the present calculation after an interrupted attempt. The two times quoted above are for the successful sweeps.

\par\nobreak{\footnotesize\itshape\noindent\phantomsection\label{tilecall:D.7}\hyperref[tilesec:D.7]{D.7\enspace The K34 join and detour, p.~\pageref*{tilesec:D.7}}\par}

To put the joining time in perspective, in a complete \(K=32\) crossing test on a Tesla T4 the host took \(205.38\) seconds to combine all \(47\,772\,405\) reports. The whole calculation took \(3\,148.93\) seconds. Most of the time went into obtaining the reports.

\par\nobreak{\footnotesize\itshape\noindent\phantomsection\label{tilecall:D.1}\hyperref[tilesec:D.1]{D.1\enspace Time and memory in a full scan, p.~\pageref*{tilesec:D.1}}\par}

\par\nobreak{\footnotesize\itshape\noindent\phantomsection\label{tilecall:D.2}\hyperref[tilesec:D.2]{D.2\enspace Early exit and complete scans, p.~\pageref*{tilesec:D.2}}\par}

\Needspace{7\baselineskip}
\subsection{6.4. Communication, memory and running time}\label{tilesec:6.4}

On the largest of three smaller grids we gave two programs the same \(107\,490\) reports. One retained every group. The other kept only the frontier. Peak memory fell from 102.24 to 12.14 MiB. The saving came at a price. On one CPU thread the second program took 1.92 times as long (\hyperref[tiletab:D.7]{Table~D.7}).

\Needspace{7\baselineskip}
\subsubsection{6.4.1. Report size and host memory}\label{tilesec:6.4.1}

In the \(K=32\) annulus of \hyperref[tiletab:6.3]{Table~6.3} the crossing test and the census found the same primes. How many bits did the GPU send the host in each case?

Count every bit in every ordinary report, including the unused places. For the crossing test~we~sent \[
 \frac{47\,772\,405\times256\times8}{138\,994\,660\,106}
 =0.7038967\ldots\quad\text{bits per prime}.
\] We had room to say which contacts were connected, yet too little room to put a single tick against each prime. For the census we sent \(1\,552\) additional bytes per tile, bringing the total to \(4.971\) bits per prime. We count the report arrays alone, including marks, status and padding (\hyperref[tilesec:D.5]{§D.5} and \hyperref[tilesec:F.3]{§F.3}). We exclude samples and framing.

The \(47\,772\,405\) reports occupy \(12.23\) GB in all. Saving every one of them would take that much memory. Reading one batch at a time reduces the memory we need on the host. It does nothing to reduce the \(12.23\) GB we send.

The price per tile is fixed. The price per prime goes up as the primes thin out. At \(K=40\) the independent calculation of \hyperref[tilesec:6.1.3]{§6.1.3} retained \(5\,449\,751\,079\,571\) sites, including possible composites. Even if every one were prime, the ordinary reports would cost \textbf{at least \(1.0108\) bits per prime} (\hyperref[tilesec:D.5]{§D.5}).

For a more literal comparison, consider 512 sampled tiles in the six-unit experiment at width \(15\,787\). We counted \(1\,009\,084\) occurrences of primes in their halos and \(918\,480\) primes owned by these tiles. Suppose we send just two one-byte offsets and a two-byte group number for each owned prime. That takes \(3\,673\,920\) bytes before any framing. The 512 reports take \(131\,072\) bytes, about a twenty-eighth as much. They answer a more limited question. These tiles were selected in part for their positions and their crowding. We cannot apply the factor 28 to the entire annulus.

\textbf{Host memory.} At \(K=40\) the host consumed \[
2\,689\,814\,835\times256=688\,592\,597\,760\quad\text{bytes}
\] of reports. On the RTX 4090 system we passed \textbf{688.6 GB} through the calculation while the largest sampled resident set size of the host processes was \textbf{448.65 MiB}. The reports arrived in batches. After a column was joined we kept its effect on the frontier and the answer so far (\hyperref[tilesec:3.4.2]{§3.4.2}).

\noindent\begin{minipage}{\linewidth}
\phantomsection\label{tiletab:6.5}
\begin{center}
\small
\setlength{\tabcolsep}{10pt}
\renewcommand{\arraystretch}{1.16}
\begin{tabular}{@{}lrrr@{}}
\hline
System & Engine, s & Joining, s & Observed peak, MiB\\
\hline
RTX 4090 & $31\,019.00$ & $4\,608.56$ & $448.65$\\
RTX 5090 & $27\,047.56$ & $6\,251.92$ & $535.35$\\
\hline
\end{tabular}
\end{center}

\vspace{-5pt}{\small\textcolor{sea}{\textbf{Table 6.5.}} Two complete scans at \(K=40\), radii \(855\,000\,001\) and \(855\,262\,145\). The first memory sample series covers the host process group. The second covers one process and starts after the scan began. Neither includes GPU memory.\par}\vspace{5pt}
\end{minipage}\par

The second machine used \(13\,488\) host batches and \(161\,849\) device slabs. It completed the scan sooner, although joining the reports took longer. A measured peak can miss a short excursion. Neither observation gives a bound on memory, or a comparison of the two GPUs in isolation.

\textbf{How small might we have made a report?} We allowed 192 of the 256 bytes for the four lists of ports, one byte per entry. The first scan in \hyperref[tiletab:6.5]{Table~6.5} used just over 68 entries on average. With 96 places, \(99\,795\) reports would have been too long. With 112 places \textbf{one} would still have been too long. We can identify the prime which took the last place.

\begin{figure}
\centering
\includegraphics[width=1\linewidth,height=\textheight,keepaspectratio]{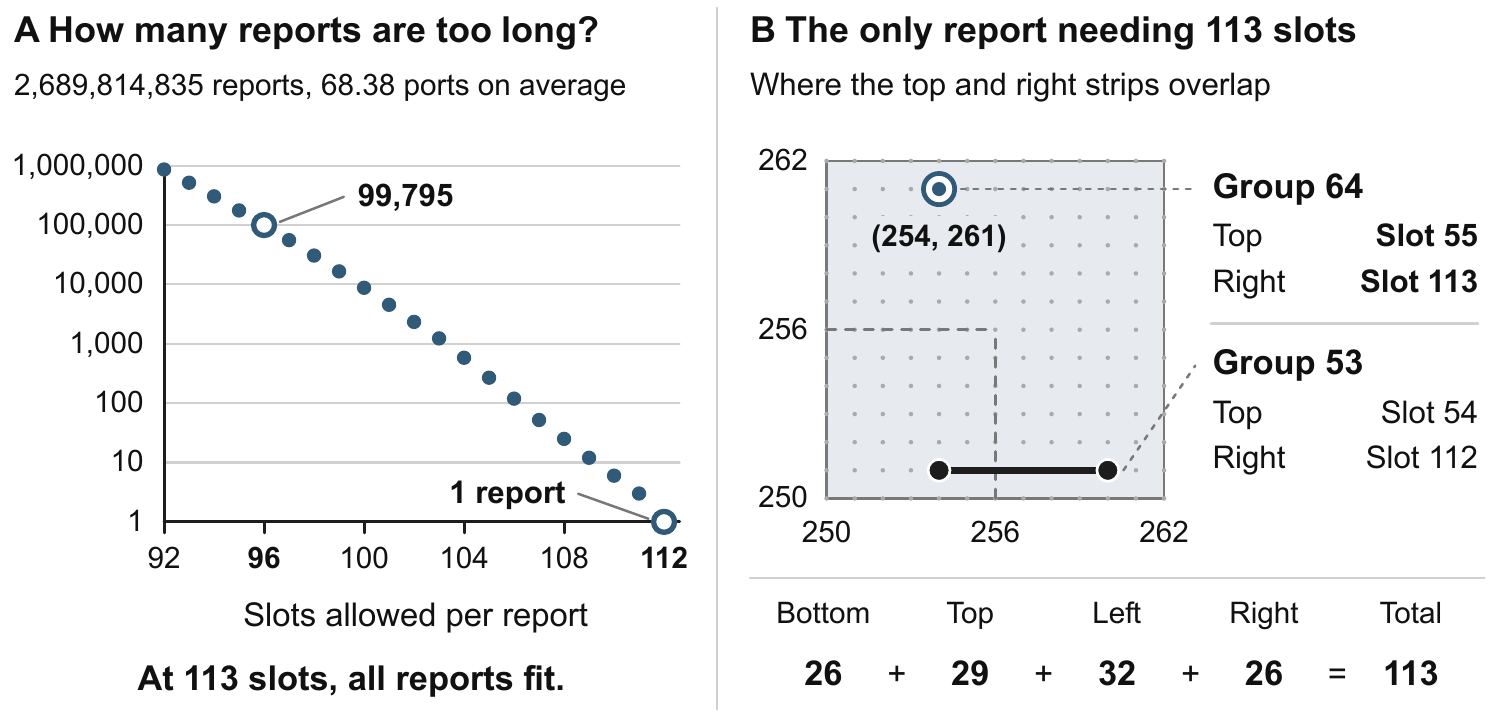}
\caption{At left, the number of reports exceeding each allowance in the December \(K=40\) scan, on a logarithmic vertical scale. At right, the top right corner of the only tile requiring 113 entries. The ringed prime comes last in two lists.}
\label{tilefig:69}
\end{figure}

The tile in \hyperref[tilefig:69]{Figure~34} has indices \((1\,688\,645,2\,882\,105)\). Its halo contains \(2\,172\) primes in 111 groups, of which 65 meet a side strip. The bottom, top, left and right lists have 26, 29, 32 and 26 entries respectively. Consider the prime \[
 (432\,293\,374,737\,819\,141).
\] Relative to the lower left corner it is at \((254,261)\). Its only two prime neighbours within jumping distance lie at \((252,263)\) and \((252,267)\). The halo ends at row 262. The prime is alone in its group.

Yet it belongs to both the top and right strips. Both neighbouring tiles must be able to identify it. Counting from one, we find its label, 64, at positions \(26+29=55\) and \(55+32+26=113\).

We recovered the same distributions of port counts on both machines. On each, this was the only report requiring 113 port entries. Yet in the much smaller \(K=32\) calculation, 466 reports needed more than 112. An allowance chosen by averaging over a few billion successful jobs might still fail on the very next one. \hyperref[tilesec:D.3]{Appendix~D.3} compares the five histograms and the cost of the CUDA corrections.

Here 113 counts entries in the four lists. In \hyperref[tilesec:E.5]{§E.5} we show how 113 \emph{bytes} suffice to encode the crossing information for as many as 192 entries.

\par\nobreak{\footnotesize\itshape\noindent\phantomsection\label{tilecall:D.3}\hyperref[tilesec:D.3]{D.3\enspace The CUDA corrections, p.~\pageref*{tilesec:D.3}}\par}

\Needspace{7\baselineskip}
\subsubsection{6.4.2. The additional cost of a census or a walk}\label{tilesec:6.4.2}

\textbf{A count.} At \(K=32\) we sent an extra \(74.14\) GB to obtain the count and the farthest prime. Every group still on the frontier might yet become reachable.

We processed the same \(47\,772\,405\) tiles with and without the census on one RTX 4090 and Intel Core i9-13900KF. We ran the crossing tests first, then the censuses. After one warm-up for each version, the median of three engine times rose from \(510.584\) seconds for the crossing test to \(563.102\) seconds with the census, an increase of \(10.3\%\). Dividing the annular population by these times gives \textbf{272.23 and 246.84 million distinct Gaussian primes per second}, respectively. The extra time includes the transfers and a change in the number of tiles per device slab (\hyperref[tiletab:D.6]{Table~D.6}).

On a T4 our first two scans gave an increase of \(11.4\%\). They used different builds and could have had different hosts. We therefore repeated the comparison twice on the same machine, turning the extra work on and off.

\noindent\begin{minipage}{\linewidth}
\phantomsection\label{tiletab:6.6}
\begin{center}
\small
\setlength{\tabcolsep}{6pt}
\renewcommand{\arraystretch}{1.16}
\begin{tabular}{@{}lrrr@{}}
\hline
& Crossing test & With census & Increase\\
\hline
Engine, s & $2\,969.13$ & $3\,248.10$ & $278.97$\\
Dispatch, s & $2\,721.78$ & $2\,863.46$ & $141.68$\\
Joining ordinary reports, s & $216.96$ & $219.13$ & $2.17$\\
Joining counts and maxima, s & --- & $134.90$ & $134.90$\\
Peak resident size, MiB & $185.31$ & $263.97$ & $78.66$\\
\hline
\end{tabular}
\end{center}

\vspace{-5pt}{\small\textcolor{sea}{\textbf{Table 6.6.}} Full scans at \(K=32\) on one T4. Means of two runs per mode, in opposite orders, using a single executable. Each pair used the same grid, sampling and batch size. Dispatch includes the extra device pass.\par}\vspace{5pt}
\end{minipage}\par

Counting added \textbf{9.40\%} on average. Of the extra \(278.97\) seconds, \(134.90\) went on joining the counts and maxima. The new pass on the device itself took \(11.05\) seconds, already included in dispatch. The extra bytes passed through in batches. The average peak increased by less than 79 MiB.

\textbf{A walk across the annulus.} The crossing test has quite deliberately forgotten how it got there. Let us now ask the program to remember. We compare two runs of the six-unit scan at width \(15\,787\) with the same samples. In one we ask only whether we can cross. In the other we record the joins, recover a chain of tiles and regenerate the primes needed to give a coordinate walk (\hyperref[tilesec:B.2.4]{§B.2.4}).

On one RTX 4090 we discarded a warm-up pair and alternated the order over four further pairs. The median engine times without and with tracing were \(186.15\) and \(236.44\) seconds. The median increase \emph{within a pair} was \(50.44\) seconds, or \(27.1\%\) by the median of the ratios. In each of the five runs with tracing we recorded \(54\,719\,679\) joins. We used 189 of them to pick out the chain. All five walks had the same \(10\,332\) jumps. Peak host memory rose from a median \(399.94\) MiB to \(10\,751.83\) MiB. This is a good reason to hunt for an interesting pair of radii first and ask for the walk afterwards.

\textbf{A walk from zero.} If we know the intended destination we have another choice. We can work backwards from it, looking for a chain of overlapping squares leading to zero. We then find the primes that let us follow the chain. We used this separate CPU search at \(K=32\). A spacing of 64 between successive grid lines gave the shortest median time to a walk in our comparison, \(147.24\) seconds. A spacing of 256 took \(250.78\) seconds, used less memory and gave a shorter walk. Counting from zero in both cases, shortening the latter walk gave us \(1\,647\,956\) jumps against \(1\,745\,301\) for the walk in \hyperref[tiletab:6.4]{Table~6.4} with its initial jump restored. Neither walk excludes a shorter one.

\par\nobreak{\footnotesize\itshape\noindent\phantomsection\label{tilecall:D.6}\hyperref[tilesec:D.6]{D.6\enspace Pairs of timed runs, p.~\pageref*{tilesec:D.6}}\par}

\Needspace{7\baselineskip}
\subsection{6.5. Crossings beyond the reach of zero}\label{tilesec:6.5}

Suppose a thousand starting primes will do. Have we a thousand ways across, or a thousand ways of getting to the same path? Is there a single jump we shall all have to make?

At \(K=36\) we followed \(13\,193\,215\) starting primes as we moved the outer circle out one unit at a time. Each step admits new primes and new jumps. It also moves the beginning of the finishing collar one unit farther away.

\Needspace{7\baselineskip}
\subsubsection{6.5.1. Crossings near Tsuchimura's upper bound}\label{tilesec:6.5.1}

Fix \(K=36\) and the inner radius at \(80\,000\,000\). Through \hyperref[tilesec:6.5.5]{§6.5.5} we work in the closed octant \(0\le a\le b\). The two collars include their boundary circles.

Near Tsuchimura's bound our \href{https://github.com/buildoak/gaussian-moat-cuda/blob/ed97165a0f5111574c10521ce6488e6c00ee214f/docs/supportive/2026-04-22-moat-boundary-final-sweep.md\#L59-L88}{April 2026 search} used steps of ten in the outer radius. The detector reported a crossing at \(80\,015\,780\) and none at \(80\,015\,790\). We also tried the bound itself, \(80\,015\,782\) (\hyperref[tilesec:2.4]{§2.4}). It too gave a positive reading. We repeated the last two tests in December, eight units apart.

We have a walk of \(10\,331\) jumps of length at most six. At the end the impala is more than eighty million units from the origin. Before we congratulate it we had better ask where it started.

The first prime on our walk is \((6\,703\,874,79\,718\,621)\), at a distance of \(80\,000\,002.880\) from the origin, to three decimal places. We have given the impala a head start of slightly over eighty million units.

The last prime is \((6\,707\,371,79\,734\,156)\), at a distance of \(80\,015\,776.312\). In the first row of \hyperref[tiletab:6.2]{Table~6.2} the outer collar begins at \(80\,015\,782-6=80\,015\,776\). We are just inside it. We checked all \(10\,332\) primes and the jumps between them in Lean (\hyperref[tilesec:C.3]{§C.3}).

In the second row of \hyperref[tiletab:6.2]{Table~6.2} we keep every prime of this walk. What we lose, just as in \hyperref[tilesec:1.5]{§1.5}, is the right to stop at the last one. The outer collar now begins at \(80\,015\,784\). The full scan found no route to it from \emph{any} starting prime. The first timing includes recovering the path, so the two rows measure different amounts of work.

Tinsman's farthest prime at \(K=36\) lies at radius \(66\,869\,527.457\) to three decimals (\hyperref[tilesec:2.6]{§2.6}). Every first landing from zero belongs to the component of \(1+i\) (\hyperref[tilesec:4.7]{§4.7}). Our walk \emph{begins} more than thirteen million units beyond the farthest prime we can reach from zero. What, then, had come to an end so close to Tsuchimura's bound?

Look just beyond the end of our walk. From \((6\,707\,371,79\,734\,156)\) jump one unit to the left and five up. The squared length is 26. We arrive at \((6\,707\,370,79\,734\,161)\), at radius \(80\,015\,781.210\) to three decimals. We can move the outer circle out by five units to \(80\,015\,787\) and still cross. \textbf{The sixth unit changes the answer.} At \(80\,015\,788\) the collar begins at \(80\,015\,782\), beyond the maximum found by the CPU in its wider scan out to \(80\,015\,790\). Tsuchimura's bound is precisely the first integer above that maximum. We do not know where he started his search.

We also ran both adjacent widths on the GPU. At \(15\,787\) we recovered a crossing of \(10\,332\) jumps. At \(15\,788\) we read all \(15\,450\,740\) reports without finding one. These checks settle the original eight-unit question.

\Needspace{7\baselineskip}
\subsubsection{6.5.2. Successful starts and crossing components}\label{tilesec:6.5.2}

At width \(15\,790\) the annular octant contains \(34\,711\,154\,961\) primes. The \(13\,193\,215\) in the inner collar are the same at every width we shall try. Call a start \emph{successful} if it can reach the outer collar within the annulus. Every start in the same connected component then succeeds. Call such a component a \emph{crossing component}.

Suppose we know the largest radius attained by a component in the widest annulus. For a narrower one, ask only whether this radius reaches the beginning of its outer collar. We may have found the maximum by a long detour outside the narrower annulus. Why can we use it?

Because we can stop. Starting from any of the component's inner primes, walk towards that maximum and stop on first reaching the nearer collar. No jump can overshoot the entire collar. Conversely every crossing of the narrower annulus is available as a path in the wider one. Thus a single complete calculation with maxima lets us count successful starts at \textbf{every} smaller width \(W>2\sqrt K\).

Can we use the same calculation to count the crossing components? Try width \(4\,096\). Group the successful starts according to which of them are connected in the widest annulus. This gives \(2\,005\) groups. Make the calculation at \(4\,096\) itself and we find \(2\,013\). We could shorten a path \emph{to} the outer collar. We cannot shorten the detour that connected two starts and still expect them to be connected.

\begin{figure}
\centering
\includegraphics[width=1\linewidth,height=\textheight,keepaspectratio]{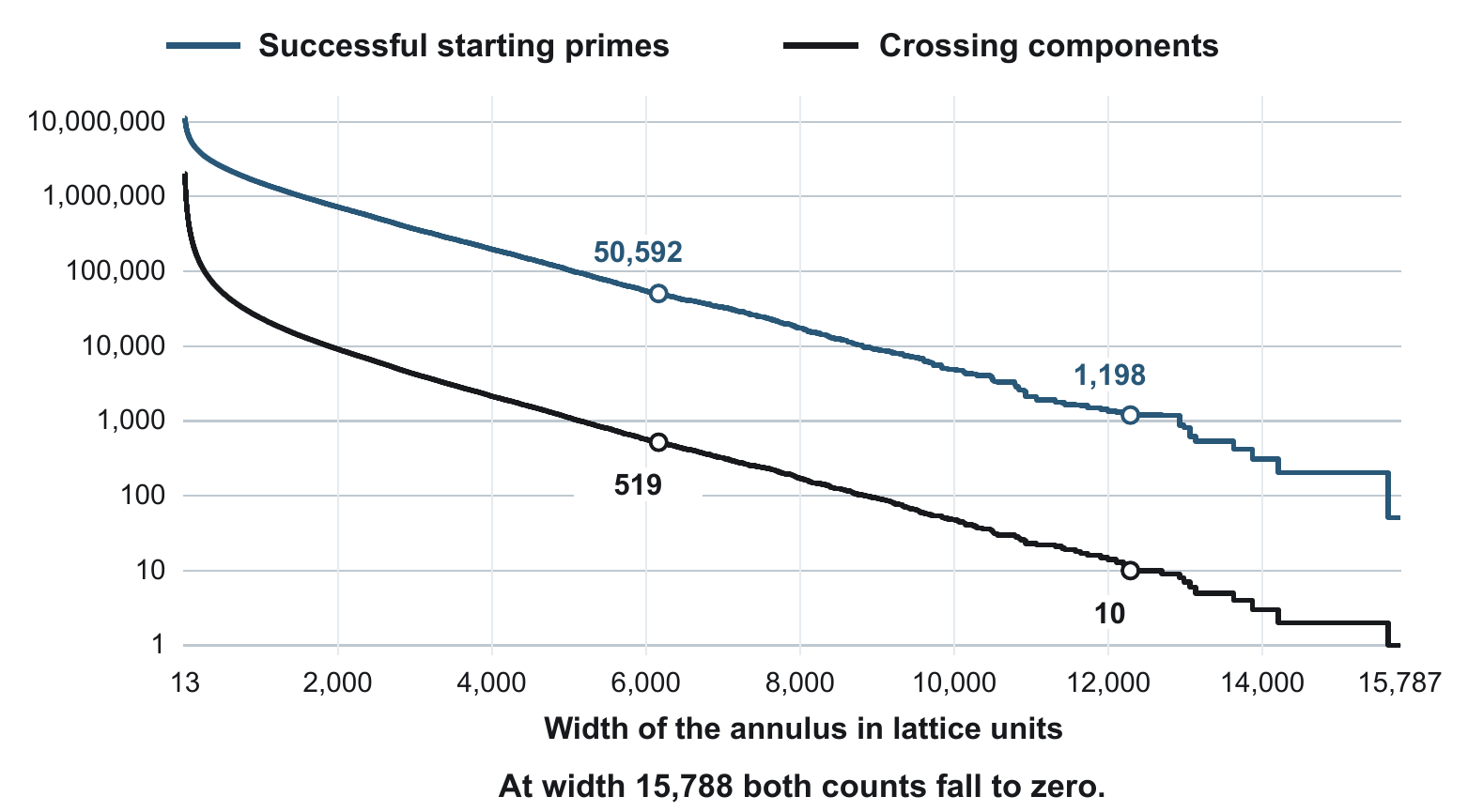}
\caption{Crossings at fixed inner radius \(80\,000\,000\). Each step is determined by the integer widths, starting at 13, the first for which the two closed radial intervals are disjoint. The marked widths are \(6\,163\) and \(12\,288\). Each vertical division is a factor of ten. The last three widths, \(15\,788\) to \(15\,790\), have zero counts and cannot be plotted on this scale.}
\label{tilefig:79}
\end{figure}

For the second count we kept the width at which each connection first became possible. We could again do most of the work independently in strips, retaining the first widths at which contacts became connected (\hyperref[tilesec:D.8]{§D.8}). This gives the two curves of \hyperref[tilefig:79]{Figure~35}.

The strip calculation needs only the positive gap between these intervals. For the compositor of \hyperref[tilesec:3]{§3} with \(S=256\) and \(K=36\), \hyperref[tileeq:4.1]{(4.1)} requires a width of at least 375.

At width 13 there are \(11\,093\,161\) successful starts in \(2\,004\,875\) crossing components. At \(8\,192\) there are \(15\,180\) in 148. By \(12\,288\) we have \(1\,198\) in ten. There are \(15\,778\) integer widths in the calculation. Let us look closely at two steps.

\par\nobreak{\footnotesize\itshape\noindent\phantomsection\label{tilecall:D.8}\hyperref[tilesec:D.8]{D.8\enspace Counting crossings at each width, p.~\pageref*{tilesec:D.8}}\par}

\Needspace{7\baselineskip}
\subsubsection{6.5.3. Merger of two crossing components}\label{tilesec:6.5.3}

At \(6\,162\) we have \(50\,592\) starts in 520 crossing components. Widen the annulus by one. We still have exactly the same \(50\,592\) starts. Yet there are now only 519 crossing components.

Two of them, with 60 and 119 starts, have joined. The extra unit has admitted \(2\,196\,585\) new primes. We needed just one of them, \[
M=(49\,000\,506,63\,245\,051).
\] It lies only \(0.664\) units beyond the old outer circle, to three decimals. Take the two old primes \(P=M+(-6,0)\) and \(Q=M+(2,-4)\).

\begin{figure}
\centering
\includegraphics[width=1\linewidth,height=\textheight,keepaspectratio]{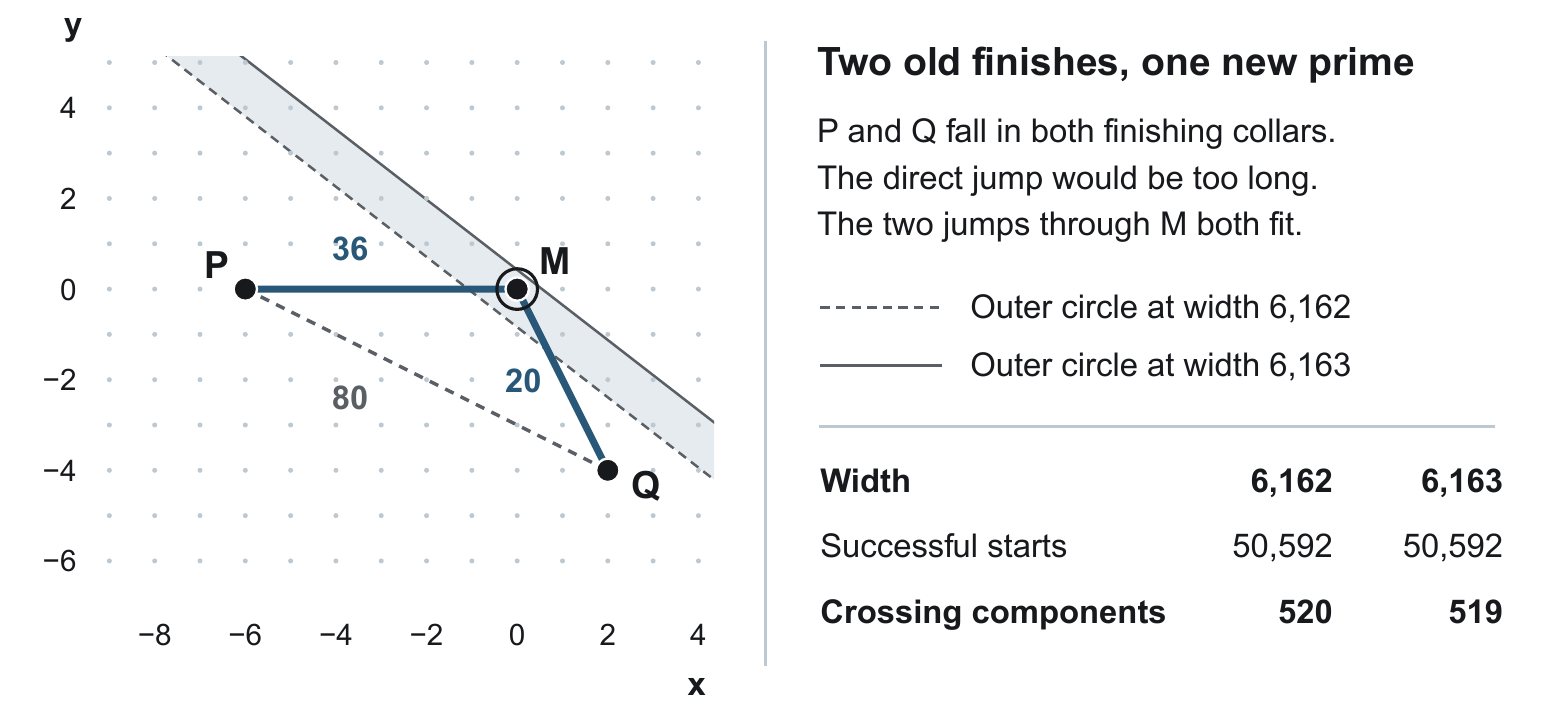}
\caption{Offsets from \(M\). Numbers on the lines are squared distances. A direct jump from \(P\) to \(Q\) would require \(80>36\). The shaded region lies between the two outer circles. Only three primes of a connecting walk are shown.}
\label{tilefig:80}
\end{figure}

The walk that connects the two groups has \(7\,023\) jumps. Only \(M\) is new. Break it at \(M\) and read the second part backwards. We have two walks of \(3\,783\) and \(3\,238\) jumps from the inner collar, one to \(P\) and one to \(Q\). Both points are still in the new outer collar.

This proves that \(M\) suffices. To show we need it, admit \emph{every other new prime} and try to get round it. Searches in the complete component with \(M\) removed reached disjoint sets of \(199\,004\) and \(322\,564\) primes. Restore it and we have one connected set of \(521\,569\). Thus \(M\) is indispensable for joining these groups at this width. Neither group needs it to get across.

This was the last merger. The number of components meeting the inner collar, counting even those that cannot cross, fell from \(2\,242\,159\) to \(2\,242\,158\). It had the same value at \(15\,790\). These groups can merge but cannot split as we widen the annulus. Every subsequent fall in the lower curve must therefore have a different explanation.

\Needspace{19\baselineskip}
\subsubsection{6.5.4. The loss of 152 starts at width 15,637}\label{tilesec:6.5.4}

Throughout widths \(14\,209\) to \(15\,636\) just two components cross. One has 152 successful starts and the other 51. Take a crossing in each. The two walks have no prime in common.

Call a jump \emph{compulsory} if every crossing \textbf{in our octant} uses that pair of primes at least once, in either direction. We allow different starts, different finishes, detours and repeated visits. In the full annulus we could turn any crossing through half a revolution about zero to get another with no jump in common with it.

At width \(15\,636\) the 152 starts have only one possible finish, \[
 z=(45\,917\,485,65\,529\,274),\qquad |z|=80\,015\,630.846\ldots
\] The outer collar begins at \(80\,015\,630\). Widen the annulus by one.

At width \(15\,636\), \(3.498\%\) of the lattice points in our annular octant were prime. In the single unit just added we count \(2\,197\,196\) primes among \(62\,844\,107\) lattice points, or \(3.496\%\). We have gained \(4\,365\,903\) possible jumps and lost none. \textbf{How, then, have 792 jumps become compulsory?}

Leave every one of the new primes and jumps in place. Move only the beginning of the finishing collar back by one unit. We can immediately produce two crossings without a single prime in common. We had both of them before widening the annulus.

Now put the threshold back at \(80\,015\,631\). Even \(z\), the most distant of the \(1\,131\,609\) primes in its component, falls short by \(0.154\) units. \textbf{All 152 starts fail together.}

The other component still gives us 51 starts. Within it the same 792 jumps were compulsory at both widths (\hyperref[tilesec:D.9]{§D.9}). Until now we could avoid every one of them simply by starting somewhere else.

\begin{figure}
\centering
\includegraphics[width=1\linewidth,height=\textheight,keepaspectratio]{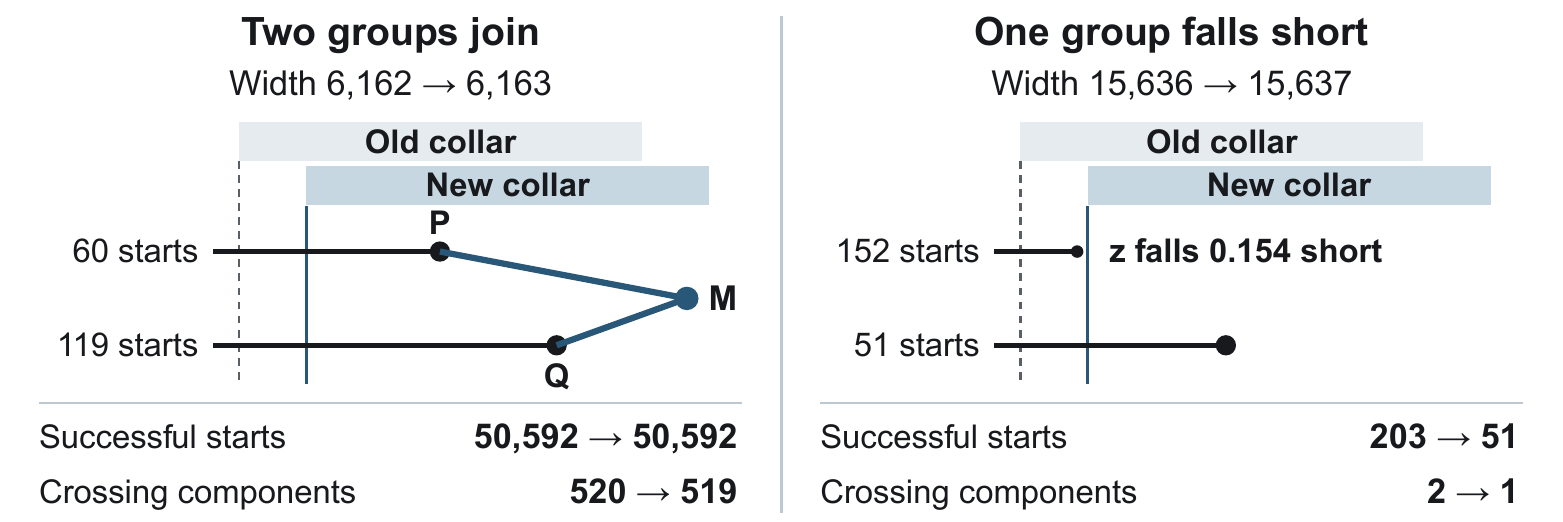}
\caption{Two ways to lose a crossing component. Schematic, with radius increasing to the right. The bands show the old and new finishing collars. On the left both paths still reach the new collar and \(M\) joins them. On the right the path to \(z\) falls short. The counts cover the whole annular octant.}
\label{tilefig:83}
\end{figure}

\noindent\begin{minipage}{\linewidth}
\phantomsection\label{tiletab:6.7}
\begin{center}
\small
\setlength{\tabcolsep}{4pt}
\renewcommand{\arraystretch}{1.16}
\begin{tabular}{@{}rrrrrr@{}}
\hline
Width & Starts & Components & Finishes & Jumps required & Primes required\\
\hline
$14\,209$ & 203 & 2 & 177 & 0 & 0\\
$15\,636$ & 203 & 2 & 27 & 0 & 0\\
$15\,637$ & 51 & 1 & 24 & 792 & $1\,577$\\
$15\,782$ & 51 & 1 & 2 & 810 & $1\,611$\\
$15\,783$ & 51 & 1 & 1 & 811 & $1\,612$\\
$15\,787$ & 51 & 1 & 1 & 811 & $1\,612$\\
$15\,788$ & 0 & 0 & 0 & --- & ---\\
\hline
\end{tabular}
\end{center}

\vspace{-5pt}{\small\textcolor{sea}{\textbf{Table 6.7.}} Crossings in the closed octant at six units. We count only the starts, components and finishes that occur on a crossing. The last two columns count the distinct undirected jumps and primes common to all crossings, allowing any start and any finish. The dashes mean that no crossing exists.\par}\vspace{5pt}
\end{minipage}\par

At \(15\,636\) two disjoint crossings suffice to show that no jump is compulsory. At \(15\,637\) we have to exclude the possibility of another crossing anywhere in the octant. We scanned each width separately in 64 strips. Joining the strips gave 203 successful starts in two components at the first width and 51 in one at the second. These scans and the calculation for all widths use the same primality routine (\hyperref[tilesec:D.8]{§D.8}).

At the earlier width it takes two deleted jumps to stop all crossings. One must break each component. Within one there are 792 choices and within the other 746. This gives \(792\times746=590\,832\) pairs. At the next width any one of the same 792 jumps will do. There can still be a great many different walks.

\Needspace{7\baselineskip}
\subsubsection{6.5.5. The 811 compulsory jumps}\label{tilesec:6.5.5}

The 51 starts survive together for another 151 widths, counting \(15\,637\) as the first. At the last successful width, \(15\,787\), they have a single finish. We have arrived back at \[
 F=(6\,707\,370,79\,734\,161).
\] We shall establish that exactly 811 jumps are compulsory without listing all the walks.

We need the complete count first. We enumerated the component of \(F\) independently. It has \(1\,035\,893\) primes joined by \(2\,162\,103\) undirected edges. It contains 51 possible starts. The count across the \emph{entire annular octant} gives 51 successful starts, so we can now work in this one component. Without the count we might have missed a crossing elsewhere.

\textbf{At most 811.} Take two walks from different starts to \(F\), one of \(9\,353\) jumps and the other of \(13\,405\). They have 811 jumps in common. For any other jump we can already exhibit a crossing which avoids it.

\textbf{At least 811.} Delete all 811 common jumps from the component. It falls into 812 connected pieces. Follow the first walk, recording just the changes of piece. It visits each piece once in this list. All 51 starts are in the first piece and \(F\) is in the last. Each deleted jump joins two consecutive pieces and there is exactly one between each successive pair. We have to use them all.

\Needspace{32\baselineskip}

\begin{figure}
\centering
\includegraphics[width=1\linewidth,height=\textheight,keepaspectratio]{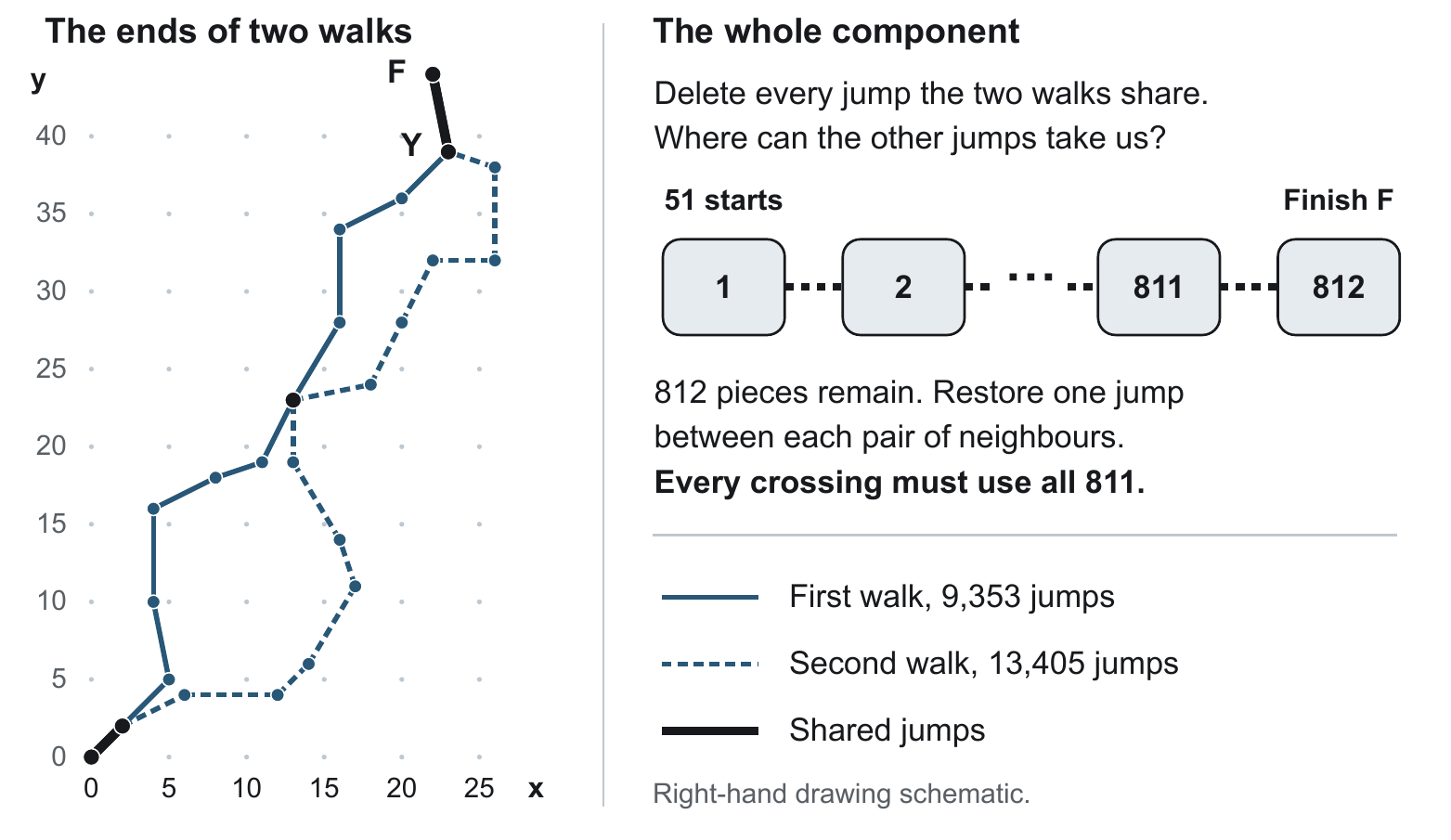}
\caption{Left, the ends of the two walks, in coordinates relative to \((6\,707\,348,79\,734\,117)\). The heavy segments are the last two common jumps. \(Y=(6\,707\,371,79\,734\,156)\). Right, each box stands for a connected piece. Broken links between boxes indicate the deleted jumps.}
\label{tilefig:81}
\end{figure}

For comparison we tried two other perfectly good crossings with \(7\,000\) common jumps. The deletion test failed. A shared jump may simply be one we happened to choose twice.

A similar test gives \(1\,612\) compulsory primes, counting the finish. To find \emph{when} a jump becomes compulsory, remove it and measure the greatest radius still attainable from any start. We can use the same stopping argument as in \hyperref[tilefig:79]{Figure~35}. The first finishing collar beyond that radius makes the jump compulsory within the component. We checked all \(811+1\,612\) thresholds by individual deletions (\hyperref[tilesec:D.9]{§D.9}). As long as the other component can cross, it provides a way round them all.

\par\nobreak{\footnotesize\itshape\noindent\phantomsection\label{tilecall:D.9}\hyperref[tilesec:D.9]{D.9\enspace Certifying compulsory jumps, p.~\pageref*{tilesec:D.9}}\par}

The very last increase in these counts we can see for ourselves. In \hyperref[tilefig:81]{Figure~38} we can finish at either \(Y\) or \(F\) at width \(15\,782\). At \(15\,783\) only \(F\) qualifies. Its only neighbour in the component is \(Y\). The extra jump we made in \hyperref[tilesec:6.5.1]{§6.5.1} is now compulsory. It is the 811th.

At \(15\,788\) we lose \(F\) as well. We still have all \(2\,162\,103\) jumps. We have run out of places to finish.

\clearpage
\subsubsection{6.5.6. Starts that require an inward detour}\label{tilesec:6.5.6}

Put the outer circle back at width \(15\,636\). Consider the starting prime \[
 U=(6\,703\,523,79\,718\,648).
\] It lies \(0.372\) units beyond the inner circle. Of the 112 other lattice points within jumping distance, precisely one is prime. It is on the wrong side of the circle.

\begin{figure}
\centering
\includegraphics[width=1\linewidth,height=\textheight,keepaspectratio]{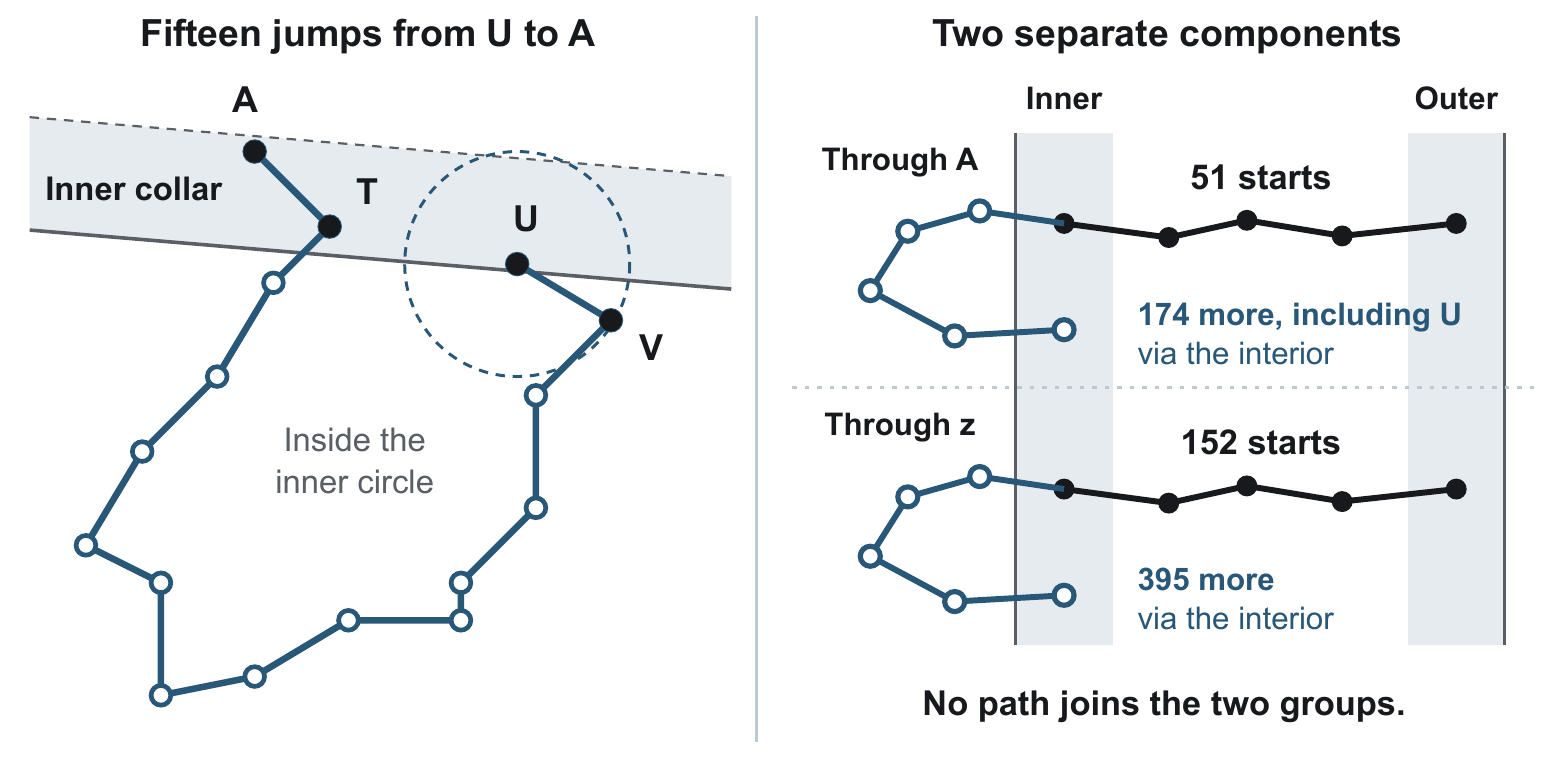}
\caption{Left, the fifteen jumps from \(U\) to \(A\), to scale. The small dashed circle has radius six. Of the primes other than \(U\), only \(V\) lies in that disk. The shaded strip is the inner collar. Right, the two full components, schematically. Solid dots show starts and paths within the band. Open dots show how additional starts, including \(U\), can connect by going inside the inner circle. Each line can stand for many jumps.}
\label{tilefig:84}
\end{figure}

Keep the same starting prime and the same finishing collar, but let the impala go inside the inner circle. Its only move takes it five units to the right and three down, to \(V\). After another thirteen jumps we are back in the annulus at \(T\) (\hyperref[tilefig:84]{Figure~39}). One more takes us to \(A\), the very first prime of the shorter walk in \hyperref[tilesec:6.5.5]{§6.5.5}. Follow it for \(9\,282\) jumps and we are in the outer collar.

How many starts did we lose by insisting that the impala stay in the annulus?

We started a search from each crossing component of our octant. We now followed every possible jump in the plane, ignoring both circles and the sides of the octant. Each search ran out of neighbours to try while still inside its own rectangle. The rectangles were disjoint (\hyperref[tilesec:D.9.1]{§D.9.1}). \textbf{No walk in the plane joins the two crossings.}

The full component containing \(A\) and \(F\) has 225 primes in the inner collar. From 51 we could cross within the annulus. In the component of \(z\) we found 547, of which 152 would do. Thus of the \(225+547=772\) starts in these two components, \textbf{569 require an inward detour}. At \(U\) the very first jump must take us in. For the others we claim only that we must go in at some point.

Start at any of the 569 and stop on first reaching the outer collar. No jump could have skipped it. Had we never gone inside the inner circle, we should have counted this start among the 203.

Take our walk from \(U\). Rub out everything before \(T\). We now have a perfectly good crossing. We have also changed the starting prime.

\clearpage
\subsection{6.6. An island of 215,967,229 Gaussian primes}\label{tilesec:6.6}

At eighty million we followed two crossings beyond the circles that defined them. Let us try the same experiment much nearer home.

Keep the jump limit at six. Tinsman's farthest prime lies at radius \(66\,869\,527.457\) to three decimals (\hyperref[tilesec:6.2.2]{§6.2.2}). We took the next integer, \(66\,869\,528\), for the inner radius and tried a width of \(65\,536\). Here are the first three primes of the walk our GPU program found. \[
P=(40\,589,66\,869\,520),\quad (40\,589,66\,869\,526),\quad (40\,590,66\,869\,531).
\] Six up. Then one to the right and five up. How did the impala get to the first prime?

\textbf{We put it there.}

The outer collar of the annulus of width \(600\,000\) in \hyperref[tilesec:6.2.2]{§6.2.2} is our inner collar here. We could not reach it from the inside. This time we started in it and made \(62\,635\) jumps.

The radius of \(P\) is \(66\,869\,532.319\) to three decimals. The radii of \(P\) and Tinsman's farthest prime differ by less than five units. The primes themselves are over 34 million units apart. How far \emph{inwards} can we go from \(P\)? This time we must allow the impala to leave the annulus on~either~side.

\begin{figure}
\centering
\includegraphics[width=.96\linewidth,height=\textheight,keepaspectratio]{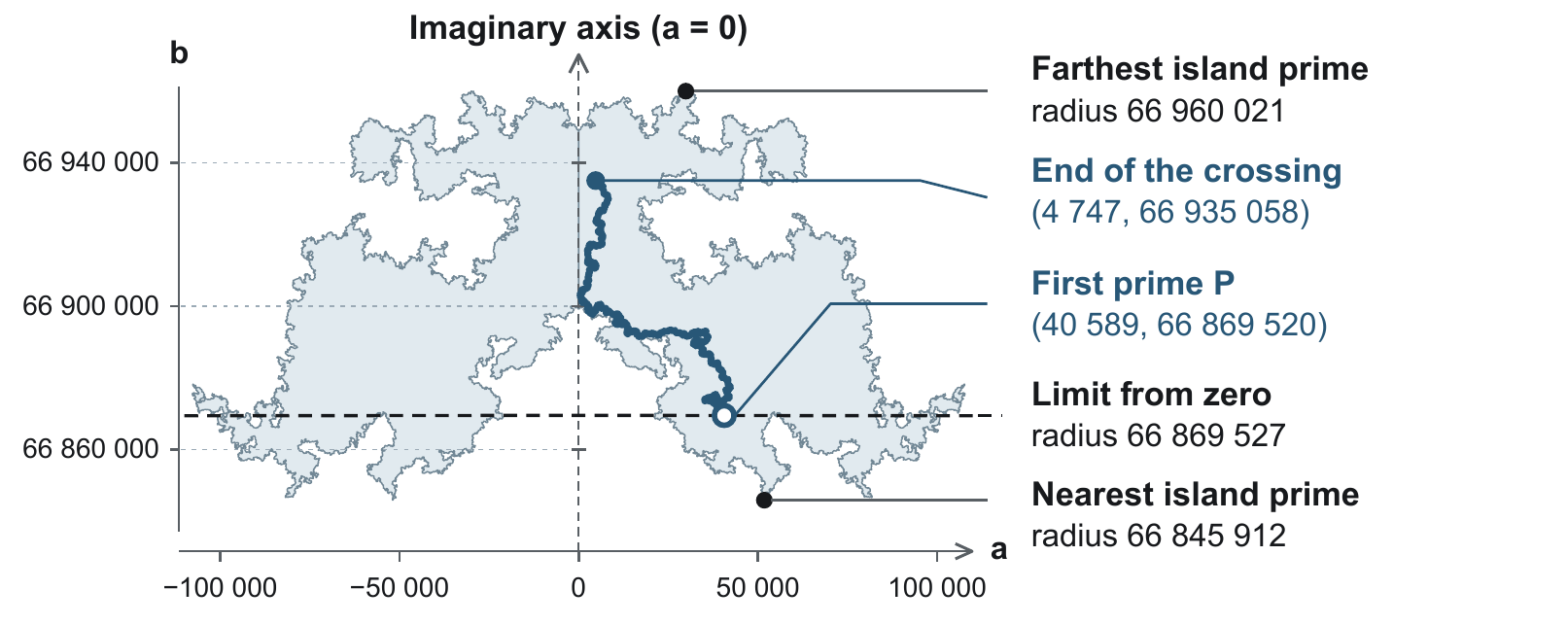}
\caption{We plot \(a+bi\) with \(a\) increasing to the right and \(b\) upwards, at the same scale. Zero is far below the picture. The two halves of the island meet at 95 primes on the imaginary axis. The walk starts at the open circle \(P\) and takes \(62\,635\) jumps. The dashed arc marks the greatest radius attainable from zero. At this scale \(P\) appears to lie on it. The shaded enclosure can contain other components.}
\label{tilefig:82}
\end{figure}

We followed the component of \(P\) in a separate calculation on the CPU. Our first rectangle was too small. The component reached its right edge. We widened it and this time ran out of neighbours with seven columns to spare. On the left we reached the imaginary axis. Here we knew exactly what lay on the other side (\hyperref[tilefig:82]{Figure~40}).

We counted \(107\,983\,662\) primes, of which 95 lay on the axis. The component and its reflection therefore meet. The margins at the three remaining sides all exceed six, so no jump leads out of their union. Counting the common primes just once gives \[
\boxed{2\times107\,983\,662-95=215\,967\,229\ \text{Gaussian primes}.}
\]

\par\nobreak{\footnotesize\itshape\noindent\phantomsection\label{tilecall:D.10}\hyperref[tilesec:D.10]{D.10\enspace Measuring the island, p.~\pageref*{tilesec:D.10}}\par}

The farthest prime on this island lies at radius \(66\,960\,020.673\). The nearest lies at \(66\,845\,912.065\). From \(P\) we can come more than \(23\,615\) units \textbf{inside} the circle through Tinsman's farthest prime. If we could get to a single prime on this island from zero, we could continue to \(P\), beyond the farthest prime reachable from zero.

\clearpage
\markright{7. Further results and open questions}
\section{7. Further results and open questions}\label{tilesec:7}

We developed the Tile Operator to obtain upper bounds on the distance reachable from zero. The same calculation gave us access to the structure of components beyond that distance. How far we can pursue these investigations depends in part on what we retain from each local calculation.

We first consider larger jump limits (\hyperref[tilesec:7.1]{§7.1}) and the distribution of the work among several machines (\hyperref[tilesec:7.2]{§7.2}). We then ask what information would allow us to follow the component of zero through successive bands (\hyperref[tilesec:7.3]{§7.3}), recover a shortest crossing (\hyperref[tilesec:7.4]{§7.4}) or recognise a component encountered in an earlier scan (\hyperref[tilesec:7.5]{§7.5}). Finally we consider which features of the Gaussian prime graph made the method economical and where else we might find them (\hyperref[tilesec:7.6]{§7.6}).

\Needspace{7\baselineskip}
\subsection{7.1. Larger jump limits}\label{tilesec:7.1}

Consider two Gaussian primes, \((256,281)\) and \((263,282)\). Their norms are \(144\,497\) and \(148\,693\). The squared length of the jump between them is \(7^2+1^2=50\). Take a tile of side \(S=256\) with its right face at \(a=256\) and the first prime on that face. At \(K=40\) its halo ends at \(a=262\). At \(K=50\) the new jump is permitted, and we need the extra column at \(a=263\).

Increasing \(K\) changes two local calculations. The margin \(C=\lfloor\sqrt K\rfloor\) grows in steps, enlarging the halo to \((S+1+2C)^2\) lattice positions. The jump-offset table gains possible neighbours. In our example the side of the halo increases from 269 to 271 positions and the number of offsets to earlier sites from 64 to 80.

Some of the new jumps may join groups which used to be separate, so we may finish with fewer ports. Yet a job may exhaust the array holding the primes long before it has a report to send. Doubling the size of the report would give us all the extra space at the wrong stage.

The computations of \hyperref[tilesec:6]{§6} stop at \(K=40\). The geometric argument allows larger jumps. The present proof that the computer evaluates the collar inequalities without an arithmetic overflow assumes \(K\le40\) (\hyperref[tilesec:4.9]{§4.9}). A larger-\(K\) configuration therefore needs a fresh assessment of temporary storage, interface occupancy, arithmetic bounds and kernel indexing.

Smaller tiles reduce each job's working set but increase the number of jobs and the work repeated in overlapping halos. The tile side must exceed twice the margin, and its diagonal must be shorter than the gap between the collars (\hyperref[tilesec:4.2]{§4.2}). Within these limits we should compare tile sizes on the same annuli, measure the use of each array, check the results independently and include the cost of retries.

\Needspace{7\baselineskip}
\subsection{7.2. Dividing the work among more machines}\label{tilesec:7.2}

In \hyperref[tilesec:6.3]{§6.3} we put the two frontiers side by side at the end of two independent scans. Now divide the grid into \emph{three} parts. What must the middle machine send us?

There are contacts on both sides. A group may join one side to the other, or join two contacts on the same side. One sufficient report gives the partition of the combined list, the marks and a record of any crossing already found. Sending a separate partition for each side would lose the very connections for which we wanted the middle part (\hyperref[tilesec:E.5]{§E.5}).

We could repeat this operation. To combine two adjacent parts, make the matches at their common boundary, unite the groups and keep the resulting partition on the outside, with the marks and the crossing bit. The argument of \hyperref[tilesec:4.6]{§4.6} suggests a way of organising a whole tree of such joins. For a census we must also transfer weights and account exactly once for every group that can no longer meet another. It remains to compare such a tree with a single ordered scan, including the cost of transferring the intermediate results.

There is a simpler arrangement. Let several machines compute individual batches of tiles and send the reports to one host. The host can restore the order before joining them. How much space would it need while it waits?

After processing a column we retain the connections along its right edge, their collar marks and a record of any crossing found so far. The connections and marks form the live frontier. We also need space for the reports which arrive too early. If the first column arrives last we may have to store every report before we can use one.

\begin{figure}
\centering
\includegraphics[width=1\linewidth,height=\textheight,keepaspectratio]{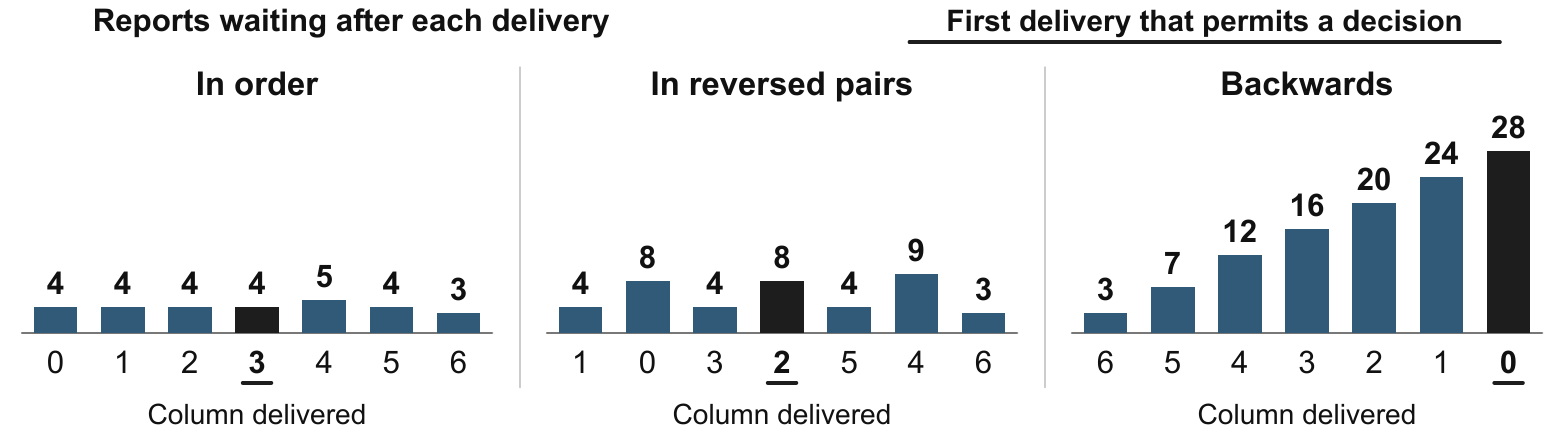}
\caption{The same 28 tile reports delivered in three orders. Each bar gives the number of reports waiting just after a delivery. The underlined delivery first permits the host to finish processing column 3 and establish a crossing. We continue to the end in all three experiments.}
\label{tilefig:64}
\end{figure}

We tried three orders of delivery on the annulus of radii 35 and 47, with \(K=4\) and \(S=5\) (\hyperref[tilefig:64]{Figure~41}). Its seven columns, numbered from zero, contain \(4,4,4,4,5,4,3\) tiles. Four CPU threads compute the tiles of one column at a time. On delivery of a complete column we count the waiting reports, including those just received. We then process as many consecutive columns as we can, starting with the first one still required.

The scan first detects a crossing in column 3. In the middle experiment, columns 1 and 0 arrive first. We can now process both. Column 3 arrives next. It contains all the reports needed to establish a crossing, but we cannot process it until column 2 arrives.

With the columns in order we had at most 5 reports waiting. Reversing successive pairs raised this number to 9. Reversing the whole order raised it to 28. The largest number of classes on the frontier was five in every case.

We need room for only 16 reports to delay the answer until the last delivery. Deliver \(0,1,2,4,5,6,3\). Just before processing column 3 the host holds \(4+5+4+3=16\) reports. Fewer will not do. We must withhold one of the first four columns until the end. When it arrives, columns 3 through 6 must all still be processed.

We can bound the number of waiting reports by limiting how far ahead of the scan we work. Let \(j\) be the first unprocessed column. Admit only columns \(j\) through \(j+q-1\) for a fixed \(q\ge1\), each at most once. As \(j\) advances, any columns still waiting remain in the new interval. If no column contains more than \(H\) tiles, at most \(qH\) reports can be waiting. A slow job may leave processors idle.

For example, the tallest column in the \(K=40\) scan of width \(262\,144\) has \(1\,450\) tiles, one below the general bound in \hyperref[tilesec:4.8]{§4.8}. Four columns therefore require at most \(4\cdot1\,450\cdot256=1\,484\,800\) bytes for the reports alone. In \mbox{\texttt{Delivery.lean}}, \mbox{\texttt{capacity}} and \mbox{\texttt{four\_columns}} prove these storage bounds.

The width of this window has no bearing on correctness. Under the geometric hypotheses of \hyperref[tilesec:4.2]{§4.2} and \(K\le R_{\mathrm{in}}^2\), \mbox{\texttt{packets}} proves that any permutation of the complete columns gives the correct crossing answer once we restore their order. This requires correct, accepted reports at every address.

To measure a speedup we should time the same calculation on one GPU and on several, including transfers, reordering and composition. Complete scans and searches stopped at the first crossing need separate comparisons. For the latter we should also count the reports produced beyond the stopping point. The two independent sweeps of \hyperref[tilesec:6.3]{§6.3} show that we can do the calculation in parts. They give us no such controlled comparison.

\Needspace{7\baselineskip}
\subsection{7.3. Continuing across radial bands from the origin}\label{tilesec:7.3}

In \hyperref[tilesec:6.2.2]{§6.2.2} we began with the farthest prime someone else had found. Suppose nobody has told us where to look. Can we start at zero and keep adding one more band? Finding a crossing in each of two successive bands need not give us a crossing of their union. The first walk may finish at one end of the common arc and the second start at the other.

For a lower bound on reach from zero we should like to exhibit a single walk. Check every prime on it and every jump, including the first jump from zero. The distance of the last prime gives a lower bound, however much of the plane we have left unexplored. To prove it is a farthest prime we also need a matching upper bound, as in Tinsman's argument in \hyperref[tilesec:2.6]{§2.6}.

Suppose the region already processed meets the next band at three contacts \(a,b,c\). We have reached only \(a\) from zero. We have also found a path from \(b\) to \(c\) in the processed region. The new band joins \(a\) to \(b\) and has a route from \(c\) to its far side. We can now go from \(a\) to \(b\), \textbf{back into the preceding region} to get to \(c\), and out again. Retaining only the contact reached from zero would lose this route.

On the column frontier we kept even the classes which had reached neither collar (\hyperref[tilesec:4.6]{§4.6}). At a radial cut we likewise need the contacts available to the next computation, their partition according to connections through the processed region, and the marks of the resulting classes. A radial cut requires its own coverage argument. Both bands must identify the same contacts and account for every jump across the cut. When we use ports, we must include the parts of their strips extending beyond the cut.

For a crossing test on the whole annulus the two marks refer throughout to the \emph{original} collars. A cut by itself gives no prime a mark. We must also remember any crossing already found.

For a search from zero, a mark must record a verified connection to zero. Marking every prime in each new inner collar would allow us to start afresh there. A farthest-point search must also keep the maxima of groups that may subsequently be reached. Even with bands of fixed width, the length of the circular interface grows with the radius.

In a \href{https://github.com/buildoak/gaussian-moat-cuda/blob/e2f5d318a51a11adfa8e6daf1058f2865eeedada/tiles-maxxing/lb-source-propagation/docs/lb-static-reach-production-report-20260609.md\#L94-L108}{June comparison} we took \(K=36\), inner radius \(60\,000\,000\) and width \(8\,192\). We computed the annulus first in one piece and then in two bands of width \(4\,096\). The program visited \(6\,125\,167\) tiles the first time and \(6\,359\,560\) the second. It reported a crossing in both cases and the same connections at the far boundary. The saved checksums of the two final records agree (\mbox{\texttt{paper/evidence/bands/split.json}}). In both calculations we allowed every prime in the original inner collar as a start. The comparison tells us nothing about which of these primes we could reach from zero.

To test continuation from zero we would begin with an exact calculation in a small disk, as we did at \(K=32\) in \hyperref[tilesec:6.2.1]{§6.2.1}. At each cut we would compare all the retained contacts, their partition and their marks with those from a single computation up to the same cut. In the three-contact example both versions could agree that only \(a\) had been reached and still disagree about \(b\) and \(c\). Finally, we would reconstruct and check a walk from zero, including any excursions back across the cuts.

\Needspace{7\baselineskip}
\subsection{7.4. The shortest crossing}\label{tilesec:7.4}

How many jumps do we need to get from one collar to the other? Suppose we saved every tile report. Could we read the answer from them?

With jumps of at most two units we crossed the annulus of radii 46 and 58 in five jumps (\hyperref[tilesec:1.5]{§1.5}). Let us forbid a single landing in our octant. \textbf{The minimum will go up from five jumps to six. Every tile will send exactly the same report as before.}

\begin{figure}
\centering
\includegraphics[width=1\linewidth,height=\textheight,keepaspectratio]{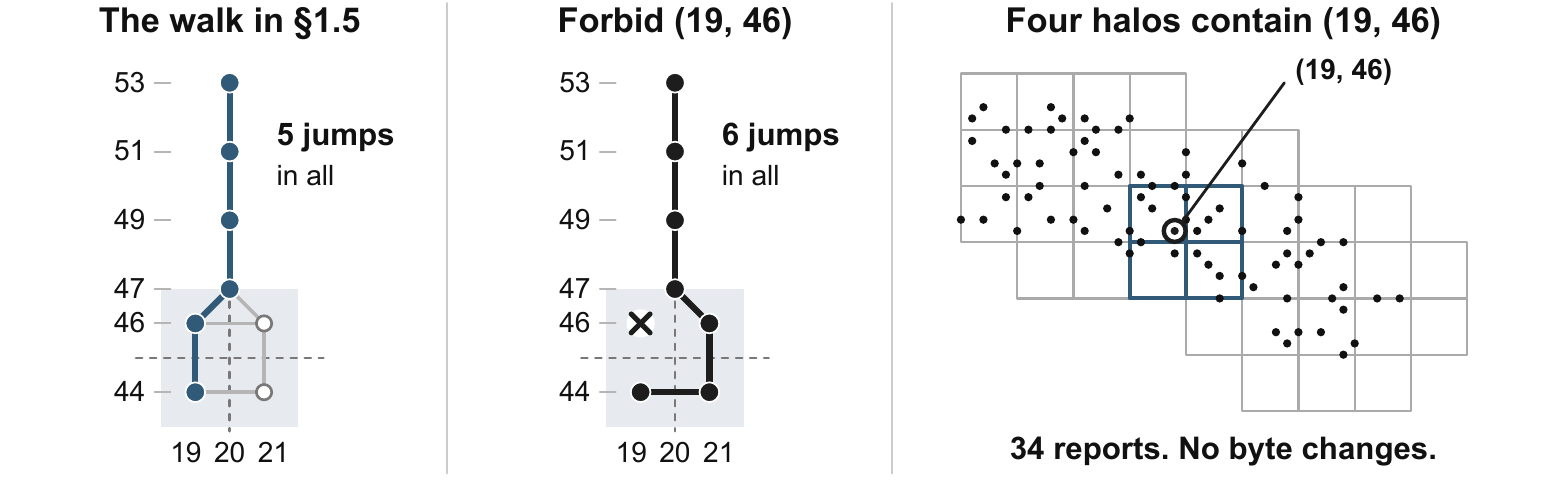}
\caption{The octant annulus and the two walks. At right the 79 primes are shown on the grid of 34 tiles. The four tiles with heavy outlines have \((19,46)\) in their halos. At left and centre, the shading shows the part common to all four halos. The dashed lines meet at the tile corner \((20,45)\).}
\label{tilefig:65}
\end{figure}

Take the 79 Gaussian primes in our octant of the annulus. We supply them directly, since the large-radius sieve does not apply here. At \(K=4\) and \(S=5\) there are 34 tiles. \hyperref[tilefig:65]{Figure~42} shows the walk of five jumps. \[
(19,44)\to(19,46)\to(20,47)\to(20,49)\to(20,51)\to(20,53).
\] Forbid the landing at \((19,46)\). The point is still a Gaussian prime. We have imposed an extra restriction on the walk. To get from \((19,44)\) to \((20,47)\) we can take three jumps in place of the first two. \[
(19,44)\to(21,44)\to(21,46)\to(20,47).
\] The last three jumps are unchanged.

\textbf{Allowing for every starting prime.} Run a breadth-first search from \emph{all} the inner-collar primes at once. Give them level zero, give their unnumbered neighbours level one, and continue. The first outer-collar prime occurs at level five in the original graph and level six after the deletion. Since one jump can raise the level by at most one, these are lower bounds as well as the lengths of the displayed walks.

\Needspace{20\baselineskip}
\textbf{The information in the reports.} The three neighbours of \((19,46)\) are \((19,44)\), \((21,46)\) and \((20,47)\). All three lie on the detour. The forbidden prime lies one unit to the left of \(a=20\) and one above \(b=45\). With a margin of two units, every halo and every face strip containing the prime also contains the entire detour. A local group is a component in the halo and a port is a component in a strip. In either case we can replace a visit to the forbidden prime by a path between its neighbours in the very same region. No group or port splits.

The forbidden prime carries neither collar mark. Nor can it be the first prime in its group or port, since \((19,44)\) precedes it in either coordinate order. The groups keep their labels and the ports keep their positions.

The check in \mbox{\texttt{paper/evidence/pin}} compares all \(34\cdot256=8\,704\) bytes. In \mbox{\texttt{Pin.lean}}, \mbox{\texttt{sites\_iff}} checks the original prime set, \mbox{\texttt{five}} and \mbox{\texttt{six}} check the walks and \mbox{\texttt{minimum}} proves both lower bounds. Even if we add the coordinates of the first prime in every group and port, the reports still agree~(\mbox{\texttt{same}}).

Both sets of permitted landings admit a crossing. Only one admits a crossing in five jumps. Any rule for computing the minimum from the addresses and reports alone must give the same number for both inputs and hence be wrong for one (\mbox{\texttt{no\_distance}}).

There is an expensive way of saving enough. Give every prime shared by two or more halos a name. In each halo tabulate the minimum number of jumps between every pair of named primes, from each to each collar and between the two collars, always staying in the halo. Use infinity where there is no path. Use the collars only as endpoints. Change halos only at the same named prime, at no cost. The least sum from collar to collar is the answer. Assign each jump of a shortest crossing to a halo containing it (\hyperref[tileres:5]{Lemma~5}). Splitting the walk at each change of halo gives a sum no greater than its length. Conversely, every finite sum along such a route can be realised by joining local walks.

With \(m\) shared primes in a halo the first table alone has \(\binom{m}{2}\) entries. How much can we save? It is tempting to keep just one prime per port. Even in the unmodified prime graph, requiring a walk to visit the representative can cost extra jumps.

\par\nobreak{\footnotesize\itshape\noindent\phantomsection\label{tilecall:F.4}\hyperref[tilesec:F.4]{F.4\enspace A detour via a representative, p.~\pageref*{tilesec:F.4}}\par}

\clearpage
\subsection{7.5. Recognising a component when we meet it again}\label{tilesec:7.5}

At width \(15\,636\) we had to leave the annulus to reach a finish from \(U\) (\hyperref[tilesec:6.5.6]{§6.5.6}). If we may choose our starting prime we can leave out the detour altogether. This freedom lets us answer a question about a whole component from just two of its primes.

Take a nearest prime to zero and a farthest one in the component. Keeping the width of the annulus fixed, slide both circles outwards. For how long can this component supply a crossing?

\Needspace{5\baselineskip}
\phantomsection\label{tileres:18}
\textbf{Proposition 18 (the interval of crossings).} Let \(H\) be a finite component of the full Gaussian prime graph with jump limit \(d=\sqrt K\). Write \(m\) and \(M\) for its least and greatest radii. Fix \(W>2d\). The starting prime may vary with \(r\). For \(r>0\), the annulus of radii \(r\) and \(r+W\) contains a crossing in \(H\) if and only if \[
 m\le r+d \qquad\text{and}\qquad M\ge r+W-d.
\]

\begin{figure}
\centering
\includegraphics[width=1\linewidth,height=\textheight,keepaspectratio]{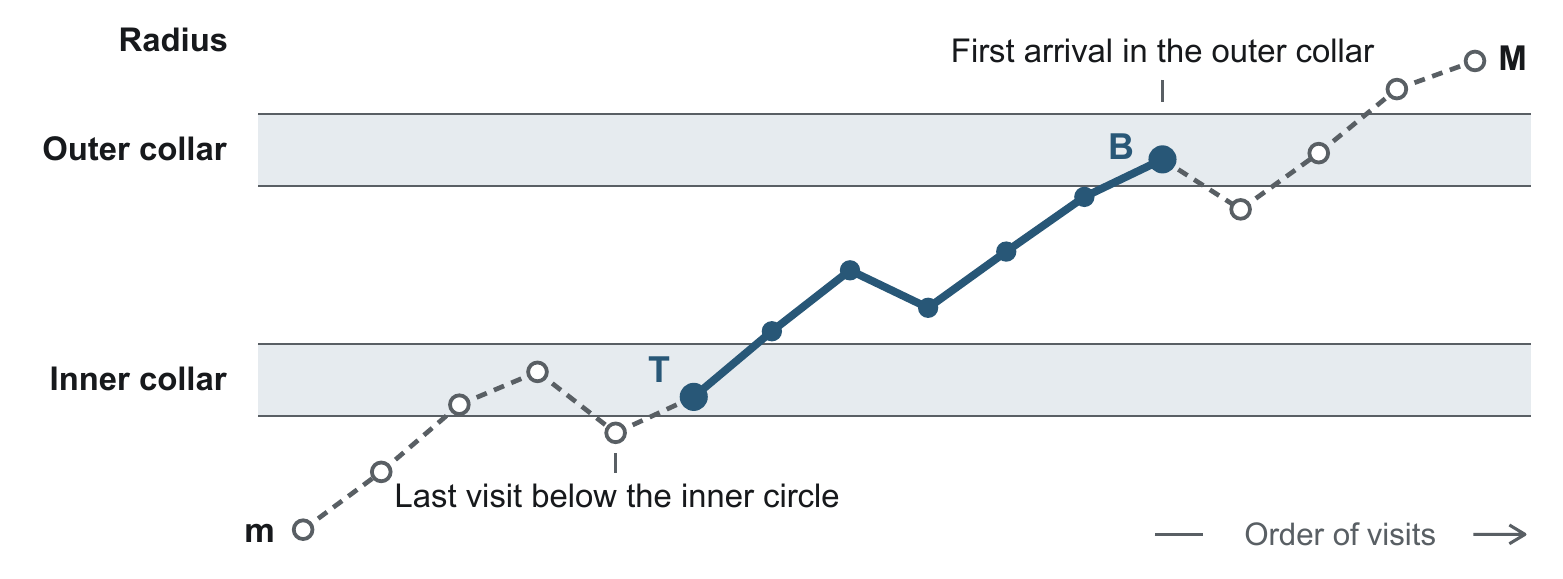}
\caption{One walk from a nearest prime to a farthest, drawn schematically. Height gives radius. No jump can change it by more than the thickness of a shaded strip. Stop at \(B\). Read backwards from \(B\) until we first find a prime below the inner circle. Keep the walk from the next landing \(T\) in the forward direction, just as we did in \hyperref[tilesec:6.5.6]{§6.5.6}.}
\label{tilefig:85}
\end{figure}

\emph{Proof.} The first and last primes of any crossing give the two inequalities.

Conversely, take any path in \(H\) from a prime of radius \(m\) to one of radius \(M\). Stop at the first landing of radius at least \(r+W-d\). We started strictly below that radius since \(m\le r+d<r+W-d\). The last jump had length at most \(d\), so we stopped inside the outer circle.

If we went below radius \(r\) before stopping, begin just after the last such visit. That jump took us into the inner collar. Otherwise the initial prime already belonged to it. The retained path stays in the annulus and meets both collars.~\(\square\)

For positive integer inner radii we get a single interval, possibly empty, \[
 \max\{1,\lceil m-d\rceil\}\ \le r\le\ \lfloor M+d-W\rfloor .
\] The last-entry argument is formalised in \mbox{\texttt{LastEntry.lean}}. \hyperref[tileres:18]{Proposition~18} is proved here on paper. The interval tells us where a crossing exists. A single component may still break into many pieces inside the annulus.

\clearpage

\textbf{Which component lasts longer?} With the inner radius fixed at \(80\,000\,000\), the group of 152 starts failed first. It finished at \(z\). The other group could go on for another 151 widths, all the way to \(F\).

Now let us choose where to put the inner circle. \hyperref[tiletab:D.11]{Table~D.11} gives the extrema. The component through \(z\) extends almost 889 units farther \emph{inwards} than the component through \(F\). It more than makes up for what it loses at the other end.

\begin{figure}
\centering
\includegraphics[width=1\linewidth,height=\textheight,keepaspectratio]{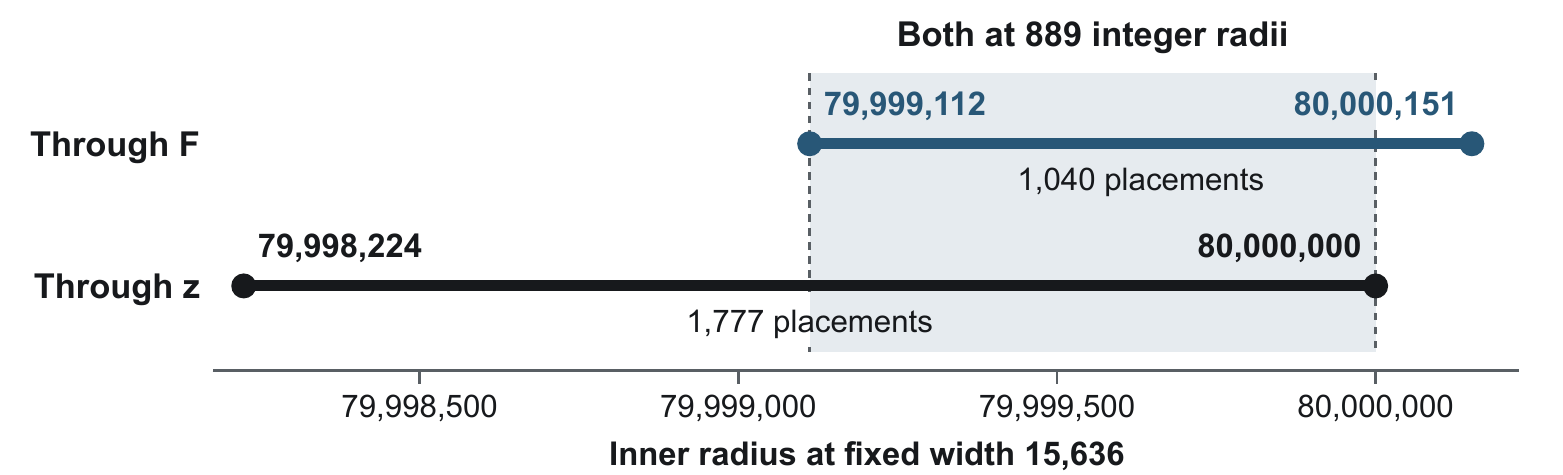}
\caption{Integer placements of the same annulus, using the exact squared radii in the computational records. At \(80\,000\,000\) both components still supply crossings. Move both circles out by one and the component through \(F\) still crosses and the one through \(z\) fails. Other components may supply crossings elsewhere on the scale.}
\label{tilefig:86}
\end{figure}

In fact the widest annuli with integer radii that the two components can cross have widths \[
\begin{aligned}
 \text{through } F\colon\quad &80\,015\,787-79\,999\,112=16\,675,\\
 \text{through } z\colon\quad &80\,015\,636-79\,998\,224=17\,412.
\end{aligned}
\] The component which failed first can cross an annulus \textbf{737 units wider}. For the island in \hyperref[tilesec:6.6]{§6.6}, the same calculation gives \(48\,584\) integer placements at width \(65\,536\).

\textbf{Recognising a return.} A gap in a sequence of crossings at fixed width tells us something even without the extrema. Take the jumps of length at most two in \hyperref[tilesec:C.1]{§C.1}. At width twelve we can cross at inner radius 35. At 36 through 42 we cannot. At 43 we can again. If one component supplied both crossings, take a path from the start of the first to the finish of the second. The proof of \hyperref[tileres:18]{Proposition~18} would give us a crossing at every intervening radius. The proof of \mbox{\texttt{separate\_crossings}} in \mbox{\texttt{FixedWidth.lean}} uses the smaller barrier from 38 to 48.

In two overlapping annuli we may be lucky enough to find a prime common to both walks. If we find none, a connection may still lie outside both. \href{https://www.preprints.org/manuscript/202612.0779/v1}{Tinsman (§4.1)} distinguishes components crossing one band from those connected to a specified base. Here we have no such base.

In \hyperref[tilesec:6.5.6]{§6.5.6} we settled the matter by following both components to exhaustion. \textbf{What could we save from two annular scans that would let us recognise the same component without measuring its full extent?}

\clearpage
\subsection{7.6. Local connectivity in other graphs}\label{tilesec:7.6}

In which graphs would we gain by using \hyperref[tileres:17]{Lemma~17}? For a prescribed set of named contacts we know how many bits a crossing test requires if we allow arbitrary undirected continuations (\hyperref[tilesec:E.5]{§E.5}). In choosing the pieces we have a further liberty. We can choose what to call a contact. By doing some of the work twice we arranged for two jobs to agree on a whole connected set of primes without either job sending us a single coordinate.

Edges of bounded range on a lattice allow narrow overlaps. We stand to gain most when we can compute the overlaps cheaply, send small reports in place of large interiors and keep few contacts live at a time.

\textbf{An application.} What can we learn about an electrical network without knowing the conductances? Take a finite network with positive conductances and two disjoint sets of terminals \(A\) and \(B\). Hold \(A\) at potential one and \(B\) at zero, with no internal sources. Given a solution of Kirchhoff's equations, the reports tell us whether the effective conductance is positive. At unit potential difference the current supplied at \(A\) equals the total power dissipated. A path from \(A\) to \(B\) has a voltage drop on at least one edge, so this power is positive. In the absence of such a path, sum the current balances over the vertices reachable from \(A\). No edge leaves this set and the net current supplied at \(A\) is zero.

Double every conductance. The same potentials still solve the equations and the current doubles. Every report remains unchanged.\footnote{\label{tilefn:07-further-work-response} The Lean proofs in \mbox{\texttt{formal/contacts}} assume rational conductances and a given rational solution. See \mbox{\texttt{sign\_from\_contacts}} in \mbox{\texttt{Boundary.lean}} and \mbox{\texttt{doubling}} in \mbox{\texttt{Network.lean}}. Calculating a boundary response requires further information. \href{https://arxiv.org/abs/1102.2950}{Dörfler and Bullo} describe the electrical reduction. \href{https://doi.org/10.1016/j.jcp.2017.04.021}{Hardin and Schuh} combine boundary responses recursively in a finite element calculation of effective conductivity.}

When we began putting our code on GitHub, we hoped somebody might come across it and find a use for it. Before we had finished writing this paper, somebody did.

Tinsman found a use for the sieve. We are particularly curious about the other half of the program.

We intend to try the following experiment on other graphs. We invite researchers and AI agents to try it with us, preferably on a problem they know a good deal better than we do.

Choose an instance small enough to solve in one piece. Solve it again in independent pieces. What is the smallest report each job can send and still let you recover the answer? Compare the two calculations for accuracy, time, peak memory and data transferred.

Now try to make the report a little smaller still. Leave something out.

\textbf{Can you construct two graphs which your shorter reports can no longer tell apart, although in one we can get from \(A\) to \(B\) and in the other we cannot?}

If you can, you have just explained why you kept that information.

\clearpage
\markright{Software and computational records}
\phantomsection
\section*{Software and computational records}\label{tilesec:intro-75}
\addcontentsline{toc}{section}{Software and computational records}

In the \href{https://github.com/buildoak/gaussian-moat-cuda/tree/paper-i-2026-12-24}{Paper I repository}, start with \mbox{\texttt{RELEASE.md}}. It identifies the original manuscript, the programs (revision \mbox{\texttt{0dc75486329e}}) and the separate inputs. The two experiments below need only the editable paper sources and Python.

\textbf{Two small experiments.} In the editable sources, run \mbox{\texttt{python3\ -B\ paper/diagrams/join.py}} with no additional libraries. It generates the primes in \hyperref[tilefig:19]{Figure~19}, constructs the two lists and joins them. Then it moves the outer circle from radius 47 to 48. The two lists stay the same. The outer marks in byte 212 change. To check the example after \hyperref[tileres:8]{Lemma~8}, run \mbox{\texttt{python3 -B paper/diagrams/portless.py}}.

\textbf{The algorithm.} Each job writes one 256-byte report. It contains four lists of connections, two sets of marks and a status byte (\hyperref[tilesec:A.4]{§A.4}). In \mbox{\texttt{paper/evidence/reports}} we reconstruct, among others, the only one of nearly \(2.69\) billion reports in the scan at \(K=40\) which required a 113th entry.

\textbf{The proof.} To read the statements of \hyperref[tilesec:4]{§4} alongside their formal counterparts, start with \mbox{\texttt{formal/Read.lean}}. The proof of the main theorem is in \mbox{\texttt{formal/TileOp/Theorem.lean}}. \hyperref[tilesec:F.1]{Section~F.1} gives the correspondence between steps of the argument and files.

\textbf{The computations.} Start in \mbox{\texttt{paper/evidence/tested-source}}. Choose a row of \hyperref[tiletab:6.2]{Table~6.2}, reconstruct the source files used for it and identify the executable and the records it produced. To check the positive answer, take the shorter walk in \mbox{\texttt{paper/evidence/witnesses}}. All \(10\,331\) jumps can be verified without a GPU. The checks of the three longer walks in \hyperref[tilesec:D.4]{§D.4} are in \mbox{\texttt{formal/paths}}.

\textbf{The comparisons.} In \mbox{\texttt{verification}}, the directories \mbox{\texttt{compare-paths}} and \mbox{\texttt{compare-curves}} give our two checks of Tinsman's certificates (\hyperref[tilesec:6.2.2]{§6.2.2}). To repeat our independent merge of the 64 strips in \hyperref[tilesec:D.5]{§D.5} one needs the separate archive \mbox{\texttt{tileop-k32-cuts.tar.xz}} or a fresh calculation of the strips.

\textbf{The additional experiments.} The data for the drawings include the integer counts for all \(15\,778\) widths, the two walks of \hyperref[tilesec:6.5.5]{§6.5.5}, the list of individual deletions, and the local check for \hyperref[tilefig:78]{Figure~33}. Checking the arithmetic in these tables is much less work than repeating the searches. In particular, the two walks alone cannot establish that there is no third way across.

For \hyperref[tilefig:84]{Figure~39} run \mbox{\texttt{python3 -B paper/diagrams/inward.py}}. It checks the possible first jumps from \(U\) and the walk to the outer collar. The sources and recorded output for \hyperref[tiletab:D.11]{Table~D.11} are in \mbox{\texttt{paper/evidence/components}}. Its \mbox{\texttt{check.py}} verifies the arithmetic without repeating the full searches.

For \hyperref[tilefig:82]{Figure~40} the editable sources include the \(62\,635\) jumps of \hyperref[tilesec:6.6]{§6.6}, the outline and the records of the census and separation check.

\textbf{The work on the paper.} The model totals and the arithmetic for the account of AI use are in \mbox{\texttt{paper/evidence/usage}}. Selected exchanges appear in \mbox{\texttt{research-process}}. The full records remain private.

\clearpage
\markright{Thanks}
\phantomsection
\section*{Thanks}\label{tilesec:intro-76}
\addcontentsline{toc}{section}{Thanks}

Well, this was quite a journey. Switching from \emph{we} to \emph{I} for a bit.

I had a very good time working on this problem. Educational, character-building and occasionally quite mind-boggling, particularly when it came to the analytical proofs.

I would like to thank my parents, my sisters and my friends for their infinite love, faith and support. A great many of the things I like about this paper I can trace back to you. Quite a lot of how I approach problems, how I think about them and around them, and where I look for leverage has been shaped by the most important people in my life.

Babushka Marina and Dedushka Sasha, when I was little you told me every day that I would grow up to be a great inventor and ``the CEO of flying saucers''.

Thank you both for being so wonderfully certain of my genius, for encouraging it and for loving that part of me unconditionally.

I would like to thank John Tinsman for the remarkably timely publication of his paper. It occurred to me upon reading it that I should probably sit down and finish mine, instead of waiting another month to reread it with a fresh mind.

Reading \href{https://purplesyringa.moe/blog/}{purplesyringa's blog} gave me a considerable appetite for squeezing the last few bytes and bits out of the protocol by which our tiles report their findings. A single byte per tile amounts to nearly 2.7 GB in one of our experiments.

Thank you, Fero, for helping me rediscover my enthusiasm and a good deal of my faith in the world when I needed it most.

Thank you, Lu, for the endlessly interesting and inspiring conversations that helped me through the last, and by far the hardest, mile of finishing this paper.

I should also thank the summer of 2026, Benchakiti Park in Bangkok, a V60, some very good coffee beans from Yemen, GABA tea and, quite unexpectedly, a blocked GitHub account.

\emph{Let's see them block a mathematics paper}, I thought at the time.

And Nobuyuki Tsuchimura. I have spent a considerable part of this year thinking about which primes he could afford to throw away.

\clearpage
\markright{On the use of AI}
\phantomsection
\section*{On the use of AI}\label{tilesec:intro-77}
\addcontentsline{toc}{section}{On the use of AI}

By the end of 2026 I suppose it is fairly obvious that AI had something to do with the production of this manuscript.

Quite how much is a story in itself.

In February 2026 a little \href{https://github.com/buildoak/tortuise}{terminal renderer of Gaussian splats} I had written went viral. While I was enjoying the rather unusual experience of watching the stars accumulate on GitHub, my account got suspended.

Being reasonably upset and unreasonably rebellious, I took particular pleasure in the thought that I had just found something nobody could ever block.

Mathematics.

One of my favourite books as a boy was John Derbyshire's \emph{Prime Obsession}. I have had a somewhat disproportionate interest in prime numbers ever since. My trusty agents had already given some thought to my strengths, weaknesses and rather deeply ingrained engineering habit of looking for leverage. They thought I might be of some use in the search for abc triples, on the Busy Beaver problem or on the Gaussian moat problem.

Naturally I picked the last one. It seemed the closest I could get to the Riemann hypothesis from my favourite book.

Incidentally, I had managed to go from Gaussian splats to Gaussian primes without leaving the month of February.

Things escalated somewhat.

There were hundreds of experiments, including a considerable amount of hill climbing in the space of CUDA implementations on a \$250 potato of a computer, my Jetson Orin Nano.

On the morning of 21 March, over a cheeseburger in Sandakan, I enquired how long one of the experiments was going to take.

About 57 years.

I spent the better part of the day explaining to my agents, with the aid of a freshly written mathematical description in \LaTeX, how we could start looking for a moat several hundred million units away from zero.

The new implementation passed its tests.

Guess where it started.

Zero.\footnote{\label{tilefn:back-sandakan} Alas, \href{https://www.nickoak.com/posts/flowers-for-dry-claude/}{my account of these events} appeared in March. Anthropic introduced the \href{https://www.anthropic.com/news/expanding-safeguards-ai-research}{restriction on AI research} in June and \href{https://www.wired.com/story/anthropic-responds-to-backlash-on-claudes-secret-sabotage-on-ai-research/}{later apologised} for failing to disclose it. We appear to have achieved the slowdown independently.}

Had I managed to get my research throttled by Anthropic before it became fashionable?

I eventually put Codex in charge.

There were days of this sort. There were days spent almost entirely with a fountain pen and a piece of paper. Days of experimentation, days of trying to understand what on earth we had just discovered and, eventually, a surprising number of days spent writing this paper.

The models changed. The software I used to talk to them changed. The way I organised their work, the things I trusted them with and the things I insisted on checking myself changed considerably.

The Gaussian moat problem remained.

\clearpage

It became something of a litmus test for every new arrangement I could think of for working with agents. In the process I built a private system of my own for coordinating them, which I call Jenkins.

By the small hours of 23 December 2026 I could account for \textbf{\(3\,190\) sessions} devoted to this problem. I took part in 140. In \(3\,034\) an agent had been sent off to do a job. The remaining 16 were 14 automatic warm-ups and two queries whose origin I could no longer establish.\footnote{\label{tilefn:back-jenkins} We count conversations, including unsuccessful attempts. An agent can receive several assignments in one session. From the count on 20 December we followed the two dedicated manuscript conversations and their workers to 01:23 Dubai time on 23 December 2026. We attribute each session to its recorded model. Providers differ in how they count tokens. We computed totals before rounding. The editable sources give the breakdown.}

Between us we had consumed 14.65 billion input tokens and produced 57.6 million output tokens. Of the former, 14.12 billion were read from a cache.

In fairness to the paper, we did read it more than once.

\begin{center}
\small
\setlength{\tabcolsep}{9pt}
\renewcommand{\arraystretch}{1.12}
\begin{tabular}{@{}lrrr@{}}
\toprule
& & \multicolumn{2}{c}{Tokens, millions}\\
\cmidrule(lr){3-4}
Model or family & Sessions & Input & Output\\
\midrule
Legacy Anthropic models & $1\,363$ & $2\,601.65$ & $18.819$\\
GPT-5.4 & $333$ & $808.38$ & $5.530$\\
GPT-5.5 & $564$ & $4\,254.60$ & $12.332$\\
GPT-6 Astra & $115$ & $886.18$ & $3.100$\\
GPT-6.3 Astra & $384$ & $5\,868.29$ & $14.315$\\
Other GPT models & $412$ & $231.50$ & $3.280$\\
Gemini family & $19$ & $2.54$ & $0.252$\\
\midrule
Total & $3\,190$ & $14\,653.14$ & $57.627$\\
\bottomrule
\end{tabular}
\end{center}

I estimate my own contribution at 600--800 hours, including a fair amount of thinking that took place between messages.

The agents helped me explore algorithms, write and optimise the CUDA code, conduct experiments, hunt for counterexamples, develop and formalise the proofs and prepare the figures and text of this manuscript. Astra Pro supplied the interval argument in \hyperref[tilesec:7.5]{§7.5} and the starting primes for the two searches in \hyperref[tilesec:D.9.1]{§D.9.1}. I take responsibility for the results.

Occasionally I went to considerable trouble to make sure an agent knew \emph{less}.

Take \hyperref[tilesec:3.2.5]{§3.2.5}. Having spent months thinking about tile reports, I had become singularly unqualified to judge how difficult it was to understand one for the first time. We gave fresh AI agents different versions of the explanation, one apiece, and a new pair of reports to join. Another agent marked their answers without knowing who had read which version.

One reader matched all three pairs of ports correctly and still joined the wrong groups.

I would have learnt very little by asking whether the explanation was clear.

I have been trying to think of a good way to convey what having access to all this machinery feels like.

When I was eight, I wrote a letter to Santa Claus asking him for a laboratory. A proper one. There was quite enough room for it in my parents' garden.

It has taken a little longer than I expected.

I have my laboratory now.

And I am very happy.

\clearpage
\markright{References}
\phantomsection
\section*{References}\label{tilesec:intro-78}
\addcontentsline{toc}{section}{References}

\begingroup
\linespread{1}\small
\setlength{\parskip}{2pt plus .5pt}

\Needspace{7\baselineskip}
\phantomsection
\subsection*{Gaussian primes and the moat problem}\label{tilesec:intro-79}
\addcontentsline{toc}{subsection}{Gaussian primes and the moat problem}

K. Conrad. \href{https://kconrad.math.uconn.edu/blurbs/ugradnumthy/Zinotes.pdf\#page=33}{The Gaussian Integers}. See Theorem 9.9.

P. Erdős. \href{https://doi.org/10.1007/BFb0063064}{Problems and Results on Combinatorial Number Theory III}. In \emph{Number Theory Day}, Lecture Notes in Mathematics \textbf{626}, 43--72, 1977. See \href{https://web.archive.org/web/20241212042457id_/https://renyi.hu/~p_erdos/1977-27.pdf\#page=27}{p.~69}.

T. F. Bloom. \href{https://www.erdosproblems.com/952}{Erdős Problem 952}.

Zoo de La Palmyre. \href{https://www.zoo-palmyre.fr/en/impala}{Impala}. For the length of a jump in §1.2.

\Needspace{7\baselineskip}
\phantomsection
\subsection*{Periodic sieves, random models and the general theorem}\label{tilesec:intro-80}
\addcontentsline{toc}{subsection}{Periodic sieves, random models and the general theorem}

E. Gethner and H. M. Stark. \href{https://doi.org/10.1080/10586458.1997.10504616}{Periodic Gaussian Moats}. \emph{Experimental Mathematics} \textbf{6}, 289--292, 1997.

I. Vardi. \href{https://doi.org/10.1080/10586458.1998.10504373}{Prime Percolation}. \emph{Experimental Mathematics} \textbf{7}, 275--289, 1998. See \href{https://empslocal.ex.ac.uk/people/staff/mrwatkin/zeta/vardi2.pdf\#page=10}{§§6--7}.

C. Hammarsten, R. Helmreich, A. Krishnan, J. Meier and N. Schmitz. \href{https://topology.nipissingu.ca/tp/reprints/v56/tp56001.pdf\#page=2}{Persistent Homology and Random Models of the Gaussian Primes}. \emph{Topology Proceedings} \textbf{56}, 1--24, 2020.

J. Merikoski, reporting joint work with J. Maynard. \href{https://ems.press/content/serial-article-files/46986?nt=1\#page=46}{On the Gaussian Moat Problem}. In \href{https://doi.org/10.4171/OWR/2022/50}{\emph{Analytic Number Theory}}, \emph{Oberwolfach Reports} \textbf{19}, 2940--2942, 2022.

OpenAI. \href{https://github.com/openai/math/blob/adc7f1241b42e322a6451854ab7e4b4c146bf78a/preprints/Bounded-Step-Walks-on-Gaussian-Primes-September-26-2026/paper.pdf}{Bounded-Step Walks on Gaussian Primes}. Preprint, 26 September 2026. See also the \href{https://github.com/openai/math/blob/adc7f1241b42e322a6451854ab7e4b4c146bf78a/lean/OAI/NumberTheory/GaussianMoat/Main.lean\#L99-L103}{Lean formalisation}.

OpenAI. \href{https://openai.com/index/sharing-ai-progress-in-mathematics/}{Sharing AI progress in mathematics}. Release announcement, 6 October 2026.

Y. Zhang. \href{https://doi.org/10.5281/zenodo.23249743}{Bounded step walks on irreducibles in quadratic orders}. Zenodo, version 1.0, 8 October 2026.

R. Popescu. \href{https://hexagonmath.org/pdf/2612.00582v1}{Bounded-Step Walks on Irreducibles in Quadratic Number Fields}. Hexagon 2612.00582v1, dated 29 November 2026.

\Needspace{7\baselineskip}
\phantomsection
\subsection*{Searches and certificates}\label{tilesec:intro-81}
\addcontentsline{toc}{subsection}{Searches and certificates}

J. H. Jordan and J. R. Rabung. \href{https://doi.org/10.1090/S0025-5718-1970-0256976-8}{A Conjecture of Paul Erdős Concerning Gaussian Primes}. \emph{Mathematics of Computation} \textbf{24}, 221--223, 1970.

E. Gethner, S. Wagon and B. Wick. \href{https://doi.org/10.1080/00029890.1998.12004889}{A Stroll Through the Gaussian Primes}. \emph{American Mathematical Monthly} \textbf{105}, 327--337, 1998.

N. Tsuchimura. \href{https://www.keisu.t.u-tokyo.ac.jp/data/2004/METR04-13.pdf}{Computational Results for Gaussian Moat Problem}. University of Tokyo, METR 2004--13, March 2004. Our page and section numbers refer to this report. \href{https://doi.org/10.1093/ietfec/e88-a.5.1267}{Journal version} in \emph{IEICE Transactions on Fundamentals} \textbf{E88-A}, 1267--1273, 2005.

S. Prasad. \href{https://arxiv.org/abs/1412.2310v1}{Walks on Primes in Imaginary Quadratic Fields}. arXiv:1412.2310v1, 2014.

H. Florez and A. Cárdenas-Avendaño. \href{https://doi.org/10.1007/978-3-030-61702-8_33}{A Computer-Based Approach to Study the Gaussian Moat Problem}. In \emph{Applied Informatics}, CCIS \textbf{1277}, 481--492, 2020.

Z. Engberg. \href{https://github.com/zebengberg/gaussian-integer-sieve/tree/7b9ddb39d7ba906789702f680571efd86b67c8f2}{Gaussian Integer Sieve}. Software, revision \mbox{\texttt{7b9ddb3}}, 30 January 2021.

Erdős Problem a Day. \href{https://erdosproblemaday.com/report/952}{Erdős Problem 952. Gaussian moat problem}. Working report, §3, consulted 20 December 2026.

N. M. P. S. K. Bandara. \href{https://doi.org/10.5539/jmr.v18n3p101}{Step-Norm Thresholds and Prime-Walk Connectivity in the Eisenstein Integers}. \emph{Journal of Mathematics Research} \textbf{18}, 101--113, 2026.

J. Tinsman. \href{https://doi.org/10.5281/zenodo.24600452}{Gaussian Prime Moat Certificates: K20--K40}. Zenodo, 27 November 2026.

J. Tinsman. \href{https://doi.org/10.20944/preprints202612.0779.v1}{Exact Gaussian Moat Points to \(K=40\) with Verifiable Certificates Using Adaptive Corridors}. Preprints.org, version 1, 8 December 2026.

\clearpage

\Needspace{7\baselineskip}
\phantomsection
\subsection*{Connected components and information at a boundary}\label{tilesec:intro-82}
\addcontentsline{toc}{subsection}{Connected components and information at a boundary}

A. Hajnal, W. Maass and G. Turán. \href{https://doi.org/10.1145/62212.62228}{On the Communication Complexity of Graph Properties}. \emph{STOC}, 186--191, 1988. See the matrix on \href{https://igi-web.tugraz.at/PDF/38.pdf\#page=2}{p.~187}.

D. A. Bader and J. JáJá. \href{https://doi.org/10.1145/209936.209950}{Parallel Algorithms for Image Histogramming and Connected Components with an Experimental Study (Extended Abstract)}. \emph{PPoPP}, 123--133, 1995.

N. R. Moloney and G. Pruessner. \href{https://doi.org/10.1103/PhysRevE.67.037701}{Asynchronously Parallelized Percolation on Distributed Machines}. \emph{Physical Review E} \textbf{67}, 037701, 2003.

I. Mező. \href{https://cs.uwaterloo.ca/journals/JIS/VOL14/Mezo/mezo9.pdf\#page=2}{The \(r\)-Bell Numbers}. \emph{Journal of Integer Sequences} \textbf{14}, Article 11.1.1, 2011.

R. van Bevern, R. G. Downey, M. R. Fellows, S. Gaspers and F. A. Rosamond. \href{https://doi.org/10.1007/s00453-015-9977-x}{Myhill--Nerode Methods for Hypergraphs}. \emph{Algorithmica} 73 (2015), 696--729. See \href{https://arxiv.org/abs/1211.1299v5}{Definition 3.6}.

O. Štava and B. Beneš. \href{https://doi.org/10.1016/B978-0-12-384988-5.00035-8}{Connected Component Labeling in CUDA}. In \emph{GPU Computing Gems Emerald Edition}, 569--581, 2011. See \href{https://www.cs.purdue.edu/cgvlab/www/resources/papers/Stava-2011-Chapter_35_-_Connected_Component_Labeling_in_CUDA.pdf\#page=4}{§35.3}.

J. Chen, Q. Yao, H. Sabirin, K. Nonaka, H. Sankoh and S. Naito. \href{https://arxiv.org/abs/1708.08180v2}{An Optimized Union-Find Algorithm for Connected Components Labeling Using GPUs}. arXiv:1708.08180v2, 2017.

F. Bolelli, S. Allegretti, L. Lumetti and C. Grana. \href{https://doi.org/10.1109/TPDS.2024.3434357}{A State-of-the-Art Review With Code About Connected Components Labeling on GPUs}. \emph{IEEE Transactions on Parallel and Distributed Systems} \textbf{37}, 885--904, 2026.

F. Dörfler and F. Bullo. \href{https://doi.org/10.1109/TCSI.2012.2215780}{Kron Reduction of Graphs With Applications to Electrical Networks}. \emph{IEEE Transactions on Circuits and Systems I} \textbf{60}, 150--163, 2013.

T. J. Hardin and C. A. Schuh. \href{https://doi.org/10.1016/j.jcp.2017.04.021}{Fast finite element calculation of effective conductivity of random continuum microstructures: The recursive Poincaré--Steklov operator method}. \emph{Journal of Computational Physics} \textbf{342}, 1--12, 2017.

\Needspace{7\baselineskip}
\phantomsection
\subsection*{Primality tests and CUDA}\label{tilesec:intro-83}
\addcontentsline{toc}{subsection}{Primality tests and CUDA}

J. Feitsma, with data arranged and edited by W. Galway. \href{https://web.archive.org/web/20250716032931/https://www.cecm.sfu.ca/Pseudoprimes/}{Tables of pseudoprimes and related data}. Updated 25 April 2013.

W. Izykowski. \href{https://miller-rabin.appspot.com/}{Deterministic variants of the Miller--Rabin primality test}. See \href{https://miller-rabin.appspot.com/\#records}{J. Sinclair's seven bases} of 20 April 2011 and the \href{https://miller-rabin.appspot.com/\#links}{filtered list of base-two strong pseudoprimes}.

M. Forišek and J. Jančina. \href{https://ceur-ws.org/Vol-1326/020-Forisek.pdf}{Fast Primality Testing for Integers That Fit into a Machine Word}. \emph{CEUR Workshop Proceedings} \textbf{1326}, 20--30, 2015. See §§2.2--3.

J. Sorenson and J. Webster. \href{https://doi.org/10.1090/mcom/3134}{Strong Pseudoprimes to Twelve Prime Bases}. \emph{Mathematics of Computation} \textbf{86}, 985--1003, 2017. See \href{https://arxiv.org/pdf/1509.00864\#page=2}{Theorem 1.1}.

A. Epstein. \href{https://github.com/Eppie/euler/blob/d45112ecb86e4cca7946d3062c4d30a129947168/bench/FJ64_262K.cc}{FJ64\_262K implementation and witness table}. \mbox{\texttt{Eppie/euler}}, revision \mbox{\texttt{d45112ec}}, 5 May 2019.

NVIDIA. \href{https://docs.nvidia.com/cuda/archive/12.4.1/cuda-c-programming-guide/index.html}{CUDA C++ Programming Guide}, 12.4.1, §§4.1--4.2 and 7.14.

NVIDIA. \emph{CUDA Programming Guide}, 13.5. See \href{https://docs.nvidia.com/cuda/archive/13.5.0/cuda-programming-guide/02-basics/writing-cuda-kernels.html\#gpu-device-memory-spaces}{GPU Device Memory Spaces}, §2.3.3, and \href{https://docs.nvidia.com/cuda/archive/13.5.0/cuda-programming-guide/05-appendices/cuda-cpp-memory-model.html\#data-races}{Data Races}, §5.8.4.

\endgroup

\clearpage
\markright{Appendix A. CUDA implementation}
\section{Appendix A. CUDA implementation of TileOp}\label{tilesec:A}

\Needspace{7\baselineskip}
\par\addvspace{9pt}\phantomsection\label{tilesec:A.1}\nobreak
\addcontentsline{toc}{subsection}{A.1. Dividing prime generation among threads}\nobreak
\hrule height .4pt\nobreak\vspace{3pt}\nobreak
{\noindent\small\textsc{CUDA implementation}\hfill\emph{\hyperref[tilecall:A.1]{Back to \S3.2.1, p.~\pageref*{tilecall:A.1}}}\par}\nobreak\vspace{-7pt}\nobreak
\subsection*{A.1. Dividing prime generation among threads}

The sieve produces a list of candidates. The primality test turns that list into a bitmap (\hyperref[tilesec:3.2.1]{§3.2.1}). A thread sieving a column can cross out an arithmetic progression of sites once it has found the first. A thread testing one site has little use for its neighbours. We therefore divide the columns among threads in the first kernel and the list of candidates in the second.

The sieve and the primality test use different tables. The host starts with the \(1\,229\) ordinary primes through \(10\,000\). There is one even prime, handled by a parity mask. Of the remaining primes, \(609\) are congruent to \(1\) modulo \(4\) and split in the Gaussian integers. The other \(619\) are congruent to \(3\) modulo \(4\) and remain prime. For each split prime \(p\), the host finds the smaller positive root \(r_p\) of \(-1\) modulo \(p\). Roots, sieving primes and reciprocal constants for fast remainders go to constant memory. The larger table supplies the second base for the primality test.

The sieve stage assigns one GPU block to one tile. Each active thread takes one vertical column, fixing \(a\) and scanning its integer positions along \(b\). It keeps a private mask with one bit per position. A set bit excludes that position. At \(S=256\) with \(K=36\) or \(40\), a column's 269 positions require nine 32-bit words.

Consider one divisor. Take \(p=5\), \(r_p=2\), and a column with \(a\equiv 1\bmod 5\). The rows excluded by 5 have \(b\equiv 2\) or \(3\bmod 5\). Subtract the first halo row \(b_0\) modulo 5 to get the first two mask indices. From either index, advance by 5 until leaving the mask. No operation in this loop needs to form \(a^2+b^2\). Even when the halo extends across an axis, the starting remainder must lie in \([0,p-1]\).

The column \(a=0\) needs special care. Every sieving prime divides zero. Applying the rule for \(p\equiv3\bmod4\) on this column would cross out \((0,103)\) as a multiple of 103. Yet \((0,103)\) is itself a Gaussian prime. We omit these exclusions on the axis and test \(b\) itself. Off the axis we test the norm, which in the admitted annulus exceeds every prime in the sieve.

The \(262\,144\) bases for the second round of FJ64\_262k occupy 512 KiB of read-only device storage, 16 bits per entry. A thread testing a survivor needs at most one entry, selected by hashing the integer under test.

\textbf{Prime-generation pseudocode.} Assume \(R_{\mathrm{in}}\ge100\), representable coordinate and norm arithmetic, and the shared tables described above. The input is a tile corner \((t_a,t_b)\), side \(S\), squared jump limit \(K\), annular radii and candidate capacity \(M\) (\(16\,384\) in production). Here \(\operatorname{Prime}_{\rm full}\) includes small-factor screening. \(\operatorname{Prime}_{\rm screened}\) uses the sieve's screening. Both use the cited FJ64 construction.

\begin{center}
\begin{minipage}{\linewidth}
\small
\renewcommand{\arraystretch}{1.08}
\begin{tabular}{@{}r@{\quad}p{0.91\linewidth}@{}}
1 & $C\gets\lfloor\sqrt K\rfloor$; $h\gets S+2C+1$; $(a_0,b_0)\gets(t_a-C,t_b-C)$.\\
2 & $Q\gets[\,]$ with capacity $M$; $\mathit{overflow}\gets\mathrm{false}$.\\
3 & For each column $x=0,\ldots,h-1$, independently:\\
4 & \quad $a\gets a_0+x$; initialise $E[y]\gets[a\bmod 2=(b_0+y)\bmod 2]$.\\
5 & \quad For each tabulated $p\equiv1\pmod4$:\\
6 & \qquad set $E[y]\gets1$ wherever $b_0+y\equiv\pm r_p\cdot(a\bmod p)\pmod p$.\\
7 & \quad If $a\ne0$, for each tabulated $p\equiv3\pmod4$ dividing $a$:\\
8 & \qquad set $E[y]\gets1$ wherever $p\mid(b_0+y)$.\\
9 & \quad Atomically reserve slots in $Q$ for this column's survivors $(x,y)$ with $E[y]=0$. Write only slots below $M$ and flag any excess.\\
10 & After all columns finish, initialise the $h\times h$ prime bitmap $B\gets0$.\\
11 & For each stored $(x,y)\in Q$, independently:\\
12 & \quad $(a,b)\gets(a_0+x,b_0+y)$; $n\gets a^2+b^2$.\\
13 & \quad Skip unless $0\le a\le b$ and $R_{\mathrm{in}}^2\le n\le R_{\mathrm{out}}^2$.\\
14 & \quad If $a=0$: $q\gets[b\equiv3\pmod4]\land\operatorname{Prime}_{\rm full}(b)$.\\
15 & \quad Otherwise: $q\gets[n\equiv1\pmod4]\land\operatorname{Prime}_{\rm screened}(n)$.\\
16 & \quad If $q$ is true, set bit $B[y,x]$ by atomic OR on its word.\\
17 & If $\mathit{overflow}$ is true, return $\mathrm{INVALID}$; discard the partial result.\\
18 & Otherwise return $(B,\mathrm{VALID})$.\\
\end{tabular}
\end{minipage}
\end{center}

All mask indices satisfy \(0\le y<h\). In line 4 we compare the low bits of the two coordinates. Each fits in a signed 32-bit integer, but their sum need not. In line 6 we reduce before multiplying. In line 12 we widen both coordinates to 64 bits before squaring. The validity flag refers to this stage alone. In particular, an invalid result must never be used to infer the absence of primes.

\textbf{CUDA execution and storage.} The two prime-generation stages use separate kernels, \mbox{\texttt{kernel\_sieve}} and \mbox{\texttt{kernel\_mr}}, each assigning one thread block to a tile. CUDA schedules threads in groups of 32, called \emph{warps}.\footnote{\label{tilefn:a-cuda-cuda-execution} NVIDIA, \href{https://docs.nvidia.com/cuda/archive/12.4.1/cuda-c-programming-guide/index.html\#simt-architecture}{\emph{CUDA C++ Programming Guide}, version 12.4.1, sections 4.1--4.2}. A block's warps need not execute simultaneously. Resident blocks are limited by hardware resources, including registers and shared memory. We give the default launch sizes.} With \(S=256\) and \(C=6\), the sieve needs 269 column workers. Its default block size, 288, is the smallest multiple of 32 that covers them. That gives nine warps, with 19 threads skipping the column work. With only 256 threads, 13 columns would go unsieved. A compile-time check rejects such a configuration. Each active thread's nine-word mask represents 269 positions in 288 bits, with unused bits excluded from the survivor count. This keeps the repeated sieve updates private to the thread instead of maintaining a shared mask for the whole tile.

After sieving, each active thread counts its survivors and reserves a consecutive range in the tile's candidate buffer using an atomic addition to a per-tile counter in CUDA shared memory. Atomic reservation prevents threads from writing over one another. The thread enumerates its surviving bit positions and stores their two halo-relative coordinates in one 32-bit word per candidate. The buffer holds up to \(16\,384\) candidates in 64 KiB. Writes beyond this capacity are suppressed, the retained count is capped, and any excess sets an overflow flag. The testing stage may still process the bounded partial list, but its bitmap is invalid. Overflow leaves the computation incomplete.\footnote{\label{tilefn:a-cuda-candidate-overflow} The flag travels with the report. The kernels can finish bounded work on the partial list, but the audit rejects the run.}

The testing kernel divides the candidate list among 256 threads, or eight warps. Thread \(t\) handles candidates \(t,t+256,t+512,\ldots\) until it reaches the end of that list. Changing the number of threads and the stride together leaves the same set of candidates to test. Thus 256 is a tunable execution choice, independent of both the candidate count and our choice of \(S=256\).

The two kernels are launched in order on the same CUDA stream, so candidate testing starts after sieving has finished. Before testing, the threads collectively clear their tile's bitmap and synchronise within that block. Accepted primes set bits using atomic OR, so simultaneous updates to different bits of the same word are not lost. Each bitmap row occupies nine 32-bit words. All 269 rows require \(269\times9\times4=9\,684\) bytes. The candidate buffer and bitmap reside in global device memory and pass results between kernels without a trip through host memory. Separating the kernels permits different block sizes and compiler register limits for the two tasks.

Two threads can reserve space for their candidates in either order. Each accepted prime, however, sets a bit at a position determined entirely by its coordinates. We shall number the primes by reading the \emph{completed bitmap} in row order. The order in which the candidates arrived disappears here.

The private mask is only part of the working storage. A thread needs other variables too, and the compiler decides which values live in registers. The nine words therefore tell us neither the thread's total register count nor whether the compiler keeps every word in registers.

\par\nobreak{\footnotesize\itshape\noindent\phantomsection\label{tileend:A.1}\hyperref[tilecall:A.1]{Back to \S3.2.1, p.~\pageref*{tilecall:A.1}}\par}

\Needspace{7\baselineskip}
\par\addvspace{9pt}\phantomsection\label{tilesec:A.2}\nobreak
\addcontentsline{toc}{subsection}{A.2. Concurrent unions in the halo}\nobreak
\hrule height .4pt\nobreak\vspace{3pt}\nobreak
{\noindent\small\textsc{CUDA implementation}\hfill\emph{\hyperref[tilecall:A.2]{Back to \S3.2.2, p.~\pageref*{tilecall:A.2}}}\par}\nobreak\vspace{-7pt}\nobreak
\subsection*{A.2. Concurrent unions in the halo}

For each set bit in the prime bitmap we need the index of the prime and the root of its group (\hyperref[tilesec:3.2.2]{§3.2.2}). The compaction kernel numbers the primes in row order. The connectivity kernel uses this same numbering to find the two records at the ends of each permitted jump. During compaction we count the primes on each row once. During connectivity we may consult the same word of the bitmap many times.

Each kernel assigns one cooperating thread block to each tile. In the first kernel, one active thread handles each bitmap row. In the second, the default block of 128 threads divides the prime list, with thread \(t\) processing indices \(t,t+128,t+256,\ldots\). These threads inspect different primes concurrently and update the same union--find parent array for the tile. Atomic updates protect concurrent merges, and block barriers separate phases that must finish before the next begins. Different tiles exchange no connectivity state.

To look up a neighbour at column \(x\) and row \(y\), a thread first tests the bit \(B[y,x]\). If it is set, the prime's index \(\operatorname{index}(y,x)\) is the number of earlier set bits. The prefix \(P_y\) counts all the set bits in earlier rows. To this we add the population counts of the preceding words on row \(y\) and the number of set bits preceding \(x\) in its own word. The current 269-column layout needs at most nine word counts. All tiles share the same jump-offset table in GPU constant memory.

\textbf{Two jumps and a race.} Consider three entries from a single halo, with \(S=256\), \(K=36\) and lower-left tile corner \((19\,999\,744,70\,206\,976)\). Start with one group per prime and consider just the two edges in the table.

\[
\begin{array}{c|r r|c}
i&a&b&\text{edge considered here}\\ \hline
10&19\,999\,901&70\,206\,970&\varnothing\\
11&19\,999\,907&70\,206\,970&10\\
38&19\,999\,912&70\,206\,973&11
\end{array}
\]

The squared lengths of the two jumps are 36 and 34. Thread 11 wants to link 11 to 10. Thread 38 wants to know where 11 leads. In a block of 128 threads, these two belong to different groups of 32, or warps. Either thread can reach slot 11 first.

If thread 38 reads the parent of 11 before the link, it sees 11. If it reads it afterwards, it sees 10. In either order we need the three records to end up together. It is tempting to make only the write atomic and let 38 read normally. An earlier version of the kernel did just that. An ordinary read can conflict with a concurrent atomic write to the same slot. Under the CUDA C++ memory model this is a data race.\footnote{\label{tilefn:a-cuda-cuda-races} See NVIDIA's \href{https://docs.nvidia.com/cuda/archive/13.5.0/cuda-programming-guide/05-appendices/cuda-cpp-memory-model.html\#data-races}{CUDA C++ memory model} and \href{https://docs.nvidia.com/cuda/archive/12.4.1/cuda-c-programming-guide/index.html\#atomic-functions}{atomic operations in CUDA 12.4.1}.}

The corrected kernel supplied with this paper uses a 16-bit atomic compare-and-swap (CAS) for every concurrent parent access. To read slot \(i\), compare its content with \(i\) and propose \(i\) in its place. Whether the comparison succeeds or fails, this returns the observed value and leaves it unchanged. To link two unequal observed roots, replace the larger by the smaller only if the larger is still a root. Otherwise repeat the search.

Every nontrivial link descends in index. The smaller observed root can have acquired its own parent in the meantime. This is harmless because following a link never leaves the component, and merging never separates any pair. On a successful link the endpoints are together. When all edges have been processed, the minimum index represents the whole component.

Even the final pass needs care. All threads wait for the unions to finish. A single thread now owns the write to each slot, but other threads can still read it on the way to a root. That owner uses an atomic comparison with its observed parent to install the shortcut, if needed. A second barrier completes compression before ordinary reads resume.

\textbf{Local-connectivity pseudocode.} Put \(h=S+2C+1\). Give the two kernels the \(h\times h\) bitmap \(B\), the jump-offset table \(\mathcal J_K\) and space for \(M_p\) prime records (\(8\,192\) in this build). We write \(\operatorname{ReadCAS}\) for the atomic read above, \(\operatorname{FindRootCAS}\) for following links with these reads and \(\operatorname{Union}_{\rm CAS}\) for the retrying union. This is a test of validity. A previous overflow invalidates the result even if the device has continued with a truncated input. The following steps apply to an intact bitmap.

\begin{center}
\begin{minipage}{\linewidth}
\small
\renewcommand{\arraystretch}{1.08}
\begin{tabular}{@{}r@{\quad}p{0.91\linewidth}@{}}
1 & If the input is invalid, return $\mathrm{INVALID}$. Otherwise count $q_y\gets\operatorname{popcount}(B[y,:])$ for every row in parallel.\\
2 & Form $P_0,\ldots,P_h$ by a synchronised exclusive scan; set $n\gets P_h$.\\
3 & For each occupied site $(x,y)$, in parallel:\\
4 & \quad $i\gets\operatorname{index}(y,x)$; if $i<M_p$, store $L[i]\gets hy+x$.\\
5 & Complete compaction before starting connectivity.\\
6 & If $n>M_p$, return $\mathrm{INVALID}$.\\
7 & Set $\mathrm{parent}[i]\gets i$ for $0\le i<n$, in parallel.\\
8 & Synchronise the block.\\
9 & For each prime index $i$, in parallel:\\
10 & \quad $(y,x)\gets(\lfloor L[i]/h\rfloor,L[i]\bmod h)$.\\
11 & \quad For each $(\delta_x,\delta_y)\in\mathcal J_K$:\\
12 & \qquad $(y',x')\gets(y+\delta_y,x+\delta_x)$.\\
13 & \qquad If $(y',x')$ is in the halo and $B[y',x']=1$,\\
14 & \qquad\quad apply $\operatorname{Union}_{\rm CAS}(i,\operatorname{index}(y',x'))$.\\
15 & Synchronise after all unions finish.\\
16 & For each $i$ in parallel, set $p\gets\operatorname{ReadCAS}(i)$. If $p\ne i$, set $r\gets\operatorname{FindRootCAS}(p)$ and, if $r\ne p$, apply $\operatorname{CAS}(\mathrm{parent}[i],p,r)$.\\
17 & Synchronise after compression.\\
18 & Return $(L,\mathrm{parent},\mathrm{VALID})$ for local connectivity.\\
\end{tabular}
\end{minipage}
\end{center}

An empty bitmap produces an empty partition. Compaction bounds its writes. If \(n>M_p\), the connectivity kernel detects the excess before reading an incomplete list. Line 1 states the rule for accepting input. On the device, compaction can still process a partial bitmap after candidate overflow. The connectivity kernel checks that flag before attempting any union.

\textbf{CUDA execution and working memory.} The compaction kernel's prefix scan uses shared memory and block barriers. The completed prefixes and packed prime positions are written to global device memory. The connectivity kernel follows on the same stream, so it starts only after compaction completes. The bitmap, row prefixes, prime positions and parent array have backing storage in global device memory and persist between kernels. The current connectivity kernel does not copy these arrays into CUDA shared memory.

Storage location and access cost are different questions. Hardware caches can serve repeated reads from global-memory arrays. CUDA shared memory is instead an explicitly managed scratchpad for a block.\footnote{\label{tilefn:a-cuda-connectivity-memory} NVIDIA, \href{https://docs.nvidia.com/cuda/archive/13.5.0/cuda-programming-guide/02-basics/writing-cuda-kernels.html\#gpu-device-memory-spaces}{\emph{CUDA Programming Guide}, sections 2.3.3.1--2.3.3.6}. Global storage, hardware caches, block-local shared memory and thread-private registers are distinct. Actual cache behaviour requires profiling.} Here the prefix scan uses that scratchpad, while all tiles reuse the jump-offset table in constant memory. Bit packing and narrow indices reduce the working data, but do not guarantee that every access hits a cache. Separate compilation also allows different register budgets. The current build caps compaction at 32 registers per thread and connectivity at 40. The compiler determines actual register use.

At \(S=256\) and \(C=6\), the row-prefix array has 270 entries of 16 bits, requiring 540 bytes. Compaction also uses a shared-memory array of that size for its scan. The prime-position array reserves \(8\,192\times4\) bytes (32 KiB) and the parent array \(8\,192\times2\) bytes (16 KiB), in addition to the \(9\,684\)-byte bitmap. These are allocation sizes for just these arrays.

\textbf{Can the last row prefix overflow before we check it?} The halo has \(72\,361\) sites. A 16-bit unsigned integer can hold only \(65\,535\). But every bit set in the bitmap came from the candidate list. Even when this list overflows, the testing kernel reads at most \(16\,384\) entries. No row prefix, including the total \(P_h\), can be larger. A truncated list still makes the answer invalid.

We have used each edge as we found it. What remains is a compact list of primes and one root for every prime. The connectivity kernel also prepares per-prime collar information and the retained-group mapping discussed in \hyperref[tilesec:3.2.4]{§3.2.4}. Those operations are fused with connectivity in the implementation, although we explain their reporting role separately. To decide which primes connect \emph{within a face strip} we must now restrict the permitted jumps to that strip.

\par\nobreak{\footnotesize\itshape\noindent\phantomsection\label{tileend:A.2}\hyperref[tilecall:A.2]{Back to \S3.2.2, p.~\pageref*{tilecall:A.2}}\par}

\Needspace{14\baselineskip}
\par\addvspace{9pt}\phantomsection\label{tilesec:A.3}\nobreak
\addcontentsline{toc}{subsection}{A.3. Constructing and ordering the ports}\nobreak
\hrule height .4pt\nobreak\vspace{3pt}\nobreak
{\noindent\small\textsc{CUDA implementation}\hfill\emph{\hyperref[tilecall:A.3]{Back to \S3.2.3, p.~\pageref*{tilecall:A.3}}}\par}\nobreak\vspace{-7pt}\nobreak
\subsection*{A.3. Constructing and ordering the ports}

The two jobs in \hyperref[tilefig:16]{Figure~16} find the same twelve primes in their common strip. Grouping them by their halo roots would give two entries on the bottom face of \(T\) and three on the top face of \(U\). The difference comes from a path in \(T\) which leaves the strip and returns to it (\hyperref[tilesec:3.2.3]{§3.2.3}). A fresh union--find on the strip primes gives the same three ports in both jobs. The halo roots then tell us which of these ports each tile connects.

\textbf{Shared-port pseudocode.} In addition to the tile geometry and \(K\), the inputs are a valid compact prime list \(L\) and its completed halo roots \(g_T\). Here \(\operatorname{Point}(L[i])\) recovers a prime's coordinates. We measure \(h_f\) along the face from its left or lower end. The signed displacement \(d_f\) from the face line increases upwards across a horizontal face and to the right across a vertical one. Thus both neighbours use the same pair \((h_f,d_f)\) for a shared prime.

\begin{center}
\begin{minipage}{\linewidth}
\small
\renewcommand{\arraystretch}{1.08}
\begin{tabular}{@{}r@{\quad}p{0.91\linewidth}@{}}
1 & For each face $f$ in (bottom, top, left, right):\\
2 & \hspace*{1em}$J\gets[i:|d_f(\operatorname{Point}(L[i]))|\le C]$, in increasing $i$.\\
3 & \hspace*{1em}$m\gets|J|$; initialise a fresh union–find $D$ on $0,\ldots,m-1$.\\
4 & \hspace*{1em}For $j=0,\ldots,m-1$:\\
5 & \hspace*{2em}For $k=j+1,\ldots,m-1$:\\
6 & \hspace*{3em}$p\gets\operatorname{Point}(L[J[j]])$; $q\gets\operatorname{Point}(L[J[k]])$.\\
7 & \hspace*{3em}If $|p-q|^2\le K$, apply $D.\operatorname{Union}(j,k)$.\\
8 & \hspace*{1em}Replace each $D$ parent by its final root.\\
9 & \hspace*{1em}Initialise an empty representative map $M$.\\
10 & \hspace*{1em}For $j=0,\ldots,m-1$:\\
11 & \hspace*{2em}$r\gets D.\operatorname{Find}(j)$; $p\gets\operatorname{Point}(L[J[j]])$.\\
12 & \hspace*{2em}If $M[r]$ is absent, or $p$ has a smaller pair $(h_f,d_f)$,\\
13 & \hspace*{3em}set $M[r]\gets(p,g_T(p))$.\\
14 & \hspace*{1em}Sort the entries of $M$ by their representative pairs $(h_f,d_f)$.\\
15 & \hspace*{1em}Set $N_f\gets|M|$.\\
16 & \hspace*{1em}Set $R_{T,f}\gets$ the ordered halo roots carried by those entries.\\
17 & Return the four lists $(R_{T,f})_f$ and their lengths $(N_f)_f$.\\
\end{tabular}
\end{minipage}
\end{center}

\textbf{CUDA execution and working memory.} The first of the two face-construction kernels selects the strip primes and finds the ports. This face-encoding kernel assigns one block to each tile, with one group of 32 threads (a warp) per face. This gives 128 threads in the default build. Each warp scans the compact prime list in batches of 32 and selects the indices satisfying its strip predicate. A warp vote collects the successful tests into a bit mask. Population counts give each selected index its position in the strip list.

After all four lists are complete, the block synchronises. Lane zero of each face warp then runs that strip's pairwise union--find and selects its representatives. The four faces use separate parent arrays, so these unions need no atomic updates. The lists, strip parents and representatives have backing storage in global device memory. These are working data. Only the ordered labels and counts are needed from the strips for the report.

The face-sorting-and-packing kernel gives each face one warp and shared-memory scratch space. It pads each representative list to a power of two and applies a bitonic sorting network. Successive compare-and-swap steps order the coordinate pairs, with a warp synchronisation between steps. The comparator also checks halo labels when both coordinates tie. Distinct ports cannot tie, since equal \((h_f,d_f)\) identifies the same prime. Halo labels therefore do not determine port order.

In this description the list carries each port's halo root. The CUDA kernels already have a short label for each root they need to report. Using the label in place of the root leaves the port order unchanged.

\par\nobreak{\footnotesize\itshape\noindent\phantomsection\label{tileend:A.3}\hyperref[tilecall:A.3]{Back to \S3.2.3, p.~\pageref*{tilecall:A.3}}\par}

\Needspace{18\baselineskip}
\par\addvspace{9pt}\phantomsection\label{tilesec:A.4}\nobreak
\addcontentsline{toc}{subsection}{A.4. Collar tests and report representation}\nobreak
\hrule height .4pt\nobreak\vspace{3pt}\nobreak
{\noindent\small\textsc{CUDA implementation}\hfill\emph{\hyperref[tilecall:A.4]{Back to \S3.2.4, p.~\pageref*{tilecall:A.4}}}\par}\nobreak\vspace{-7pt}\nobreak
\subsection*{A.4. Collar tests and report representation}

The ordered lists tell us which ports the tile connects. We also need to know which groups reach \(I\) or \(O\), the primes of the annulus within \(\sqrt K\) of the inner or outer circle, respectively. A prime well away from every port can supply the only collar mark in its group. We must therefore test the primes of the whole clipped halo.

\textbf{Testing a prime.} We can decide collar membership without taking a square root, even for a prime close to the boundary. Put \(n=a^2+b^2\) and take either radius \(R\). In the supported domain \(R\ge\sqrt K\). The inequalities \(R-\sqrt K\le\sqrt n\le R+\sqrt K\) are equivalent to \(|n-R^2-K|\le2R\sqrt K\). Clipping to the annulus has already taken care of one side of the interval in each case. Squaring gives the integer tests of \hyperref[tilesec:3.2.4]{§3.2.4}.

Before squaring, a preliminary test rejects \(|n-R^2-K|>2R\lceil\sqrt K\rceil+1\). Rounding \textbf{up} here prevents false rejection for nonsquare \(K\). The tile margin still uses \(\lfloor\sqrt K\rfloor\). The surviving squared comparison uses two 64-bit limbs for the 128-bit product. The signed differences and norm calculations remain subject to the arithmetic domain in \hyperref[tilesec:3.2.1]{§3.2.1}.

\begin{figure}
\centering
\includegraphics[width=1\linewidth,height=\textheight,keepaspectratio]{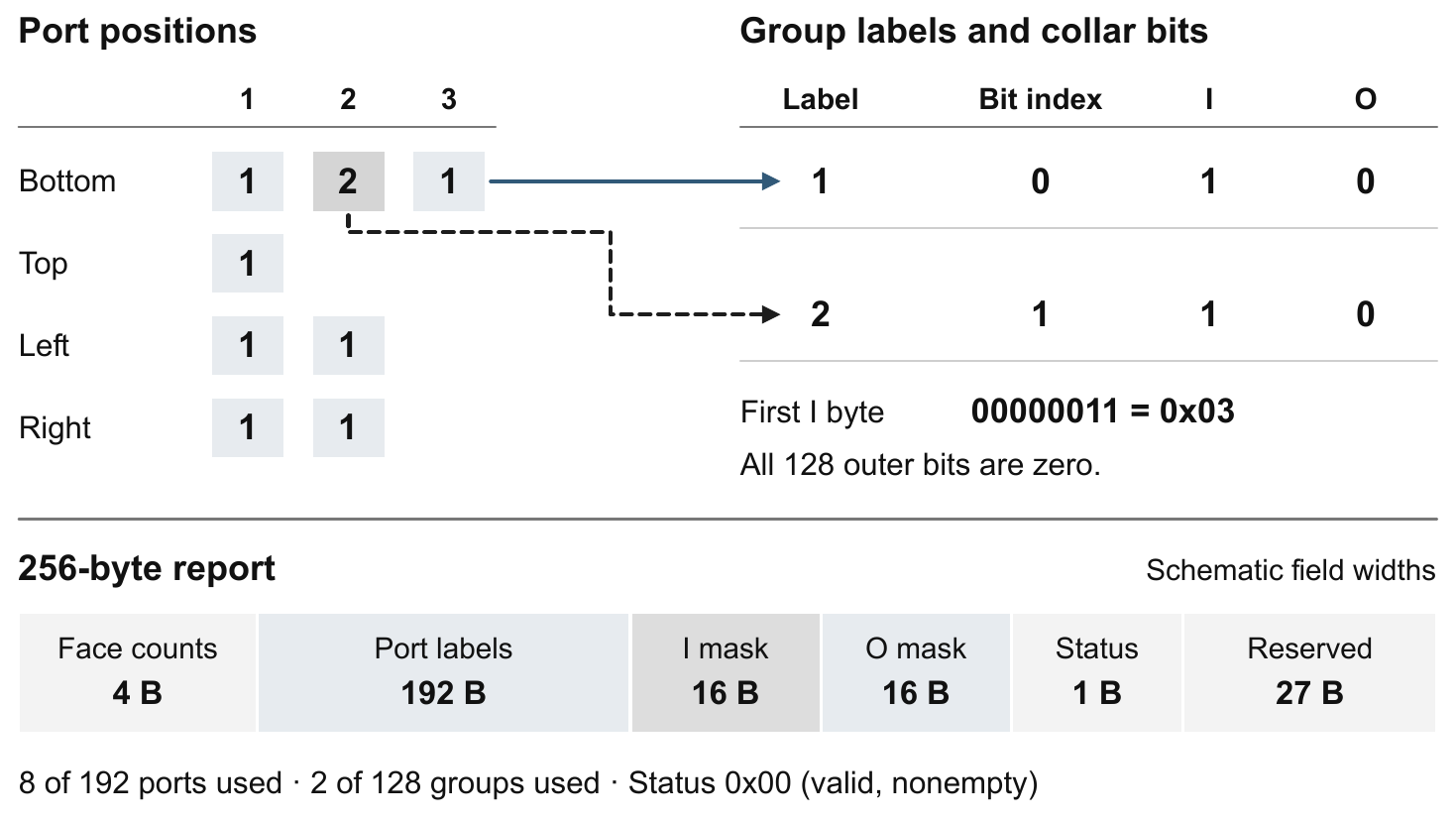}
\caption{Reading the report for the same 50-prime tile. A port's position identifies a shared contact. Its stored value names a local group. The arrows follow two entries to their groups and collar bits. Seven entries refer to group 1, whose marks are stored only once. Labels 1 and 2 set inner-mask bits 0 and 1, giving hexadecimal 03. The outer mask is zero. The lower strip locates these fields in the 256-byte record. Widths are schematic.}
\label{tilefig:47}
\end{figure}

\textbf{Packing both outputs into one record.} \hyperref[tilefig:47]{Figure~45} shows the fixed 256-byte output. Connectivity occupies four count bytes and one 192-byte array shared by the ordered bottom, top, left and right lists. Each port uses one byte for its report label, so the array holds at most 192 ports \emph{in total}. The code calls the bottom and top faces \mbox{\texttt{I}} and \mbox{\texttt{O}}. Their names refer only to the orientation of a tile.

Collar membership occupies two separate 16-byte masks, one for \(I\) and one for \(O\), supporting up to 128 groups. Label \(\ell\) uses bit \((\ell-1)\bmod8\) in byte \(\lfloor(\ell-1)/8\rfloor\), counting bits from the least significant end. The lists refer to groups by label. The masks use those same labels to locate their marks. A status byte and 27 reserved zero bytes complete the record.

\[4+192+16+16+1+27=256\text{ bytes}.\]

The array's 192 bytes are allocated to every tile. In \hyperref[tilefig:47]{Figure~45}, the four counts are \(3,1,2,2\). Eight label entries are used and the remaining 184 are zero. Unused mark bits are zero too. The report remains 256 bytes regardless of occupancy. Its 27 reserved bytes stay zero and provide no overflow storage.

Read byte 228 before interpreting the lists, numbering from zero. The mask \mbox{\texttt{0x01}} denotes overflow. The mask \mbox{\texttt{0x02}} denotes an empty prime set. All four lists may be empty even when neither bit is set. The halo may contain primes, all too far from its faces to occur in a port.

The separate limit of 128 applies to retained halo groups, including marked groups without ports. Repeating a label uses another port entry without adding a group. \hyperref[tilefig:47]{Figure~45}'s eight entries refer to just two groups. Two earlier limits apply to the whole halo. We allow \(16\,384\) candidates before clipping to the annular octant and \(8\,192\) primes after clipping and testing. An overflow at one stage can leave the later counts unknown.

On overflow the GPU clears the payload and sets the \mbox{\texttt{OVERFLOW}} bit. There is no automatic retry. If the host compositor reads this report, it sets its internal \mbox{\texttt{SPANNING}} flag to prevent a false negative. There is no crossing witness in this report. We reject either verdict on a nonzero overflow counter or an emitted overflow flag (\hyperref[tilesec:B.2.3]{§B.2.3}).

To find a face list, add the counts of the preceding faces and skip that many labels. This presupposes a well-formed record. A reader of untrusted bytes must first check that the four counts sum to at most 192, then that every occupied entry lies in \(1,\ldots,128\). The record contains no coordinate, prime count, root array or separate group-count field. Which tile produced it is a separate question (\hyperref[tilesec:B.1.2]{§B.1.2}).

\Needspace{15\baselineskip}
\textbf{Which kernel does what?} We compute the collar marks in the connectivity kernel. For each set of tiles in device memory, the following three kernels run in order on one stream.

{\def\LTcaptype{none} 
\Needspace{12\baselineskip}
\begin{longtable}[]{@{}
  >{\raggedright\arraybackslash}p{(\linewidth - 2\tabcolsep) * \real{0.3457}}
  >{\raggedright\arraybackslash}p{(\linewidth - 2\tabcolsep) * \real{0.6543}}@{}}
\toprule\noalign{}
\begin{minipage}[b]{\linewidth}\raggedright
Kernel
\end{minipage} & \begin{minipage}[b]{\linewidth}\raggedright
Work relevant to the report
\end{minipage} \\
\midrule\noalign{}
\endhead
\bottomrule\noalign{}
\endlastfoot
\mbox{\texttt{kernel\_uf\_v2}} & After completing halo connectivity, tests each prime for \(I/O\) membership, selects and numbers retained groups, then accumulates their collar marks. \\
\mbox{\texttt{kernel\_face\_encode\_v2}} & Writes the group marks into the two report masks. Constructs strip ports and attaches the prepared report label to each representative. \\
\mbox{\texttt{kernel\_face\_sort\_pack}} & Checks port capacities, sorts the representatives and writes the four counts and ordered label lists. On success, preserves the masks and status already written. \\
\end{longtable}
}

\Needspace{6\baselineskip}
We can number groups before constructing ports. A prime is visible as soon as it satisfies any strip predicate or carries a collar bit. The connectivity kernel computes the bits, waits for the block and lets thread 0 number the retained groups in compact-prime order. Another barrier makes this numbering available to all threads.

Earlier code combined marks in packed bytes, updating the enclosing word by compare-and-swap after an ordinary read. Even two \emph{different} labels could then race if they shared a word. The corrected kernel gives each of the 128 possible groups a separate 32-bit word in shared memory. The block initialises this array, threads accumulate the bits by atomic OR, and a barrier precedes the final transfer. One thread per group copies its marks to a byte in the intermediate array \mbox{\texttt{d\_group\_flags}}. In the next kernel thread zero alone packs these bytes into the two masks in the report. The extra \(128\times4\) bytes are temporary. The report still occupies 256 bytes.

The following pseudocode expresses the two procedures in the explanatory order of \hyperref[tilesec:3.2.4]{§3.2.4}. For the \(n\) compact prime records, \(r_i\) is prime \(p_i\)'s compressed halo root. Here \(F_f\) is a working copy of the ordered root list \(R_{T,f}\) from \hyperref[tilesec:3.2.3]{§3.2.3} and \(\lambda\) maps roots to report labels. An implementation must synchronise parallel phases before using their results. \mbox{\texttt{INVALID}} means the tile supplied no usable evidence.

\begin{center}
\begin{minipage}{\linewidth}
\small
\begin{tabular}{@{}r@{\quad}l@{}}
1 & If an earlier stage is invalid, return $\mathrm{INVALID}$.\\
2 & For each prime $p_i$, compute $b_i=(\mathbf1\{p_i\in I\},\mathbf1\{p_i\in O\})$.\\
3 & $V\gets\{r_i:p_i\text{ lies in a face strip or }b_i\ne(0,0)\}$.\\
4 & Initialise root map $\lambda\gets0$ and retained-group count $g\gets0$.\\
5 & For $i=0,\ldots,n-1$, in increasing prime-record order:\\
6 & \quad If $r_i\in V$ and $\lambda[r_i]=0$:\\
7 & \qquad If $g=128$, return $\mathrm{INVALID}$; otherwise $g\gets g+1$.\\
8 & \qquad $\lambda[r_i]\gets g$.\\
9 & Initialise both group-mark arrays to zero.\\
10 & For every prime with $\lambda[r_i]\ne0$, OR $b_i$ into its group's marks.\\
11 & For each face $f$, replace every root in $F_f$ by its label under $\lambda$.\\
12 & If $\sum_f|F_f|>192$, return $\mathrm{INVALID}$.\\
13 & Initialise a 256-byte output record to zero.\\
14 & Store the four counts $|F_f|$ in bottom, top, left, right order.\\
15 & Concatenate the four label lists into the report's label array.\\
16 & For $\ell=1,\ldots,g$, put its two marks into bit $\ell-1$ of the masks.\\
17 & If $n=0$, set the empty status bit.\\
18 & Return the record.\\
\end{tabular}
\end{minipage}
\end{center}

An empty-prime tile carries the empty status bit. A nonempty tile whose groups are all omitted can have an all-zero report without being tagged empty. Both can be read safely. The overflow bit distinguishes an unusable report from either of these two cases.

\par\nobreak{\footnotesize\itshape\noindent\phantomsection\label{tileend:A.4}\hyperref[tilecall:A.4]{Back to \S3.2.4, p.~\pageref*{tilecall:A.4}}\par}

\Needspace{21\baselineskip}
\par\addvspace{9pt}\phantomsection\label{tilesec:A.5}\nobreak
\addcontentsline{toc}{subsection}{A.5. From a full-size tile to its report}\nobreak
\hrule height .4pt\nobreak\vspace{3pt}\nobreak
{\noindent\small\textsc{CUDA implementation}\hfill\emph{\hyperref[tilecall:A.5]{Back to \S3.2.4, p.~\pageref*{tilecall:A.5}}}\par}\nobreak\vspace{-7pt}\nobreak
\subsection*{A.5. From a full-size tile to its report}

Let us follow a single tile from its \(2\,506\) halo primes to the 256 bytes returned by the GPU. The primes fall into 120 groups. The report names 53 of those groups in 75 places.

Every group reaching a face strip or a collar needs a label. Every port needs an entry in one of the four lists. A single group may therefore account for several entries, even in the same list. We can check both counts from the coordinates.

\begingroup\spaceskip=3.62pt plus 2.05pt minus 1.47pt Take the left tile \(T\) of the pair in \hyperref[tilefig:17]{Figure~17} (\hyperref[tilesec:3.2.3]{§3.2.3}). Its lower-left corner is \((19\,999\,744,70\,206\,976)\). Put \(S=256\), \(K=36\), \(C=6\) and take the two circles of radii \(73\,000\,000\) and \(73\,008\,192\). The nearest and farthest corners of the halo have radii strictly between \(73\,000\,006\) and \(73\,008\,186\). Every one of the \(269^2=72\,361\) positions is in the annular octant and both collar masks must be zero.\par\endgroup

\textbf{A prime and a composite.} Start six units below and six to the left of the corner of \(T\). Count positions from zero, running along the bottom row first. The first set bit in this row is at position 19. It represents the prime \((19\,999\,757,70\,206\,970)\), of norm \(5\,329\,008\,916\,639\,949\). Its index is zero.

Now move to position \(15\,751=58\cdot269+149\), at offset \((143,52)\) from the corner of the tile. Its norm factors as \[
  19\,999\,887^2+70\,207\,028^2
  = 72\,551\,933\cdot73\,451\,141.
\]

Both prime factors exceed the sieve limit. The site survives the sieve but fails the primality test. The gap is visible in the compact list. Records 512 and 513 give positions \(15\,717\) and \(15\,761\). Here is the rest of the calculation.

\begin{center}
\begin{tabular}{@{}lrl@{}}
\hline
In $T$ & Count & What we counted\\
\hline
After the sieve & $5\,563$ & Candidates\\
After primality testing & $2\,506$ & Set bits in the bitmap\\
After $4\,850$ undirected edges & $120$ & Groups in the halo\\
On the four strips & $118/128/126/112$ & Primes, in report order\\
Within those strips & $22/21/16/16$ & Ports, in the same order\\
In the report & $75/53$ & Entries and distinct labels\\
\hline
\end{tabular}
\end{center}

The four strips contain 484 occurrences of just 461 distinct primes. The difference comes from the corners. Take record 34. Its prime lies two units to the left of the tile proper and three units below it. On the left face it represents the first port. On the bottom face it is in the first port too, but prime 58 represents that port. We can get from 34 to 58 in one jump, \((-3,3)\). We can make that jump on \emph{either} strip. Each of the 23 corner primes gets counted twice.

\begin{figure}
\centering
\includegraphics[width=1\linewidth,height=\textheight,keepaspectratio]{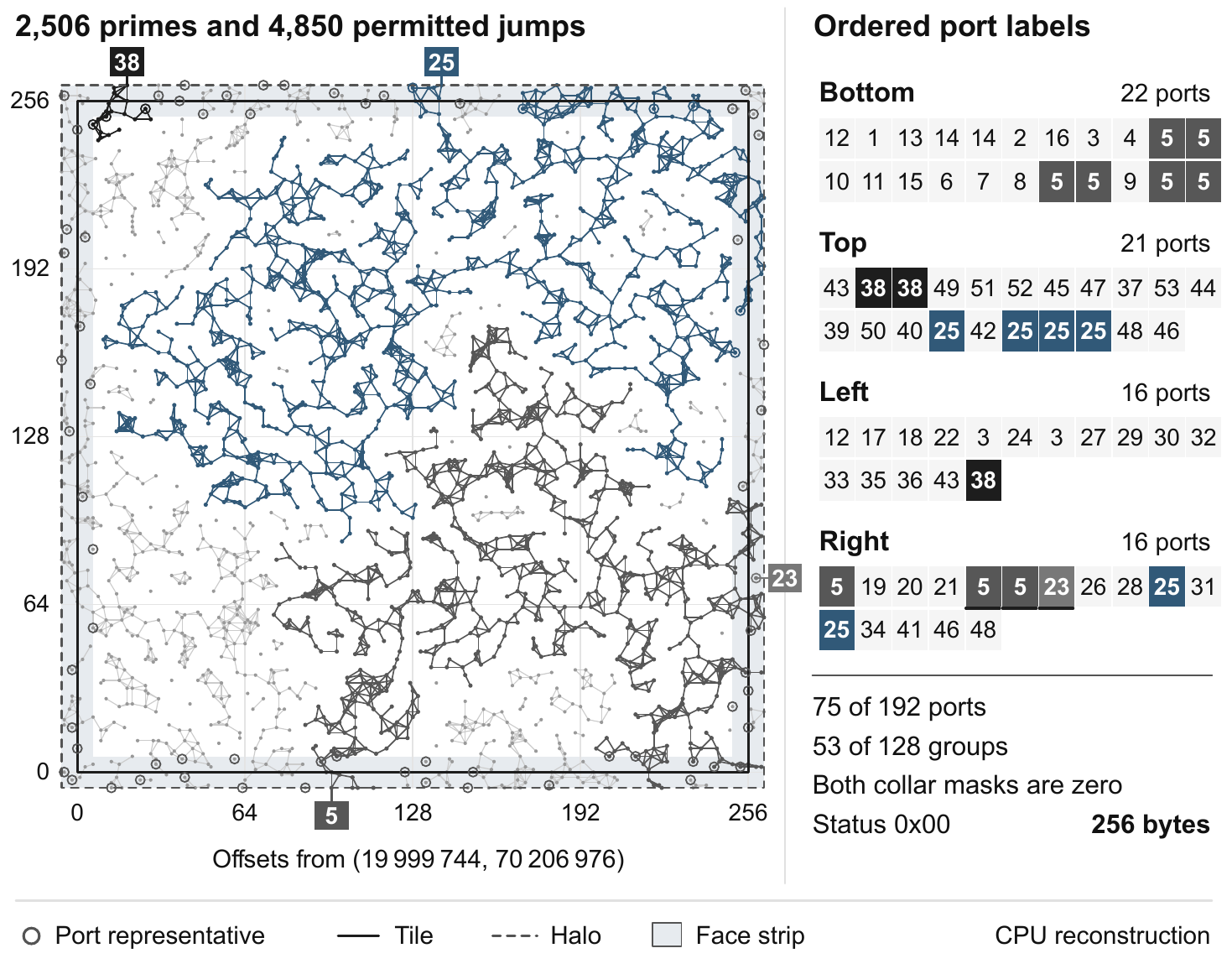}
\caption{A complete production-size TileOp near radius 73 million. All 2,506 halo primes and 4,850 permitted edges are plotted. The four groups labelled 5, 23, 25 and 38 are picked out on the plot and in the lists. The 75 port entries refer to 53 retained groups. The other 67 groups have neither ports nor collar primes and are omitted from the report. A repeated label connects distinct ports through the halo. Both radial mark masks are zero. The square and halo use equal axis scales. The figure generator reconstructs all coordinates, edges, ports and report bytes.}
\label{tilefig:48}
\end{figure}

Read the right-face list in \hyperref[tilefig:48]{Figure~46}. Positions 5 and 6 both contain label 5. Position 7 contains label 23. Thus this tile connects the first pair of contacts but not the third. These are the same contacts used in \hyperref[tilefig:17]{Figure~17}, where the neighbouring tile supplies the missing connection. Within the 256-byte record, 75 of the 192 port slots are used and the remaining 117 are zero. The 53 group labels fit within the 128-group capacity.

Both collar masks are zero. This does not prevent \(T\) from joining routes between neighbouring tiles. Conversely, a port can lead to a collar even if none of its own primes belongs to it. We saw such a port on the top face of the 50-prime tile in \hyperref[tilefig:18]{Figure~18}.

\textbf{Comparing the report with the GPU output.} We regenerated \hyperref[tilefig:48]{Figure~46} independently on the CPU. To compare connectivity it suffices to check which positions share a group and which marks belong to it. To compare bytes we must also assign the same labels. The C++ sieve normally enumerates primes in order of increasing \(a\), then \(b\). We supplied its encoder with the same primes in bitmap order, increasing \(b\), then \(a\).

\Needspace{8\baselineskip}
In December 2026 we sent \(T\), its four neighbours and two tiles clipped at the axis and diagonal through the CUDA code on an RTX 4090 and an A100. We saved the production bytes. In a separate pass we also saved the intermediate data.\footnote{\label{tilefn:a-cuda-gpu-tile-release} The paired captures used CUDA 12.4 and compilation targets \mbox{\texttt{sm\_89}} for the GeForce RTX 4090 and \mbox{\texttt{sm\_80}} for the A100. The saved observations include \mbox{\texttt{T}} and \mbox{\texttt{right}}, the adjacent pair in \hyperref[tilefig:17]{Figure~17}. Lean checks the supplied bytes. Their correspondence to the hardware output rests on the captures.} For all seven inputs the CPU reconstruction, the diagnostic pass and the production output agreed on all 256 bytes, including the 27 reserved bytes omitted from the campaign samples.

\textbf{Ordering the representatives.} The diagnostic file lists representatives in the order in which the strip calculation found them. To recover the bytes of the report we still have to sort that list.

Go \(133\) units along the bottom face of \(T\). There is a representative four units below the face and another four above it. The two keys are \((133,-4)\) and \((133,4)\). They belong to different ports. The one below goes first. Thus ports 13 and 14 are represented by primes 28 and 97 in that order. The labels are 11 and 15. Look at offsets 16 and 17 in the report, counting the first byte as zero.

\textbf{One prime with two indices.} The neighbouring tile \(U\) has \(2\,540\) primes, \(4\,987\) edges and 87 groups. Its left strip has exactly the 112 primes on the right strip of \(T\). Now take the representative of the sixth port, \((20\,000\,001,70\,207\,030)\).

\begin{center}
\begin{tabular}{@{}lrrrrr@{}}
\hline
Tile & Prime index & Root & Label & Port & Byte offset\\
\hline
$T$ & 542 & 5 & 5 & 6 & 68\\
$U$ & 540 & 174 & 19 & 6 & 49\\
\hline
\end{tabular}
\end{center}

Read the offsets directly from the counts. In \(T\), skip four count bytes, then \(22+21+16\) labels on the other three faces and five earlier entries on the right. We have reached byte \(4+59+5=68\). In \(U\), there are 40 entries on the bottom and top together. The sixth entry on the left is at \(4+40+5=49\).

In \(T\) the preceding entry is also 5. In \(U\) the following entry is also 19. Thus \(T\) connects \(P_5\) to \(P_6\) and \(U\) connects \(P_6\) to \(P_7\). Any two primes of \(P_6\) are connected within the shared strip. We can join the two paths there without sending a single coordinate.

For these two reports we can check in Lean every prime, every omission, the components of the two halos and of all eight strips, the order of the representatives and all 512 bytes. The theorem \mbox{\texttt{combined}} in \mbox{\texttt{formal/farm/Farm.lean}} connects the representatives of \(P_5\) and \(P_7\) through the representative of \(P_6\) in the union of the two halos. It also proves that neither halo alone connects them.

\par\nobreak{\footnotesize\itshape\noindent\phantomsection\label{tileend:A.5}\hyperref[tilecall:A.5]{Back to \S3.2.4, p.~\pageref*{tilecall:A.5}}\par}

\clearpage
\markright{Appendix B. Host implementation}
\section{Appendix B. Host composition and execution}\label{tilesec:B}

\Needspace{17\baselineskip}
\par\addvspace{9pt}\phantomsection\label{tilesec:B.1}\nobreak
\addcontentsline{toc}{subsection}{B.1. Updating the frontier on the host}\nobreak
\hrule height .4pt\nobreak\vspace{3pt}\nobreak
{\noindent\small\textsc{Host implementation}\hfill\emph{\hyperref[tilecall:B.1]{Back to \S3.4.2, p.~\pageref*{tilecall:B.1}}}\par}\nobreak\vspace{-7pt}\nobreak
\subsection*{B.1. Updating the frontier on the host}

Let us join the two reports we have just read (\hyperref[tilesec:A.5]{§A.5}). For ports 5, 6 and 7 the entries are \([5,5,23]\) on the right of \(T\) and \([22,19,19]\) on the left of \(U\) (\hyperref[tilefig:17]{Figure~17}). By the time we read \(U\), positions 5 and 6 already lead to the same component on the frontier. At position 6 we join that component to group 19 of \(U\). Position 7 leads to this very group. All three ports now connect.

\Needspace{7\baselineskip}
\subsubsection{B.1.1. Processing one column}\label{tilesec:B.1.1}

The number 19 has meaning only within the report of \(U\). In general we give each group used at a port a node \((T,\ell)\), where \(T\) is the tile and \(\ell\) its label. Write \(\Lambda_T\) for the set of labels used at ports on \(T\). We may omit a marked group without ports in the crossing test (\hyperref[tilesec:3.2.4]{§3.2.4}). If it has an inner mark, we shall need it when we count the primes reachable from the inner collar (\hyperref[tilesec:D.5]{§D.5}).

We enter column \(i\) with the right-face ports of the preceding column, their partition into connected classes and the two marks of each class. We also know whether any component has already joined the collars. We shall update this information as we pass from frontier \(F_{i-1}\) to \(F_i\) (\hyperref[tilesec:3.4.2]{§3.4.2}).

The transition has three parts. First, create nodes for the groups used at ports in the new column, copy their marks and join vertical neighbours. Second, match the left-face lists against the preceding column's right ports, at equal rows and port positions. Third, visit every current right-face entry and find its final union--find root. Give each distinct root found in this way one compact node carrying its accumulated marks. Several entries may refer to that node. No later report can join a component without a current right-face entry. A crossing found in such a component survives in the separate \(\mathit{span}\) flag.

\textbf{Column-transition pseudocode.} The input is the next column index \(i\) and its complete, valid report array, supplied in increasing row order. The previous frontier and its compact union--find state are retained from column \(i-1\). Initially both are empty and \(\mathit{span}=\mathrm{false}\). \mbox{\texttt{Join}} combines roots and ORs their marks. The pseudocode describes valid-input composition. Capacity-failure handling remains as in \hyperref[tilesec:3.2.4]{§3.2.4}.

\begin{center}
\begin{minipage}{\linewidth}
\small
\renewcommand{\arraystretch}{1.16}
\begin{tabular}{@{}r@{\quad}p{0.91\linewidth}@{}}
1 & Require the next scheduled index $i$ and the grid's exact report count for $i$.\\
2 & Initialise a fresh map from current tile/label pairs to host nodes.\\
3 & For each tile $T=T_{i,j}$, in increasing $j$:\\
4 & \quad For each distinct $\ell\in\Lambda_T$, create node $(T,\ell)$ with its report marks.\\
5 & \quad If $T_{i,j-1}$ exists, then require equal top/bottom port counts.\\
6 & \qquad For each shared position $k$, \texttt{Join} the groups named by those entries.\\
7 & For each row $j$ present in both columns $i-1$ and $i$:\\
8 & \quad Require equal preceding-right and current-left port counts.\\
9 & \quad For each shared position $k$:\\
10 & \qquad \texttt{Join} the old frontier node at $(j,k)$ with $(T_{i,j},L_{T_{i,j},\mathrm{left}}[k])$.\\
11 & $\mathit{span}\gets\mathit{span}\lor[\text{some current root has marks }(1,1)]$.\\
12 & Initialise empty next-frontier list $F'$, compact-node map $Q$ and mark array $M'$.\\
13 & For each current right-face entry, in increasing $(j,k)$:\\
14 & \quad $r\gets\operatorname{Find}(T_{i,j},L_{T_{i,j},\mathrm{right}}[k])$.\\
15 & \quad If $r$ is absent from $Q$, then assign it a fresh compact node $q$.\\
16 & \qquad Set $Q[r]\gets q$ and $M'[q]\gets$ the two marks at $r$.\\
17 & \quad Append $((j,k),Q[r])$ to $F'$.\\
18 & Replace the old union–find by one root per compact node, with marks $M'$.\\
19 & Replace the frontier by $F'$; discard all other connectivity nodes.\\
20 & Retain this column's reports and grid coordinates for the next face matches.\\
21 & Advance the expected column index; return $\mathit{span}$.\\
\end{tabular}
\end{minipage}
\end{center}

Line 11 tests for a crossing before any component retires. The implementation obtains the same result by testing the bits after each mark update and union. With no current right ports, lines 12--19 produce an empty connectivity state. An empty scheduled column is processed the same way. It clears the frontier and becomes the preceding column. The algorithm never skips a gap to connect nonadjacent columns. A later column can still contain a crossing.

\Needspace{7\baselineskip}
\subsubsection{B.1.2. Host implementation and storage}\label{tilesec:B.1.2}

\textbf{Which tile sent this report?} After \mbox{\texttt{init(grid)}}, \mbox{\texttt{StreamingCompositor}} takes one column at a time through \mbox{\texttt{ingest\_column(i,\ column\_tileops)}}. It checks the column index and length against the grid, assigns successive reports to successive rows and checks the labels it uses against the range \(1,\ldots,128\). It rejects unequal counts at a shared face. It relies on the caller to supply well-formed reports in the right places.

How much damage could we do by exchanging just two reports in a column? Take \(K=4\), \(S=5\) and the two annuli below in our octant. We can afford to test every candidate by trial division and every pair of primes for a jump. The radii are too small for the production sieve (\hyperref[tilesec:B.2.1]{§B.2.1}). We formed the whole graph and, separately, joined the strip reports by position. The two answers agreed. Then we interchanged the indicated reports and repeated the joins. Every shared face still had matching counts.

\begin{center}
\small
\begin{tabular}{@{}lrrlccc@{}}
\hline
Radii & Primes & Tiles & Pair & Ports & Correct & Swapped\\
\hline
$55$–$70$ & 112 & 46 & $(5,10),(5,11)$ & $2,2,1,2$ & Crossing & None\\
$40$–$52$ & 75 & 31 & $(1,8),(1,9)$ & $2,2,2,2$ & None & Crossing\\
\hline
\end{tabular}
\end{center}

The four counts apply to either tile, in bottom, top, left, right order. In the second pair even the partition of the eight port positions is identical. Both bottom ports of \((1,8)\) lead to the inner collar. Both top ports of \((1,9)\) lead to the outer collar. Exchange the reports and these are precisely the faces we join. Either match now gives a spurious crossing.

Reversing the order in which we visited the reports while keeping their tile indices fixed left both graph answers intact. The streaming algorithm has the additional requirement that we present complete columns in order. The examples show why we need the assignment hypothesis even with perfect local calculations. They give no evidence of a misplaced report in a campaign.

\textbf{Storing a column.} For the current column, \mbox{\texttt{current\_group\_nodes}} reserves 128 lookup slots per tile. \mbox{\texttt{node\_for\_group}} fills a slot on first use and reuses it thereafter. Actual union--find nodes are created only for referenced groups. \mbox{\texttt{mark\_tile\_ports}} visits all four face lists. \mbox{\texttt{match\_io}} performs vertical top/bottom matches, and \mbox{\texttt{match\_lr}} joins to the old frontier using row and one-based port position. The names \mbox{\texttt{I/O}} in the former method denote bottom/top faces. The radial marks are held separately. Host parent and reach arrays hold the composed partition. Root merges use OR for the two bits and update \mbox{\texttt{spanning\_detected}} when both are present.

\mbox{\texttt{build\_current\_frontier}} collects \textbf{all} current right ports, including exposed ones with no neighbour to come. \mbox{\texttt{compact\_to\_frontier}} assigns a new node to each represented root and copies its marks. These compact node numbers are temporary. The implementation also retains the preceding column's TileOps and coordinates for the next count checks and row matches. The call to \mbox{\texttt{ingest\_column}} updates the state. We read the flag of line 21 separately with \mbox{\texttt{has\_spanning()}}. \mbox{\texttt{finalize()}} permits a negative result only after the final scheduled column.

During a transition we need the preceding frontier, the new column's groups, the reports and coordinates of adjacent columns, and temporary arrays for compaction. At fixed report capacities the largest columns held simultaneously determine the storage required for these objects. Clearing a vector can retain its allocated capacity. Thus a smaller frontier need not reduce the memory in use. The grid, report batches, device workspace and any additional records kept to reconstruct a path have their own costs.

\Needspace{7\baselineskip}
\subsubsection{B.1.3. When is a single change of tile sufficient?}\label{tilesec:B.1.3}

In \hyperref[tilesec:3.4.1]{§3.4.1} we went from \(u=(8599,8656)\) to \(w=(8608,8667)\) through the two halos with 23 primes between them. Ten primes lie in both. At \(K=10\) we can get from \(u\) to port 1 on the left, go from port 1 to port 2 on the right, reach port 3 on the left and finish on the right. The sets of ports accessible from \(u\) on the left and from \(w\) on the right are disjoint.

With only one change we should have to increase the jump limit. We can say by how much. Keep the two sets of primes fixed, \(V_T\) on the left and \(V_U\) on the right. Write \(\beta_T(p,q)\) for the least jump length bound that connects \(p\) and \(q\) within \(V_T\), and similarly for \(U\).

For a change at \(v\) we must allow the larger of the two bounds. The best we can do with a single change is

\[
\min_{v\in V_T\cap V_U}\max\{\beta_T(u,v),\ \beta_U(v,w)\}.
\]

Three of the ten choices require a jump of length \(4\), the other seven \(\sqrt{26}\). We can check these numbers by trying the squared distances between the primes plotted in \hyperref[tilesec:3.4.1]{§3.4.1} in increasing order until both parts of the walk are possible. With three changes the longest jump need only be \(\sqrt{10}\).

For two neighbouring halos the reports alone tell us whether one change suffices for \textbf{every} connected pair of groups on opposite sides. Give each left group a row and each right group a column. Mark a cell if the groups share a port. The condition is that any three marked corners of a rectangle imply the fourth.

Indeed, three corners give a walk with three changes. A single change between the same end groups would require the fourth corner. Conversely, take a shortest sequence of changes between two connected groups on opposite sides. Its length is odd. If there are three or more changes, the rule lets us replace the first three by one, contradicting minimality.

Return to the full-size tile \(T\) and its \textbf{right} neighbour in \hyperref[tilefig:17]{Figure~17}. They fail this test. At positions 12, 6 and 5 on the shared face we find \((25,19)\), \((5,19)\) and \((5,22)\). We have three corners. The left list contains 25 only at positions 10 and 12. Opposite these entries the right list has 25 and 19. There is no \((25,22)\).

\par\nobreak{\footnotesize\itshape\noindent\phantomsection\label{tileend:B.1}\hyperref[tilecall:B.1]{Back to \S3.4.2, p.~\pageref*{tilecall:B.1}}\par}

\Needspace{19\baselineskip}
\par\addvspace{9pt}\phantomsection\label{tilesec:B.2}\nobreak
\addcontentsline{toc}{subsection}{B.2. Scheduling the GPU and the host}\nobreak
\hrule height .4pt\nobreak\vspace{3pt}\nobreak
{\noindent\small\textsc{Host implementation}\hfill\emph{\hyperref[tilecall:B.2]{Back to \S3.5, p.~\pageref*{tilecall:B.2}}}\par}\nobreak\vspace{-7pt}\nobreak
\subsection*{B.2. Scheduling the GPU and the host}

Nothing in a tile calculation requires the preceding column to have finished. The host, however, needs a complete column before it can update the frontier. We can therefore divide the GPU work to fit the available device memory, provided we restore the order of the reports before composition (\hyperref[tilesec:3.5]{§3.5}). \hyperref[tilefig:52]{Figure~47} shows the default schedule, in which the host finishes reading one batch before dispatching the next.

\Needspace{7\baselineskip}
\subsubsection{B.2.1. Preparing a finite run}\label{tilesec:B.2.1}

A group without ports cannot leave its tile. To rule out a crossing within such a group, we required the gap between the two radial collars to exceed the diagonal of a tile. We must check this inequality before starting a run. Both radii are integers, but the diagonal and the jump length need not be.

The inputs are integer radii \(R_{\mathrm{in}},R_{\mathrm{out}}\) and the squared jump limit \(K\). The executable must be built for that \(K\). The grid has \(S=256\) and zero offset. We require

\[
2\lfloor\sqrt K\rfloor<S,
\qquad R_{\mathrm{out}}-R_{\mathrm{in}}>S\sqrt2+2\sqrt K.
\]

Write \(W=R_{\mathrm{out}}-R_{\mathrm{in}}\). Squaring the second lower bound and rounding the remaining square root upwards gives the sufficient test

\[
W^2>2S^2+4S\lceil\sqrt{2K}\rceil+4K.
\]

At \(S=256\) the smallest integer width passing this test is 374 for \(K=32\) and 375 for both \(K=36\) and~\(40\). At all three jump limits the exact and rounded conditions admit the same integer widths. Rounding can matter. At \(K=34\) the exact inequality allows width 374 and the program requires 375. In general rounding increases the squared threshold by less than \(4S\). Whenever \(W\) passes the exact test, \((W+2)^2-W^2=4W+4>4S\), so adding two integer units always suffices. This comparison is proved in \mbox{\texttt{Thickness.lean}} as \mbox{\texttt{two\_more}}.

There is a second, optional test in the C++ library. It rounds \(\sqrt2\) up \emph{before} multiplying by \(S\). This would require \(W>524\) at \(K=36\) and \(W>526\) at \(K=40\). The CUDA application does its own check and leaves this option off.

For comparison, at \(K=36\) the two closed radial intervals are disjoint exactly when \(W>12\). With \(S=256\), the port-based composition uses \(W>256\sqrt2+12\approx374.04\). The choice of \(K\) must also give a supported CUDA layout. In particular the number of rows, the number of words per row and the sizes of the thread blocks must agree with the indexing code.

The application requires \(R_{\mathrm{in}}>\sqrt{2K}\), a restriction independent of the folding argument for the octant. To avoid crossing out prime norms as multiples of themselves, the release application also enforces the sieve bound \(R_{\mathrm{in}}\ge100\) (\hyperref[tilesec:3.2.1]{§3.2.1}).

At the other end we need room for the last halo. Even if a circle passes through a grid line, the closed square beginning on that line can be active. The largest coordinate in a halo is bounded by \(S\lfloor R_{\mathrm{out}}/S\rfloor+S+C\). To keep this within a signed 32-bit coordinate the application requires \[
R_{\mathrm{out}}\le S\left\lfloor\frac{2^{31}-1-C}{S}\right\rfloor-1.
\] The lowest coordinate is at least \(-C\). At \(S=256\), \(C=6\), the upper limit on \(R_{\mathrm{out}}\) is \(2\,147\,483\,391\). The norms fit in signed 64-bit arithmetic, and \hyperref[tilesec:A.4]{§A.4} gives the wider collar comparison. Each tile must still pass the separate capacity checks.

A lattice point strictly inside the inner circle has squared radius at most \(R_{\mathrm{in}}^2-1\). Even before we test for primality, this single unit can rule out a proposed jump into the inner collar. There is a corresponding restriction outside the outer circle.

Before grid construction and GPU work, the application also checks narrow intervals of squared distances near the collar thresholds for Gaussian-prime norms. This is the \emph{bad zone} (BZ) check. Passing it does not establish that every collar prime can jump to an integer point beyond the corresponding boundary. The upper bound uses only the inclusion of every possible crossing endpoint in its radial collar (\hyperref[tilesec:4.7]{§4.7}).

The application rejects an unclean or unsupported BZ case unless a diagnostic override is explicitly enabled. The default test requires square \(K\). The option \mbox{\texttt{-\/-exact-integer-bz}} also handles nonsquare \(K\) by integer comparisons and cannot be combined with the override. If a run uses the override, we need a separate boundary record to assess it (\hyperref[tilesec:C.4]{§C.4}).

Grid construction determines every required column, its row interval and the total number \(N\) of tile jobs (\hyperref[tilesec:3.3]{§3.3}). The host checks the shape of the towers, the shifts of their endpoints and the neighbours at diagonal contacts. It expands the row intervals into lists of tile coordinates only as batches are needed, preserving increasing column and then row order.

We initialise the dispatcher once per run. It uploads the annulus constants, sieve tables and jump-offset table to device constant memory, and the fixed FJ64 base table to a separate device allocation. Every tile uses these common read-only inputs. The host sends the position and grid indices of each tile to the GPU. It has to recover the identity of the returning report from its position in the batch.

\Needspace{7\baselineskip}
\subsubsection{B.2.2. Producing reports with bounded device storage}\label{tilesec:B.2.2}

At \(K=40\) and radii \(855\,000\,001\) and \(855\,262\,145\) the grid has \(2\,689\,814\,835\) tiles. At 256 bytes apiece, the reports alone would take over 640 GiB if we kept them all at once. Use 64 bits for cumulative tile counts, offsets into the full list of jobs and byte totals. The GPU can reuse a set of working arrays once it has finished computing the corresponding reports. The host needs to keep each report until it has made the last face match that uses it. These two storage requirements lead to different ways of dividing the same list of jobs.

\begin{figure}
\centering
\includegraphics[width=1\linewidth,height=\textheight,keepaspectratio]{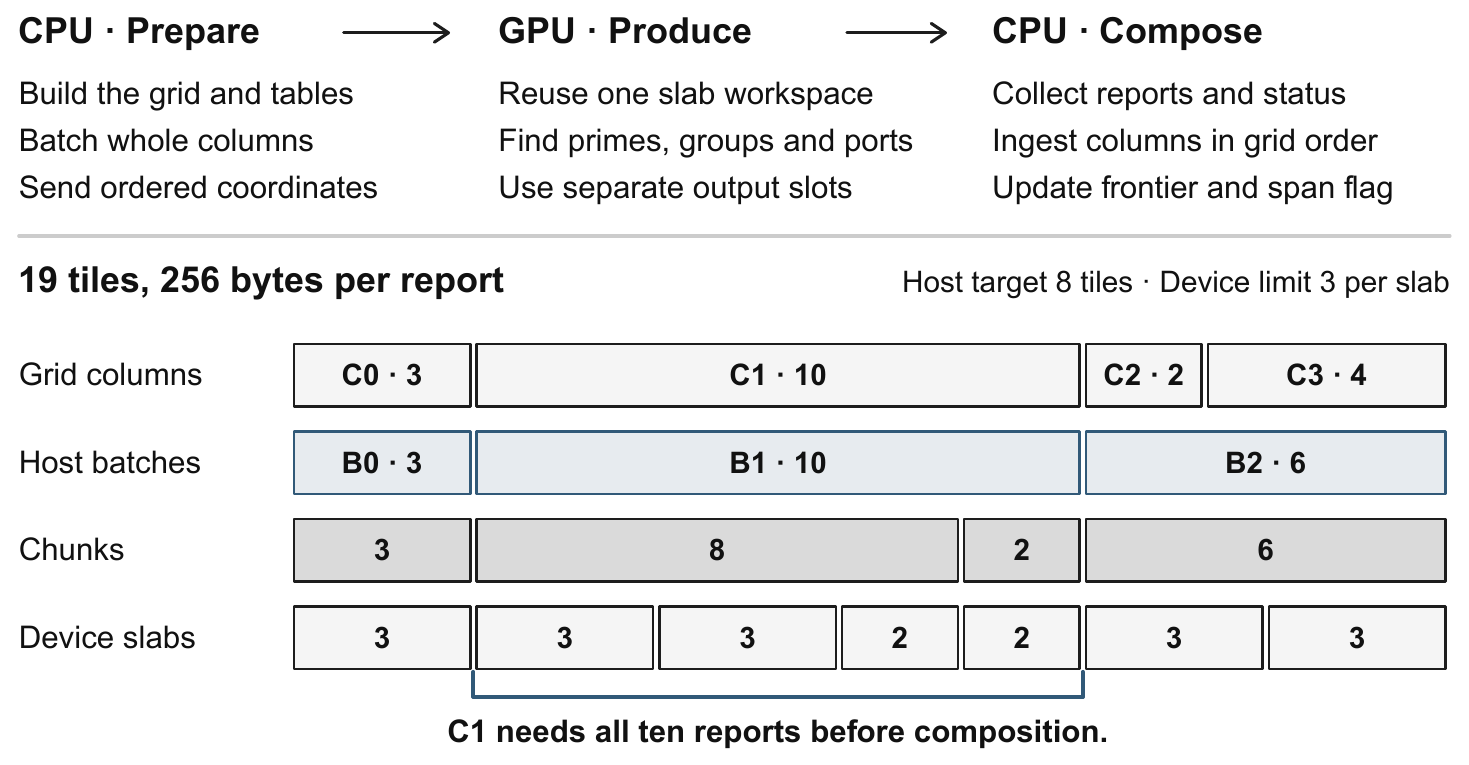}
\caption{Execution ownership and scheduling, shown schematically. The upper panel separates host scheduling, device working arrays and host composition. The lower panel partitions the same 19 jobs at four levels. With target 8, the ten-tile column forms an oversized host batch. Its chunks and slabs split the column, but composition receives all ten reports together. Shared tables and status transfers are part of the run.}
\label{tilefig:52}
\end{figure}

The application forms a \textbf{host batch} from consecutive whole columns, aiming for a configured tile-count target \(H_b\). The default is \(200\,000\). It closes a nonempty batch before adding a column that would exceed the target. A single taller column is kept intact, so a host batch can exceed \(H_b\). An empty scheduled column is handled explicitly between batches and requires no GPU job.

Inside each dispatch, the same ordered coordinate list is divided into \textbf{chunks} of at most \(H_b\) tiles, then into \textbf{device slabs} small enough for the allocated workspace. A chunk or slab may end halfway through a column. These divisions control storage and transfer. The dispatcher writes each returned slab into its original positions in the host result array. When the dispatch finishes, those positions again form complete columns.

In \hyperref[tilefig:52]{Figure~47} the ten tiles of column 1 exceed the host target of eight. The dispatcher takes eight tiles and then two. With room for three tiles at a time, the first chunk needs three slabs of sizes 3, 3 and 2. The second chunk needs one slab of size 2. The compositor receives all ten reports together.

\textbf{The six kernels.} For each slab the dispatcher copies its coordinates to the GPU, waits for that transfer, and launches six kernels in order on one compute stream. Each main kernel assigns one cooperating thread block to each tile in the slab. Block sizes differ as described in \hyperref[tilesec:A.1]{§§A.1}--\hyperref[tilesec:A.3]{A.3}.

{\def\LTcaptype{none} 
\Needspace{14\baselineskip}
\begin{longtable}[]{@{}
  >{\raggedright\arraybackslash}p{(\linewidth - 2\tabcolsep) * \real{0.3457}}
  >{\raggedright\arraybackslash}p{(\linewidth - 2\tabcolsep) * \real{0.6543}}@{}}
\toprule\noalign{}
\begin{minipage}[b]{\linewidth}\raggedright
Kernel
\end{minipage} & \begin{minipage}[b]{\linewidth}\raggedright
Data produced for the following stages
\end{minipage} \\
\midrule\noalign{}
\endhead
\bottomrule\noalign{}
\endlastfoot
\mbox{\texttt{kernel\_sieve}} & Bounded candidate lists and candidate-overflow status. \\
\mbox{\texttt{kernel\_mr}} & Clipped, primality-tested halo bitmaps. \\
\mbox{\texttt{kernel\_compact}} & Row prefixes, compact prime positions and counts. \\
\mbox{\texttt{kernel\_uf\_v2}} & Halo connectivity, retained-group labels and collar marks. \\
\mbox{\texttt{kernel\_face\_encode\_v2}} & Strip-port representatives with group labels and report masks. \\
\mbox{\texttt{kernel\_face\_sort\_pack}} & Ordered face lists in the completed 256-byte reports. \\
\end{longtable}
}

The order matters \emph{within} each tile. Ports require the prime list and halo labels, and packing requires the port representatives. Between tiles there is no such dependency. A later kernel can read working arrays left in device memory by the preceding kernel, without returning them to the CPU. The logical stages explained separately in \hyperref[tilesec:3.2]{§3.2} are fused where the table indicates. Collar marking does not introduce another launch. The code's historical K1--K5 stage names thus cover six main kernel launches. A separate overflow-summary kernel collects status counters when that reporting path is enabled.

Adding up the primes found in overlapping halos would count some primes more than once. In the census runs we assigned each prime to just one tile by including the lower and left edges of its square and excluding the upper and right edges. An additional kernel reads the halo labels just after local union--find, before face encoding, and records counts and maxima for the assigned primes (\hyperref[tilesec:D.5]{§D.5}). See \hyperref[tilesec:D.7]{§D.7} for the two parts of the disk at \(K=34\).

\textbf{Workspace and report lifetimes.} Each dispatch allocates one workspace and reuses it slab by slab. The space required per tile includes candidates, bitmaps, prime records, parent arrays and temporary data for all four faces. The dispatcher uses these sizes, the configured memory budget and the amount of free device memory to determine how many tiles fit. The device scheduler determines how many blocks can run at once.

Before overwriting the workspace for another slab, the dispatcher waits for its preceding computation to finish. Completed reports reside in separate output buffers. By default, three slots are reused cyclically, each with its own device output array and pinned host transfer buffers. For a slab of \(m\) tiles starting at offset \(u\) in the batch, the dispatcher uploads coordinates \(u,\ldots,u+m-1\) and saves \((u,m)\) with the slot. Before reusing it, the dispatcher waits for the download and copies its \(m\) reports into the host array starting at \(u\). The working arrays can thus be reused while an earlier slot's reports are still being returned.

One dispatch test compares the bytes at each of five positions under two schedules. It asks for all five tiles together in one slot, then for chunks of three and two, one tile per slab, alternating two slots (\mbox{\texttt{test\_dispatch\_multi\_slab\_no\_stats.cpp}}). This exercises slot reuse. To check placement independently of the host's offset we could have each job identify its run and tile when producing the report and check that identity on receipt. Attaching the expected index at the destination would accept both exchanges of \hyperref[tilesec:B.1.2]{§B.1.2}.

\Needspace{8\baselineskip}
Three CUDA streams handle coordinate upload, computation and report download. Events enforce upload-before-compute and compute-before-download. Slot completion protects reuse. This permits some transfer work to overlap computation when hardware and scheduling allow it. Only one stream runs the kernels. Before returning, the dispatcher drains pending transfers and synchronises its streams. The application then has every report in that host batch, together with overflow accounting. Ordinary composition receives compact reports. The prime lists and parent arrays remain on the device unless requested for diagnostics.

Shared tables, output slots, pinned transfer buffers, the host batch and grid table add storage to the tile workspace. CPU composition retains the frontier state of \hyperref[tilesec:3.4.2]{§3.4.2}. The workspace and transfer slots are released after each dispatch. The shared tables persist across dispatches.

\Needspace{7\baselineskip}
\subsubsection{B.2.3. Ordered consumption and stopping}\label{tilesec:B.2.3}

In \hyperref[tilefig:52]{Figure~47} the last batch contains two reports for column 2 and four for column 3. Suppose the host first finds a crossing on completing column 2. With early stopping enabled it need never pass column 3 to the compositor. The GPU has produced all 19 reports. The compositor has used 15.

After a batch returns, the application passes its reports to \mbox{\texttt{ingest\_column}}, one complete column at a time, in increasing column and row order. The compositor updates the frontier and remembers any crossing (\hyperref[tilesec:3.4.2]{§3.4.2}). When early stopping is enabled, the application tests this flag after each complete column.

For this schedule, distinguish the number \(N_{\mathrm{produced}}\) of returned tile reports from the number \(N_{\mathrm{ingested}}\) actually supplied to composition.

\[
N_{\mathrm{ingested}}\le N_{\mathrm{produced}}\le N.
\]

A valid positive may stop with strict inequalities. Additional reports cannot undo the connection. Our run protocol requires every scheduled column for a negative, including empty ones, and \(N_{\mathrm{ingested}}=N\). Tile count alone is insufficient. Correct identities, ordering and valid contents matter too. A valid empty report still counts as one completed tile job.

An overflow sets a flag in the report. On reading such a report the compositor sets \mbox{\texttt{SPANNING}} to prevent a false negative. The program counts overflows throughout the returned batch, including reports beyond an early stopping column. The subsequent audit rejects the run even if the program has signalled a crossing.

The optional \mbox{\texttt{-\/-overlap-compositor}} mode launches the next host batch while the CPU ingests the preceding one. If we stop early while the next batch is running, the host waits for it to finish and discards its result. Such discarded speculative work is not accumulated into the current produced-tile statistics, so those counters are not an exhaustive GPU-work measure in this mode. The scans in \hyperref[tiletab:6.2]{Table~6.2} and the \(K=32\) census used serial ingestion with early exit disabled. Snapshots also require complete serial ingestion. The \(K=34\) census permits sampling with the overlap option. We used it for both sweeps in \hyperref[tilesec:D.7]{§D.7}, again with early exit disabled.

\Needspace{32\baselineskip}
\textbf{Complete-run pseudocode.} Given the host target \(H_b\), \mbox{\texttt{Columns}} returns batches of whole columns, giving each empty column a batch of its own. Put \(E\) for early stopping and \(D\) for the slab capacity chosen at each dispatch. \mbox{\texttt{ComposeColumn}} joins the new reports to the frontier, carries the resulting connections and marks to the right face and preserves the crossing flag (\hyperref[tilesec:B.1.1]{§B.1.1}). We omit transfer overlap. We use \mbox{\texttt{INVALID}} for a computation that fails the checks required for acceptance.

\begin{center}
\begin{minipage}{\linewidth}
\small
\renewcommand{\arraystretch}{1.16}
\begin{tabular}{@{}r@{\quad}p{0.91\linewidth}@{}}
1 & Require the supported configuration and the complete full-octant region.\\
2 & Construct and check grid $\mathcal T$; set $N\gets|\mathcal T|$.\\
3 & Prepare and upload shared arithmetic tables and annulus constants.\\
4 & Initialise the empty compositor, $\mathit{span}\gets\mathrm{false}$ and $n\gets0$.\\
5 & For each whole-column batch $Q$ from $\operatorname{Columns}(\mathcal T,H_b)$:\\
6 & \quad Allocate host report array $R$ in the tile order of $Q$.\\
7 & \quad For each consecutive chunk of at most $H_b$ tiles in $Q$:\\
8 & \qquad For each consecutive slab $U$ of at most $D$ tiles in that chunk:\\
9 & \qquad\quad Make workspace and an output slot available; upload $U$'s coordinates.\\
10 & \qquad\quad After upload, sieve each halo into its candidate list.\\
11 & \qquad\quad Clip and test candidates; form the prime bitmaps.\\
12 & \qquad\quad Compact the bitmaps into indexed prime records.\\
13 & \qquad\quad Compute halo groups, retained labels and collar marks.\\
14 & \qquad\quad Construct strip ports and write the report masks.\\
15 & \qquad\quad Sort ports and pack the reports, preserving failure status.\\
16 & \qquad\quad Transfer reports into their indexed positions in $R$; collect status.\\
17 & \quad Wait for all reports and status for $Q$ to be returned.\\
18 & \quad On detected overflow or execution failure in $Q$, reject the run as $\mathrm{INVALID}$.\\
19 & \quad For each complete column $i$ of $Q$, in increasing order:\\
20 & \qquad $\mathit{span}\gets\operatorname{ComposeColumn}(i,R_i)$.\\
21 & \qquad If the column contract fails, return $\mathrm{INVALID}$.\\
22 & \qquad $n\gets n+|R_i|$.\\
23 & \qquad If $E$ and $\mathit{span}$, return $\mathrm{SPANNING}$.\\
24 & Verify that every scheduled column was ingested and $n=N$.\\
25 & Return $\mathrm{SPANNING}$ if $\mathit{span}$, otherwise $\mathrm{MOAT}$.\\
\end{tabular}
\end{minipage}
\end{center}

Even an empty column needs lines 19--22. Line 16 assumes that each report came from the job assigned to its position. The checks in line 21 cannot establish this. Lines 18 and 24 state acceptance conditions. The program counts overflows on the whole returned batch before reading its columns. The audit checks the counts afterwards. For a negative it also checks that the scheduled, produced and ingested tile counts agree. An interruption before a verdict leaves the answer open.

\Needspace{35\baselineskip}
\subsubsection{B.2.4. Recovering a walk}\label{tilesec:B.2.4}

In a valid computation the crossing flag tells us that a path exists. If we have kept only this flag and the final frontier, we may already have discarded every group that supplied the crossing. The option \mbox{\texttt{-\/-trace-spanning-path}} tells the host to record the joins as it reads the reports. Requesting a coordinate certificate enables this recording automatically.

\textbf{Find the tiles.} Until the first crossing the host records the joins that merge components, identifying each group by tile and label. It also remembers where the two collar marks came from. Suppose the first connection between the collars occurs on joining two groups. Set this last join aside. Through the earlier recorded joins the host looks for a path from the inner source to one end of the join, and a path from the outer source to the other end, trying the two orientations. Putting the join back gives a walk in the report graph.

\textbf{Find the primes.} Take the distinct tiles on this walk. On the CPU regenerate the primes in their clipped halos, retaining each coordinate once. Start a breadth-first search at all their inner-collar primes. For each new prime record the preceding prime. From an outer-collar prime reached at minimum depth follow the predecessors back to a starting prime. Reverse this list to obtain the certificate.

\textbf{Reconstructing a path from two reports.} Let us do this by hand on a grid too small for the CUDA program. Take the annulus with radii 35 and 47, \(K=4\) and tile side five. Tile \(A\) at grid position \((3,7)\) lies immediately above tile \(B\) at \((3,6)\). The bottom list of \(A\) and the top list of \(B\) both read \([2,1]\). Matching the first entries joins group 2 in \(B\), which has the inner mark, to group 2 in \(A\), which has the outer mark.

Recomputing the two clipped halos gives 17 primes in \(A\) and 10 in \(B\). Eight occur twice, leaving 19 distinct primes. Two have the inner mark, \((15,32)\) and \((20,31)\). Put a zero against each. Put a one against their unnumbered neighbours and continue. The first outer mark we come to has a seven against it. Reading backwards gives \[
\begin{aligned}
 (17,42)&\leftarrow(17,40)\leftarrow(17,38)\leftarrow(18,37)\\
        &\leftarrow(18,35)\leftarrow(16,35)\leftarrow(15,34)\leftarrow(15,32).
\end{aligned}
\] Where does the path pass from \(B\) to \(A\)? We can make the change at \((15,34)\) or at \((18,37)\). All three intervening jumps lie in the common strip. We have recovered a shortest walk in the union of the two clipped halos without having to specify where to change tiles. \hyperref[tilefig:62]{Figure~54} shows the first choice.

A union--find pointer may join distant members of a group. Even a perfectly accurate list of the shared ports leaves open \emph{which} prime in each port to visit. The recorded joins tell us where to search. Within the indicated halos we can take any permitted jump, including one that shortens the original walk. A shorter crossing could still exist elsewhere in the annulus.

This optional search keeps all distinct primes of the selected halos in host memory. In the present implementation their number must fit in a C++ \mbox{\texttt{int}}. The recorded joins are also essential. If the first crossing is detected without a corresponding join in the trace, this procedure can fail to produce a certificate. Once we have the coordinates, however, we can check the walk without the trace or the reports (\hyperref[tilesec:5.3]{§5.3}).

\par\nobreak{\footnotesize\itshape\noindent\phantomsection\label{tileend:B.2}\hyperref[tilecall:B.2]{Back to \S3.5, p.~\pageref*{tilecall:B.2}}\par}

\clearpage
\markright{Appendix C. Verification}
\section{Appendix C. Experiments and verification}\label{tilesec:C}

\Needspace{7\baselineskip}
\par\addvspace{9pt}\phantomsection\label{tilesec:C.1}\nobreak
\addcontentsline{toc}{subsection}{C.1. Varying the radii}\nobreak
\hrule height .4pt\nobreak\vspace{3pt}\nobreak
{\noindent\small\textsc{Verification}\hfill\emph{\hyperref[tilecall:C.1]{Back to \S5.1, p.~\pageref*{tilecall:C.1}}}\par}\nobreak\vspace{-7pt}\nobreak
\subsection*{C.1. Varying the radii}

Keep \(K\) and \(R_{\mathrm{in}}\) fixed. A single crossing gives us crossings at every smaller width \(W>2\sqrt K\).

Take a walk across the wider annulus. Let \(R_1\) be the outer radius of the narrower one. The walk starts at radius at most \(R_{\mathrm{in}}+\sqrt K<R_1-\sqrt K\). Stop at the first prime of radius at least \(R_1-\sqrt K\). The preceding prime was more than one jump short of the nearer circle, so the new prime is still inside it. We have crossed the narrower annulus.

Given a crossing and a negative at a greater width, we can therefore use binary search to find the greatest integer width admitting a crossing.

Moving \emph{both} circles changes the starting primes. Take \(K=4\) and a fixed width of twelve. For each integer inner radius \(r\) from 35 to 46 we enumerate the primes in the annular octant. Starting from every prime in the inner collar, we follow every jump of length at most two. The crossing disappears and then returns. \[
\begin{array}{c|ccc}
r&35&36,37,\ldots,42&43,44,45,46\\
\hline
\text{Crosses from }r\text{ to }r+12&\text{yes}&\text{no}&\text{yes}
\end{array}
\]

At \(r=35\) we reach 34 primes from nine possible starts. The farthest of them, \((17,42)\), has radius \(\sqrt{2053}\simeq45.31\). It lies in the outer collar, which begins at 45.

At \(r=36\) we still have nine starts. Five of the 34 primes now lie inside the inner circle. The only new start previously out of reach is \((23,30)\). From there we can also reach \((23,32)\). Thus we reach \(34-5+2=31\) of the 66 primes. The farthest is still \((17,42)\), but the outer collar now begins~at~46.

\textbf{Checking all seven negatives.} For \(36\le r\le38\) every path across \([r,r+12]\) would have to cross \([38,48]\). Follow it to its first prime of radius at least 46. If the path went below 38, keep only the part after its last such visit. The jump limit puts the first remaining prime in the inner collar of \([38,48]\) and the last in its outer collar. For \(39\le r\le42\) the same argument applies to \([42,51]\).

Starting from all the primes in the inner collar, we reach 22 of the 57 primes in \([38,48]\) and 24 of the 53 in \([42,51]\). The respective farthest primes, \((17,42)\) and \((32,37)\), both fall short of the outer collar. A single walk establishes the last four positives. \[
\begin{aligned}
 &(23,38),(23,40),(23,42),(22,43),(21,44),\\
 &(21,46),(20,47),(20,49),(20,51),(20,53).
\end{aligned}
\] This walk crosses from 43 to 58. For each of the four annuli, stop when we first reach its outer collar and begin after the last visit inside its inner circle, if any. Testing only the two extremes, 35 and 46, would have missed all seven negatives.

In the larger searches we therefore record the order of the tests, the rule for choosing the next annulus and the stopping limit, if any. A change of answer between successive tests need not be the only change between their radii.

\par\nobreak{\footnotesize\itshape\noindent\phantomsection\label{tileend:C.1}\hyperref[tilecall:C.1]{Back to \S5.1, p.~\pageref*{tilecall:C.1}}\par}

\Needspace{7\baselineskip}
\par\addvspace{9pt}\phantomsection\label{tilesec:C.2}\nobreak
\addcontentsline{toc}{subsection}{C.2. Arithmetic, storage and boundary checks}\nobreak
\hrule height .4pt\nobreak\vspace{3pt}\nobreak
{\noindent\small\textsc{Verification}\hfill\emph{\hyperref[tilecall:C.2]{Back to \S5.2, p.~\pageref*{tilecall:C.2}}}\par}\nobreak\vspace{-7pt}\nobreak
\subsection*{C.2. Arithmetic, storage and boundary checks}

The host checks that the annulus is wide enough to omit components without ports. Squaring the lower bound on the width and rounding the remaining square root upwards gives the sufficient integer test \[
W^2>2S^2+4S\lceil\sqrt{2K}\rceil+4K.
\] Rounding can exclude a width admissible in the proof (\hyperref[tilesec:B.2.1]{§B.2.1}). Even when the width passes, the radii themselves must lie within the range of the sieve.

\textbf{A lower limit on the radius.} At \(K=36\) the annulus from 48 to 450 passes the width test and requires only four tiles. Among its \(8\,948\) octant primes there is a path of 75 jumps from \((10,53)\) to \((218,387)\). The norm of the first prime is \(2\,909\). A sieve that crosses out every multiple of \(2\,909\) removes the prime itself.

In fact the sieve of \hyperref[tilesec:3.2.1]{§3.2.1} would remove \textbf{all 40 possible starts}. Their off-axis norms lie between \(48^2\) and \(54^2\), well within the sieve limit of \(10\,000\). No integer from 48 to 54 is a prime congruent to 3 modulo 4. In the accompanying source both the application and the routine that uploads constants to the GPU reject \(R_{\mathrm{in}}<100\). All the December measurements already meet this lower bound. Equality is safe because \(100^2\) is composite. The application also requires \(R_{\mathrm{in}}>\sqrt{2K}\).

\textbf{The other end of the range.} A closed square can begin on the outer circle. Its halo extends a full side and the margin \(C=\lfloor\sqrt K\rfloor\) beyond that point. In the zero-offset grid the exact upper-coordinate check for the signed 32-bit sieve arithmetic is \[
 \left\lfloor R_{\mathrm{out}}/S\right\rfloor S+S+C\le 2^{31}-1.
\] The lower end is at least \(-C\). Necessity follows from the tile on the axis containing \((0,R_{\mathrm{out}})\) and beginning at ordinate \(\lfloor R_{\mathrm{out}}/S\rfloor S\). At \(S=256\), \(C=6\), the largest admitted outer radius by this test is \(2\,147\,483\,391\). The sum of the two squared coordinates fits in a signed 64-bit integer. The differences and products in the collar tests have their own range requirements (\hyperref[tilesec:E.1]{§E.1}).

\textbf{Errors in primality testing.} A composite can create a crossing. If we keep every prime and every permitted jump, it cannot destroy one. A complete negative on the larger graph therefore excludes a prime crossing. To apply \hyperref[tilesec:4]{§4} each job must see exactly the restriction of this graph to its halo. In particular, copies of a shared strip must contain the same vertices, and all edges and radial marks must be computed within the storage limits.

An odd prime \(p\) passes every round of the strong probable-prime test. Write \(p-1=2^s d\) with \(d\) odd. For a base \(a\) coprime to \(p\), start with \(a^d\) and square \(s\) times, all modulo \(p\). By Fermat's little theorem we end at 1. Either we started at 1, or the first 1 was preceded by a square root of 1 different from 1. Modulo a prime this can only be \(-1\). These are precisely the two ways to pass the test for such a base.

If a positive base is a multiple of the prime, the code accepts the round. All \(262\,144\) table entries are positive, the smallest being 3. The argument assumes that the sieve preserved the prime and that the arithmetic stays within range (\hyperref[tilesec:F.1]{§F.1}).

A composite in one of our annuli shows the use of the second base. Between radii \(855\,000\,001\) and \(855\,262\,145\) the site \((175\,926\,686,836\,802\,521)\) has norm \[
 n=731\,188\,657\,998\,898\,037=9\,046\,733\cdot80\,823\,503\,689.
\] It survives the small sieve. Write \(n-1=4d\). Then \(2^{2d}\equiv-1\bmod n\), so the first strong test passes. The table supplies 491, which rejects \(n\). At \(K=40\) the extra point would join \((175\,926\,685,836\,802\,526)\) to \((175\,926\,691,836\,802\,520)\) in two jumps of squared length 26 each. Their direct squared distance is 72.

Before upload the program checks the table's SHA-256 digest. To check the values themselves we repeated the comparison described by \href{https://doi.org/10.20944/preprints202612.0779.v1}{Tinsman, §3.2} against the \href{https://web.archive.org/web/20250716032931/https://www.cecm.sfu.ca/Pseudoprimes/}{Feitsma--Galway enumeration}. The \href{https://miller-rabin.appspot.com/\#links}{base-two strong pseudoprime list} contains \(31\,894\,014\) composites below \(2^{64}\). All failed on the selected second base using direct double-width arithmetic. For the \(23\,355\,139\) below \(2^{63}\) we also ran the device formulas as host code. This comparison relies on the completeness of the enumeration. It does not test an execution on the GPU.

\textbf{Bounded storage.} The four limits apply at different stages. The CUDA configuration allows \(16\,384\) sieve candidates before geometric clipping and \(8\,192\) prime records per tile. The exported report can hold 128 retained groups and 192 ports. We require zero device capacity counters and clear overflow bits in every report received by the host.

\textbf{Ordering and boundaries.} The caller supplies complete columns in increasing order, with the rows of each column in increasing order. We can reconstruct the expected row intervals from the two radii. Two reports interchanged within a column can pass both the workload check and every face count (\hyperref[tilesec:B.1.2]{§B.1.2}). In the recorded scans we rely on the producer and the transfer of each batch to put each report in its assigned slot.

For the boundary check (BZ) in \hyperref[tilesec:5.2]{§5.2} we look for primes too far from the inner circle to have come from strictly inside it, or too far from the outer circle to jump strictly beyond it. The two intervals of squared radii are given in \hyperref[tilesec:E.2]{§E.2}. The original integer check required square \(K\). With \mbox{\texttt{-\/-exact-integer-bz}} the application evaluates both intervals by integer comparisons for nonsquare \(K\) as well. We keep the application's record and any separate boundary evidence used in the audit. The confinement argument in \hyperref[tilesec:4.7]{§4.7} needs only the inclusion of all possible crossing endpoints in the radial collars.

\par\nobreak{\footnotesize\itshape\noindent\phantomsection\label{tileend:C.2}\hyperref[tilecall:C.2]{Back to \S5.2, p.~\pageref*{tilecall:C.2}}\par}

\Needspace{7\baselineskip}
\par\addvspace{9pt}\phantomsection\label{tilesec:C.3}\nobreak
\addcontentsline{toc}{subsection}{C.3. Two complete path certificates}\nobreak
\hrule height .4pt\nobreak\vspace{3pt}\nobreak
{\noindent\small\textsc{Verification}\hfill\emph{\hyperref[tilecall:C.3]{Back to \S5.3, p.~\pageref*{tilecall:C.3}}}\par}\nobreak\vspace{-7pt}\nobreak
\subsection*{C.3. Two complete path certificates}

To verify a crossing we can start with the two radii, the jump limit and a list of coordinates. Here the jump limit is six in both cases, so \(K=36\). The two files in \mbox{\texttt{paper/evidence/witnesses}} give the primes in the order of the walk.

{\def\LTcaptype{none} 
\Needspace{7\baselineskip}
\begin{longtable}[]{@{}rrrr@{}}
\toprule\noalign{}
\(R_{\mathrm{in}}\) & \(R_{\mathrm{out}}\) & Points & Jumps \\
\midrule\noalign{}
\endhead
\bottomrule\noalign{}
\endlastfoot
\(80\,000\,000\) & \(80\,015\,782\) & \(10\,332\) & \(10\,331\) \\
\(73\,339\,843\) & \(73\,372\,611\) & \(30\,340\) & \(30\,339\) \\
\end{longtable}
}

The second walk runs from \((38\,515\,728,62\,412\,115)\) to \((38\,544\,823,62\,432\,650)\). The independent checker \mbox{\texttt{span\_cert\_check}} requires the full octant, at least two coordinate pairs and distinct consecutive points. It checks that each point is prime and in the prescribed region, each jump is within range and the two endpoints belong to the appropriate collars. Both files passed.

\textbf{Checking the two walks in Lean.} We can prove the primality of the individual points without the GPU sieve or its table of witnesses. The two builds in \mbox{\texttt{formal/paths/README.md}} start from the same coordinate files.

For an off-axis point the program proposes a Lucas certificate for the norm \(n\), giving a base and a complete factorisation of \(n-1\) into primes with their own proofs. We can reuse the proof for a repeated factor. The two calculations use \(35\,586\) and \(94\,367\) such certificates respectively. The proof of the criterion and its arithmetic is in \mbox{\texttt{PrimeCertificate.lean}}.

We divide each walk into pieces of at most 256 jumps. The last point of one must be the first of the next. In each build \mbox{\texttt{TileOp.PaperRoute.route}} checks the walk and \mbox{\texttt{span}} establishes the crossing. We read the coordinates back in Python and compare them in order with the file.

\textbf{Distinct visits.} A crossing may revisit a prime. Neither of these two does. For each walk we give a function that takes the squared distance of a point from zero and returns its index, starting at zero. Lean checks every position (\mbox{\texttt{ordered}}). Two visits to one prime would require two values for the same argument (\mbox{\texttt{different}}).

\par\nobreak{\footnotesize\itshape\noindent\phantomsection\label{tileend:C.3}\hyperref[tilecall:C.3]{Back to \S5.3, p.~\pageref*{tilecall:C.3}}\par}

\Needspace{11\baselineskip}
\par\addvspace{9pt}\phantomsection\label{tilesec:C.4}\nobreak
\addcontentsline{toc}{subsection}{C.4. Coverage of the independent checks}\nobreak
\hrule height .4pt\nobreak\vspace{3pt}\nobreak
{\noindent\small\textsc{Verification}\hfill\emph{\hyperref[tilecall:C.4]{Back to \S5.4, p.~\pageref*{tilecall:C.4}}}\par}\nobreak\vspace{-7pt}\nobreak
\subsection*{C.4. Coverage of the independent checks}

For each positive above we checked one entire walk. For a negative we have to account for every route a walk could have taken. At \(K=40\) and inner radius \(855\,000\,001\) this meant combining \(2\,689\,814\,835\) reports.

The host must consume every scheduled column with valid reports in their correct positions. In particular, we check the equality \[
N_{\mathrm{ingested}}=N_{\mathrm{produced}}=N,
\] where \(N\) is the scheduled number of tiles. The program records how many reports the host ingested and how many the GPU produced. We also check the parameters, build identity, boundary evidence and overflow counters. The scope of an independent check depends on how much of the graph we reconstruct.

\textbf{A complete comparison.} Two programs that agree on every tile could still have missed the same jump across a corner. When the entire graph fits in memory we can dispense with the grid. The reference program \mbox{\texttt{exact\_global\_uf}} enumerates the Gaussian primes, finds all permitted neighbours and constructs the component partition directly.

A small test exposed an omission in the reference program itself. Take \(K=1\) and radii 1 and 3. Here the collars touch, outside the width conditions of \hyperref[tileres:14]{Theorem~14}. The octant contains \((1,1),(1,2),(0,3)\). The first two are a unit apart. One is in the inner collar and the other in the outer collar. An earlier version returned \mbox{\texttt{MOAT}}. It allowed the exceptional norm 2 when testing a number but overlooked it when testing a point.

The separate boundary check also missed \(1+i\). Its inner interval contains \(2,3,4\). The old program started looking eight places below the upper endpoint. The unsigned subtraction wrapped round and the program examined no numbers at all. The revised programs find a crossing and a failed boundary check. No large annulus here includes this prime.

For \(0\le l\le h\) the CPU checker now decides \(\sqrt h\le\sqrt l+\sqrt K\) by first asking if \(h-l\le K\). If so, the answer is yes. Otherwise it compares \((h-l-K)^2\) with \(4lK\) using unsigned 128-bit arithmetic within the checked range. Taking the sign into account before squaring also works close to zero.

\textbf{Reconstructing a sample.} The standard audit selects 512 distinct tiles. Five classes target the inner collar, the outer collar, the axis, the diagonal and reports with high scores. For a valid report we add the lengths of the four port lists and double the sum. Then we add one for each nonzero byte in the two 16-byte arrays of collar marks. The general class fills the remaining places. A tile may be eligible for several classes. We record the seed, ranking rule, quotas, assignments and population counts available for that run.

For each sampled tile the checker enumerates the halo's primes afresh. It computes the whole-halo groups and the separate strip components, orders the ports and derives the marks. It compares the four face counts, the partition of ordered entries, the associated collar marks and the status. For example, the same three positions may read \([5,5,23]\) on one machine and \([1,1,2]\) on another. If the marks correspond and the renaming holds throughout the report, both describe the same connections.

For two saved GPU samples we can go further and compare the representation byte for byte. Each entry contains the 229 defined bytes of the report. The 27 reserved bytes are omitted. The two separate captures of \hyperref[tilesec:A.5]{§A.5} retain all 256.

The independent sample checker uses direct enumeration, all-pairs distance checks, double-width modular multiplication and the \href{https://miller-rabin.appspot.com/\#records}{seven Miller--Rabin bases recorded by Jim Sinclair}. It imports no campaign or CUDA headers. Several verification programs do share the same arithmetic routines. Comparisons against the campaign's own CPU routines, including the diagnostics on evenly spaced tiles, have an additional dependency on that code.

\textbf{Coverage along the scan.} At \(K=36\) and radii \(80\,000\,000\) and \(80\,015\,782\) we reserved 85 places for each of the five special classes. There were only 63 axis tiles and 45 diagonal tiles. The general class therefore received \(87+22+40=149\) places. In May all 149 came from seven columns. With a different seed in December they came from just five of the \(221\,015\) columns.

\Needspace{6\baselineskip}
We had been taking the smallest ranks under a function that could assign similar ranks to nearby tiles. The revised sampler packs the two 32-bit grid indices into one 64-bit word and applies a seeded permutation. With the December seed and quotas held fixed, the 149 places went to 149 different columns. The rule is deterministic. We assign no probability of detecting a defect to the sample.

The sample checker compares the declared counts with the submitted addresses, checks membership of the active grid and rejects duplicates. A missed quota requires declared exhaustion of the class. Since a tile may qualify for several classes but receives only one assignment, the count of assignments can fall short even when every eligible tile is present. A sample can be rejected on these grounds.

For fewer than 512 tiles the sample checker requires exhaustion of the general population. The checker for the whole run requires exhaustion of \emph{all} requested classes. Neither independently enumerates all the selection populations on a large grid.

\textbf{Reading the verification record.} The detector records its answer to the crossing question. The following entries tell us which checks on that answer passed.

{\def\LTcaptype{none} 
\Needspace{14\baselineskip}
\begin{longtable}[]{@{}
  >{\raggedright\arraybackslash}p{(\linewidth - 2\tabcolsep) * \real{0.4267}}
  >{\raggedright\arraybackslash}p{(\linewidth - 2\tabcolsep) * \real{0.5733}}@{}}
\toprule\noalign{}
\begin{minipage}[b]{\linewidth}\raggedright
Status
\end{minipage} & \begin{minipage}[b]{\linewidth}\raggedright
Meaning
\end{minipage} \\
\midrule\noalign{}
\endhead
\bottomrule\noalign{}
\endlastfoot
\mbox{\texttt{REJECT}} & A required check failed or required evidence was absent. \\
\mbox{\texttt{RUN\_CONTRACT\_PASS}} & The recorded run is consistent. No sample audit or path proof was accepted. \\
\mbox{\texttt{TILE\_SAMPLE\_AUDIT\_PASS}} & Run checks and the independent sample audit passed. \\
\mbox{\texttt{SPAN\_PROOF\_PASS}} & A coordinate path and the applicable run checks passed. \\
\mbox{\texttt{CLAIM\_PROOF\_MISSING}} & A requested proof was missing from an otherwise valid record. \\
\end{longtable}
}

A run submitted for acceptance as a positive without a valid coordinate certificate is rejected. For a negative, \mbox{\texttt{MOAT\_PROOF\_PASS}} is reserved for a complete independent certificate. The checker cannot issue this status.

Of the 38 legacy profiles selected in October, four have an accepted path, twelve passed the sample audit and ten were rejected. The remaining twelve have no saved decision. These grades record the checks made on the earlier runs. The sample audits could not rule out the two races we corrected in December (\hyperref[tilesec:D.3]{§D.3}).

\textbf{Moving both circles by one.} At \(K=40\) the inner boundary interval on 15 May contained the norm of the Gaussian prime \((494\,469\,694,697\,513\,249)\). No permitted jump from this prime lands inside the circle of radius \(855\,000\,000\). Increase both radii by one. The prime remains in the inner collar. We can now jump to five lattice points inside the circle. All five have composite norms.

The new intervals contain only \(731\,025\,012\,524\,989\,651\) and \(731\,473\,325\,851\,695\,567\), respectively (\hyperref[tilesec:E.2]{§E.2}). Both are \(3\bmod4\). Neither can be a sum of two squares. The check therefore passes even though the starting prime still has no jump to a prime inside the circle.

On 16 May we overrode the boundary check on the RTX 4090 run because it required square \(K\). The later audit used a separate calculation at 50 decimal digits. The entry \mbox{\texttt{override\_used\ =\ false}} belongs to that audit. In December the application checked both intervals by integer arithmetic without an override.

The 87 general selections came from 16 columns in May and 87 in December. Both the seed and the rule changed. The samples shared 67 high-occupancy tiles, nine on the axis and nine on the diagonal. All 85 common reports agree. Independent CPU reconstruction thus covers \(512+512-85=939\) distinct addresses across the two runs. Adding the second December scan brings the union to \(1\,342\) (\hyperref[tilesec:D.3]{§D.3}). Each run contributed just 512 reports for inspection.

\Needspace{8\baselineskip}
\textbf{What to preserve.} To repeat a scan we need the geometry, build, device, command, schedule and stopping rule. To check what happened we need the completed columns, counts, overflow counters, boundary evidence, profiles, samples and any path. We link these records by file identity to the checker, its coverage, results and warnings. The accompanying data retain selected fields, samples, paths and original hashes where available. Most raw logs are omitted. A sample audit reconstructs the reports at the saved addresses. Repeating a final join requires the two cut files in \hyperref[tilesec:D.7]{§D.7} or the strip boundaries in \hyperref[tilesec:D.8]{§D.8}. Neither operation repeats the underlying scan.

\par\nobreak{\footnotesize\itshape\noindent\phantomsection\label{tileend:C.4}\hyperref[tilecall:C.4]{Back to \S5.4, p.~\pageref*{tilecall:C.4}}\par}

\Needspace{7\baselineskip}
\par\addvspace{9pt}\phantomsection\label{tilesec:C.5}\nobreak
\addcontentsline{toc}{subsection}{C.5. Counts and timing intervals}\nobreak
\hrule height .4pt\nobreak\vspace{3pt}\nobreak
{\noindent\small\textsc{Verification}\hfill\emph{\hyperref[tilecall:C.5]{Back to \S5.5, p.~\pageref*{tilecall:C.5}}}\par}\nobreak\vspace{-7pt}\nobreak
\subsection*{C.5. Counts and timing intervals}

In a legacy timing experiment the grid contained \(23\,802\,929\) tiles. The GPU produced \(199\,958\) reports. The host used 259. All three counts describe the same run at \(K=40\), \(R_{\mathrm{in}}=60\,000\,000\), \(W=32\,768\) and \(S=256\).

The detector stopped after \(2.992411759\) seconds. Dividing the scheduled count by this time would give nearly eight million tiles per second. The rate of production over the same interval was about \(66\,822\) reports per second.

The 259 reports fill just two columns. In these columns \(0\le a\le512\). Since \(512^2+(60\,000\,000-1)^2<60\,000\,000^2\), the ordinate of any lattice point in this part of the annulus lies between \(60\,000\,000\) and \(60\,032\,768\). These heights are grid lines 128 tile sides apart. Our squares are closed, so we include an extra row on each side. That makes 130. In the second column we lose the top row, whose only point was on the axis. Thus \(130+129=259\).

With a target of \(200\,000\) tiles, the first batch held \(1\,550\) whole columns containing \(199\,958\) tiles. One more column would have brought the count to \(200\,087\). Stopping after two columns left \(199\,699\) reports unused. A complete scan took \(324.186\) seconds. Neither timing run supplied a path.

\textbf{Timing intervals.} The engine starts its timer at entry to \mbox{\texttt{main}} and stops after writing requested samples and certificates, before writing the profile. External process time also includes startup, profile writing and shutdown. For legacy measurements we use the intervals defined by the corresponding builds.

The field \mbox{\texttt{cuda\_k1\_k5}} uses a host clock around dispatcher calls, including allocation, transfers and synchronisation. Device events time individual stages. The host measures composition and snapshots separately. Adding overlapping intervals counts some of the time twice.

To isolate a change in the code we hold the workload and hardware fixed. We record the device, host, build, driver, batch and slab sizes, instrumentation and stopping rule. At \(K=32\) (\hyperref[tilesec:6.4.2]{§6.4.2}) we ran each program once to warm up the device and timed three further runs on the same machine. A single long run gives no estimate of run-to-run variation.

\textbf{Memory and cost.} Count the live entries to measure the frontier and the allocated slots to measure the space reserved for it. The operating system reports the resident memory of the entire process. On the device \mbox{\texttt{phase1\_peak\_bytes}} and \mbox{\texttt{phase2\_peak\_bytes}} estimate allocations. The compiler limit gives the permitted register count, the build report the number used by a kernel. Cost depends on the rate and the time actually billed, including any charge for provisioning or idle time.

\par\nobreak{\footnotesize\itshape\noindent\phantomsection\label{tileend:C.5}\hyperref[tilecall:C.5]{Back to \S5.5, p.~\pageref*{tilecall:C.5}}\par}

\clearpage
\markright{Appendix D. Measurements}
\section[Appendix D. Additional results and performance measurements]{Appendix D. Additional results\\and performance measurements}\label{tilesec:D}

\Needspace{7\baselineskip}
\par\addvspace{9pt}\phantomsection\label{tilesec:D.1}\nobreak
\addcontentsline{toc}{subsection}{D.1. Time and memory in a complete scan}\nobreak
\hrule height .4pt\nobreak\vspace{3pt}\nobreak
{\noindent\small\textsc{Measurements}\hfill\emph{\hyperref[tilecall:D.1]{Back to \S6.3.3, p.~\pageref*{tilecall:D.1}}}\par}\nobreak\vspace{-7pt}\nobreak
\subsection*{D.1. Time and memory in a complete scan}

In six complete May scans we more than doubled the number of tiles, from \(15\,452\,696\) to \(31\,735\,020\). Time rose in almost the same proportion, from \(194.408\) to \(398.857\) seconds. We kept \(K=36\) and the inner radius at \(80\,000\,000\) and moved the outer circle.

The six widths were \(15\,790\), \(17\,000\), \(18\,000\), \(19\,000\), \(20\,000\) and \(32\,768\). All six scans ran to completion on an RTX 4090 and reported no crossing. Their rates ranged from \(79\,224\) to \(79\,590\) tiles per second, to the nearest tile. At width \(15\,782\) the program reported a crossing. Here the \(256.438\) seconds include the additional work of constructing the path.

\begin{figure}
\centering
\includegraphics[width=1\linewidth,height=\textheight,keepaspectratio]{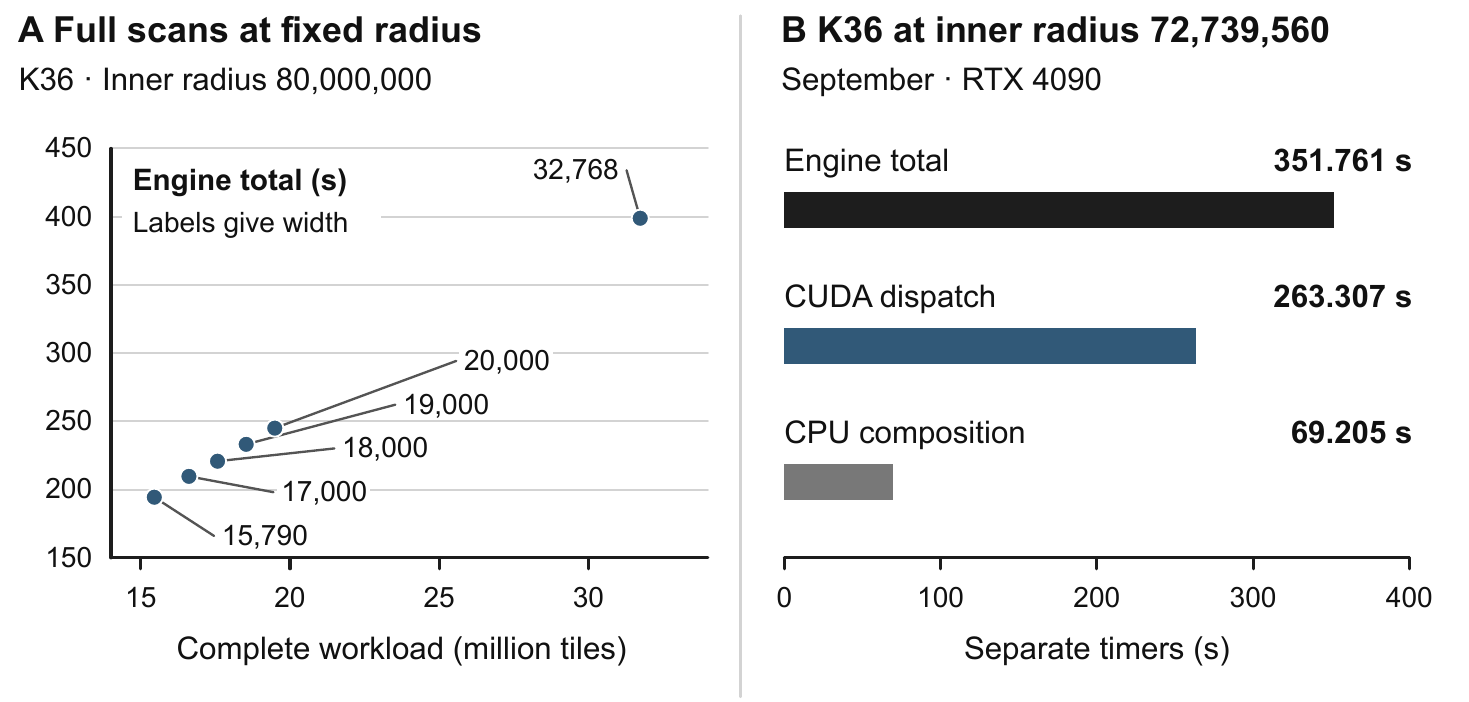}
\caption{At left, six complete May scans at fixed inner radius, one observation per width. At right, a September scan at inner radius \(72\,739\,560\) on an RTX 4090. The first bar gives the engine total. The two shorter bars measure parts of that time on the host.}
\label{tilefig:56}
\end{figure}

\textbf{Producing and joining reports.} The September scan at inner radius \(72\,739\,560\) took \(351.761\) seconds (\hyperref[tilefig:56]{Figure~48}). The host spent \(263.307\) of these in CUDA dispatch calls, including allocations, transfers and synchronisation, and \(69.205\) consuming columns. Overlap between device production and host composition was disabled.

Device events show how much work remained after we found the primes. Sieving took \(41.199\) seconds and primality testing \(104.539\), the most expensive kernel stage. Local union--find took a further \(45.704\) seconds and face encoding \(33.950\), before the host could join the reports.

At \(K=40\) and inner radius \(855\,000\,001\), engine time fell from \(32\,931.843\) seconds in May to \(31\,018.998\) in December. Host composition fell from \(6\,297.730\) to \(4\,608.562\) seconds, the largest measured change. Time in CUDA dispatch rose from \(25\,007.044\) to \(25\,175.179\) seconds. Both the build and the host changed. At \(K=36\) we can compare builds on the same machine (\hyperref[tilesec:D.3]{§D.3}).

\textbf{Memory for a path.} For the September scan GNU \mbox{\texttt{time}} recorded a maximum resident set of \(332\,648\) KiB, or \(324.9\) MiB, for the entire process on the RTX 4090 host. To return a path we must also be able to trace a connection through columns which have left the frontier.

Two complete scans of the positive annulus in \hyperref[tilesec:6.5.1]{§6.5.1} on one H100 NVL host used the same source revision, compilation target and device workspace. With profiling alone the peak was \(0.329\) GiB and the time \(211.286\) seconds. With samples and a coordinate path the peak was \(10.439\) GiB and the time \(260.987\) seconds. The difference includes both kinds of evidence. Only the second scan supplied an accepted path.

\par\nobreak{\footnotesize\itshape\noindent\phantomsection\label{tileend:D.1}\hyperref[tilecall:D.1]{Back to \S6.3.3, p.~\pageref*{tilecall:D.1}}\par}

\Needspace{7\baselineskip}
\par\addvspace{9pt}\phantomsection\label{tilesec:D.2}\nobreak
\addcontentsline{toc}{subsection}{D.2. Early exit and comparisons across machines}\nobreak
\hrule height .4pt\nobreak\vspace{3pt}\nobreak
{\noindent\small\textsc{Measurements}\hfill\emph{\hyperref[tilecall:D.2]{Back to \S6.3.3, p.~\pageref*{tilecall:D.2}}}\par}\nobreak\vspace{-7pt}\nobreak
\subsection*{D.2. Early exit and comparisons across machines}

How much work a crossing saves depends on where it first appears and how far ahead the GPU has worked. On one H100 NVL host we timed five pairs of legacy scans, each with and without early stopping.

Within each pair the profiles agree on geometry, source revision, compilation target, device workspace settings and grid identity. We set a target of \(200\,000\) tiles per batch and enabled profiling. Device production and host composition ran without overlap. Neither mode collected samples or coordinate certificates.

\noindent\begin{minipage}{\linewidth}
\phantomsection\label{tiletab:D.1}
\begin{center}
\small
\setlength{\tabcolsep}{4pt}
\renewcommand{\arraystretch}{1.2}
\begin{tabular}{@{}r r r r r r@{}}
\hline
$K$ & $R_{\mathrm{in}}$ & $W$ & Full grid $N$ & Early produced & Early ingested\\
\hline
26 & $1\,015\,639$ & $22\,682$ & $283\,219$ & $199\,968$ & $13\,874$\\
32 & $2\,823\,055$ & $50\,112$ & $1\,721\,784$ & $599\,461$ & $489\,915$\\
34 & $79\,999\,488$ & $1\,024$ & $1\,294\,191$ & $199\,996$ & $58\,743$\\
36 & $80\,000\,000$ & $15\,782$ & $15\,444\,897$ & $1\,799\,777$ & $1\,644\,732$\\
40 & $60\,000\,000$ & $32\,768$ & $23\,802\,929$ & $199\,958$ & $259$\\
\hline
\end{tabular}
\end{center}

\vspace{-5pt}{\small\textcolor{sea}{\textbf{Table D.1.}} Each complete scan produced and consumed all \(N\) reports. The two rightmost columns give the work done with early exit enabled. All ten scans reported a crossing and zero overflow. All ten received \mbox{\texttt{REJECT}} for missing audit evidence. For nonsquare \(K\) the built-in boundary check was also overridden. We use them only to time a detector decision.\par}\vspace{5pt}
\end{minipage}\par

\begin{figure}
\centering
\includegraphics[width=1\linewidth,height=\textheight,keepaspectratio]{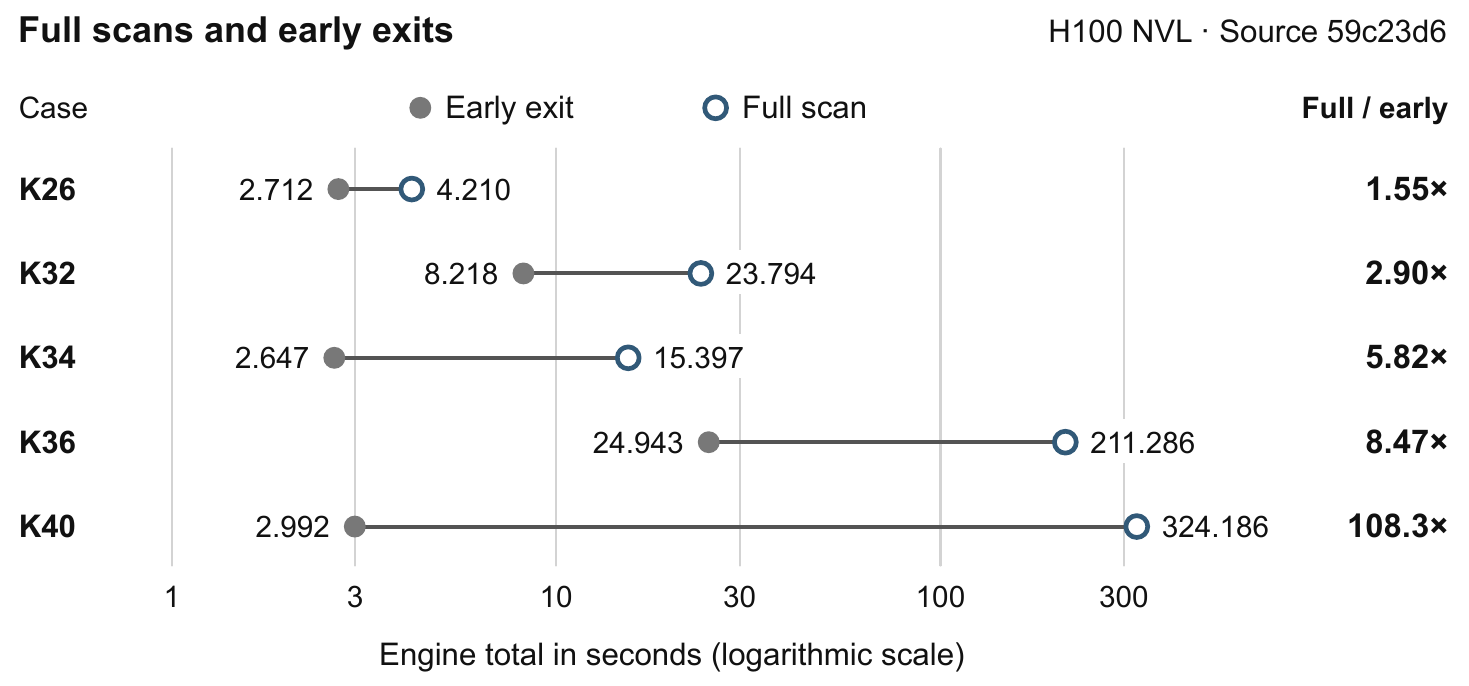}
\caption{Engine times for the pairs in \hyperref[tiletab:D.1]{Table~D.1} on a logarithmic scale. Each point represents one execution. The labels give seconds and the ratio of full to early time.}
\label{tilefig:57}
\end{figure}

At \(K=36\) the host consumed \(10.65\%\) of the grid. Time fell from \(211.286\) to \(24.943\) seconds (\hyperref[tilefig:57]{Figure~49}). At \(K=40\) the host used only 259 reports, by which time the GPU had produced \(199\,958\) (\hyperref[tilesec:C.5]{§C.5}). The factor of \(108.3\) for this early exit comes from the recorded times, \(324.185544306/2.992411759=108.33587\ldots\). Dividing the rounded labels \(324.186\) and \(2.992\) would give \(108.4\).

In the May search at \(K=40\), \(R_{\mathrm{in}}=840\,000\,000\) and \(W=720\,896\), the detector reported a crossing after about \(19.86\) hours. The host had consumed \(5\,595\,879\,483\) of \(7\,263\,478\,353\) reports, about \(77.0\%\). The GPU had produced another \(143\,876\). An attempt at width \(786\,432\) reached its two-hour limit without a verdict. Neither record in \mbox{\texttt{paper/evidence/summaries}} supplies a path or a complete negative.

\textbf{Complete runs on different hosts.} At inner radius \(72\,739\,560\) we repeated the six-unit scan on four GPU types. Each processed the same \(28\,855\,587\) tiles and returned a negative. The four audits examined the same 512 addresses. Three machines also completed the calibration positive at inner radius \(80\,000\,000\), supplying a path each time.

\noindent\begin{minipage}{\linewidth}
\phantomsection\label{tiletab:D.2}
\begin{center}
\small
\setlength{\tabcolsep}{5pt}
\renewcommand{\arraystretch}{1.08}
\begin{tabular}{@{}l l r r@{}}
\hline
GPU & Build / target & Engine (s) & Host RSS (GiB)\\
\hline
\multicolumn{4}{@{}l}{Negative at $72\,739\,560$, full scan and 512-tile audit [S]}\\
RTX 4090 & A / sm89 & $351.761$ & $0.317$\\
RTX 3090 & B / sm86 & $561.411$ & $0.318$\\
H100 NVL & C / sm90 & $396.498$ & $0.327$\\
A100 SXM4 & C / sm80 & $599.152$ & $0.324$\\
\hline
\multicolumn{4}{@{}l}{Positive at $80\,000\,000$, $W=15\,782$, full scan, samples and path [P]}\\
RTX 4090 & A / sm89 & $264.582$ & $10.432$\\
H100 NVL & C / sm90 & $260.987$ & $10.439$\\
A100 SXM4 & C / sm80 & $371.172$ & $10.432$\\
\hline
\end{tabular}
\end{center}

\vspace{-5pt}{\small\textcolor{sea}{\textbf{Table D.2.}} Legacy measurements at \(K=36\), one complete scan per row. A, B and C denote revisions \mbox{\texttt{87e4a4c}}, \mbox{\texttt{3f424f9}} and \mbox{\texttt{59c23d6}}. All three predate the CUDA repairs (\hyperref[tilesec:D.3]{§D.3}). {[}S{]} and {[}P{]} record the sample audits and path checks made on those builds. Host memory is the maximum resident set reported by GNU \mbox{\texttt{time}}, in GiB (\(2^{30}\) bytes).\par}\vspace{5pt}
\end{minipage}\par

The last two devices used the same source with different native targets. Host CPU allocations, compiler settings and drivers also varied across the runs. The times therefore compare complete configurations.

\textbf{The legacy measurements.} The 38 profiles selected in October (\mbox{\texttt{paper/evidence/runs.csv}}) cover 25 annuli, with 33 complete scans and five early exits. Six also appear among the 139 May scans of \hyperref[tilesec:6.1.1]{§6.1.1}. All 19 profiles naming a source revision precede the repair described below. For the other 19 profiles the revision is unknown. \hyperref[tiletab:6.2]{Table~6.2} uses only the December repetitions.

\par\nobreak{\footnotesize\itshape\noindent\phantomsection\label{tileend:D.2}\hyperref[tilecall:D.2]{Back to \S6.3.3, p.~\pageref*{tilecall:D.2}}\par}

\Needspace{14\baselineskip}
\par\addvspace{9pt}\phantomsection\label{tilesec:D.3}\nobreak
\addcontentsline{toc}{subsection}{D.3. Repetition after corrections to the CUDA implementation}\nobreak
\hrule height .4pt\nobreak\vspace{3pt}\nobreak
{\noindent\small\textsc{Measurements}\hfill\emph{\hyperref[tilecall:D.3]{Back to \S6.4.1, p.~\pageref*{tilecall:D.3}}}\par}\nobreak\vspace{-7pt}\nobreak
\subsection*{D.3. Repetition after corrections to the CUDA implementation}

To measure the cost of the two repairs in \hyperref[tilesec:5.2]{§5.2}, we repeated the three six-unit scans on the same RTX 4090. The first two rows of \hyperref[tiletab:D.3]{Table~D.3} use the same annuli, seeds, sample selection and stopping rules. The second build made all concurrent parent accesses atomic and gave each group a separate word for the collar marks (\hyperref[tilesec:A.2]{§§A.2} and \hyperref[tilesec:A.4]{A.4}).

\noindent\begin{minipage}{\linewidth}
\phantomsection\label{tiletab:D.3}
\begin{center}
\small
\setlength{\tabcolsep}{4pt}
\renewcommand{\arraystretch}{1.08}
\begin{tabular}{@{}l l r r r@{}}
\hline
Device & Experiment & $80$M, $W=15\,782$ & $80$M, $W=15\,790$ & Lower shell\\
\hline
4090 & Before repair & 197.975 & 163.396 & 308.022\\
4090 & After repair & 206.384 & 171.140 & 319.821\\
4090 & Revised sample & 205.276 & 172.093 & 319.006\\
A100 & Revised sample & 383.933 & 332.632 & 626.066\\
\hline
\end{tabular}
\end{center}

\vspace{-5pt}{\small\textcolor{sea}{\textbf{Table D.3.}} December engine seconds for complete \(K=36\) scans. The first two annuli start at \(80\,000\,000\). The third starts at \(72\,739\,560\) and has width \(32\,768\). Each row gave positive, negative, negative, in that order. Each entry has a 512-tile audit. The first timing column includes construction of the path.\par}\vspace{5pt}
\end{minipage}\par

\textbf{Repeating the measurements.} After the repair the three sample files and the path agreed byte for byte with the originals. All three scans took longer. In the third annulus the device time for local union--find rose from \(47.680\) to \(62.124\) seconds. Agreement on these inputs alone could not have ruled out either race.

For the last two rows we revised the sample selection (\hyperref[tilesec:C.4]{§C.4}) and corrected two diagnostics. We compiled for each GPU and used the same annuli, seeds, batch limit and stopping rule on both. The three pairs of sample files and the two paths again agreed byte for byte.

Rows one and two used revisions \mbox{\texttt{f961b9cd}} and \mbox{\texttt{3d9342a1}}. The last two used \mbox{\texttt{9380e08b}}, as did the \(K=40\) scan of \hyperref[tiletab:6.2]{Table~6.2}. See \mbox{\texttt{paper/evidence/release/measurements}} for the revisions and executable digests.

All eight selected profiles for the calibration crossing, four December and four legacy, refer to the same \(10\,332\) coordinates. A file digest links each profile to the path. The path itself contains no run identifier.

\textbf{Coverage of the checks.} Combining the legacy sample with the two December selection rules gives \(1\,159\), \(1\,158\) and \(1\,089\) distinct addresses in the three annuli. Changing the machine alone added none. At \(K=40\) the May sample and the sample from the December run in \hyperref[tiletab:6.2]{Table~6.2} together cover 939 addresses (\hyperref[tilesec:C.4]{§C.4}).

The encoding experiment of \hyperref[tilesec:E.5]{§E.5} counts reports with repetitions. The twelve scans in \hyperref[tiletab:D.3]{Table~D.3}, four ordinary crossing tests at \(K=32\) and the December scan at \(K=40\) supply \(17\times512=8\,704\) entries. The files contain the defined fields. We supply zeros for the 27 reserved bytes.

\textbf{The two diagnostics.} On the first tile at inner radius \(80\,000\,000\) the CPU gave parent 0 for the prime at index 1 and the GPU gave parent 1. The two programs had assigned index 1 to different primes.

The CPU was counting by columns. Its second prime was \((5,80\,000\,004)\), one jump from the first, \((4,80\,000\,001)\). The GPU was counting by rows. Its first two primes, \((19,80\,000\,000)\) and \((59,80\,000\,000)\), belong to different components in this halo. Both answers were correct. We now put the CPU list in bitmap order and check the coordinates at every index before comparing parents.

The other diagnostic copied whole arrays after writing only the occupied entries. The initialisation check on the seven tiles of \hyperref[tilesec:A.5]{§A.5} reported \(8\,055\) errors. After we filled unused entries with values outside the index range it reported none. This check concerns the diagnostic copies. The separate test for races in shared memory cannot exclude one in the global parent array. See \mbox{\texttt{paper/evidence/release/HARDWARE.md}}.

\textbf{Allowances for ports.} For the capacity test in \hyperref[tilesec:6.4.1]{§6.4.1} we need the largest sum of the four lengths in any one report. The maximum length of an individual face list would answer a different question.

\noindent\begin{minipage}{\linewidth}
\phantomsection\label{tiletab:D.4}
\begin{center}
\small
\setlength{\tabcolsep}{6pt}
\renewcommand{\arraystretch}{1.16}
\begin{tabular}{@{}r r r r r r@{}}
\hline
$K$ & $R_{\mathrm{in}}$ & Width & Mean entries & Maximum & Above 112\\
\hline
36 & $80\,000\,000$ & $15\,782$ & 73.617 & 118 & 8\\
36 & $80\,000\,000$ & $15\,790$ & 73.617 & 118 & 8\\
36 & $72\,739\,560$ & $32\,768$ & 73.891 & 116 & 17\\
40 & $855\,000\,001$ & $262\,144$ & 68.384 & 113 & 1\\
32 & $101$ & $2\,822\,960$ & 78.074 & 128 & 466\\
\hline
\end{tabular}
\end{center}

\vspace{-5pt}{\small\textcolor{sea}{\textbf{Table D.4.}} Entries in the four port lists together. The last column counts reports. We use statistics from the full histograms from the four scans in \hyperref[tiletab:6.2]{Table~6.2} and a fifth complete crossing test at \(K=32\) on the same type of GPU.\par}\vspace{5pt}
\end{minipage}\par

The scan with the most tiles had the smallest maximum. At \(K=32\) an allowance of 112 would have been insufficient for 466 reports. A single uncorrected overflow would invalidate a negative result.

The two December scans at \(K=40\) agree in the full histograms of the number of groups, the largest count on a face and the total number of ports. In the two samples of 512 reports, 84 positions occur in both. All 229 defined bytes agree for every one of the 84. The union of these two samples and the sample of 16 May contains \(1\,342\) distinct tiles.

\par\nobreak{\footnotesize\itshape\noindent\phantomsection\label{tileend:D.3}\hyperref[tilecall:D.3]{Back to \S6.4.1, p.~\pageref*{tilecall:D.3}}\par}

\Needspace{7\baselineskip}
\par\addvspace{9pt}\phantomsection\label{tilesec:D.4}\nobreak
\addcontentsline{toc}{subsection}{D.4. Independent CPU searches and matching bounds}\nobreak
\hrule height .4pt\nobreak\vspace{3pt}\nobreak
{\noindent\small\textsc{Measurements}\hfill\emph{\hyperref[tilecall:D.4]{Back to \S6.2.2, p.~\pageref*{tilecall:D.4}}}\par}\nobreak\vspace{-7pt}\nobreak
\subsection*{D.4. Independent CPU searches and matching bounds}

For each negative in \hyperref[tiletab:6.2]{Table~6.2} we measured how far a walk could get from the inner collar even with some extra landings allowed. The CPU calculation of \hyperref[tilesec:6.1.3]{§6.1.3} uses neither the tile grid nor the primality witness table.

On the axis we take ordinary primes congruent to 3 modulo 4, using trial division. Off the axis we keep odd norms, remove multiples of primes up to \(4\,096\) and retain the survivors \(n\) for which \[
 2^{n-1}\equiv1\pmod n.
\] In these three annuli every off-axis prime norm is odd and exceeds \(4\,096\). By Fermat's little theorem each survives. We allow every permitted jump between the retained sites and take every site of the inner collar as a possible start. Any crossing on primes would thus be present in the larger graph.

\textbf{Testing for a crossing.} In successive columns of lattice points a horizontal displacement of \(h\) permits a vertical displacement of at most \(\lfloor\sqrt{K-h^2}\rfloor\). For both jump limits we keep the current column and its six predecessors, preserving connections through earlier columns. Each component carries an inner mark and a farthest point. Even an unmarked component needs that point. A later join may make it reachable long after its column has gone.

Let \(M\) be the greatest norm reached from the inner collar in this graph. We update it at each marked singleton and after every join giving a marked component, retaining it even after the component retires. With no starts the program records \(M=0\) and no farthest point. For \(R=R_{\mathrm{out}}\) the first integer norm in the outer collar is \[
 L_O=\left\lceil(R-\sqrt K)^2\right\rceil
     =R^2+K-\left\lfloor\sqrt{4KR^2}\right\rfloor.
\] Thus a complete scan gives a negative precisely when \(M<L_O\). The last column below counts all retained sites, including any composites.

\begin{center}
\small
\setlength{\tabcolsep}{5pt}
\renewcommand{\arraystretch}{1.2}
\begin{tabular}{@{}r r r r r@{}}
\hline
$K$ & $R_{\mathrm{in}}$ & $W$ & Lattice points & Retained vertices\\
\hline
36 & $80\,000\,000$ & $15\,790$ & $992\,212\,885\,574$ & $34\,711\,155\,427$\\
36 & $72\,739\,560$ & $32\,768$ & $1\,872\,441\,692\,494$ & $65\,848\,680\,155$\\
40 & $855\,000\,001$ & $262\,144$ & $176\,060\,727\,311\,663$ & $5\,449\,751\,079\,571$\\
\hline
\end{tabular}
\end{center}

All three maxima fell short. In the order of the rows, the differences \(L_O-M\) in squared distance from zero were \(446\,443\,835\), \(2\,228\,224\,923\) and \(92\,590\,470\,080\,074\).

We can use the maximum to locate the change of answer between the two outer circles in \hyperref[tilesec:6.5.1]{§6.5.1}. For the first annulus the CPU reported \[
 (6\,707\,370,79\,734\,161),\qquad M=6\,402\,525\,242\,690\,821.
\] The last prime of the walk in \hyperref[tilesec:6.5.1]{§6.5.1} was \((6\,707\,371,79\,734\,156)\). Move one unit to the left and five up. The squared length of this jump is 26 and we arrive at the point above. A single additional primality certificate for \(M\) now lets us reach the reported maximum on primes alone.

\textbf{Two consecutive outer radii.} With the inner radius fixed at \(80\,000\,000\) we have \[
 80\,015\,781^2<M<80\,015\,782^2.
\] Put the outer circle at \(80\,015\,787\). Its collar begins at \(80\,015\,781\), so the extended walk crosses. Move the circle out by one. The collar now begins at \(80\,015\,782\). Any walk reaching it would also lie in the larger annulus scanned to \(80\,015\,790\), where the CPU found no arrival of so great a norm.

In \mbox{\texttt{formal/paths/Calibration.lean}} we check the additional prime, the extended walk and the crossing at \(80\,015\,787\). For the negative at \(80\,015\,788\) we prove the implication just used, taking the upper bound \(M\) from the scan. The two consecutive radii concern one fixed inner circle. The walk still begins more than eighty million units from zero.

\textbf{Reaching the other two maxima.} For the remaining annuli the reported farthest points themselves give us a place to start searching for a walk on primes.

In the order of the last two rows, the points were \[
 (2\,533\,144,72\,728\,205)\qquad\text{and}\qquad (98\,423\,873,849\,525\,442).
\] We searched backwards to the inner collar. We allowed only Gaussian primes in the annulus and never exceeded the starting norm \(M\). Of the primes awaiting examination we took the one nearest the origin first, keeping the others. A walk need not approach the origin at every step. Read the resulting walk at \(K=40\) outwards from the inner collar. Of its \(307\,611\) jumps, \(129\,317\) take us \emph{nearer} the origin.

Both searches reached the inner collar. Thus, subject to the three scans, the extra sites made no difference to the greatest norm reachable in any of the three annuli.

\textbf{The last outer circle we can reach.} For a fixed inner circle put \(T=\lfloor\sqrt M+\sqrt K\rfloor\). Every prime on the walk lies inside the circle of radius \(T\), the last one in its collar. Move that circle out by one and the collar begins at radius \(T+1-\sqrt K>\sqrt M\).

\begin{center}
\small
\setlength{\tabcolsep}{6pt}
\renewcommand{\arraystretch}{1.08}
\begin{tabular}{@{}r r r r r@{}}
\hline
$K$ & Inner radius & Jumps & Crossing at $T$ & No crossing at $T+1$\\
\hline
36 & $80\,000\,000$ & $10\,332$ & $80\,015\,787$ & $80\,015\,788$\\
36 & $72\,739\,560$ & $36\,305$ & $72\,772\,312$ & $72\,772\,313$\\
40 & $855\,000\,001$ & $307\,611$ & $855\,208\,013$ & $855\,208\,014$\\
\hline
\end{tabular}
\end{center}

The penultimate column can be checked from the coordinates. The last also requires the upper bound from the wider scan. A walk to the collar at \(T+1\) would occur in that scan and reach a norm greater than \(M\). Any walk crossing a still wider annulus would do the same. Stop it at the first landing of radius at least \(T+1-\sqrt K\). Its preceding point was below that radius, so this landing is inside the circle of radius \(T+1\).

Conversely, stop the walk to \(T\) on its first arrival in a nearer outer collar. We require a positive gap between the two closed radial intervals, \(W>2\sqrt K\). For both jump limits the smallest such integer width is 13. Thus for each fixed inner radius \(r\), subject to the corresponding scan and this width restriction, the integer outer radii for which we can cross are exactly \[
 r+13,\ r+14,\ \ldots,\ T.
\]

Why specify the intervals? At \(K=36\) and width 12 they touch at \(r+6\). In both \(K=36\) rows this is an even integer greater than two. No Gaussian prime has that radius. Off the axes its norm would be a square, and on an axis the coordinate would be composite. The two sets of collar primes are therefore already disjoint. We can cross in a single jump in each case, \[
\begin{aligned}
(46,80\,000\,001)&\longrightarrow(49,80\,000\,006),\\
(2,72\,739\,565)&\longrightarrow(3,72\,739\,570).
\end{aligned}
\] The squared lengths are 34 and 26. Both examples lie outside the range of widths just specified.

The same bound \(M\) applies to the norm of every prime reachable from zero. On entering the annulus from inside, a walk must land in the inner collar. Until it returns inside, its norm cannot exceed \(M\), which is too small for a jump past the outer circle of the wider scan. The argument applies afresh at each entry.

For each row \mbox{\texttt{formal/paths/link.py}} checks two results in Lean. The first establishes the crossing at \(T\) and arrival at norm \(M\) on primes. The second deduces the cutoff and the bound from zero given the CPU result that no greater norm is reachable from the inner collar even in the larger graph. See \mbox{\texttt{Thresholds.lean}} and \mbox{\texttt{Endpoints.lean}} in the same directory.

\textbf{Moving both circles.} The middle row of the table also settles the last 15 missing positions in \hyperref[tilefig:26]{Figure~31}. Write \([a,b]\) for the closed annulus of inner radius \(a\) and outer radius \(b\). On the left below we move both circles out by one unit. Notice the directions of the inclusions. \[
\begin{aligned}
{}[72\,739\,544,72\,772\,312] &\subset [72\,739\,432,72\,772\,312],\\
{}[72\,739\,545,72\,772\,313] &\supset [72\,739\,560,72\,772\,313].
\end{aligned}
\] The upper line gives a crossing. In December we found a walk of \(36\,954\) jumps across the wider annulus on the right. Counting the starting prime as the first, primes 42 and 43 have radii \(72\,739\,542.409\) and \(72\,739\,546.406\) to three decimal places. Start at the 43rd, now in the inner collar on the left. All \(36\,912\) remaining jumps stay in the narrower annulus.

The lower line gives an exclusion. A crossing on the left would give one on the right. Even allowing every start in the inner collar on the right, the greatest radius found by the CPU is \(72\,772\,306.690\ldots\). The outer collar begins at \(72\,772\,307\).

For inner radii \(72\,739\,432\) through \(72\,739\,544\) we can shorten the same walk at both ends. Stop on first reaching the required outer collar. Read backwards until the preceding point is inside the inner circle or we run out of points. Keep just this part of the walk. The jump limit puts the new endpoints in the two collars. From \(72\,739\,545\) through \(72\,739\,560\) every annulus contains the band excluded by the middle row.

The program \mbox{\texttt{formal/paths/may.py}} checks the walk and the deductions in Lean. The 113 crossings follow from the coordinates. The 16 exclusions use the CPU bound. Of the 63 positions missed in May, 48 belong to the first interval and 15 to the second.

\Needspace{10\baselineskip}
\textbf{Dividing the work.} The two \(K=36\) sweeps took \(342.692\) and \(683.525\) seconds on an AMD EPYC 9575F with 32 workers and slabs 256 columns wide. On an Apple M4 Pro we repeated both with three workers and slabs of 128 columns, then four workers and slabs of 64.

We also divided each annulus into 64 pieces, using six workers and slabs of 96 columns. We saved the two end strips of each piece and joined the pieces afterwards. All four methods gave the same two result files, byte for byte.

At \(K=40\) the elapsed times of 64 pieces sum to \(88\,302.598\) seconds across four hosts. Some pieces ran concurrently. The sum excludes the final joins and gives no single elapsed time for the calculation. At the cuts we examined \(3\,319\,251\) edges, of which \(797\,934\) joined groups that were still distinct.

Taking the greatest of the 64 separate maxima at \(K=40\) would have given \textbf{exactly the same result}. To check the joins we therefore need to look at the groups which actually met across a cut.

\textbf{Checking the joins.} Every jump across a cut has both ends within six columns of it. Each piece supplies two end strips of that width. We name each group by its farthest point in the piece, settling ties by the least first coordinate and then the least second coordinate.

In the saved lists no group name occurs on both end strips of the same piece. To cross two successive cuts a walk would have to get from one strip to the other within the intervening piece. We can therefore treat the cuts separately, allowing any number of crossings of the same cut.

Among the groups meeting a cut, compare the greatest norm reachable from the inner collar before and after restoring all jumps across it. At \(K=40\) this maximum increased at 26 of the 63 cuts. Yet after the joins it still fell short of the maximum already reached in \emph{each} of the two whole pieces at every cut.

In the two \(K=36\) repetitions the corresponding maximum increased at 28 and 26 cuts respectively. In all three cases we can repeat every join from the saved strips in \mbox{\texttt{verification/direct-annulus}}. This checks the assembly of the pieces given the connections found inside them.

\Needspace{7\baselineskip}
\subsubsection{D.4.1. A path requiring seven crossings of one cut}\label{tilesec:D.4.1}

One of the 28 increases in the first \(K=36\) calculation illustrates why a walk may need to return many times across a cut. Take the annulus from \(80\,000\,000\) to \(80\,015\,790\). Number the pieces from zero. Piece 60 ends at column \(53\,927\,533\) and piece 61 begins at \(53\,927\,534\). We count a change of side whenever the truth value of \(a<53\,927\,534\) changes.

Among the groups meeting the two six-column strips, the most distant point reported reachable from the inner collar after joining was \[
 Q=(53\,927\,703,\ 59\,097\,070).
\] The calculation which suggested \(Q\) allowed some composites. On Gaussian primes alone we can give an exact answer. \textbf{Seven changes of side are necessary and sufficient} to reach \(Q\) from the inner collar in this octant annulus. We may choose any starting prime in the collar and make as many jumps of length at most six as we please.

\begin{figure}
\centering
\includegraphics[width=1\linewidth,height=\textheight,keepaspectratio]{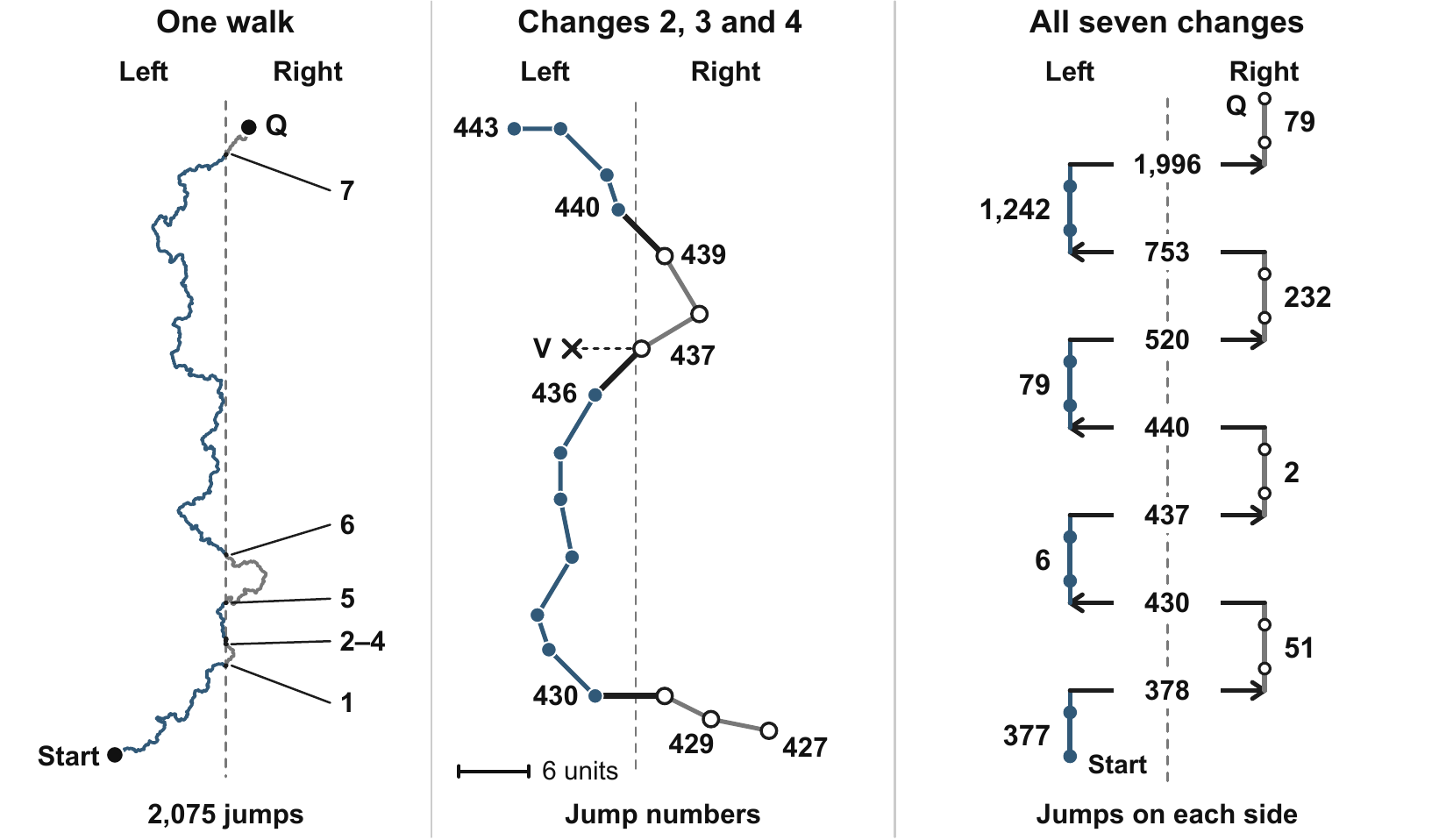}
\caption{A walk on Gaussian primes to \(Q\). Read upwards. The middle drawing enlarges a short stretch of the walk. After jump 437 we make two jumps on the right before returning to the left. The norm of \(V\) ends in 5, so we cannot land there. At right the numbers between the arrow shafts identify the jumps across the cut. The other numbers count jumps wholly on one side.}
\label{tilefig:66}
\end{figure}

\textbf{Sufficiency.} The walk in \hyperref[tilefig:66]{Figure~50} starts at \((53\,926\,705,59\,092\,396)\). Its \(2\,075\) jumps change sides at jumps 378, 430, 437, 440, 520, 753 and \(1\,996\). At jump 430 we arrive on the left. Six jumps on that side, and jump 437 takes us back to the right. On our next two visits to the left we make 79 and \(1\,242\) jumps respectively. We can compute all the connections on the left without knowing in which order we shall use them.

The file of \(2\,076\) coordinates uses outer radius \(80\,004\,131\), the least integer radius enclosing \(Q\). This lets us use the path checker of \hyperref[tilesec:C.3]{§C.3}. Every point still lies in the annulus when we restore the original outer radius. We have reached \(Q\), well short of the original outer collar.

\textbf{Necessity.} Work backwards from \(Q\). Jumps on the right cost us no change of side. The first jump to the left costs one. We shall account for every landing possible with at most six changes.

For this purpose we give seven sets \(A_0,\ldots,A_6\) of lattice sites, allowing composites. The sets with even indices are on the right and those with odd indices on the left. We check the following conditions.

\begin{enumerate}
\def\labelenumi{\arabic{enumi}.}
\tightlist
\item
  \(Q\in A_0\). Every set lies strictly beyond radius \(80\,000\,006\).
\item
  From a site in \(A_j\) every permitted prime landing on the same side belongs to \(A_j\).
\item
  From \(A_j\) with \(j<6\) every permitted prime landing across the cut belongs to \(A_{j+1}\) or, when \(j>0\), to \(A_{j-1}\).
\end{enumerate}

By induction, after at most six changes we are in some \(A_j\) with \(j\) at most the number of changes so far. We cannot have reached the inner collar. A jump from \(A_6\) to the opposite side would already cost the seventh change.

We need to exclude a potential landing only if it lies outside the sets allowed by these rules. The checked rectangle lies entirely off the axes. A proper divisor of the norm greater than one therefore suffices for each exclusion.

For instance, at the end of jump 437 we are at \((53\,927\,534,59\,093\,251)\) in \(A_4\). Try jumping six units to the left, to \(V\) in \hyperref[tilefig:66]{Figure~50}. We should have to find it in \(A_3\) or \(A_5\). It is in neither. The last digits of its coordinates are 8 and 1. Its norm ends in 5. We can strike out this jump.

The certificate supplies \(426\,644\) such divisors. Its 180 separate checks each cover 30 rows of possible destinations. Only sites at most six rows above and below can contribute, and the rectangle leaves room at the edges for every possible jump. In \mbox{\texttt{formal/seven}} the Lean theorem \mbox{\texttt{seven}} combines the checked walk with the lower bound. The large CPU calculation suggested the point and the cut. The theorem requires no assumption about that calculation.

\Needspace{7\baselineskip}
\subsubsection{D.4.2. Upper bounds that meet the walks}\label{tilesec:D.4.2}

Now put the outer circle just beyond the destination of a walk from \(1+i\) (\hyperref[tilesec:6.2.2]{§6.2.2}). The same enlarged graph may give us an exact upper bound. The outer mark begins at integer norm \[
H=R_{\mathrm{out}}^2+K-\lfloor 2R_{\mathrm{out}}\sqrt K\rfloor .
\] We need both \(M<H\) and a walk on primes from \(1+i\) to norm \(M\). The first inequality keeps the origin component inside the outer circle. The last-entry argument above bounds its norm by \(M\). The walk then attains the bound. Here are the two successful comparisons. \[
\begin{array}{rrrrr}
K &R_{\mathrm{in}}&R_{\mathrm{out}}&M&H-M\\
34 &24\,027\,314&24\,289\,458&589\,977\,476\,476\,321&10\,196\,155\\
36 &66\,269\,534&66\,869\,534&4\,471\,533\,702\,369\,421&72\,573\,363
\end{array}
\] For \(K=36\) the earlier choice \(R_{\mathrm{in}}=66\,607\,390\) admits a crossing from \((12\,421\,548,65\,438\,905)\) to \((12\,460\,245,65\,698\,378)\) at the same outer radius. The final two primes of this walk both lie farther from zero than the proposed destination. The 24 pieces of the wider CPU search give the second row above on joining their stored boundary data. Repeating the join still relies on each piece having been computed correctly.

\textbf{Recovering the two walks.} We began with the destinations at \(K=34\) and \(36\) in \hyperref[tiletab:6.4]{Table~6.4} and worked towards \(1+i\), preferring smaller norms among pending primes. We could save a stretch of the walk and start afresh. From the walk thus obtained we kept the squares of side 128 visited and their immediate neighbours. A new search in this region in order of number of jumps could shorten the walk. Restricting the search can hide a shorter route.

Read either resulting file from \(1+i\). For each byte divide by \(2C+1\), where \(C=\lfloor\sqrt K\rfloor\). Subtract \(C\) from both quotient and remainder to get the two displacements. Check the new point, both displacement bounds and the exact squared jump limit. Check every norm for primality with the independent twelve-base test, using the axis rule where appropriate. Require the last byte to land us at the proposed destination. The tests in \mbox{\texttt{verification/origin-walk}} and the maxima in \mbox{\texttt{verification/direct-annulus}} are separate from the two checkers of Tinsman's supplied certificates.

\par\nobreak{\footnotesize\itshape\noindent\phantomsection\label{tileend:D.4}\hyperref[tilecall:D.4]{Back to \S6.2.2, p.~\pageref*{tilecall:D.4}}\par}

\Needspace{7\baselineskip}
\par\addvspace{9pt}\phantomsection\label{tilesec:D.5}\nobreak
\addcontentsline{toc}{subsection}{D.5. The annular tests and the two censuses}\nobreak
\hrule height .4pt\nobreak\vspace{3pt}\nobreak
{\noindent\small\textsc{Measurements}\hfill\emph{\hyperref[tilecall:D.5]{Back to \S6.2.1, p.~\pageref*{tilecall:D.5}}}\par}\nobreak\vspace{-7pt}\nobreak
\subsection*{D.5. The annular tests and the two censuses}

At \(K=32\) on 7 May we tested three widths with the outer circle at the first integer radius beyond Tsuchimura's farthest prime. The detector reported three crossings. With both circles sixteen units farther out it reported none (\hyperref[tiletab:D.5]{Table~D.5}). Each run used a separate boundary check and a 512-tile audit. These runs predate the repairs of \hyperref[tilesec:D.3]{§D.3}. We have no coordinate walks for these positives.

\noindent\begin{minipage}{\linewidth}
\phantomsection\label{tiletab:D.5}
\begin{center}
\small
\setlength{\tabcolsep}{6pt}
\renewcommand{\arraystretch}{1.16}
\begin{tabular}{@{}r r r r r@{}}
\hline
 & \multicolumn{2}{c}{$R_{\mathrm{out}}=2\,823\,055$} & \multicolumn{2}{c}{$R_{\mathrm{out}}=2\,823\,071$}\\
Width & Primes & Seconds & Primes & Seconds\\
\hline
$150\,000$ & $13\,901\,069\,162$ & $59.342$ & $13\,901\,145\,101$ & $59.081$\\
$200\,000$ & $18\,377\,348\,769$ & $78.447$ & $18\,377\,449\,612$ & $78.484$\\
$250\,000$ & $22\,774\,773\,820$ & $98.266$ & $22\,774\,900\,233$ & $97.839$\\
\hline
\end{tabular}
\end{center}

\vspace{-5pt}{\small\textcolor{sea}{\textbf{Table D.5.}} Six complete annular tests with sampling on an RTX 4090 on 7 May. The times are engine seconds. We counted the distinct Gaussian primes in each annular octant separately.\par}\vspace{5pt}
\end{minipage}\par

The widest annulus on the left contains nearly 23 billion primes. The ordinary reports let us test for a crossing. They give no count of the primes reachable from zero. For that we used a separate annulus together with the small disk of \hyperref[tilesec:6.2.1]{§6.2.1}.

\textbf{The starting primes at \(K=32\).} Our sieve requires an inner radius of at least 100. We chose 101. The octant contains 634 primes strictly inside this circle and 59 in its inner collar. By direct search from zero we can reach all 693 without going beyond the collar. In fact we can visit the 59 in order of increasing \(a/b\), from \(103i\) to \(72+73i\). All 58 jumps fit. For this particular collar we have earned the right to start at any of its primes.

\textbf{Counting the population independently.} We can count the primes in the annular octant without finding their coordinates. Let \(\pi_j(x)\) count ordinary primes up to \(x\) congruent to \(j\) modulo 4. In one closed octant we have \(1+i\) for \(x\ge2\), one off-axis point for each ordinary prime \(1\bmod4\) through \(x\), and one axis prime for each ordinary prime \(3\bmod4\) through \(\lfloor\sqrt{x}\rfloor\). By uniqueness up to symmetry in the sum of two squares, the number through squared radius \(x\) is \[
 G(x)={\bf 1}_{x\ge2}+\pi_1(x)+\pi_3(\lfloor\sqrt{x}\rfloor).
\] Each annular count in \hyperref[tiletab:D.5]{Table~D.5} is \(G(R_{\mathrm{out}}^2)-G(R_{\mathrm{in}}^2-1)\). The subtraction includes primes on the inner circle.

\textbf{The extra \(76\,390\) primes.} Our count of reachable primes agrees with Tsuchimura's, yet we examined more primes. The farthest reachable prime in \hyperref[tilesec:6.2.1]{§6.2.1} has squared radius \(N=7\,969\,636\,944\,389\). The last integer norm within one jump in radial distance is \[
 L=\left\lfloor(\sqrt N+\sqrt{32})^2\right\rfloor
   =N+32+\lfloor\sqrt{128N}\rfloor
   =7\,969\,668\,883\,637.
\] The two ordinary prime counts give \(G(L)=138\,994\,584\,349\). This is \textbf{one short} of the number Tsuchimura reports generating.

A sweep in order of increasing radius can detect that the next prime lies too far away by reading it. The first such prime here is \[
 (966\,419,2\,652\,490),\qquad
 966\,419^2+2\,652\,490^2=L+24.
\] Including this prime gives exactly the published \(138\,994\,584\,350\). Thus the totals agree with a sweep stopping at that first prime. This is a reconstruction from the counts.

In our calculation the outer radius was fixed in advance at the first integer more than one jump beyond the endpoint. Counting through the whole disk gives \[
\begin{aligned}
 G(2\,823\,061^2)&=1+138\,994\,558\,173+102\,566\\
                 &=138\,994\,660\,740.
\end{aligned}
\] This accounts for the difference of \(76\,390\). Subtracting the 634 primes strictly inside the inner circle gives the \(138\,994\,660\,106\) primes in the GPU scan.

\textbf{Checking the count on small disks.} At outer radii 478, 768, \(2\,048\) and \(8\,192\) we compared the census with a direct search in the truncated disk, covering 501 tiles in all. In the annulus from 101 to 768 we reached \(23\,585\) of \(23\,586\) primes. Including the small disk gives \(24\,219\) of \(24\,220\). A difference of one lets us identify the missing prime.

The CPU search keeps the sum of the norms in each component as well as its population. In this disk the sums over all primes and over reachable primes are \(6\,825\,391\,969\) and \(6\,825\,075\,000\). Their difference gives the missing norm, \(316\,969=563^2\). The missing prime is \((0,563)\). Its nearest prime neighbour in the octant is \((3,568)\), at squared distance 34. We can reach every one of the 59 primes in the inner collar and still miss a prime on the axis.

\textbf{The extra table.} To send the count and farthest point we allow a 32-bit count and a 64-bit maximum for each of 128 labels. For a prime of norm \(n\) and coordinates \((x,y)\) relative to its owner's square, we compare the integers \[
                2^{16}n+256x+y.
\] The ownership convention makes 255 the largest possible relative coordinate. An increase of one in the norm therefore outweighs any change in the coordinates. The norm fits in the upper 48 bits, since \(n\le 2\,823\,061^2<2^{43}\). The two low bytes recover the position. Zero means that the group owns no prime. Four further 32-bit fields bring the size to \(1\,552\) bytes per tile, in addition to the usual 256. They give the total number of owned primes, the number of these in the inner collar, an error flag and a reserved zero.

A prime can belong to a group with no label. Thus the total number of primes owned by a tile can exceed the sum of the 128 counts.

Take tile \((0,6)\). There are two labels. The first group has four members, all below the bottom edge of the tile proper. It owns none of them. The second group owns \(5\,643\) primes. The tile owns~\(5\,644\).

The remaining prime is \((242,1655)\). Its nearest neighbour is at squared distance 34. It cannot reach a strip and has no collar mark. It counts towards the population of the annulus all the same.

The last two bytes of the maximum for the second label are 254 and 255. Add these to the lower left corner \((0,1536)\) to get \((254,1791)\). Its norm is \(3\,272\,197\). The entire table can be checked in \mbox{\texttt{paper/evidence/source32}}.

While the host still has the address of the tile, it restores absolute coordinates from the two offsets and checks the norm. It widens the counts to 64 bits before adding them. The table is temporary. Counts and maxima survive with the frontier groups (\hyperref[tilesec:4.6]{§4.6}). When a group retires, we add its count to the reachable total if it has an inner mark. We update the farthest point at the same time.

\textbf{Timing the census.} In the first timed pair the census added more than fifty seconds. Only \(1.648\) seconds went on the extra device pass. Most of the additional time went on combining the counts on the host.

\noindent\begin{minipage}{\linewidth}
\phantomsection\label{tiletab:D.6}
\begin{center}
\small
\setlength{\tabcolsep}{4pt}
\renewcommand{\arraystretch}{1.2}
\begin{tabular}{@{}l r r r r@{}}
\hline
Seconds & Warm-up & Run 1 & Run 2 & Run 3\\
\hline
Crossing only & $510.371$ & $509.587$ & $510.584$ & $510.692$\\
Crossing and census & $563.791$ & $563.102$ & $563.064$ & $563.287$\\
\quad Extra device pass & $1.648$ & $1.648$ & $1.648$ & $1.647$\\
\quad Extra host reduction & $45.543$ & $45.397$ & $45.481$ & $45.412$\\
\hline
\end{tabular}
\end{center}

\vspace{-5pt}{\small\textcolor{sea}{\textbf{Table D.6.}} Engine seconds on the same RTX 4090 and Intel Core i9-13900KF. The indented timers are inside the second row. Both builds collected samples with the same seed in each column. The entire first sequence preceded the second.\par}\vspace{5pt}
\end{minipage}\par

The crossing test used revision \mbox{\texttt{32a1c4f9}}, with the same program sources as \mbox{\texttt{9380e08b}} compiled for \(K=32\). Revision \mbox{\texttt{b44a7898}} added the census. The engine times include writing the requested samples and census output. They exclude the final profile, compilation and independent verification.

For the historical comparison we timed the census program from outside (\hyperref[tilesec:C.5]{§C.5}). The three times were \(563.186\), \(563.153\) and \(563.366\) seconds. The median of \(563.186\) seconds and the engine median of \(563.102\) seconds both round to 9.4 minutes. The separate calculation establishing access to the inner collar is outside both intervals.

Both builds made 244 batches. The extra table reduced the number of tiles that would fit in a device slab from \(16\,785\) to \(16\,642\) and increased the number of slabs from \(2\,923\) to \(2\,936\). The \(10.3\%\) increase in median engine time includes these changes, extra transfers and both indented operations.

In the \(510.584\)-second run the GPU spent \(221.114\) seconds sieving and testing the survivors (\(43.31\%\) of engine time), \(118.641\) joining primes within tiles and \(66.332\) encoding and packing reports. The host spent \(71.191\) seconds combining them. These timings use different clocks and can~\mbox{overlap}~(\hyperref[tilesec:C.5]{§C.5}).

With the census, sieving and primality testing took almost exactly as long, \(220.999\) seconds in the \(563.102\)-second run. Their share of the longer run fell to \(39.25\%\).

For \(47\,772\,405\) ordinary reports we transferred \(12\,229\,735\,680\) bytes. Adding \(1\,552\) bytes per tile gives \(86\,372\,508\,240\) bytes. \hyperref[tilesec:6.4.1]{Section~6.4.1} divides the size in bits of these arrays alone by the number of distinct annular primes, excluding job descriptions, samples, other transfers and temporary storage.

In a sparser region the same report can cost more than a bit per prime. At \(K=40\), even if every site retained in \hyperref[tilesec:D.4]{§D.4} were prime, the ordinary reports alone would require \[
 \frac{2\,689\,814\,835\times256\times8}{5\,449\,751\,079\,571}
 =1.0108\ldots\quad\text{bits per prime}.
\]

\textbf{Checking the weights.} All eight scans in \hyperref[tiletab:D.6]{Table~D.6} finished without reported overflow or a crossing. In each column the two ordinary sample files, each with 512 entries, agreed byte for byte. A separate check of counts and maxima covered \(1\,797\) distinct tiles across four seeds. All four censuses gave the same answers.

An ordinary comparison permits a consistent renaming of the groups. In the census the count and maximum must follow the new name. The checker reconstructs the labels in row order and compares all 128 counts and maxima on the sampled tiles, including the zeros. The extra record and the separate CPU disk summary both carry the status \mbox{\texttt{DIAGNOSTIC\_NON\_CLAIM}}. The ordinary audit grades the crossing verdict. Its acceptance gives no guarantee for an unsampled weight. \textbf{Checking the whole disk.} To check the totals we followed the primes directly in a separate computation on the CPU. The six possible first landings in the octant are \[
 (1,1),\ (0,3),\ (1,2),\ (2,3),\ (1,4),\ (2,5).
\] All five alternatives are within one jump of \((1,1)\). We can follow just that component and check that it contains all six.

Every composite off-axis norm in the disk has a prime divisor at most \(2\,823\,061\). We sieve with all these primes, taking care to keep primes divisible by themselves. On the axis we use the ordinary primes congruent to \(3\bmod4\). This calculation uses no witness table.

Divide the octant into 64 disjoint vertical strips. In one column consecutive primes with a gap of at most five belong to the same group. A jump over intervening primes in the column can be replaced by successive shorter jumps. For displacements of one to five columns the vertical allowances are respectively five, five, four, four and two units. Six columns is already too far. Keep five columns behind the current one, preserving connections through earlier columns. Use the same jump table at cuts between strips.

The scan visited \(3\,129\,685\,838\,517\) lattice points and counted \(283\,113\,108\,247\) undirected edges between distinct primes, even between primes already known to be connected. We used unsigned 128-bit integers for the sums of norms. At radius \(2\,823\,061\) we obtained the following totals.

\begin{center}
\small
\setlength{\tabcolsep}{6pt}
\begin{tabular}{@{}lrr@{}}
\hline
& Primes & Sum of norms \\
\hline
Whole octant disk & $138\,994\,660\,740$ & $543\,839\,847\,249\,081\,686\,374\,413$\\
Reachable from zero & $103\,711\,268\,594$ & $351\,029\,319\,499\,945\,502\,681\,863$\\
\hline
\end{tabular}
\end{center}

We can check the first sum without generating a single Gaussian prime. Write \(r\) for the disk radius. Using the same correspondence as for \(G\), we obtain \[
 2+\sum_{\substack{p\le r\\p\equiv3\bmod4}}p^2+
   \sum_{\substack{p\le r^2\\p\equiv1\bmod4}}p ,
\] where \(p\) runs over ordinary primes. The three summands are \(2\), \(258\,648\,791\,262\,404\,182\) and \(543\,839\,588\,600\,290\,423\,970\,229\). Their sum checks the total for the disk. It leaves open which primes belong to the component of \(1+i\).

All six first landings belonged to that component. Its farthest prime agreed with \hyperref[tilesec:6.2.1]{§6.2.1}. Its largest norm, \(7\,969\,636\,944\,389\), falls short of the first integer norm in the outer collar, \(7\,969\,641\,470\,464\). A walk leaving the disk would first have to reach that collar.

The scan and first merge took \(7\,720.54\) seconds with four workers on an Apple M4 Pro shared with other computations. Joining the saved cuts a second time took \(12.35\) seconds and gave a byte-for-byte identical result.

We also read all the saved cuts into memory together. The separate reader finds \(27\,782\,059\) jumps joining \(5\,781\,567\) pairs of labels. Breadth-first search from the label of \(1+i\) visits \(4\,101\,836\) of \(7\,827\,962\) labels. Their weights recover the second row and the same farthest prime. Both ways of joining the cuts use the calculations inside the strips.

\textbf{Changing the inner radius.} At \(K=26\) we tried the same inner radius of 101. The boundary check found \((21,104)\) of norm \(11\,257\). We moved the inner circle out by one. We then had 644 primes strictly inside it and 52 starts. The direct calculation in the whole disk of radius \(1\,015\,645\) examined \(405\,083\,621\,946\) lattice points, finding \(19\,374\,286\,259\) primes. The component reached from \(1+i\) contained every first landing from zero. Joining the eight stored strips gave the same \(14\,542\,615\,005\) reachable primes as the GPU census. The greatest norm was \(1\,031\,522\,101\,121\), below the first outer mark at \(1\,031\,524\,408\,464\).

On 22 December the two complete T4 censuses at \(K=26\) and \(K=32\) took \(465.54\) and \(3\,508.47\) engine seconds. The ordinary scan at \(K=32\) took \(3\,148.93\) seconds. The \(K=26\) build adapted the jump and geometry constants. The \(K=32\) measurements in \hyperref[tiletab:6.6]{Table~6.6} use a further four scans with one executable. For the population rates in the text we use the medians on the RTX 4090 in \hyperref[tiletab:D.6]{Table~D.6}.

\par\nobreak{\footnotesize\itshape\noindent\phantomsection\label{tileend:D.5}\hyperref[tilecall:D.5]{Back to \S6.2.1, p.~\pageref*{tilecall:D.5}}\par}

\Needspace{7\baselineskip}
\par\addvspace{9pt}\phantomsection\label{tilesec:D.6}\nobreak
\addcontentsline{toc}{subsection}{D.6. What changes between two timed runs?}\nobreak
\hrule height .4pt\nobreak\vspace{3pt}\nobreak
{\noindent\small\textsc{Measurements}\hfill\emph{\hyperref[tilecall:D.6]{Back to \S6.4.2, p.~\pageref*{tilecall:D.6}}}\par}\nobreak\vspace{-7pt}\nobreak
\subsection*{D.6. What changes between two timed runs?}

\textbf{The cost of keeping only the frontier.} We saved the reports on three smaller grids and gave the same sequence to two CPU programs, one keeping the full graph of groups and the other keeping the frontier. We made them read to the end even if they already knew the answer.

\noindent\begin{minipage}{\linewidth}
\phantomsection\label{tiletab:D.7}
\begin{center}
\small
\setlength{\tabcolsep}{9pt}
\renewcommand{\arraystretch}{1.16}
\begin{tabular}{@{}rrrrr@{}}
\hline
Reports & All, ms & Frontier, ms & All, MiB & Frontier, MiB\\
\hline
$1\,899$ & 0.551 & 0.855 & 11.53 & 10.03\\
$27\,216$ & 8.750 & 13.848 & 33.23 & 10.11\\
$107\,490$ & 67.160 & 129.111 & 102.24 & 12.14\\
\hline
\end{tabular}
\end{center}

\vspace{-5pt}{\small\textcolor{sea}{\textbf{Table D.7.}} Reading and joining saved reports at \(K=36\). Each entry is a median of eight single-threaded trials after warm-up on a shared Apple M4 Pro. ``All'' retains the full calculation. ``Frontier'' compacts after each column. Memory is peak process resident size.\par}\vspace{5pt}
\end{minipage}\par

The answers and the columns at which the first crossing was detected agreed. On the largest grid the full calculation used 8.42 times as much peak memory. The streaming one took 1.92 times as long. Rebuilding the frontier costs time.

\textbf{Number of CPU workers.} In the first experiment of \hyperref[tiletab:D.7]{Table~D.7} we also timed generation of the \(1\,899\) reports. At \(K=36\) and radii \(65\,536\) and \(67\,584\), median times with one, two and four workers were \(30.627\), \(14.496\) and \(9.169\) seconds. We warmed up each configuration once and rotated the order for three rounds. Two further four-worker trials assigned the jobs in reverse and in shuffled order. Both gave the same bytes in grid order. The clock covers the parallel loop, including thread startup. The separate composition trials of \hyperref[tiletab:D.7]{Table~D.7} include initialisation, reading the saved bytes and joining the reports, with a fresh process each time.

\textbf{Changing systems.} For the two annuli of \hyperref[tiletab:6.2]{Table~6.2} at eighty million we held the grid, revision, audit seed, target batch size of \(4\,096\) and stopping rule fixed and ran each once on each of two systems. Colab supplied a T4, RunPod an RTX 4090. Both 512-tile samples and the walk agreed byte for byte between systems.

\noindent\begin{minipage}{\linewidth}
\phantomsection\label{tiletab:D.8}
\begin{center}
\small
\setlength{\tabcolsep}{5pt}
\renewcommand{\arraystretch}{1.16}
\begin{tabular}{@{}rrlrrrr@{}}
\hline
Width & Tiles & Answer & T4 & 4090 & T4 join & 4090 join\\
\hline
$15\,782$ & $15\,444\,897$ & Yes & $1\,048.95$ & $349.86$ & $90.51$ & $62.21$\\
$15\,790$ & $15\,452\,696$ & No & $987.54$ & $300.42$ & $51.20$ & $29.34$\\
\hline
\end{tabular}
\end{center}

\vspace{-5pt}{\small\textcolor{sea}{\textbf{Table D.8.}} Complete six-unit scans in seconds from inner radius \(80\,000\,000\). Columns four and five are engine times. The last two are included in them. The positive runs include a walk of \(10\,331\) jumps.\par}\vspace{5pt}
\end{minipage}\par

The ratios \(3.00\) and \(3.29\) compare these runs. Both the host and the GPU build changed. In particular they do not isolate the effect of a change of GPU. On 22 December the RTX 4090 scan at radius \(72\,739\,560\) took \(349.05\) seconds. The pair at widths \(15\,787\) and \(15\,788\) used a larger batch target of \(200\,000\) and took \(243.41\) and \(185.85\) seconds. Only the first of this pair includes path recovery.

\textbf{Changing the question.} For the four \(K=32\) trials of \hyperref[tiletab:6.6]{Table~6.6} we used a single T4, the same binary, the same \(4\,096\) target, and the order census, ordinary, ordinary, census. The increases over the ordinary time within pairs were \(9.41\%\) and \(9.38\%\). All four sample files matched. At \(K=36\) and width \(15\,787\) we held the hardware, build, samples and \(200\,000\) target fixed and varied the request for a walk. The four increases in engine time lay between \(25.4\%\) and \(28.2\%\). Median time in dispatch changed from \(149.25\) to \(149.24\) seconds. Median time joining reports changed from \(29.63\) to \(61.23\) seconds.

\textbf{Changing the search for a walk.} The auxiliary \(K=32\) search of \hyperref[tilesec:6.4.2]{§6.4.2} uses overlapping squares. Each spans five more lattice coordinates per side than the spacing of the grid lines. The search is single-threaded. \hyperref[tiletab:D.9]{Table~D.9} uses one Linux host, Clang 22.1.3, libc++ and the same destination throughout. CUDA squares remain of side 256 in all the GPU scans.

\noindent\begin{minipage}{\linewidth}
\phantomsection\label{tiletab:D.9}
\begin{center}
\small
\setlength{\tabcolsep}{9pt}
\renewcommand{\arraystretch}{1.16}
\begin{tabular}{@{}rrrrr@{}}
\hline
Spacing & Chain, s & Total, s & Peak MiB & Raw jumps\\
\hline
32 & 131.875 & 154.321 & 354 & $1\,915\,105$\\
64 & 118.120 & 147.240 & 180 & $1\,780\,119$\\
128 & 122.331 & 169.064 & 122 & $1\,709\,754$\\
256 & 162.218 & 250.780 & 103 & $1\,670\,620$\\
\hline
\end{tabular}
\end{center}

\vspace{-5pt}{\small\textcolor{sea}{\textbf{Table D.9.}} Working back from the \(K=32\) endpoint in a separate CPU search. Each numerical column gives its own median of three trials after a warm-up. Total time includes finding the chain and recovering a raw walk. It excludes shortening and verification.\par}\vspace{5pt}
\end{minipage}\par

In a control at spacing 32, changing just the standard library changed the raw walk. At the 68th removal from the queue the same prime occurred in two squares of equal priority. The two libraries selected different squares. Specifying the order of equal priorities restored equality of the two outputs. Both earlier walks already passed the independent coordinate check.

In the first single-process run on a Mac, finding the chain took \(62.292\) seconds and reconstruction brought the total to \(72.669\) seconds. Shortening took another \(0.89\) seconds and independent verification \(12.75\) seconds. The shortened walk has \(1\,745\,301\) jumps counting from zero. \hyperref[tiletab:6.4]{Table~6.4} omits the first jump to \(1+i\). These times are separate from the controlled comparison in \hyperref[tiletab:D.9]{Table~D.9}.

\par\nobreak{\footnotesize\itshape\noindent\phantomsection\label{tileend:D.6}\hyperref[tilecall:D.6]{Back to \S6.4.2, p.~\pageref*{tilecall:D.6}}\par}

\Needspace{7\baselineskip}
\par\addvspace{9pt}\phantomsection\label{tilesec:D.7}\nobreak
\addcontentsline{toc}{subsection}{D.7. A census on two machines}\nobreak
\hrule height .4pt\nobreak\vspace{3pt}\nobreak
{\noindent\small\textsc{Measurements}\hfill\emph{\hyperref[tilecall:D.7]{Back to \S6.3.3, p.~\pageref*{tilecall:D.7}}}\par}\nobreak\vspace{-7pt}\nobreak
\subsection*{D.7. A census on two machines}

\Needspace{7\baselineskip}
\subsubsection{D.7.1. Meeting at the cut}\label{tilesec:D.7.1}

Put \(S=256\), \(K=34\) and use radii 101 and \(24\,289\,458\). For column \(i\) we take rows \[
\max(0,i-1)\quad\text{through}\quad
\left\lfloor\frac{\sqrt{24\,289\,458^2-(256i)^2}}{256}\right\rfloor.
\] The lower limit takes account of the diagonal. The exclusion of the small disk does not remove any of these tiles. Columns 0 through \(21\,168\) give \(1\,767\,719\,271\) tiles. From \(67\,090\) down to \(21\,169\) we have \(1\,767\,641\,935\) more. The union is the full grid. One side retains right ports, the other left ports. A partial answer from either machine is insufficient.

\textbf{Where do we put the extra two bits?} The farthest prime has norm \(589\,977\,476\,476\,321\). This takes 50 bits. The record in \hyperref[tilesec:D.5]{§D.5} allows 48 for the norm and eight for each coordinate offset.

Every Gaussian prime in this annulus has odd norm. Off the axes one coordinate is even and the other odd. On an axis the norm is the square of an odd prime. Either way, the last two bits of the norm are always \(01\). The tile checks this for every prime it owns. It can therefore use \[
 q=\frac{n-1}{4},\qquad
 2^{16}q+256x+y
\] in place of the key in \hyperref[tilesec:D.5]{§D.5}. We have \(q<2^{48}\) even at the outer radius. The order is unchanged. For a nonzero key the host recovers \(4q+1\) and compares it with the norm calculated from the tile address and the two offsets. At the cut the files carry the full norm.

The two samples of 512 tiles gave \(22\,901\) nonzero keys. In \(15\,860\) cases the full norm would have exceeded 48 bits. Decoding all the keys in this way gave the squared distance calculated from the coordinates in every case.

\textbf{The two sweeps.} The left machine took \(18\,841.85\) engine seconds and the right \(18\,870.47\). Each overlapped part of the census reduction with GPU work. Of the \(8\,944\,826\,920\,097\) distinct primes between the circles the left owned the \(4\,532\,157\,378\,212\) with \(a<5\,419\,264\) and the right the remaining \(4\,412\,669\,541\,885\). The starting calculation in \hyperref[tilesec:6.3.1]{§6.3.1} gives access from zero to all 634 primes strictly inside radius 101 and all 60 in the inner collar.

\textbf{What the join reads.} Each file begins with a 120-byte header. A retired group can contribute to the answer only through the completed subtotal in this header. On both sides the subtotal of reachable primes was zero. The left retained \(654\,645\) groups touching the cut and the right \(668\,420\). Allow 28 bytes per group, eight each for the owned count and maximum norm, four each for the two coordinates and four for the two collar marks together. A group owning no prime has zero norm and coordinates. It still participates in the join.

Each of the \(71\,322\) common rows carries a four-byte port count followed by one four-byte group index per port, in order. The integers are little-endian. The \(1\,329\,392\) ports per side include repetitions of the same group. Thus the left file needs \[
120+28\cdot654\,645+4(71\,322+1\,329\,392)=23\,933\,036
\] bytes and the right \(24\,318\,736\). The join also reads \(1\,036\,011\) bytes of census data to check the headers. With the files already decompressed, five fresh processes after one warm-up gave join times from \(6.31\) to \(7.23\) seconds, median \(6.47\). The median including process startup and shutdown was \(6.69\) seconds and median peak resident memory \(102.43\) MiB.

We enumerated the common strip separately on the CPU before receiving these files. The port counts agreed in every row. Overlap also forced \(100\,813\) identifications between ports in successive rows. Both lists respected them. These tests leave some permutations undetected. Independent checks of counts and maxima covered \(1\,024\) tiles, 512 per machine.

\textbf{Three ways of joining.} Match ports by row and position, then take the transitive closure. There were \(1\,021\,810\) effective unions. Sum each local group's weight once in its resulting component. Only one group on the left carries the inner mark. Its component has weight \(6\,712\,781\,529\,806\) and misses the outer collar. Add 634 once, since the 60 starts are already counted.

A breadth-first search in the graph of \hyperref[tilesec:6.3.1]{§6.3.1} used the same binary reader. A third calculation read the files afresh and propagated the mark one contact per round. All three use the same two GPU summaries. For a check on the distances, every reached group except the first has a neighbour one step nearer. Every contact joins either two unreached ends or two ends whose distances differ by one. The first test gives a route of the stated length, the second excludes a shorter one.

\noindent\begin{minipage}{\linewidth}
\phantomsection\label{tiletab:D.10}
\begin{center}
\small
\setlength{\tabcolsep}{6pt}
\renewcommand{\arraystretch}{1.16}
\begin{tabular}{@{}rlrrr@{}}
\hline
Distance & Side & New groups & New primes & Reachable so far\\
\hline
$0$ & Left & 1 & $3\,638\,208\,922\,332$ & $3\,638\,208\,922\,966$\\
$1$ & Right & $212\,092$ & $3\,073\,904\,673\,804$ & $6\,712\,113\,596\,770$\\
$2$ & Left & $276\,719$ & $626\,828\,256$ & $6\,712\,740\,425\,026$\\
$3$ & Right & $91\,621$ & $32\,742\,987$ & $6\,712\,773\,168\,013$\\
$4$ & Left & $19\,967$ & $3\,376\,549$ & $6\,712\,776\,544\,562$\\
$5$ & Right & $5\,500$ & $2\,350\,798$ & $6\,712\,778\,895\,360$\\
$6$ & Left & $1\,508$ & $2\,228\,470$ & $6\,712\,781\,123\,830$\\
$7$ & Right & $597$ & $166\,240$ & $6\,712\,781\,290\,070$\\
$8$ & Left & $252$ & $107\,874$ & $6\,712\,781\,397\,944$\\
$9$ & Right & $158$ & $36\,784$ & $6\,712\,781\,434\,728$\\
$10$ & Left & $62$ & $12\,021$ & $6\,712\,781\,446\,749$\\
$11$ & Right & $33$ & $83\,383$ & $6\,712\,781\,530\,132$\\
$12$ & Left & $26$ & $234$ & $6\,712\,781\,530\,366$\\
$13$ & Right & $6$ & $67$ & $6\,712\,781\,530\,433$\\
$14$ & Left & $1$ & $7$ & $6\,712\,781\,530\,440$\\
\hline
\end{tabular}
\end{center}

\vspace{-5pt}{\small\textcolor{sea}{\textbf{Table D.10.}} The cut graph at \(K=34\). Distance counts matched ports. Travel within a group is free. The last column includes the 634 primes inside radius 101.\par}\vspace{5pt}
\end{minipage}\par

\textbf{Who owns the last seven?} The last three groups of one shortest chain meet the cut in row \(91\,303\). We recovered them by trial division, allowing the five-unit overlap on either side of the cut. Their sizes are 55, 72 and 8. They own 37, 65 and 7 primes respectively. Of the last eight, five also occur in the preceding group. A prime can be seen by both machines and still wait to be counted by the left one.

\Needspace{7\baselineskip}
\subsubsection{D.7.2. A twelve-jump proof}\label{tilesec:D.7.2}

Use the offsets in \hyperref[tilefig:78]{Figure~33}. Form the component of \(A\) after omitting one of \(U,V,G\). It suffices to find a connected set containing \(A\) and check every possible departure. The counts below allow all jumps of squared length at most 34 anywhere in the plane. \[
\begin{array}{lrrrr}
\text{Omit}&\text{Size}&\text{Attempts}&\text{Destinations}&\text{Composite norms}\\
U &7&756&298&290\\
V &8&864&341&332\\
G &57&6\,156&1\,899&1\,841
\end{array}
\] The check lists a proper factor for each composite. In every row the other destinations are the set itself and the omitted prime. The seven in the first row are precisely the seven primes owned by the final group. The second set adds \(U\). The third contains the second and \(V\). None contains \(B\). Thus the first visits to \(U,V,G\) are compulsory and occur in that order.

The squared distances \(AU^2\) and \(VG^2\) are both 170, greater than \(4\cdot34\). Each stretch costs at least three jumps. From \(U\) to \(V\) takes at least one. From \(G\) to \(B\) we must move 20 units left. To do this in four jumps each would have to take us five units to the left. Consider the first.

The new abscissa would be \(5\,419\,272\), even. The change in ordinate must be odd, of magnitude at most three. For changes \(-3,-1,1,3\) the candidate norms have divisors \(3,5,5,3\), respectively. Thus we cannot do it in four. Every walk from \(A\) to \(B\) takes at least \(3+1+3+5=12\) jumps. \hyperref[tilefig:78]{Figure~33} attains both the minimum length and the minimum excursion to the right.

\par\nobreak{\footnotesize\itshape\noindent\phantomsection\label{tileend:D.7}\hyperref[tilecall:D.7]{Back to \S6.3.3, p.~\pageref*{tilecall:D.7}}\par}

\Needspace{7\baselineskip}
\par\addvspace{9pt}\phantomsection\label{tilesec:D.8}\nobreak
\addcontentsline{toc}{subsection}{D.8. Counting crossings at every width}\nobreak
\hrule height .4pt\nobreak\vspace{3pt}\nobreak
{\noindent\small\textsc{Measurements}\hfill\emph{\hyperref[tilecall:D.8]{Back to \S6.5.2, p.~\pageref*{tilecall:D.8}}}\par}\nobreak\vspace{-7pt}\nobreak
\subsection*{D.8. Counting crossings at every width}

\textbf{The first and last widths.} Put \(r=80\,000\,000\) and write \(N=\|p\|^2\). A prime \(p\) is available from width \[
t(p)=\max(13,\lceil\sqrt N\rceil-r).
\] A jump \(pq\) is available from \(\max(t(p),t(q))\). Conversely, let \(M\) be the maximum squared radius of any prime in a given inner component at width \(15\,790\). Each of its starts succeeds exactly up to width \(\lfloor\sqrt M\rfloor-r+6\) within the study. Indeed, a path to the maximum can be stopped on first entering any nearer finishing collar (\hyperref[tilesec:6.5.2]{§6.5.2}). The integer thresholds in both directions require only square roots rounded with exact comparisons.

The large graph gives the last widths of the starts. To count the groups to which they belonged at an \emph{earlier} width, we have to find when they joined.

\textbf{A second use for independent local computation.} Divide the octant into vertical strips, each at least six lattice columns wide. Retain every starting prime and all primes in the first and last six columns of each strip. Call these the terminals. Every jump across a cut has both ends among them.

Inside each strip take the jumps in order of first availability. On joining two groups which both contain terminals, record a connection between one terminal of each at that width. A union involving fewer than two such groups does not change the partition of the terminals. By induction after processing all jumps through a given width the recorded connections give the same equivalence on the terminals then present as the complete strip. Ties in width may change which individual joins are recorded. They cannot change the final partition at that width.

Now add the actual jumps between strips at their own first widths. Every path between starts breaks up into portions inside strips and jumps across cuts. Replace each inside portion by the recorded connections between its terminal ends. Conversely expand each recorded connection into a path available in the strip at that width. We have preserved the equivalence on all the starts. A recorded connection may stand for many jumps.

\textbf{Which groups can cross?} Let \(b(w)\) be the number of groups touching the inner collar at width \(w\), and \(c(w)\) the number of these which cross. Let \(\widehat c(w)\) count the successful groups at \(w\) using the partition at the largest width \(W_*\). In a group that already fails at \(w\) no start can ever use a newly admitted vertex. To reach the first such vertex we should already have had to cross at \(w\). Thus each failing group remains a distinct failing group in this comparison. Every group at \(W_*\) whose maximum reaches the threshold at \(w\) has all its starts successful at \(w\). Subtracting the same number of failing groups from the two totals gives \[
c(w)=\widehat c(w)+b(w)-b(W_*).
\] For example at width 13 we obtain \(1\,145\,348+3\,101\,685-2\,242\,158=2\,004\,875\). A histogram of last widths alone would have given the first term.

\textbf{Checks on the counts.} The largest ordinary scan used 64 strips. Ordinary scans at eleven widths, including \(6\,162\), \(6\,163\), \(15\,636\) and \(15\,637\), agree with the corresponding counts. At widths \(8\,192\) and \(15\,790\) we have \(b=2\,242\,158\). Since inner groups cannot split, they have stopped joining by \(8\,192\). Thus it suffices to find the joins in the first \(8\,180\) widths. There were \(859\,527\) binary unions of groups containing starts after width 13. Joining three groups at the same width counts as two unions.

\textbf{The two full scans at the transition.} For \(K=36\) take \(R=80\,015\,636\) or \(80\,015\,637\). Split the \(L=\lfloor R/\sqrt2\rfloor+1\) columns at \(\lfloor iL/64\rfloor\) for \(i=0,\ldots,64\). For \(0\le i<64\) use a distinct output file for each strip. Substituting the outer radius, strip index and file name, run

\begin{center}
\small
\mbox{\texttt{starts --inner 80000000 --outer R --jobs 4 --slab 128}}\\
\mbox{\texttt{--chunks 64 --chunk i --save file}}
\end{center}

The two lines form one command. For the join replace the second line by one \mbox{\texttt{-\/-merge\ file}} per strip in order.

Four concurrent strips with four workers each gave elapsed times including checks and join of \(4\,417.52\) and \(4\,045.03\) seconds respectively. Only \(1.576\) and \(1.736\) seconds went to the final merges. Repeating both merges from the saved boundaries gave identical results byte for byte. This repeats neither prime generation nor connectivity inside a strip.

Both scans found \(13\,193\,215\) permitted starts in \(2\,242\,158\) groups in the closed octant. At width \(15\,636\) there were 203 successful starts in two groups. At \(15\,637\) there were 51 in one.

\textbf{Checking the mergers.} For the separate calculation of the merger widths through \(8\,192\), we divided the \(56\,574\,336\) lattice columns first into \(6\,906\) strips, then into \(13\,815\). Only two internal cuts were in the same place. The counts agreed throughout. These calculations test the reduction and the positions of the cuts. The strip enumerations use the same primality routine.

For the last merger we also checked the two ends of the \(7\,023\)-jump walk and enumerated the component containing them at a larger width. At width \(6\,162\) its two relevant parts had \(198\,999\) and \(322\,555\) vertices. At \(6\,163\) the graph available for the test contained \(521\,696\) vertices. With \(M\) omitted, \(199\,004+322\,564\) belonged to the two parts in question. With \(M\) restored the joined component had \(521\,569\) vertices. Other vertices in the test need not be reached at this width.

\par\nobreak{\footnotesize\itshape\noindent\phantomsection\label{tileend:D.8}\hyperref[tilecall:D.8]{Back to \S6.5.2, p.~\pageref*{tilecall:D.8}}\par}

\Needspace{7\baselineskip}
\par\addvspace{9pt}\phantomsection\label{tilesec:D.9}\nobreak
\addcontentsline{toc}{subsection}{D.9. Certifying the compulsory jumps and primes}\nobreak
\hrule height .4pt\nobreak\vspace{3pt}\nobreak
{\noindent\small\textsc{Measurements}\hfill\emph{\hyperref[tilecall:D.9]{Back to \S6.5.5, p.~\pageref*{tilecall:D.9}}}\par}\nobreak\vspace{-7pt}\nobreak
\subsection*{D.9. Certifying the compulsory jumps and primes}

\textbf{What must be checked besides the two walks?} At width \(15\,787\) the count of successful starts in the closed octant gives 51. Beginning with \(F\) of \hyperref[tilesec:6.5.5]{§6.5.5}, we tested all allowed neighbours in the band at every site reached, using a separate twelve-base primality test. The resulting set of \(1\,035\,893\) primes was the same with width increased to \(15\,790\). Rebuilding the edges from this set gives \(2\,162\,103\) unordered pairs at the smaller width and just one eligible finish. The 51 inner primes in the set exhaust the successful starts. Closure of this component and the count across the whole octant are distinct requirements.

The two walks in \hyperref[tilefig:81]{Figure~38} start at \((6\,703\,509,79\,718\,654)\) and \((6\,703\,874,79\,718\,621)\). To find them we gave capacity two to the jumps and primes thought to be compulsory, and capacity one to the others. An integral flow of two units supplied two paths. The check takes only the two resulting walks and the enumerated set of primes.

\textbf{Jumps.} Form the intersection of the two sets of unordered pairs. Remove the 811 edges in it and label the components of the remaining graph. Read these labels along the first walk, suppressing consecutive repetitions. Check that there are 812 different labels, each appearing once, that the first contains every start and the last contains \(F\). Check every deleted edge against this order. Each successive pair of labels has just one such edge between them and there are no others. This proves necessity. The intersection proves sufficiency of the list, since for every edge outside it at least one walk avoids it.

\textbf{Primes.} Add a new vertex \(s\) joined to every start. Mark \(s\) and the \(1\,612\) primes common to the walks, in order along the first walk ending at \(F\). Temporarily remove all the marked vertices, including \(s\) and \(F\), together with their incident edges. For each remaining connected piece look up its neighbours among the marked vertices in the original graph. Each piece meets at most two marks. If it meets two, they are consecutive. Direct edges between marked vertices also join only consecutive marks. Thus an excursion through a piece can never skip a mark. Every walk from \(s\) to \(F\) visits them all. Drop \(s\) from the count and include \(F\).

\textbf{Earlier widths.} A jump or prime which one of these two walks avoids can still be avoided by stopping that walk earlier. We therefore have only \(811+1\,612\) candidates to consider inside this component. For each candidate \(e\) let \(D_e\) be the largest norm still reachable from any remaining start after its deletion. For an integer width \(w\) at which the component can cross, \(e\) is compulsory for these starts exactly when \[
 D_e<(80\,000\,000+w-6)^2.
\] The proof by stopping at the first visit works just as well after deletion. We calculated the maxima from the ordered pieces and checked all \(2\,423\) maxima by separate searches with one object removed each time. All agreed.

\textbf{From one component to the octant.} At width \(15\,790\) enumerate the components of \(F=(6\,707\,370,79\,734\,161)\) and \((45\,917\,485,65\,529\,274)\). To examine a smaller width retain only the vertices within its outer circle and the edges between them. Recompute the groups containing starts. In particular, \(F\) itself lies outside the annulus of width \(15\,636\). The 51 starts of its group have been connected since width 437, and the other 152 since width \(1\,818\).

At width \(15\,636\) the first component has 51 starts and 792 compulsory jumps. The second has 152 starts, one finish and 746 compulsory jumps. We checked the latter by deleting connections and testing which detours remained. The two components exhaust the 203 successful starts of \hyperref[tilesec:D.8]{§D.8}. A pair breaking all crossings must take one compulsory jump from each, giving the product in \hyperref[tilesec:6.5.4]{§6.5.4}. Truncating a crossing from each gives two disjoint crossings at every smaller width in the study.

At width \(15\,637\) all 51 starts in the first component still succeed and the same 792 jumps are compulsory there. The second component falls short. The full scan counts exactly 51 successful starts, so the 792 jumps are compulsory throughout the closed octant. At \(15\,788\) there are no crossings to compare.

\textbf{Scope.} The GPU walks show where to look. The strip calculation gives the counts over the whole octant. The two component enumerations give the graphs on which we can test individual deletions. These are computational results for the stated geometry. The Lean proof of the crossing test does not establish the output of these enumerations.

\clearpage
\subsubsection{D.9.1. Following the two components outside the annulus}\label{tilesec:D.9.1}

At \(K=36\) and width \(15\,636\) (\hyperref[tilesec:6.5.6]{§6.5.6}) we asked which primes in the inner collar can reach the outer collar if we allow the walk to leave the annulus. We may move freely in the plane. In particular there is no artificial vertex joining the starts.

An independent review with Astra Pro supplied the two seeds \(F\) and \(z\), two starts and the interval argument in \hyperref[tilesec:7.5]{§7.5}. We repeated the enumeration by a different method. We sieved two entire lattice rectangles before searching for connections. Both lie strictly inside the octant. We removed sites with a known proper divisor of the norm and tested the remaining norms as in \hyperref[tilesec:D.10]{§D.10}. For every prime reached from a seed we tried all 112 nonzero lattice displacements of length at most six.

\noindent\begin{minipage}{\linewidth}
\phantomsection\label{tiletab:D.11}
\begin{center}
\small
\setlength{\tabcolsep}{6pt}
\renewcommand{\arraystretch}{1.14}
\begin{tabular}{@{}lrr@{}}
\toprule
& Through $F$ & Through $z$\\
\midrule
Seed $x$ & $6\,707\,370$ & $45\,917\,485$\\
Seed $y$ & $79\,734\,161$ & $65\,529\,274$\\
Start $x$ & $6\,703\,509$ & $45\,900\,709$\\
Start $y$ & $79\,718\,654$ & $65\,521\,946$\\
Rectangle, lower left & $(6\,701\,000,79\,717\,000)$ & $(45\,897\,000,65\,520\,000)$\\
Rectangle, upper right & $(6\,710\,000,79\,735\,000)$ & $(45\,918\,000,65\,531\,000)$\\
Least distance to a side & 265 & 257\\
Primes in the full component & $1\,054\,494$ & $1\,246\,219$\\
Least radius, rounded & $79\,999\,117.602$ & $79\,998\,229.090$\\
Greatest radius, rounded & $80\,015\,781.210$ & $80\,015\,630.846$\\
\midrule
Fragments in the annulus & 38 & 57\\
Meeting the inner collar & 35 & 57\\
Meeting both collars & 1 & 1\\
Primes in the crossing fragment & $1\,034\,866$ & $1\,131\,609$\\
Finishes in that fragment & 26 & 1\\
Starts in that fragment & 51 & 152\\
Starts in the other fragments & 174 & 395\\
\bottomrule
\end{tabular}
\end{center}

\vspace{-5pt}{\small\textcolor{sea}{\textbf{Table D.11.}} Full components and their fragments at inner radius \(80\,000\,000\) and width \(15\,636\). The distance to a side is the minimum over all four sides and all primes reached from the seed. Both rectangles include their edges.\par}\vspace{5pt}
\end{minipage}\par

\textbf{Why may we stop at a rectangle?} Suppose a walk from the seed escaped. The prime just before the first jump out would have been reached by the search inside. Every prime we reached is at least 257 units from the nearest side. A jump of six cannot take it out. The rectangles are disjoint.

\textbf{Which fragments did we count?} We first checked that each start belongs to the full component of its seed. We then removed all primes outside the annulus and searched the remaining graph afresh, beginning with the specified start. Starting instead at \(F\) would fail. At this width \(F\) itself is outside the outer circle.

Each full component supplies one crossing fragment. Together they account for both crossing components found in the octant (\hyperref[tilesec:D.8]{§D.8}). A walk from any other inner-collar prime of the octant to a finish could be folded into the octant (\hyperref[tilesec:4.7]{§4.7}). Stop the folded walk on first reaching the outer collar. Begin just after its last visit below the inner circle, or at the original start if it never went below. This gives a crossing in one of the two fragments. The original start would therefore belong to one of the two full components. This proves that the count of 772 exhausts the starts in our octant even when excursions are allowed.

\par\nobreak{\footnotesize\itshape\noindent\phantomsection\label{tileend:D.9}\hyperref[tilecall:D.9]{Back to \S6.5.5, p.~\pageref*{tilecall:D.9}}\par}

\Needspace{33\baselineskip}
\par\addvspace{9pt}\phantomsection\label{tilesec:D.10}\nobreak
\addcontentsline{toc}{subsection}{D.10. The component of the first prime}\nobreak
\hrule height .4pt\nobreak\vspace{3pt}\nobreak
{\noindent\small\textsc{Measurements}\hfill\emph{\hyperref[tilecall:D.10]{Back to \S6.6, p.~\pageref*{tilecall:D.10}}}\par}\nobreak\vspace{-7pt}\nobreak
\subsection*{D.10. The component of the first prime}

\textbf{The crossing.} At \(K=36\) the scan with inner radius \(66\,869\,528\) and width \(65\,536\) used \(52\,806\,644\) tile reports. The walk in \hyperref[tilesec:6.6]{§6.6} starts at \(P=(40\,589,66\,869\,520)\) and ends at \((4\,747,66\,935\,058)\). The first radius is \(66\,869\,532.319\) and the last \(66\,935\,058.168\), rounded to three decimals. Thus the walk begins and ends in the required collars. In \mbox{\texttt{paper/evidence/supplement}}, the entry \mbox{\texttt{edge36-w65536}} links the scan to the \(62\,636\) distinct primes on the walk. The walk locates a component. To count it we start again with just \(P\).

\textbf{The census.} The program \mbox{\texttt{measure.cpp}} in \mbox{\texttt{verification/island}} sweeps the integer rectangle \[
0\le x\le107\,871,\qquad 66\,845\,884\le y\le66\,960\,022
\] one column at a time. A jump can change \(x\) by at most six. After processing a column we can forget all but the last six columns, retaining the connections between the remaining primes, the counts and extrema of their groups and the mark identifying the group of \(P\). In our first attempt the right edge lay at \(98\,303\). Had we stopped there we could have missed both additional primes and connections through them.

The enlarged graph of \hyperref[tilesec:D.4]{§D.4} suffices to exclude escape. It would give us one prime too many in the half we counted. For the census we use the axis rule of \hyperref[tilesec:1.1]{§1.1} and subject the remaining off-axis norms to the strong probable-prime tests to the first twelve prime bases. Our norms are below \(2^{54}\). The least composite passing all twelve tests exceeds this limit by \href{https://arxiv.org/pdf/1509.00864\#page=2}{Sorenson and Webster, Theorem 1.1}. The records \mbox{\texttt{upper.json}} and \mbox{\texttt{primes.json}} give the two counts.

\textbf{Why have we got the whole component?} The group containing \(P\) stays within \[
x\le107\,864,\qquad 66\,845\,892\le y\le66\,960\,014.
\] The margins to the right, below and above are \(7,8,8\). No jump reaches outside through any of these sides. Across the axis we have the reflected rectangle. Fold any proposed jump by replacing \(x\) at both ends by \(|x|\). Primality is unchanged and the jump can only shorten or stay the same. If its two ends coincide after folding, there is nothing to check. Otherwise its destination must belong to the same group. Thus no jump leaves the union of the group and its reflection. The 95 shared axis primes connect the halves and count twice before subtraction (\hyperref[tilesec:6.6]{§6.6}).

Of the primes in the right half, \((51\,793,66\,845\,892)\) and \((29\,895,66\,960\,014)\) attain the minimum and maximum radii. Reflection preserves both. This also rules out a connection to zero independently of the value of Tinsman's endpoint.

\textbf{Checking separation alone.} Tinsman's enclosing curves (\hyperref[tilesec:2.6]{§2.6}) suggested a much shorter check. In the folded plane we enclose \(P\) by the line in \mbox{\texttt{island.cut}}. For each offset of length at most six, \mbox{\texttt{check\_cut.cpp}} tests possible jumps from inside to outside. A prime must survive the preliminary tests on both ends. Of \(21\,176\,032\) candidate jumps from surviving sites, none has a surviving destination. The drawing can enclose other components. This check proves separation subject to its execution. The figure shows the line at reduced resolution.

In \mbox{\texttt{formal/TileOp/IslandCount.lean}} the equality for the census assumes the correctness of the enumeration and the primality criterion. The separate proof of separation in \mbox{\texttt{formal/island/shore}} does not certify the census. Both are in revision \mbox{\texttt{267ab1f}} (see the supplement).

\par\nobreak{\footnotesize\itshape\noindent\phantomsection\label{tileend:D.10}\hyperref[tilecall:D.10]{Back to \S6.6, p.~\pageref*{tilecall:D.10}}\par}

\clearpage
\markright{Appendix E. Mathematical detail}
\section[Appendix E. Local arithmetic, radial collars and frontier bounds]{Appendix E. Local arithmetic, radial collars\\and frontier bounds}\label{tilesec:E}

\Needspace{7\baselineskip}
\par\addvspace{9pt}\phantomsection\label{tilesec:E.1}\nobreak
\addcontentsline{toc}{subsection}{E.1. Exact local operations, coverage and radial tests}\nobreak
\hrule height .4pt\nobreak\vspace{3pt}\nobreak
{\noindent\small\textsc{Mathematical detail}\hfill\emph{\hyperref[tilecall:E.1]{Back to \S4.5, p.~\pageref*{tilecall:E.1}}}\par}\nobreak\vspace{-7pt}\nobreak
\subsection*{E.1. Exact local operations, coverage and radial tests}

\textbf{The lower limit for the sieve.} \hyperref[tileres:1]{Lemma~1} starts with the Gaussian primes of the clipped halo. To obtain them by sieving, we must be sure that every prime survives to the final test.

At \(R_{\mathrm{in}}\ge100\) every off-axis norm in the annulus is at least \(10\,000\), greater than any prime in the sieve. Thus any divisor found by the sieve is proper. On the axis we test the coordinate itself. Omitting the \(3\bmod 4\) exclusions there preserves the eligible axis primes. With the correct residue tables, exact clipping and a correct final primality test on its numerical domain, we obtain precisely the vertices specified in \hyperref[tilesec:4.2]{§4.2}.

The lower limit is sharp. For any outer radius of at least 100, reducing the inner radius to 99 admits \((57,82)\). Its norm \(57^2+82^2=9\,973\) is prime. The sieve crosses out the site as a multiple of its own norm, so the final test never sees it. At \(K=36\) and radii 48 and 450 the same error would remove every possible start of a crossing (\hyperref[tilesec:C.2]{§C.2}).

\textbf{Local connectivity.} The rank of an occupied site is the number of set bits preceding it in the bitmap. These ranks give consecutive indices starting at zero. We keep just the offsets of squared length at most \(K\) to a lower row or to the left on the same row. This selects one of the two orientations of each permitted jump. Hence we encounter each halo edge once and have a pair of indices to join. For a strip we retain just those edges with both endpoints in the strip. \hyperref[tileres:1]{Lemma~1} uses the partition after all these unions have taken effect. In particular, concurrent updates of the same entries must preserve every required union.

\textbf{Keeping all the primes and losing the crossing.} In \hyperref[tilesec:4.4]{§4.4} we lost a jump by omitting a tile without a mark. Could this change the answer even if we recognised every copy of a prime anywhere in the grid?

Take \(K=4\), \(S=5\), zero offset and radii 6 and 23. Enumerate the Gaussian primes directly in the closed octant. We find 46, with five in the inner collar and six in the outer. There are 16 jobs. The one at \((5,10)\) has halo \([3,12]\times[8,17]\). Even its nearest corner has squared distance \(73>8^2\) and its farthest has squared distance \(433<21^2\). All 21 of its primes are therefore unmarked.

\begin{figure}
\centering
\includegraphics[width=1\linewidth,height=\textheight,keepaspectratio]{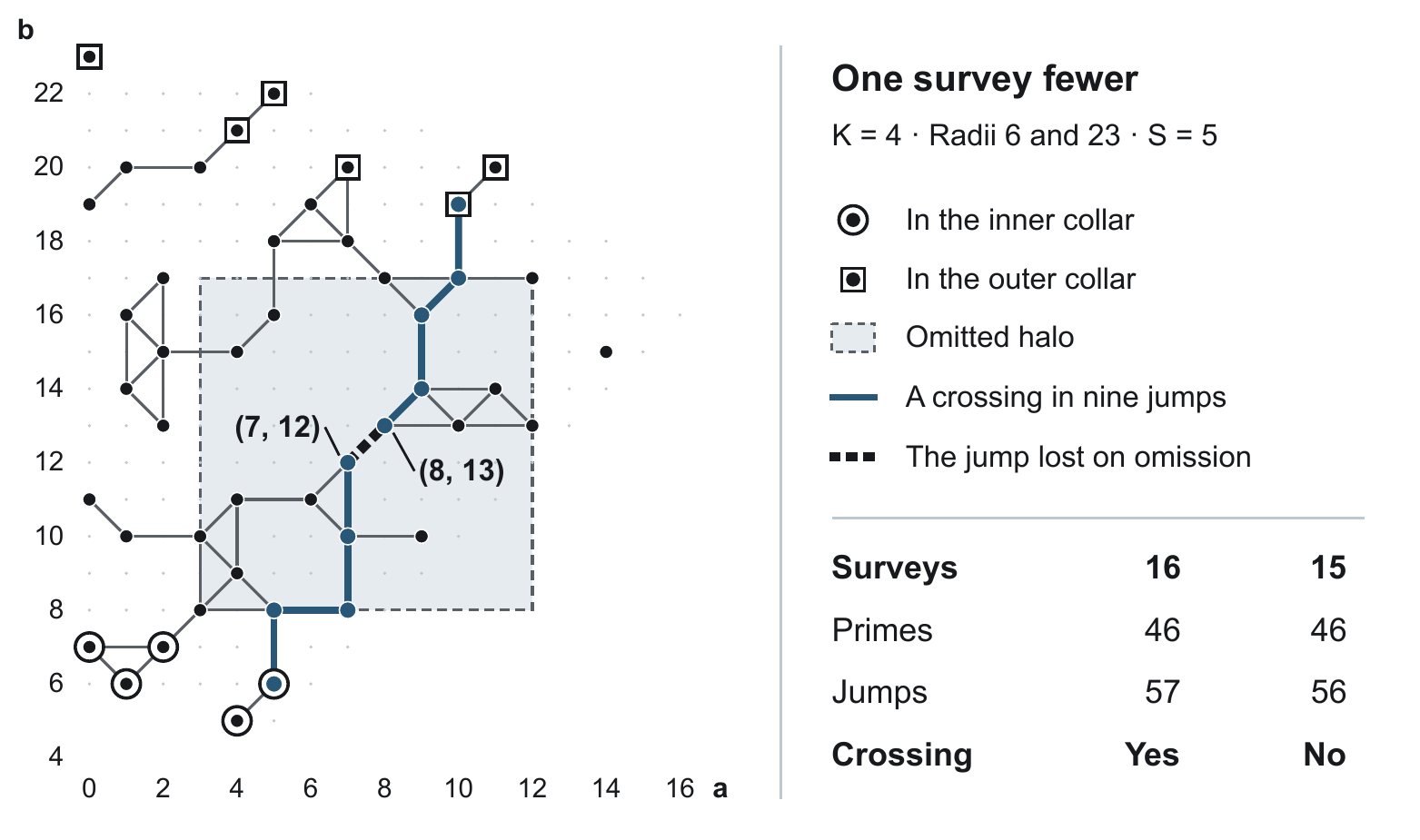}
\caption{The closed octant between radii 6 and 23. Dots give primes and the lines give all 57 permitted jumps. One jump is visible only to the shaded survey. Try to find a path from a ring to a square~without~it.}
\label{tilefig:77}
\end{figure}

Omit that job. Let any two primes be joined if they are within two units of one another and some remaining halo contains both. Give ourselves free passage between \emph{all} copies of the same prime. We still have 46 primes. Of the 57 jumps we recover 56. The missing one, \((7,12)\) to \((8,13)\), belongs to every crossing.

To check this by hand, start at each ring in \hyperref[tilefig:77]{Figure~51} and follow every available line except the broken one. No square can be reached. Restore that one jump and we can go from \((5,6)\) to \((10,19)\) in nine jumps. The condition on the \emph{proper square} in \hyperref[tilesec:3.3]{§3.3} kept this job before we knew how many primes its halo would contain.

\textbf{Rounding in the two tests.} A jump changes each coordinate by an integer. Its absolute change in either coordinate is therefore at most \(C=\lfloor\sqrt K\rfloor\). In the collar test we also use an integer bound, this time to exclude candidates before squaring.

In \hyperref[tileres:7]{Lemma~7} put \(n=\|p\|^2\) and let \(r\ge\sqrt K\) be the radius being tested. At the inner boundary membership in the annulus gives \(\|p\|\ge r\). At the outer boundary it gives \(\|p\|\le r\). Thus in each case only one side of \[
(r-\sqrt K)^2\le n\le(r+\sqrt K)^2
\] requires a test. The sign of \(n-r^2-K\) can be reversed before squaring, as in the outer test in \hyperref[tileeq:4.6]{(4.6)}. A successful comparison satisfies \[
|n-r^2-K|\le2r\sqrt K\le 2r\lceil\sqrt K\rceil+1.
\] If the absolute value exceeds the last bound we can reject the candidate. Rounding up in this preliminary comparison preserves every possible success. The remaining candidates still have to satisfy \hyperref[tileeq:4.6]{(4.6)}.

At \(r=80\,000\,000\) and \(K=36\), the right side \(4r^2K\) in \hyperref[tileeq:4.6]{(4.6)} is \(9.216\cdot10^{17}\). For the model of the word operations we also need bounds on the norm, both signed subtractions, the preliminary comparison and the products. \hyperref[tilesec:F.1]{§F.1} gives the numerical hypotheses.

The radial definitions remain valid outside the range of the squared test. At \(K=36\), \(R_{\mathrm{in}}=1\), the prime \((0,3)\) lies in the inner radial collar, but \((9-1-36)^2>4\cdot1\cdot36\). Here \(r-\sqrt K\) is negative. Squaring it introduces a lower bound on the norm that the radial definition never required.

\par\nobreak{\footnotesize\itshape\noindent\phantomsection\label{tileend:E.1}\hyperref[tilecall:E.1]{Back to \S4.5, p.~\pageref*{tilecall:E.1}}\par}

\Needspace{7\baselineskip}
\par\addvspace{9pt}\phantomsection\label{tilesec:E.2}\nobreak
\addcontentsline{toc}{subsection}{E.2. Radial collars and the limits of the boundary check}\nobreak
\hrule height .4pt\nobreak\vspace{3pt}\nobreak
{\noindent\small\textsc{Mathematical detail}\hfill\emph{\hyperref[tilecall:E.2]{Back to \S4.7, p.~\pageref*{tilecall:E.2}}}\par}\nobreak\vspace{-7pt}\nobreak
\subsection*{E.2. Radial collars and the limits of the boundary check}

A walk entering the annulus from inside the smaller circle must land in the inner collar. Its previous position supplies a lattice point strictly inside that circle, within one jump of the landing. We call any such point a witness, allowing even a composite site. At \(K=36\) the prime \((322,953)\) lies less than six units outside the circle of radius \(1\,000\). Yet none of the 112 nonzero lattice steps of length at most six reaches its interior.

\textbf{The boundary check (BZ).} Suppose \(R_{\mathrm{in}}\ge1\) and \(R_{\mathrm{out}}>\sqrt K\). Put \(a=R_{\mathrm{in}}^2\) and \(b=R_{\mathrm{out}}^2\). A lattice point strictly inside the inner circle has squared radius at most \(a-1\). One strictly outside the outer circle has squared radius at least \(b+1\). By the triangle inequality an inner-collar prime with a witness has radius at most \(\sqrt{a-1}+\sqrt K\). An outer-collar prime with a witness has radius at least \(\sqrt{b+1}-\sqrt K\).

The program therefore checks for Gaussian-prime norms in the two parts of the collars excluded by these inequalities. In squared radii the intervals are \[
\begin{aligned}
\mathrm{BZ}_I&=\bigl((\sqrt{R_{\mathrm{in}}^2-1}+\sqrt K)^2,
                         (R_{\mathrm{in}}+\sqrt K)^2\bigr],\\
\mathrm{BZ}_O&=\bigl[(R_{\mathrm{out}}-\sqrt K)^2,
                         (\sqrt{R_{\mathrm{out}}^2+1}-\sqrt K)^2\bigr).
\end{aligned}
\] Put \(q(x)=\lfloor\sqrt{4Kx}\rfloor\). The corresponding inclusive integer intervals are \[
\begin{aligned}
&[a+K+q(a-1),\ a+K+q(a)],\\
&[b+K-q(b),\ b+K-q(b+1)].
\end{aligned}
\] An interval with the endpoints reversed is empty. The first integer strictly above the open inner endpoint is its floor plus one. The last integer strictly below the open outer endpoint is its ceiling minus one. This is also why the formulas work when a square root is integral.

In our \href{https://github.com/buildoak/gaussian-moat-cuda/blob/6c174b777d8b642745c9a7737d893031ad2b3f0c/methodology/tile-operator-definition-v-claude.md\#L327-L348}{May description of the construction} we took the absence of Gaussian-prime norms from these intervals to imply that every collar prime has a witness. That implication was wrong. The triangle inequality gives a necessary condition. A displacement in the radial direction need not have integer coordinates.

\textbf{Two strict inclusions.} For the inner boundary, take \[
K=36,\qquad R_{\mathrm{in}}=1000,\qquad
R_{\mathrm{out}}=2000,\qquad p=(322,953).
\] Its squared radius \(1\,011\,893\) is prime and below \(1006^2\), so \(p\in I_R\). Among all 113 integer displacements of squared length at most 36, including zero, the minimum destination norm is \[
319^2+948^2=1\,000\,465>1000^2,
\] attained at displacement \((-3,-5)\). Hence \(p\notin I_{\mathrm w}\). The two BZ intervals contain only the candidate norms \(1\,012\,035\), \(1\,012\,036\) and \(3\,976\,036\). Each is greater than two and congruent to 0 or 3 modulo 4, whereas any Gaussian-prime norm greater than two is 1 modulo 4.

In the same annulus take \((729,1856)\). Its squared radius \(3\,976\,177\) is prime and exceeds \(1994^2=3\,976\,036\), placing this prime in \(O_R\). The largest destination norm among the same 113 displacements is \[
732^2+1861^2=3\,999\,145<2000^2,
\] attained at \((3,5)\). Thus \(p=(729,1856)\) belongs to \(O_R\) but not to \(O_{\mathrm w}\).

Both inclusions in \hyperref[tileeq:4.10]{(4.10)} are strict in this annulus, although neither interval contains a Gaussian-prime norm. In a particular large annulus equality would require a separate check. For \hyperref[tileres:13]{Lemma~13} the inclusions suffice. An actual entry or exit supplies its own witness.

\par\nobreak{\footnotesize\itshape\noindent\phantomsection\label{tileend:E.2}\hyperref[tilecall:E.2]{Back to \S4.7, p.~\pageref*{tilecall:E.2}}\par}

\Needspace{7\baselineskip}
\par\addvspace{9pt}\phantomsection\label{tilesec:E.3}\nobreak
\addcontentsline{toc}{subsection}{E.3. Attaining the bound on column height}\nobreak
\hrule height .4pt\nobreak\vspace{3pt}\nobreak
{\noindent\small\textsc{Mathematical detail}\hfill\emph{\hyperref[tilecall:E.3]{Back to \S4.8, p.~\pageref*{tilecall:E.3}}}\par}\nobreak\vspace{-7pt}\nobreak
\subsection*{E.3. Attaining the bound on column height}

\begin{figure}
\centering
\includegraphics[width=1\linewidth,height=\textheight,keepaspectratio]{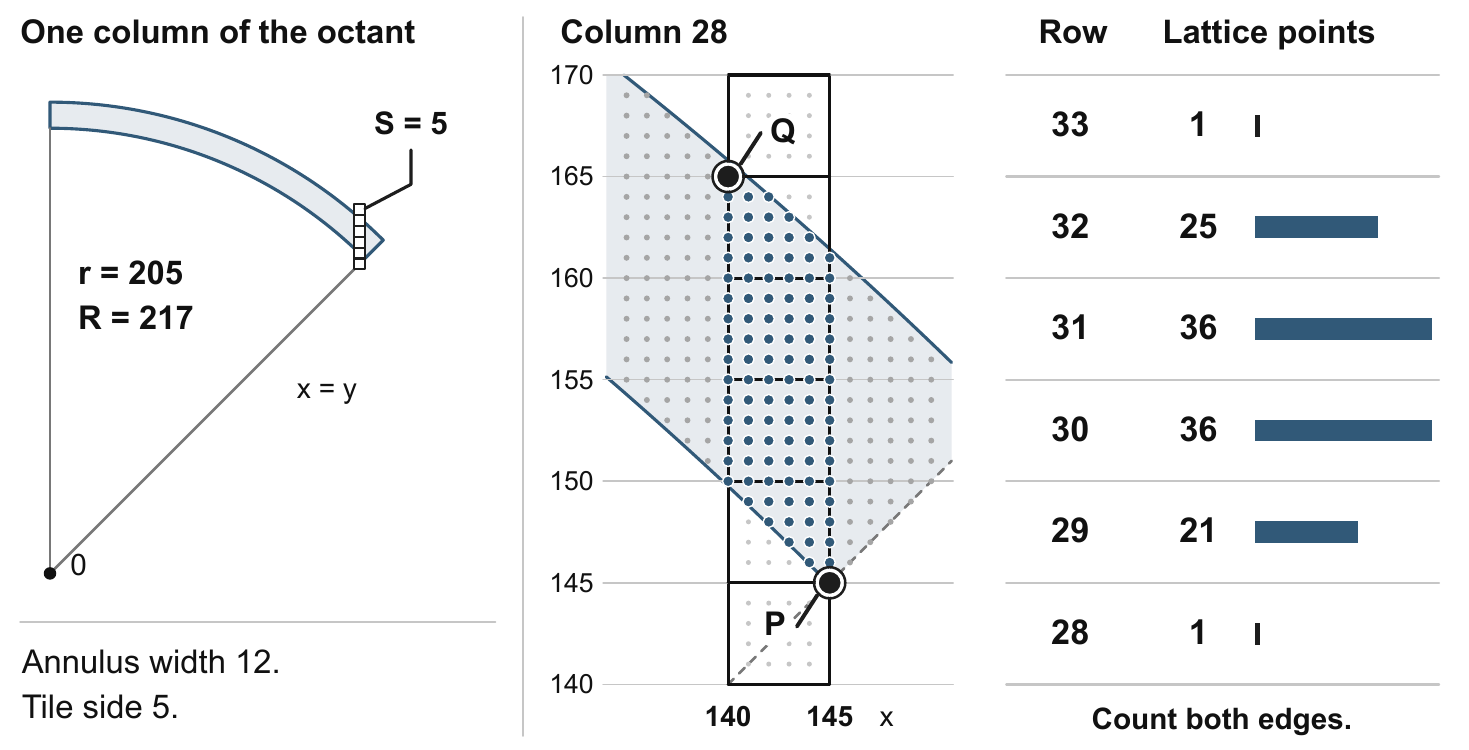}
\caption{Column 28 of the annulus from 205 to 217 with \(S=5\). The large dots in the enlargement mark the lattice points of the annulus in this column. The rings pick out \(P=(145,145)\) and \(Q=(140,165)\), the only witnesses for the bottom and top squares. Counts include both edges of a square, so a dot may count twice. Primality plays no part in selecting these jobs.}
\label{tilefig:61}
\end{figure}

\hyperref[tileres:15]{Theorem~15} bounds the number of jobs in a column by \(3+\lfloor\sqrt2\,W/S\rfloor\), independently of the radius. All three extra rows can be needed. With tile side \(S=5\) and annulus width \(W=12\), column 28 in \hyperref[tilefig:61]{Figure~52} contains six jobs.

From \(P\) to \(Q\) we move one tile side to the left and 20 units upwards. The horizontal extent of the column thus allows the ordinates to span four tile sides, although \(\lfloor12\sqrt2/5\rfloor=3\). By \hyperref[tileres:2]{Lemma~2} all four intervening rows meet the annulus. Since the squares are closed, the row immediately below \(P\) and the one immediately above \(Q\) count as well.

\textbf{An integer cutoff.} In the construction of \hyperref[tileres:15]{Theorem~15}, \(q=\lfloor\sqrt2\,W/S\rfloor\) and \(m^2+1=2n^2\). We need the upper point \(Q\) to lie inside the circle of radius \(mS+W\). Put \(a=qS\) and \(c=S^2(q^2+2q+3)\). The difference between the squared outer radius and the norm of \(Q\) is \(2S(mW-na)+W^2-c\). It suffices, in particular, to have \(mW-na\ge c\).

Since \(a<\sqrt2\,W\), we have \(a^2+1\le2W^2\). Once \(n>2ac+c^2+W^2\), the terms \(2nac+c^2+W^2\) sum to less than \(n^2\). Hence \[
(na+c)^2+W^2\le n^2(a^2+1)\le 2n^2W^2=(mW)^2+W^2.
\] Subtracting \(W^2\) and taking square roots gives the required inequality. This cutoff is sufficient and quite generous. In \hyperref[tilefig:61]{Figure~52} the third pair in the recurrence, \((m,n)=(41,29)\), already works.

\par\nobreak{\footnotesize\itshape\noindent\phantomsection\label{tileend:E.3}\hyperref[tilecall:E.3]{Back to \S4.8, p.~\pageref*{tilecall:E.3}}\par}

\Needspace{7\baselineskip}
\par\addvspace{9pt}\phantomsection\label{tilesec:E.4}\nobreak
\addcontentsline{toc}{subsection}{E.4. Counting live classes at the campaign jump limits}\nobreak
\hrule height .4pt\nobreak\vspace{3pt}\nobreak
{\noindent\small\textsc{Mathematical detail}\hfill\emph{\hyperref[tilecall:E.4]{Back to \S4.8, p.~\pageref*{tilecall:E.4}}}\par}\nobreak\vspace{-7pt}\nobreak
\subsection*{E.4. Counting live classes at the campaign jump limits}

In \hyperref[tileres:16]{Proposition~16} we choose one prime from each live class in the right strip of the last processed column. Two such primes must be more than one jump apart. At \(K=36\) and \(40\) a parity argument allows us to use larger boxes in the count.

The strip has thirteen possible abscissae. Split them into groups of five, five and three. In each group take six consecutive heights at a time. A box of five by six lattice sites has opposite corners \(\sqrt{41}\) units apart, just beyond either jump limit.

Only offsets with absolute coordinates \((4,5)\) in such a box have squared length greater than 34. These offsets change the parity of the coordinate sum. But the least possible abscissa in the right strip is \(S-C>1\), excluding a prime of norm two. Every prime in the strip therefore has odd coordinate sum. Each box contains at most one of the chosen primes. For a group of abscissae of span \(D\), \hyperref[tileres:15]{Theorem~15} bounds the span of the ordinates by \(L+D\), where \(L=\lfloor\sqrt2\,W\rfloor\). Taking \(D=4\) gives at most \[
3\left(1+\left\lfloor(L+4)/6\right\rfloor\right)
\] classes. At widths \(32\,768\) and \(262\,144\) this gives \(23\,175\) and \(185\,367\).

For \(K=40\) we can use seven heights on the last three abscissae, since \(2^2+6^2=40\). At the second width this reduces the bound to \[
2\left(1+\left\lfloor(L+4)/6\right\rfloor\right)
   +1+\left\lfloor(L+2)/7\right\rfloor=176\,540.
\] These are upper bounds on the number of classes alive at any cut. The number left after the last column can be zero.

\par\nobreak{\footnotesize\itshape\noindent\phantomsection\label{tileend:E.4}\hyperref[tilecall:E.4]{Back to \S4.8, p.~\pageref*{tilecall:E.4}}\par}

\Needspace{7\baselineskip}
\par\addvspace{9pt}\phantomsection\label{tilesec:E.5}\nobreak
\addcontentsline{toc}{subsection}{E.5. The minimum message for a prescribed set of contacts}\nobreak
\hrule height .4pt\nobreak\vspace{3pt}\nobreak
{\noindent\small\textsc{Mathematical detail}\hfill\emph{\hyperref[tilecall:E.5]{Back to \S4.8, p.~\pageref*{tilecall:E.5}}}\par}\nobreak\vspace{-7pt}\nobreak
\subsection*{E.5. The minimum message for a prescribed set of contacts}

The frontier retains connections between ports even when neither port carries a collar mark. A later column can attach the inner collar to one of them and the outer collar to the other. The answer can then depend on that one connection.

The minimum amount of information depends on which continuations are allowed. We shall count the distinguishable cases for arbitrary undirected graphs on either side of a cut.

\textbf{The question at a cut.} Add two vertices \(s,t\), called terminals. Join \(s\) to every group with an inner mark and \(t\) to every group with an outer mark. A crossing gives a path from \(s\) to \(t\). Conversely, take a shortest such path. Neither terminal occurs twice. Removing the first and last edges therefore gives a walk between the marks, possibly of length zero. In particular, joining two groups to \(s\) introduces no spurious crossing.

The two graphs on either side of the cut have in common just \(n\) named contacts and the two terminals. Their interiors are arbitrary. The names are fixed in advance. One side sends a single message before it knows the other graph. From this message and the other graph we want to decide whether \(s\) and \(t\) are connected in the union. No path need be returned. Even for two contacts we shall need eleven distinct messages.

Comparing graphs by trying all continuations at the same named vertices is a familiar device (see \href{https://arxiv.org/pdf/1211.1299v5\#page=13}{van Bevern et al., Definition 3.6}). \href{https://igi-web.tugraz.at/PDF/38.pdf\#page=2}{Hajnal, Maass and Turán (§2, p.~187)} express the test in a matrix. The row gives the partition on one side, the column the partition on the other. An entry is 1 if the two terminals are connected after the join and 0 otherwise. Two rows can use the same message precisely when they agree in every column.

\textbf{The exact count.} If the terminals are already connected, one message suffices for every such graph. Otherwise we must distinguish precisely the partitions of the \(n+2\) names induced by connectivity. Writing \(B_m\) for the number of partitions of \(m\) named objects, the minimum number of messages is \[
M(n)=B_{n+2}-B_{n+1}+1.
\]

\emph{Proof.} The partition suffices. Replace each excursion through the first graph by a connection between its endpoints in the partition. Conversely, expand each such connection into a path. This preserves the answer for every continuation.

For necessity, the continuation with no edges first distinguishes a crossing already present from all other cases. Suppose now that \(s\) and \(t\) are separate. Add just one edge \(xt\) for a contact \(x\). There is now a crossing exactly when \(x\) was connected to \(s\). Interchange \(s\) and \(t\) to test the other mark. These tests recover both terminal classes.

For any two remaining contacts \(x,y\), add just the two edges \(sx\) and \(yt\). There is now a crossing exactly when \(x\) and \(y\) were connected. This is the role of the unmarked class in \hyperref[tilefig:24]{Figure~29}. Each test uses a fresh copy of the original graph. Taken together the answers determine its entire partition on the shared names.

Every partition can be realised by connecting the members of each class. Of the \(B_{n+2}\) partitions, exactly \(B_{n+1}\) put \(s\) and \(t\) together, as we see by treating the two as one object. Replacing all of these by a single answer gives \(M(n)\).~\(\square\)

For two contacts, each can belong to the class of \(s\), to the class of \(t\), or to neither. This gives nine choices. When both contacts lie outside the terminal classes we have counted only one possibility. They may be connected or separate, giving one more choice. Finally include the case in which the terminals are already connected. Thus \(M(2)=11\). Three bits distinguish only eight messages. Four suffice.

The frontier in \hyperref[tileres:10]{Lemma~10} retains more information. For example, two groups meeting the inner collar could be distinct components before we attached \(s\). The partition after adjoining \(s\) identifies them. This distinction matters when we want to recover a route. Conversely, the geometry of a particular annulus may allow only some of the partitions and continuations used to prove necessity.

\textbf{Encoding one list.} \hyperref[tilepass]{Two neighbouring tiles} agree on the order of their common ports. Their group labels are local to each tile. We can therefore renumber the groups as long as the list records exactly which ports belong together and which reach either terminal.

Take the sixteen shared ports of \hyperref[tilesec:3.2.3]{§3.2.3} as the only available contacts. Set aside one message for a crossing already present. Otherwise give the classes of \(s\) and \(t\) the numbers 0 and 1. Read the ports in order, numbering each new class on first occurrence, starting at 2.

The two tiles \(T,U\) have no collar marks, so the first group of each list is numbered 2. On the right face of \(T\) the original labels and the new numbers are \[
\setlength{\arraycolsep}{3pt}\begin{array}{c|rrrrrrrrrrrrrrrr}
\text{Port}&1&2&3&4&5&6&7&8&9&10&11&12&13&14&15&16\\ \hline
\text{Sent}&5&19&20&21&5&5&23&26&28&25&31&25&34&41&46&48\\
\text{Renamed}&2&3&4&5&2&2&6&7&8&9&10&9&11&12&13&14
\end{array}
\] At port 12 we recognise group 25. We gave it the number 9 at port 10. The two positions must retain the same name.

Suppose we have used \(b\) names, counting the terminals. Write \(D(r,b)\) for the number of ways to fill the next \(r\) positions. At the next position we can use any of the \(b\) names, or introduce just one new name. Hence \[
 D(0,b)=1,\qquad D(r+1,b)=bD(r,b)+D(r,b+1).
\] Here \(D(n,2)\) counts partitions of \(n+2\) objects in which the first two are in different classes. In the notation of \href{https://cs.uwaterloo.ca/journals/JIS/VOL14/Mezo/mezo9.pdf\#page=2}{Mező} this is the \(2\)-Bell number \(B_{n,2}\). We have \(M(n)=D(n,2)+1\).

For a list of total length \(N\), send its position in lexicographic order, starting at zero. With \(r+1\) positions left to fill, choosing \(x\in\{0,\ldots,b\}\) skips \(xD(r,b)\) lists. This holds even for \(x=b\), since each preceding choice uses an existing name. Continue with \(r\) positions, increasing \(b\) by one just when \(x=b\). The decoder reverses the procedure by locating the block containing the received number and subtracting the size of the preceding blocks. Reserve position \(D(N,2)\) for a crossing already present.

For two contacts the lists in order are \[
\underbrace{00,\ 01,\ 02}_{0,1,2},\quad
\underbrace{10,\ 11,\ 12}_{3,4,5},\quad
\underbrace{20,\ 21,\ 22,\ 23}_{6,7,8,9}.
\] The last block has four possibilities because assigning 2 to the first contact makes one more name available to the second. Position 8 represents two connected unmarked contacts, position 9 two separate ones. Position 10 records a crossing.

For sixteen contacts we have \(M(16)=599\,211\,936\,356\), between \(2^{39}\) and \(2^{40}\). The minimum fixed width is therefore 40 bits, or five bytes. Here are the two facing lists of \hyperref[tilesec:3.2.3]{§3.2.3}, in hexadecimal, most significant byte first. \[
\begin{array}{c|ccccc}
 T&\mathtt{7F}&\mathtt{B9}&\mathtt{ED}&\mathtt{1D}&\mathtt{23}\\
 U&\mathtt{8B}&\mathtt{20}&\mathtt{BD}&\mathtt{DC}&\mathtt{05}
\end{array}
\] Decoding positions 5, 6 and 7 gives \(2,2,6\) for \(T\) and \(6,7,7\) for \(U\). The repeated 2 in \(T\) connects ports 5 and 6. The repeated 7 in \(U\) connects ports 6 and 7. We recover the connection between ports 5 and 7. The 6 in \(T\) and the 6 in \(U\) are local names and imply no connection across the reports.

\textbf{Why the four faces need common names.} Renumbering the groups of a tile preserves the connections between its ports. Renumbering each face independently can lose a crossing, even on the Gaussian prime graph.

Keep every bridge, every collar mark, every connection between ports on the same face and any crossing already present in a tile. The common terminals still connect groups carrying the same mark. We lose the information that two ports on different faces belong to the same unmarked group.

\begin{figure}
\centering
\includegraphics[width=1\linewidth,height=\textheight,keepaspectratio]{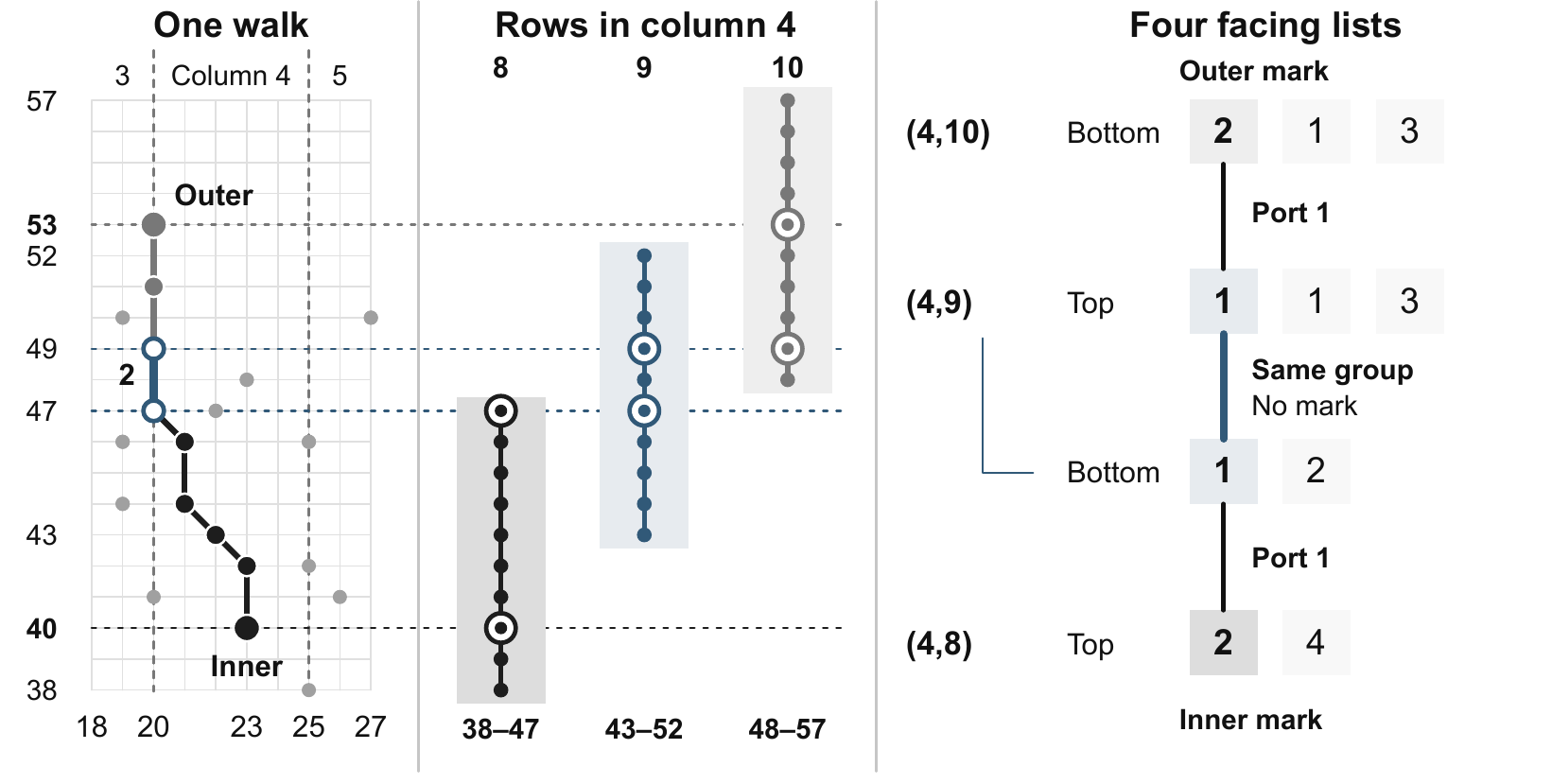}
\caption{A crossing through three tiles in the octant annulus from 45 to 57. At left are the primes of the three clipped halos and a walk of eight jumps. The middle panel gives the ordinates covered by each halo. At right are the original group labels on the four facing lists. Only the first entry on each list is needed for this walk.}
\label{tilefig:67}
\end{figure}

Take \(K=4\), \(S=5\) and radii 45 and 57 (\hyperref[tilefig:67]{Figure~53}). In the halo of tile \((4,8)\) we can get from \((23,40)\) to \((20,47)\). In that of \((4,10)\) we can finish the walk from \((20,49)\) to \((20,53)\). The intervening jump \[
(20,47)\longrightarrow(20,49)
\] lies in the halo of \((4,9)\). Its endpoints belong to group 1 of that tile, which carries neither mark. Group 1 occurs first on both the bottom and top lists. Numbering each face separately loses this connection.

It remains to exclude every alternative route. Among the 79 primes of the octant annulus there are twelve in the inner collar. Forming the components gives just one connected pair with one prime in each collar, namely \((23,40)\) and \((20,53)\). Their ordinates differ by 13. Two consecutive rows of halos cover a difference of 14, but their position matters.

With the faces numbered separately, a shortest path between the terminals can use at most one pair of facing lists, possibly several times. It cannot change faces at an unmarked class. At an outer mark it can finish, and at a further inner mark it could have started there instead. Hence the two collar primes witnessing a crossing would lie in at most two consecutive rows of halos. This also covers two tiles in the same row.

Two consecutive rows beginning at row \(j\) cover ordinates from \(5j-2\) to \(5j+12\). To include 40 we need \(j\le8\). To include 53 we need \(j\ge9\). No such pair of rows exists. Restoring just the equality of the two initial entries on the bottom and top of \((4,9)\) suffices to recover the crossing.

Separating the faces of \emph{that tile alone} has a different effect. The jump lies on \(x=20\), which is also a boundary of column 3. At \((20,47)\) we can pass from tile \((4,8)\) to \((3,8)\) and then to \((3,9)\) using the same prime. We make the jump there, pass to \((3,10)\) at \((20,49)\) and finish the walk in that tile. Each of the three changes of tile uses the second port of its shared strip.

\textbf{The four-list count.} Concatenate the lists in bottom, top, left, right order. Number the classes once, continuing across each change of face. Suppose a valid message must also give all four lengths, even when the terminals are already connected. Allow all partitions at a given layout and any total \(n\le192\). Give a failed job one separate message. There are \(\binom{n+3}{3}\) ways of putting three dividers among \(n\) entries, allowing empty lists. For each layout there are \(M(n)\) distinguishable possibilities. The exact number of messages is therefore \[
 L=1+\sum_{n=0}^{192}\binom{n+3}{3}M(n),\qquad 2^{902}<L<2^{903}.
\] The recurrence above gives both inequalities by integer arithmetic. In a fixed-width field we need 903 bits, or 113 whole bytes. We can order the messages first by total length, then by the four lengths, then by the position calculated above.

The lower bound survives a limit on the number of classes. Keep only \(n=192\) and partitions with at most 128 classes, counting even the two separate terminal classes against this allowance. Use the same recurrence for \(D_{128}\), setting \(D_{128}(0,b)=0\) for \(b>128\) and 1 otherwise. We still have \[
 \binom{195}{3}D_{128}(192,2)>2^{902}.
\]

Thus 903 bits are necessary in the abstract problem even with the restriction on the number of classes. For actual tiles this encoding gives an upper bound of 113 bytes for the crossing information, including all four lengths. A lower bound for tiles would have to take account of which partitions and continuations the geometry permits.

The shorter encoding discards the original group names and changes the cost of reading an individual entry. In the 256-byte format a sum of list lengths locates the sixth entry on the right of \(T\) at byte 68. In the shorter format, to recover that entry by the procedure above, we have to decode all preceding entries as well.

In \mbox{\texttt{paper/evidence/messages}} we encode and read back the lengths and crossing information in all \(8\,704\) sample entries of \hyperref[tilesec:D.3]{§D.3}. On the 13 small annuli of \hyperref[tilesec:1.5]{§§1.5} and \hyperref[tilesec:C.1]{C.1} we can also check the answers after each complete column. All 102 agree. Erasing the unmarked connections between faces in every report changes the final answer in just the case in \hyperref[tilefig:67]{Figure~53}. The CUDA timings in this paper all use the original report format.

\par\nobreak{\footnotesize\itshape\noindent\phantomsection\label{tileend:E.5}\hyperref[tilecall:E.5]{Back to \S4.8, p.~\pageref*{tilecall:E.5}}\par}

\clearpage
\markright{Appendix F. Lean formalisation}
\section{Appendix F. The mathematical statements in Lean}\label{tilesec:F}

\Needspace{16\baselineskip}
\par\addvspace{9pt}\phantomsection\label{tilesec:F.1}\nobreak
\addcontentsline{toc}{subsection}{F.1. From the lattice to the frontier}\nobreak
\hrule height .4pt\nobreak\vspace{3pt}\nobreak
{\noindent\small\textsc{Lean formalisation}\hfill\emph{\hyperref[tilecall:F.1]{Back to \S4.9, p.~\pageref*{tilecall:F.1}}}\par}\nobreak\vspace{-7pt}\nobreak
\subsection*{F.1. From the lattice to the frontier}

\hyperref[tileres:14]{Theorem~14} equates the final bit of the scan with the existence of a prime path across the full annulus. In \mbox{\texttt{formal/TileOp/Theorem.lean}} the scan uses the grid and the local reports. The definition of \mbox{\texttt{crossing}} uses only the primes, the two circles and the jump limit, with no tiling or restriction to an octant.

We prove the equivalence first for mathematical reports, then for their representation by 256-byte packets. Applying the result to a run requires evidence about the packets received and the computation performed on them.

\textbf{The mathematical reports.} In the namespace \mbox{\texttt{TileOp}}, the structure \mbox{\texttt{Annulus}} contains \(K,r,R,S\), where \(r\) and \(R\) stand for \(R_{\mathrm{in}}\) and \(R_{\mathrm{out}}\). It requires \(0<r<R\), \(K\ge0\) and both geometric conditions in \hyperref[tileeq:4.1]{(4.1)}. Lean expresses these conditions by integer comparisons. The function \mbox{\texttt{normSq}} gives the Gaussian norm. For nonnegative arguments \mbox{\texttt{SqrtSumLE\ x\ y\ z}} expresses \(\sqrt x\le\sqrt y+\sqrt z\).

For an annulus \mbox{\texttt{a}}, a family \mbox{\texttt{a.Reports}} includes the local data from which we form the reports. It supplies exact halo and strip bitmaps, the complete ordered strip components, their positions and a representative from each. The coordinate axes used for ordering agree on opposite faces. Local labels must distinguish different halo roots referenced by ports in one tile. In \mbox{\texttt{Theorem.lean}}, \mbox{\texttt{ideal}} constructs such a family from the mathematical prime sets. For \emph{any} such family \mbox{\texttt{A}}, \mbox{\texttt{exact\_verdict}} states \[
\mathtt{(a.scan\ A\ a.columns).span}\quad\Longleftrightarrow\quad
\mathtt{a.crossing}.
\] The bit is set if and only if a prime path crosses the full annulus. A set bit after a prefix of complete columns already suffices to prove a crossing (\mbox{\texttt{positive}}). If the bit is clear after the complete scan, every point reachable from zero has radius strictly less than \(R-\sqrt K\) (\mbox{\texttt{barrier}}).

\textbf{Joining local paths.} \mbox{\texttt{Gaussian.lean}} proves the classification of \hyperref[tilesec:1.1]{§1.1} from divisibility in the Gaussian integers. For \hyperref[tileres:1]{Lemma~1}, \mbox{\texttt{Local.lean}} treats bitmap rank, edge enumeration and the two component calculations. Opposite faces have the same ordered list of ports, even when their labels differ. This is \mbox{\texttt{Survey.face\_lists\_eq}} in \mbox{\texttt{Ports.lean}}.

\mbox{\texttt{Grid.lean}} and \mbox{\texttt{Towers.lean}} give the integer sections, row intervals and enumeration in \hyperref[tileres:2]{Lemma~2} and \hyperref[tileres:3]{Corollary~3}. For a prime common to two diagonal halos, \mbox{\texttt{corner\_transfer}} supplies the intermediate tile of \hyperref[tileres:4]{Lemma~4}. By \hyperref[tileres:5]{Lemma~5} the two endpoints of every permitted jump in the octant annulus lie in a common halo.

It follows that two represented primes are connected precisely when their ports are connected (\hyperref[tileres:6]{Lemma~6}, \mbox{\texttt{Survey.port\_prime\_iff}}). The first exit argument excludes a crossing in a group without a port. \mbox{\texttt{Host.lean}} gives the contraction to local groups and \mbox{\texttt{Radial.lean}} relates the integer tests to the collar definitions.

\textbf{The frontier after a partial scan.} After a column has been processed, a crossing may cease to meet the frontier. Its existence must still be recorded. In \mbox{\texttt{Frontier.lean}}, \mbox{\texttt{invariant}} identifies the connections and marks on the frontier with those induced by the processed graph. The bit records a crossing anywhere in that graph.

The region decided by a prefix of \(n>0\) columns extends to abscissa \(nS+C\), including the margin (\mbox{\texttt{scan\_corridor\_iff}} in \mbox{\texttt{Columns.lean}}). In \mbox{\texttt{LastColumn.lean}}, \mbox{\texttt{exact\_prefix}} gives a sufficient condition for this region to cover the whole octant annulus. In \hyperref[tileres:11]{Corollary~11} seven of eight columns already do so (\mbox{\texttt{seven\_of\_eight}}).

In general a zero bit at a cut does not give a negative answer for the whole annulus. In the first exercise at the end of \mbox{\texttt{Read.lean}} the bit is zero after three complete columns and one after the fourth. The second exercise replaces the complete column count \mbox{\texttt{a.columns}} in the negative hypothesis by an arbitrary natural number \(n\). The proof of confinement then lacks the required coverage.

\textbf{Confinement.} \mbox{\texttt{Folding.lean}} and \mbox{\texttt{Barrier.lean}} give \hyperref[tileres:12]{Lemmas~12} and \hyperref[tileres:13]{13}. The proof of \hyperref[tileres:13]{Lemma~13} in \hyperref[tilesec:4.7]{§4.7} looks back from a first visit to the outer collar. In Lean we proceed forwards by induction. The argument in \mbox{\texttt{strict\_barrier\_from}} applies to every starting vertex strictly inside the inner circle. In the absence of a crossing each new landing stays strictly below the outer collar. If the landing lies in the annulus, \mbox{\texttt{SafePrefix}} also supplies a path to it from an inner-collar prime. Each fresh entry starts such a path again.

For \(K\ge2\), starting at zero or at \(1+i\) gives the same set of nonzero destinations. This is \mbox{\texttt{origin\_iff\_seed}} in \mbox{\texttt{Barrier.lean}}. When \(K<2\) only zero is reachable from zero. See \mbox{\texttt{Boundary.lean}} for the two collar examples in \hyperref[tilesec:E.2]{§E.2} and \mbox{\texttt{Shift.lean}} for the five landings in \hyperref[tilesec:C.4]{§C.4}.

These proofs are independent of the general theorem in \hyperref[tilesec:1.3]{§1.3}. In \mbox{\texttt{Background.lean}} a separate argument assumes a uniform bound \(B\) on the number of primes in each component. Then \mbox{\texttt{origin\_radius}} bounds the distance attainable from zero by \(B\sqrt K\) and \mbox{\texttt{crossing\_width}} bounds the width of any annulus admitting a crossing by \((B+1)\sqrt K\). The same file proves the graph reductions behind the earlier searches in \hyperref[tilesec:2]{§2}, including \mbox{\texttt{BFS.run\_exact}} for the two most recent levels, \mbox{\texttt{band\_exact}} for the moving band and \mbox{\texttt{MSF.threshold\_iff}} for a minimum spanning forest.

\textbf{The size of a column and its frontier.} \mbox{\texttt{Height.lean}} proves the upper bound of \hyperref[tileres:15]{Theorem~15} and the three numerical maxima. \mbox{\texttt{HeightSharp.lean}} proves that the bound can be attained at arbitrarily large radii. At inner radius \(80\,000\,000\), width \(15\,782\) and tile side 256, exactly three columns have height 90. They are numbered \(220\,563\), \(220\,564\) and \(220\,565\) from zero (\mbox{\texttt{calibration\_height\_iff}} in \mbox{\texttt{ThreeColumns.lean}}). For \hyperref[tileres:16]{Proposition~16}, \mbox{\texttt{LiveBound.lean}} proves that two representatives on the right strip within one jump of each other already belong to the same class and gives the counts in \hyperref[tilesec:E.4]{§E.4}. \mbox{\texttt{LivePorts.lean}} bounds the number of entries, including repeated labels.

\textbf{Information at a cut.} In \hyperref[tilesec:E.5]{§E.5} we allow every undirected continuation on the named contacts and two terminals. In \mbox{\texttt{Interface.lean}}, \mbox{\texttt{terminals}} relates a crossing to a path between the two terminals. The theorem \mbox{\texttt{project}} replaces excursions into the processed graph by connections in its partition at the cut. By \mbox{\texttt{observations}}, two processed graphs give the same answer for every continuation exactly when both have already joined the terminals or their partitions of the shared names agree. The interiors may have different vertex sets.

\begingroup\spaceskip=3.62pt plus 2.05pt minus 1.47pt In \mbox{\texttt{TwoContacts.lean}}, \mbox{\texttt{enough}} and \mbox{\texttt{necessary}} check the eleven possibilities for two contacts, and \mbox{\texttt{bits}} gives the exact fixed width of four bits. The independent calculation in \mbox{\texttt{paper/evidence/interface}} tries all \(64\times64\) pairs of simple graphs on the four names. For an arbitrary number of contacts, \mbox{\texttt{sharp}} in \mbox{\texttt{Messages.lean}} gives the least number of messages, \mbox{\texttt{formula}} gives the count in \hyperref[tilesec:E.5]{§E.5} and \mbox{\texttt{fixed\_width}} the cost in bits.\par\endgroup

\mbox{\texttt{read\_rank}} and \mbox{\texttt{write\_back}} in \mbox{\texttt{Numbering.lean}} prove that numbering and decoding a partition are inverse operations. In \mbox{\texttt{formal/farm/Farm.lean}}, \mbox{\texttt{five\_bytes}} checks that the two five-byte numbers in \hyperref[tilesec:E.5]{§E.5} reproduce every equality between names in the respective recorded lists. For every further join on these names, \mbox{\texttt{all\_joins}} gives the same verdict. In \mbox{\texttt{FourLists.lean}}, \mbox{\texttt{capacity}} checks the 903-bit bound including the four lengths and the failure symbol. The lower bound survives the 128-class restriction in \mbox{\texttt{limit\_128}}. These counts allow partitions and continuations which the geometry of a tile may exclude.

\textbf{Connections between faces.} Take \(K=4\), \(S=5\) and radii 45 and 57. In \mbox{\texttt{ThreeRows.lean}}, \mbox{\texttt{three}} gives a crossing through three rows of tiles and \mbox{\texttt{neutral}} checks the unmarked middle group. By \mbox{\texttt{endpoints}}, every octant crossing joins \((23,40)\) to \((20,53)\). No two consecutive rows of halos contain both endpoints, even if the intermediate primes may lie outside those rows (\mbox{\texttt{split\_fails}}).

In \mbox{\texttt{Faces.lean}}, \mbox{\texttt{lost}} shows that the crossing disappears if we keep all matches, marks and equalities within a face but omit comparisons between different faces of every tile. Restoring just the comparison supplied by the jump from \((20,47)\) to \((20,49)\) suffices (\mbox{\texttt{restore}}). There is another route if we omit such comparisons on tile \((4,9)\) alone and keep every other report intact (\mbox{\texttt{detour}}).

\textbf{The 256-byte representation.} We now replace the local reports by packets of bytes and perform the collar tests with machine words. The theorem \mbox{\texttt{word\_complete}} gives the crossing equivalence for the decoded packets constructed in this model. In addition to the geometry and valid mathematical reports it requires \[
K\le40,\qquad K\le r^2,\qquad
R<S\left\lfloor\frac{2^{31}-1-C}{S}\right\rfloor .
\] The last condition, \mbox{\texttt{Sieve.Supported}}, keeps the signed halo coordinates in range. In \mbox{\texttt{HaloGuard.lean}}, \mbox{\texttt{all\_halos\_fit\_iff}} proves necessity as well as sufficiency for this purpose. At \(S=256\), \(C\le6\) it gives \(R\le2\,147\,483\,391\). The predicate \mbox{\texttt{prior}} records whether the earlier operations succeeded at a tile. It must hold at every tile. The four face lists together must use at most 192 positions, with at most 128 retained groups. \mbox{\texttt{Thickness.lean}} also checks that the rounded width condition in the application implies the exact inequality in \hyperref[tileeq:4.1]{(4.1)}.

\textbf{A recorded answer.} The proposition \mbox{\texttt{Reported}} asserts agreement with a scan of valid reports in correctly ordered batches. To derive it by \mbox{\texttt{reported\_of\_packets}} we need \(K\le r^2\). At each address in the processed prefix the received bytes must agree with the mathematical packet and the status must indicate success. The recorded bit must agree with the scan of the decoded packets. In particular \mbox{\texttt{lower36\_bound}} and \mbox{\texttt{selected40\_bound}} in \mbox{\texttt{Theorem.lean}} take the respective complete negatives as hypotheses. The evidence for those negatives comes from the computations.

\textbf{The primality tests.} For equality with the prime graph, \mbox{\texttt{Sieve.tile\_iff}} requires supported coordinates, \(r\ge100\), correct residue roots and a correct final primality decision on its domain. That domain consists of odd integers \(100<n<2^{63}\) with no prime divisor from 3 through 41. For \(R\ge100\), \mbox{\texttt{sharp\_inner\_radius}} in \mbox{\texttt{SieveEdge.lean}} shows that the lower limit 100 on \(r\) is sharp for correctness at every representable site. For row lengths 267 and 269, \mbox{\texttt{CudaBarrett.lean}} and \mbox{\texttt{CudaRow.lean}} account for the residue calculations and all 288 bits in the nine output words, including the padding, given the specified tables.

For confinement a weaker guarantee suffices. We may include extra vertices provided we keep every prime and every permitted jump between primes. Every prime path then remains a path in the enlarged graph, so a negative answer there rules out a prime crossing (\mbox{\texttt{NoMiss.lean}}).

In \mbox{\texttt{CudaMontgomery.lean}}, \mbox{\texttt{Input.masks}} relates the word model of both strong tests to the resulting bitmaps. For each ordinary prime \(p\le10\,000\) with \(p\equiv1\pmod4\), \mbox{\texttt{Sieve.ValidRoots}} requires the smaller positive root \(r_p\), satisfying \(0<2r_p<p\) and \(r_p^2\equiv-1\pmod p\). The second table must contain positive 16-bit witnesses. Given these tables, the three numerical restrictions above, \(r\ge100\), correct accepted packets for the enlarged graph and a negative final bit, \mbox{\texttt{Input.barrier}} gives the same strict bound for the origin component of genuine primes.

The check on the actual entries is separate. From \mbox{\texttt{formal}} run \mbox{\texttt{python3\ -B\ table/replay.py}}. The file \mbox{\texttt{table/Table.lean}} defines \mbox{\texttt{referenceInput}} by combining a proved search for the roots with the \(262\,144\) entries read from the two headers. The theorem \mbox{\texttt{keeps\_primes}} proves that every prime in the test domain passes.

The axis prime \((0,103)\) illustrates why the witnesses must be positive. It uses the entry 111 in slot \(233\,033\). Replace 111 by 206. Since \(206\ge103\), the routine reduces the base modulo 103, obtains zero and accepts. If we put zero in the slot directly, the routine skips the reduction. Every power it tests is then zero and we lose the prime. The theorem \mbox{\texttt{one\_word}} checks both changes.

The upper bound on the modulus matters too. Take the point \[
p=(1\,576\,450\,879,3\,995\,190\,446),\qquad N(p)=2^{64}-59.
\] In \mbox{\texttt{OutsideDomain.lean}} we check both that \(N(p)\) is prime and that the model of the arithmetic rejects it at base two, before using the table.

\textbf{A separate CPU calculation.} The independent check of three negative answers in \hyperref[tilesec:D.4]{§D.4} uses a sieving limit of \(4\,096\) and a Fermat test to base two for off-axis candidates. In \mbox{\texttt{Overgraph.lean}}, \mbox{\texttt{coverage}} gives the inclusion of the prime vertices. The theorems \mbox{\texttt{wide36}}, \mbox{\texttt{lower36}} and \mbox{\texttt{selected40}} require an upper bound on the norm of every vertex reached from the inner collar in that larger graph. The bound must lie strictly below the threshold for the outer collar. To use the maximum found by the search we must account for every reached vertex.

To check the cuts between pieces separately, assign a common representative to the vertices of each local group. At each cut list the representatives of all incident groups. To pass from one cut to another a walk must use a group on both lists. If no representative occurs on two lists, a walk can use at most one distinct cut, possibly many times (\mbox{\texttt{of\_labels}} and \mbox{\texttt{below\_iff}} in \mbox{\texttt{Separate.lean}}). We can then check the bound within the pieces and at one cut at a time. The computation must supply complete lists. The theorem \mbox{\texttt{two\_cuts}} gives a three-vertex counterexample if we drop the condition on the representatives.

\textbf{Checking the proofs.} The accompanying \mbox{\texttt{formal/Read.lean}} collects the statements in the order of the argument. From the \mbox{\texttt{formal}} directory, run \mbox{\texttt{python3\ -B\ check.py\ -\/-statements}} with Lean 4.22.0. The script builds the library in an empty directory with trust level zero. It checks the axiom dependencies of the indexed declarations, allowing only propositional extensionality, classical choice and soundness of quotient types. The option \mbox{\texttt{-\/-verbose}} shows the dependencies by declaration. The witness table, the pair of recorded reports and the two complete walks in \hyperref[tilesec:C.3]{§C.3} have separate checks.

The proofs concern the operations defined in the model. The compiler's translation, the contents of device memory, concurrent execution and the transfer of the answers remain outside it.

\par\nobreak{\footnotesize\itshape\noindent\phantomsection\label{tileend:F.1}\hyperref[tilecall:F.1]{Back to \S4.9, p.~\pageref*{tilecall:F.1}}\par}

\Needspace{7\baselineskip}
\par\addvspace{9pt}\phantomsection\label{tilesec:F.2}\nobreak
\addcontentsline{toc}{subsection}{F.2. Two complete small computations}\nobreak
\hrule height .4pt\nobreak\vspace{3pt}\nobreak
{\noindent\small\textsc{Lean formalisation}\hfill\emph{\hyperref[tilecall:F.2]{Back to \S4.9, p.~\pageref*{tilecall:F.2}}}\par}\nobreak\vspace{-7pt}\nobreak
\subsection*{F.2. Two complete small computations}

In \hyperref[tilesec:1.5]{§1.5} we could cross at outer radius 47 but not at 48. In \hyperref[tilesec:3.2.5]{§3.2.5} we followed two reports. Here we check both complete scans in Lean. Take \(K=4\), \(S=5\) and inner radius 35. At outer radii 47 and 48 we have the same nine starting primes in the octant, seven of them outside the component of the origin. Each grid has seven columns. The first has 28 tiles, the second 30.

\begin{figure}
\centering
\includegraphics[width=1\linewidth,height=\textheight,keepaspectratio]{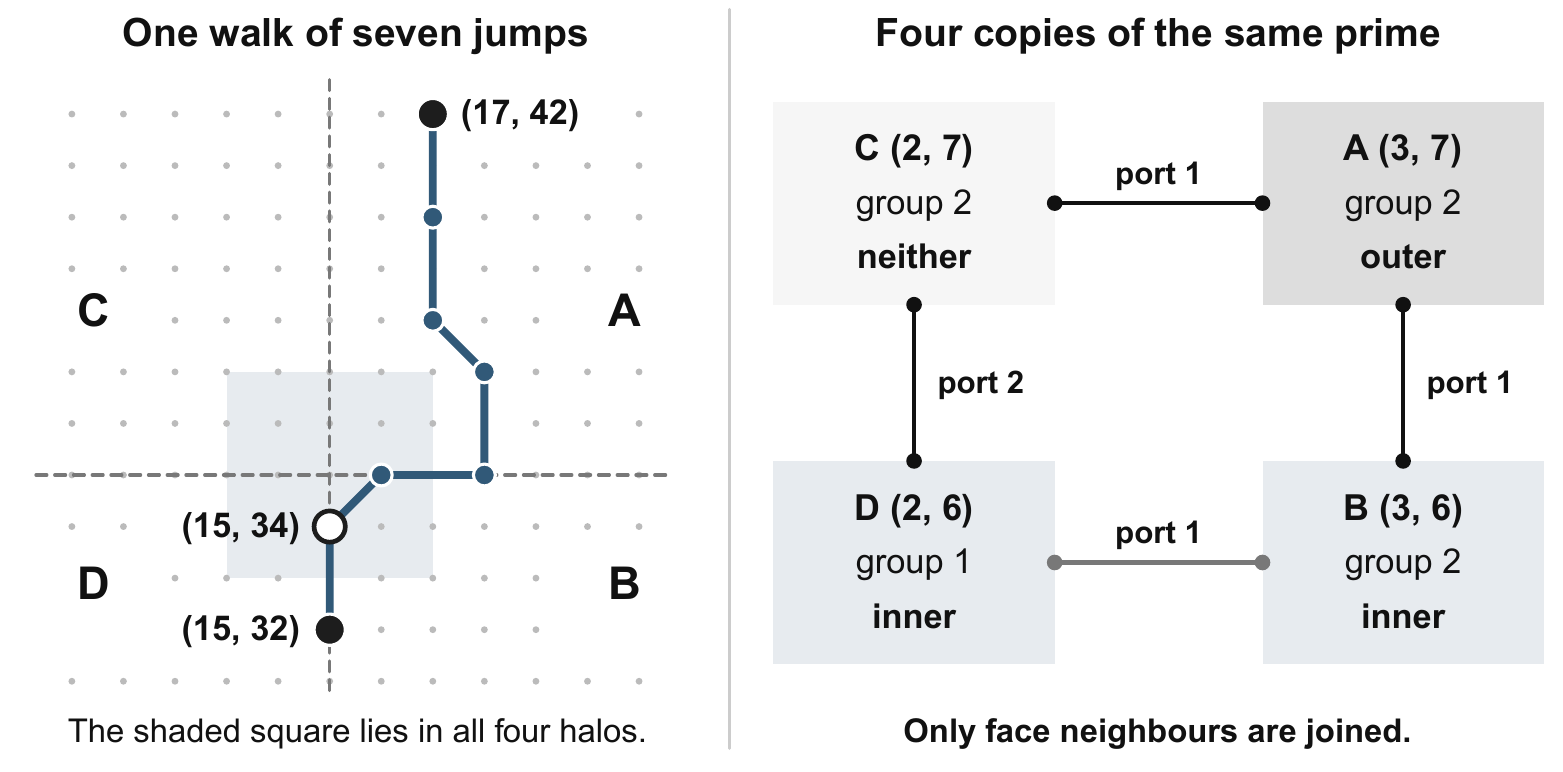}
\caption{At left, the seven-jump walk uses the first shared port of \(B\) and \(A\). The dashed lines meet at \((15,35)\). At right, each tile shows the group containing \((15,34)\) and the ports containing this prime. The alternative \(D,C,A\) uses two face matches through \(C\) without an extra jump.}
\label{tilefig:62}
\end{figure}

At 47 a single walk suffices to prove a crossing. The proof checks the seven jumps from \((15,32)\) to \((17,42)\) in \hyperref[tilefig:62]{Figure~54}. In \mbox{\texttt{Surveys.lean}}, \mbox{\texttt{Recovery.seven}} and \mbox{\texttt{at\_least\_seven}} also show that this walk is shortest in the union of the two clipped halos used to recover it in \hyperref[tilesec:B.2.4]{§B.2.4}.

At 48 we must exclude every crossing. The proof checks all 71 primes of the octant annulus. A list of 34 primes contains every start, every listed prime is reachable, and no permitted jump leads from a listed prime to an unlisted prime in the octant annulus. The largest norm on the list is \(2\,053<46^2\), so the outer collar is never reached.

\textbf{The packed reports.} At these radii the large-radius sieve is outside its domain. We form the masks from the exact prime sets and take the operations preceding packing to have succeeded. To apply the result for the 256-byte representation we must still check the two capacity limits.

The halo has \(10\times10\) sites. Split it into 25 squares of \(2\times2\) sites. Any two sites in the same square are at squared distance at most 2. All the primes in that square therefore belong to one halo group and those in any one face strip to at most one port of that strip. Thus there are at most 25 halo groups and \(4\cdot25\) ports, within the respective limits of 128 and 192. Applying \mbox{\texttt{word\_complete}} now gives the two packed verdicts, \mbox{\texttt{packed\_span}} and \mbox{\texttt{packed\_moat}} in \mbox{\texttt{FourCut.lean}}.

\textbf{The reports needed for a crossing.} At 47 let the host use any subset of the 28 reports. It identifies groups by their labels within each tile and matches ports whenever it has both reports on a common face. Four particular tiles determine whether this procedure can establish a crossing. They all contain \((15,34)\) in their halos (\hyperref[tilefig:62]{Figure~54}).

Write \(A,B,C,D\) for the presence of the reports from tiles \((3,7),(3,6),(2,7),(2,6)\) respectively. The host can establish a crossing exactly when \[
A\land\bigl(B\lor(C\land D)\bigr).
\] In \(A\) the group reaches the outer collar. In \(B\) and \(D\) it reaches the inner collar. The host can join \(A\) directly to \(B\). The diagonal pair \(A,D\) has no common face, but \(C\) supplies the two matches required to join them.

Adding a correct report cannot undo a connection. This reduces the \(2^{28}\) possible tests to five. The two subsets \(\{A,B\}\) and \(\{A,C,D\}\) suffice. Now take all reports except \(A\), all except \(B,C\), and all except \(B,D\). Each of these three collections fails. Every subset contains one of the two successful collections or lies inside one of the three unsuccessful ones.

Five choices among the four displayed reports work. The remaining 24 reports are arbitrary, giving \(5\cdot 2^{24}=83\,886\,080\) successful subsets. In \mbox{\texttt{Latch.lean}} the declaration named \mbox{\texttt{which}} requires correct bytes only at the addresses used. For complete columns processed in order, \mbox{\texttt{latch}} gives the first positive on finishing column 3, the fourth column. Failure to join the marks with a subset alone gives no negative answer for the whole annulus.

\textbf{Moving the outer circle.} When the radius increases from 47 to 48, tiles \(C\) and \(A\) retain exactly the same halo primes and jumps (\mbox{\texttt{unchanged}} in \mbox{\texttt{Letters.lean}}). The theorem \mbox{\texttt{facing}} identifies the ten shared primes in ports of sizes 2, 6 and 2. The change is in the outer marks. Only byte 212 of each report changes, from 4 to 0 on the left and from 10 to 0 on the right (\mbox{\texttt{single\_byte}}).

\textbf{Errors in the local data.} Consider the graph in our octant. At outer radius 47, deleting the edge from \((17,40)\) to \((17,42)\) removes every crossing in this graph. The deletion is made in the graph itself. Losing just one copy of an edge surveyed by several tiles need have no such effect. At radius 48, admitting the composite site \((19,42)\) produces a crossing even if the final landing must be prime. Both assertions are checked in \mbox{\texttt{FourLoss.lean}}. In the misaligned example of \hyperref[tilefig:21]{Figure~22}, \mbox{\texttt{Slide.false\_positive}} in \mbox{\texttt{Slide.lean}} shows how matching by position can give a false crossing when the strips differ.

A separate example tests the restriction on the sieve. At \(K=36\) and radii 48 and 450 there are \(8\,948\) primes in the octant annulus (\mbox{\texttt{SmallCounts.lean}}). The true graph admits a 75-jump crossing, yet sieving outside the prescribed domain eliminates all 40 possible starts (\mbox{\texttt{LostCrossing.lean}}). \mbox{\texttt{OracleRange.lean}} checks the boundary-interval arithmetic and the example with \(1+i\) in \hyperref[tilesec:C.4]{§C.4}.

\textbf{A crossing beyond the reach of the origin.} At \(K=4\) the annulus from radius 46 to 58 admits the walk of \hyperref[tilesec:1.5]{§1.5}. In \mbox{\texttt{Illustrations.lean}} the minimum squared distance from the origin component to the six primes of the walk is 8. In particular, no prime of that walk is reachable from zero. \mbox{\texttt{Four.lean}} proves the crossing, including its packed verdict, and the maximum distance attainable from the origin at \(K=4\). For the twelve translated annuli of width 12 in \hyperref[tilesec:C.1]{§C.1}, see \mbox{\texttt{packed\_pattern}} in \mbox{\texttt{FixedWidth.lean}}.

\textbf{Two reports from the device.} For the two full-size neighbours of \hyperref[tilesec:3.2.3]{§3.2.3} we can check all 512 recorded bytes. From \mbox{\texttt{formal}} run \mbox{\texttt{python3\ -B\ farm/replay.py}}. In \mbox{\texttt{farm/Farm.lean}} the statement \mbox{\texttt{matching}} identifies the prime sets on both sides of each of the 16 shared positions. At position 6 the representative is \((20\,000\,001,70\,207\,030)\) on both sides. Its local indices are 542 and 540, its roots 5 and 174, and its reported labels 5 and 19 (\mbox{\texttt{six}}). The statement \mbox{\texttt{combined}} proves that the union of the two halos connects the representatives of ports 5 and 7, although each halo taken separately fails to connect them.

Two details of the underlying prime lists illustrate the checks. In the same file, \mbox{\texttt{first\_dot}} verifies the first prime and \mbox{\texttt{gap}} justifies the omission of \((19\,999\,887,70\,207\,028)\). The point survives the small sieve, but its norm factors as \(72\,551\,933\cdot73\,451\,141\) (\mbox{\texttt{sieve\_survivor}} and \mbox{\texttt{factor}}). In \mbox{\texttt{tie}}, positions 13 and 14 along the bottom of \(T\) have the same first coordinate in the ordering key, 133. Their second coordinates, \(-4\) and \(4\), decide their order.

For a sample of many tiles the choice of addresses also matters. In \hyperref[tilesec:C.4]{§C.4}, for fixed radii, seed and sampling class, \mbox{\texttt{inverse\_rank}} in \mbox{\texttt{SampleRank.lean}} recovers both signed coordinates from a rank under the revised rule. This excludes ties. The number of different columns selected is still a measurement.

\textbf{Local groups and their composition.} A port can inherit a mark from a prime elsewhere in its halo group. For the 50 primes of \hyperref[tilefig:11]{Figure~11}, \mbox{\texttt{Worked.lean}} checks the 110 edges, the two components and this inheritance by a port containing no marked prime. In \mbox{\texttt{Examples.lean}}, \mbox{\texttt{four\_rows}} checks the column of \hyperref[tilefig:23]{Figure~28} and \mbox{\texttt{after\_C}} checks the result of combining the three reports of \hyperref[tilefig:22]{Figure~24}.

\textbf{One change of tile.} For two neighbouring tiles we can characterise exactly when every connection from one to the other can be made with just one change of tile. In a matrix mark \((i,j)\) when left group \(i\) and right group \(j\) share a port. The condition is that three marked corners of any rectangle imply the fourth (\mbox{\texttt{Handover.once}} in \mbox{\texttt{Interface.lean}}). The three corners give a walk, and the fourth shortens three changes of tile to one. Repeating this reduction proves sufficiency. If the fourth corner is missing, the three others already give a counterexample.

\par\nobreak{\footnotesize\itshape\noindent\phantomsection\label{tileend:F.2}\hyperref[tilecall:F.2]{Back to \S4.9, p.~\pageref*{tilecall:F.2}}\par}

\Needspace{15\baselineskip}
\par\addvspace{9pt}\phantomsection\label{tilesec:F.3}\nobreak
\addcontentsline{toc}{subsection}{F.3. Counting each reachable prime once}\nobreak
\hrule height .4pt\nobreak\vspace{3pt}\nobreak
{\noindent\small\textsc{Lean formalisation}\hfill\emph{\hyperref[tilecall:F.3]{Back to \S6.2.1, p.~\pageref*{tilecall:F.3}}}\par}\nobreak\vspace{-7pt}\nobreak
\subsection*{F.3. Counting each reachable prime once}

A prime may occur in four halos. The count in \hyperref[tilesec:6.2]{§6.2} must include exactly one copy if the prime is reachable from zero, and none otherwise. We first identify the set to be counted, then assign each contribution to a tile and to a column of the scan.

\textbf{The starting disk.} At \(K=32\) all 693 primes in the octant through squared radius \(11\,375\) are reachable from zero (\mbox{\texttt{Source32Data.lean}}). Of these, 634 lie strictly inside radius 101 and 59 form the inner collar. In \mbox{\texttt{Collar32.lean}}, \mbox{\texttt{one\_label}} places all 59 in one group of the first tile.

Every annular path from one of these 59 primes can be prefixed by a path from zero. Conversely, if there is no crossing from 101 to \(2\,823\,061\), a walk from zero stays inside the outer circle. If it ends in the annulus, its last entry supplies an inner-collar prime. Thus the reachable octant primes are the disjoint union of the 634 in the smaller disk and the annular primes reachable from the inner collar (\mbox{\texttt{split}} in \mbox{\texttt{Source32.lean}}).

\textbf{Ownership.} The rule in \mbox{\texttt{Source32.lean}} assigns each annular prime \((a,b)\) to tile \((\lfloor a/S\rfloor,\lfloor b/S\rfloor)\). For \(S=256\) and outer radius at most \(2\,823\,061\), \mbox{\texttt{unpack}} recovers the norm from the 64-bit value. Add the two eight-bit offsets to the lower-left corner of the owning tile to recover the coordinates. The comparison of packed values preserves the order by norm (\mbox{\texttt{packed\_le}}).

For \(P=(256,261)\), \mbox{\texttt{Surveys.lean}} checks the four tiles of \hyperref[tilefig:63]{Figure~32}. Tile \((1,0)\) contains \(P\) in two strips and owns no prime at all. Tile \((1,1)\) owns \(P\) and records offsets 0 and 5.

\textbf{Retiring a class.} A later column may still connect an unmarked class to the inner collar. We retire the class when it has no right port facing an active tile in the next column. Its contribution then enters the total if the class has an inner mark. A group with an inner mark and no ports contributes in its own column. This is the earliest safe retirement. The crossing compositor (\hyperref[tilesec:B.1]{§B.1}) keeps even exposed right ports until the next compaction. No future match can use them.

\mbox{\texttt{Retirement.lean}} follows the contribution of a group as its class joins others. In \mbox{\texttt{Streaming.lean}}, \mbox{\texttt{point\_once}} and \mbox{\texttt{point\_unique}} identify exactly one column in which each reached prime is counted. The theorem \mbox{\texttt{census}} gives the count and maximum for the annular calculation.

\Needspace{26\baselineskip}
\textbf{What does the final maximum establish?} At outer radius \(2\,823\,061\) the first integer satisfying the outer norm test is \(7\,969\,641\,470\,464\). By \mbox{\texttt{criterion32}}, the maximum norm reached from the inner collar lies strictly below this threshold if and only if the annular answer is negative. To apply \mbox{\texttt{replay32}} we supply four facts.

\begin{enumerate}
\def\labelenumi{\arabic{enumi}.}
\tightlist
\item
  Each ordinary report agrees with the mathematical packet and passes its status check.
\item
  Each pair of tile and label occurs once in the companion table, including the empty slots among the 128 slots per tile. Each entry gives the correct count and maximum for the primes owned by that group.
\item
  At each step the reduction uses one representative per live class.
\item
  The maximum returned by the reduction is \(7\,969\,636\,944\,389\).
\end{enumerate}

These four facts imply a negative answer and identify a farthest reachable prime. For the count in the whole octant we add the 634 primes strictly inside radius 101. Given also the measured annular count \(103\,711\,267\,960\), \mbox{\texttt{Streaming.recorded32}} in \mbox{\texttt{Recorded32.lean}} gives \(103\,711\,268\,594\) reachable primes in the octant and identifies \((1\,879\,505,2\,106\,442)\) as the unique farthest one there.

\textbf{Bits per prime.} \mbox{\texttt{ReportCount.jobs}} derives the \(47\,772\,405\) tiles from the grid alone. For the denominator we need all primes in the octant annulus, including those unreachable from zero. Write \(\pi_j(x)\) for the number of ordinary primes up to \(x\) congruent to \(j\) modulo 4. Given \(\pi_1(2\,823\,061^2)=138\,994\,558\,173\) and \(\pi_3(2\,823\,061)=102\,566\) as in \hyperref[tilesec:D.5]{§D.5}, \mbox{\texttt{ReportCount.traffic}} checks the denominator, both report volumes and their quotients in bits per prime, truncated to seven decimal places.

In \mbox{\texttt{OctantCount.lean}}, \mbox{\texttt{disk\_count}} proves the formula for \(G(x)\), the number of octant primes of norm at most \(x\). At the cutoff \(L\) of \hyperref[tilesec:D.5]{§D.5}, \mbox{\texttt{next\_iff}} identifies the unique octant prime with norm in \((L,L+24]\). Thus \mbox{\texttt{increment}} gives \(G(L+24)=G(L)+1\) without evaluating either large count.

\textbf{The independent disk calculation.} For the search from \(1+i\), \mbox{\texttt{Whole32.from\_strips}} requires correct factor and root tables, the specified partition into strips and correct local labels. The selected groups must be exactly those connected to \(1+i\), each counted once with its correct count and maximum. Given a maximum below the same threshold and a prime attaining it, we recover the count and a farthest prime of the origin component. In both calculations the execution supplies the local data and the measured totals.

\par\nobreak{\footnotesize\itshape\noindent\phantomsection\label{tileend:F.3}\hyperref[tilecall:F.3]{Back to \S6.2.1, p.~\pageref*{tilecall:F.3}}\par}

\Needspace{37\baselineskip}
\par\addvspace{9pt}\phantomsection\label{tilesec:F.4}\nobreak
\addcontentsline{toc}{subsection}{F.4. The cost of visiting a port representative}\nobreak
\hrule height .4pt\nobreak\vspace{3pt}\nobreak
{\noindent\small\textsc{Lean formalisation}\hfill\emph{\hyperref[tilecall:F.4]{Back to \S7.4, p.~\pageref*{tilecall:F.4}}}\par}\nobreak\vspace{-7pt}\nobreak
\subsection*{F.4. The cost of visiting a port representative}

In \hyperref[tilesec:7.4]{§7.4} we changed the set of permitted landings. Here we keep the prime graph and the endpoints fixed. A representative determines the position of a port in a list. Requiring the walk to visit that particular prime can cost two extra jumps.

Take the two adjacent tiles of \hyperref[tilefig:17]{Figure~17} at \(K=36\). The first connects ports \(P_5\) and \(P_6\), the second \(P_6\) and \(P_7\). We fix the representatives of \(P_5\) and \(P_7\) as our endpoints. In the coordinates of the drawing they are \((-1,38)\) and \((3,74)\). The representative of \(P_6\) is \(R=(1,54)\). Add \((20\,000\,000,70\,206\,976)\) to recover the original coordinates.

\begin{figure}
\centering
\includegraphics[width=.96\linewidth,height=\textheight,keepaspectratio]{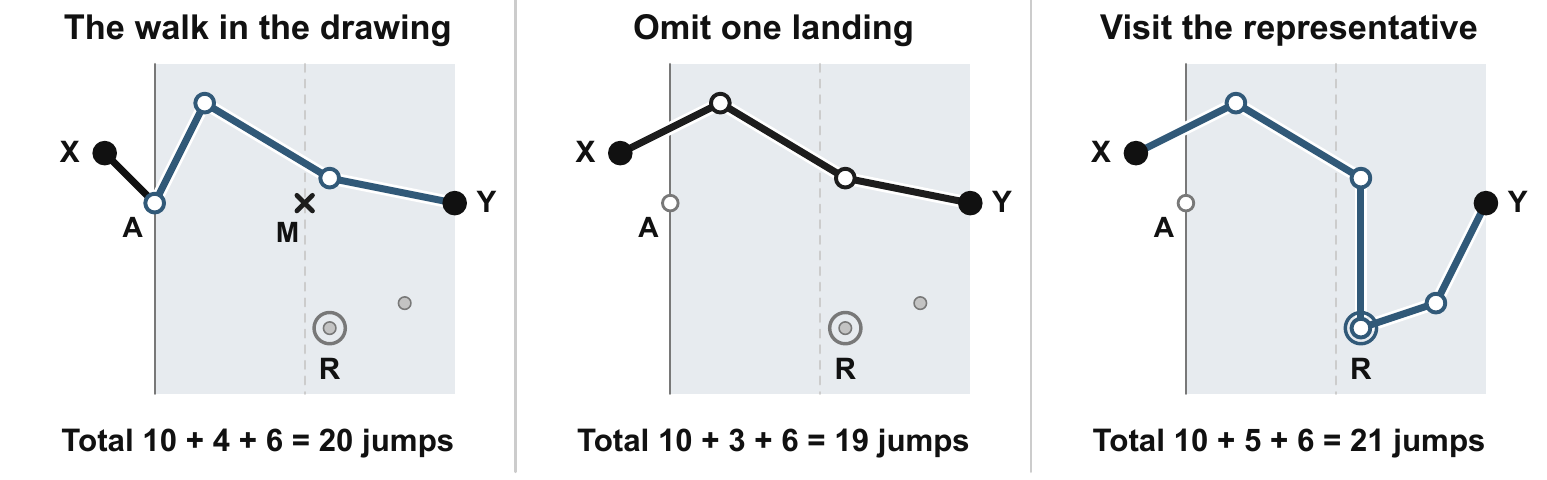}
\caption{We vary the walk from \(X\) to \(Y\). Each total includes ten jumps before \(X\) and six after \(Y\). The shading shows the common strip, the ring the representative of \(P_6\) and the cross the missing midpoint.}
\label{tilefig:68}
\end{figure}

The walk in \hyperref[tilefig:17]{Figure~17} takes twenty jumps. The first ten bring us to \(X=(-8,61)\) and the last six start at \(Y=(6,59)\). In between we jump from \(X\) to \(A=(-6,59)\) and take three more jumps within \(P_6\) to reach \(Y\) (\hyperref[tilefig:68]{Figure~55}).

The distance from \(A\) to \(Y\) is twelve. Two jumps of length at most six would require a landing at the midpoint \(M=(0,59)\). Its actual coordinates \((20\,000\,000,70\,207\,035)\) are both divisible by five.

We can, however, omit \(A\) altogether. From \(X\) we jump straight to \((-4,63)\), at squared distance \(4^2+2^2=20\), then to \((1,60)\) and on to \(Y\). This gives nineteen jumps in all. If we require a visit to \(R\), we can go from \((1,60)\) to \(R\), then to \((4,55)\) and on to \(Y\). It takes thirteen jumps to reach \(R\) and eight to finish.

\textbf{Lower bounds in the full plane.} Search from each endpoint to a depth of nine jumps, allowing every Gaussian prime in the plane. Including the starting points, we obtain lists of 52 and 45 primes. They have no prime in common. Any walk of at most eighteen jumps would have a point on both lists. Thus nineteen jumps are necessary and sufficient.

Repeat the test from the start and \(R\) with allowances of nine and three jumps. The lists of sizes 52 and 18 are disjoint. From \(R\) and the finish the allowances of three and four give disjoint lists of sizes 18 and 14. Hence the two parts require at least thirteen and eight jumps respectively. Visiting the representative raises the minimum from nineteen to twenty-one.

In \mbox{\texttt{farm/Bridge.lean}}, \mbox{\texttt{next\_point}} accounts for every possible landing up to the required depths. The statements \mbox{\texttt{picture}}, \mbox{\texttt{three}}, \mbox{\texttt{shortcut}} and \mbox{\texttt{with\_name}} check the walks and bounds. The independent check in \mbox{\texttt{paper/evidence/bridge}} uses primality certificates for 97 sites and a proper divisor for each of \(2\,609\) excluded norms.

\par\nobreak{\footnotesize\itshape\noindent\phantomsection\label{tileend:F.4}\hyperref[tilecall:F.4]{Back to \S7.4, p.~\pageref*{tilecall:F.4}}\par}

\clearpage

\markright{Global Connectivity in Implicit Graphs}
\section{Figures}\label{tileindex}
\begingroup
\small
\setlength{\parskip}{0pt}
\linespread{1.0}\fontsize{10pt}{11pt}\selectfont
\maprow{tilefig:1}{1}{Gaussian primes on a square lattice}
\maprow{tilefig:2}{2}{Eight images of a Gaussian prime}
\maprow{tilefig:3}{3}{A permitted jump and an excessive jump}
\maprow{tilefig:4}{4}{Schematic comparison at a fixed jump limit}
\maprow{tilefig:5}{5}{Selecting collars and testing for a crossing}
\maprow{tileexample}{}{\emph{Worked example.} An annular crossing beyond the reach of the origin}
\maprow{tilefig:6}{6}{Three successive expansions of a schematic graph}
\maprow{tilefig:7}{7}{Five stages of a synthetic radial scan}
\maprow{tilefig:8}{8}{Thresholding a minimum spanning tree}
\maprow{tilecertificates}{}{\emph{Two certificates.} A walk and a set with no exit}
\maprow{tilefig:9}{9}{A crossing in the annular octant}
\maprow{tilefig:10}{10}{Overlapping surveys on aligned plots}
\maprow{tilefig:11}{11}{From one halo to a compact report}
\maprow{tilefig:12}{12}{Two jobs independently construct matching ports}
\maprow{tilefig:13}{13}{Generating the Gaussian primes in one tile}
\maprow{tilefig:14}{14}{Bitmap rank lookup for one Gaussian prime}
\maprow{tilefig:15}{15}{Backward neighbours and final component records}
\maprow{tilefig:16}{16}{The shared strip and its three ordered ports}
\maprow{tilefig:17}{17}{Matching three ports across two halos}
\maprow{tilefig:18}{18}{The top port inherits a collar mark}
\maprow{tilefig:19}{19}{Three shared ports and two tile reports}
\maprow{tilefig:75}{20}{Which squares do we keep?}
\maprow{tilefig:20}{21}{From the annular octant to 24 jobs}
\maprow{tilefig:21}{22}{A false crossing after sliding one tile}
\maprow{tilepass}{}{\emph{Two neighbouring tiles.} A path through three shared ports}
\maprow{tilefig:51}{23}{Matching ports in three schematic reports}
\maprow{tilefig:22}{24}{Frontier compaction in the three-report example}
\maprow{tilefig:72}{25}{Four equivalent crossing tests and the strict bound}
\maprow{tilefig:76}{26}{From a square of the grid to its local graph}
\maprow{tilefig:73}{27}{The sixth port in two adjacent tiles}
\maprow{tilefig:23}{28}{Integer occupancy and corner transfer}
\maprow{tilefig:24}{29}{An unmarked class can complete a crossing}
\maprow{tilefig:25}{30}{Extracting a crossing from a route with inward steps}
\maprow{tilefig:26}{31}{Six scans as both circles move}
\maprow{tilefig:63}{32}{Four halos, one owner}
\maprow{tilefig:78}{33}{A compulsory detour}
\maprow{tilefig:69}{34}{Would 112 port slots have sufficed for the K40 scan?}
\maprow{tilefig:79}{35}{How many starts still work?}
\maprow{tilefig:80}{36}{The last merger}
\maprow{tilefig:83}{37}{Two ways to lose a crossing component}
\maprow{tilefig:81}{38}{What two walks can certify}
\maprow{tilefig:84}{39}{A start from which we must go inwards}
\maprow{tilefig:82}{40}{An island of 215,967,229 Gaussian primes}
\maprow{tilefig:64}{41}{Effect of column order on the number of waiting reports}
\maprow{tilefig:65}{42}{A change in distance with identical reports}
\maprow{tilefig:85}{43}{Where to begin and where to stop}
\maprow{tilefig:86}{44}{Where each component supplies a crossing}
\maprow{tilefig:47}{45}{Eight ports use two pairs of marks}
\maprow{tilefig:48}{46}{A complete production-size tile and its report}
\maprow{tilefig:52}{47}{CPU and GPU ownership and a schematic schedule}
\maprow{tilefig:56}{48}{K36 full scans and the timer scopes of a separate audit}
\maprow{tilefig:57}{49}{Full scan and early exit on five matched annuli}
\maprow{tilefig:66}{50}{A walk which must change sides seven times}
\maprow{tilefig:77}{51}{Every prime survives}
\maprow{tilefig:61}{52}{Six active tiles in one column}
\maprow{tilefig:67}{53}{Why the four lists need common labels}
\maprow{tilefig:62}{54}{A crossing from two or three tile reports}
\maprow{tilefig:68}{55}{Walk lengths with and without the port representative}
\endgroup

\end{document}